\documentclass[aps,pre,twocolumn,nofootinbib,longbibliography,superscriptaddress]{revtex4-2}

\usepackage{amsmath,amssymb}
\usepackage{graphicx}
\usepackage{pgfplots}
\pgfplotsset{compat=1.16}
\usepgfplotslibrary{groupplots}
\usetikzlibrary{decorations.pathmorphing,decorations.pathreplacing,arrows.meta,calc}
\usepackage[colorlinks=true,linkcolor=blue!60!black,citecolor=blue!60!black,urlcolor=blue!60!black]{hyperref}

\newcommand{\ii}{\mathrm i}
\newcommand{\dd}{\mathrm d}
\newcommand{\A}{\mathcal A}
\newcommand{\matmethodsref}{\textit{Materials and Methods}}

\newcommand{\E}{\mathbb E}               
\newcounter{sibibctr}
\makeatletter
\DeclareRobustCommand{\sicite}[1]{[\def\si@sep{}\@for\si@k:=#1\do{\si@sep\ref{sibib:\si@k}\def\si@sep{,\,}}]}
\makeatother

\begin{document}

\title{Anderson delocalization as resonance width condensation}

\author{Yan V. Fyodorov}
\email{yan.fyodorov@kcl.ac.uk}
\affiliation{Department of Mathematics, King's College London, London WC2R 2LS, United Kingdom}

\begin{abstract}
A wave sent through a single channel into a finite lossless
disordered sample is totally reflected.
In an infinite metal, part of the flux escapes to infinity.
This spontaneous breakdown of reflection unitarity is a scattering
manifestation of broken noncompact symmetry in localization theory.
We derive an exact sum rule linking the loss of unitarity to
the widths of resonances, the complex poles of the reflection amplitude.
As the sample grows, an increasing number of poles collapse onto the real axis
in metals and insulators alike, with their individual widths vanishing.
We show, however, that only in a metal do these poles retain a finite nonzero
total width per unit energy. We call this phenomenon
\emph{resonance width condensation}. The width-weighted resonance
density then develops a $\delta$-function at zero width. Its weight equals the mean
logarithmic reflection loss, $-\langle\ln|r|\rangle$, and provides an order parameter
for the Anderson transition.
To study the onset of condensation, we construct an exactly solvable
model on a metric Bethe lattice of disordered wires
with random unitary vertices.
We obtain the exact threshold and the small-width asymptotics
of the resonance density in the insulator and at criticality.
On the metallic side a conical function describes rare events
with appreciable escape. We predict that the condensate weight
vanishes as the inverse square root of the correlation volume.
The unitary $\sigma$-model on the Bethe lattice gives the same leading behavior.
Diagonalization of the Anderson model on random regular
graphs confirms the condensation mechanism.
\end{abstract}

\maketitle

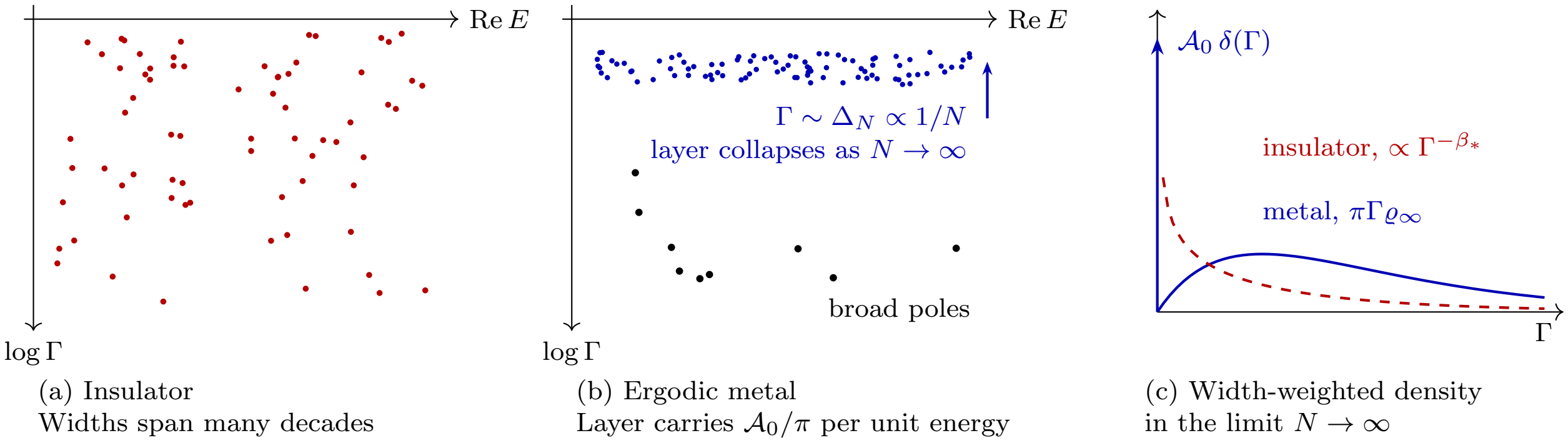
\begin{figure*}[t]
\centering
\begin{tikzpicture}[font=\footnotesize]
\pgfmathsetseed{11}
\begin{scope}
\draw[->] (0,0) -- (4.6,0) node[right]{$\mathrm{Re}\,E$};
\draw[->] (0.1,0.15) -- (0.1,-3.3) node[below]{$\log\Gamma$};
\foreach \i in {1,...,70}{
  \pgfmathsetmacro{\x}{0.35+4.0*rnd}
  \pgfmathsetmacro{\y}{-0.15-2.9*rnd^1.3}
  \fill[red!70!black] (\x,\y) circle (0.9pt);}
\node[anchor=north west, align=left] at (0.03,-3.7) {(a) Insulator\\ Widths span many decades};
\end{scope}
\begin{scope}[xshift=5.7cm]
\draw[->] (0,0) -- (4.6,0) node[right]{$\mathrm{Re}\,E$};
\draw[->] (0.1,0.15) -- (0.1,-3.3) node[below]{$\log\Gamma$};
\foreach \i in {1,...,90}{
  \pgfmathsetmacro{\x}{0.35+4.0*rnd}
  \pgfmathsetmacro{\y}{-0.35-0.35*rnd}
  \fill[blue!70!black] (\x,\y) circle (0.8pt);}
\foreach \i in {1,...,9}{
  \pgfmathsetmacro{\x}{0.35+4.0*rnd}
  \pgfmathsetmacro{\y}{-1.6-1.5*rnd}
  \fill[black] (\x,\y) circle (1.1pt);}
\draw[-{Stealth[length=4pt]}, thick, blue!70!black] (4.5,-1.05) -- (4.5,-0.45);
\node[align=right, anchor=east, blue!70!black] at (4.4,-1.05) {$\Gamma\sim\Delta_N\propto1/N$};
\node[align=right, anchor=east, blue!70!black] at (4.4,-1.4) {layer collapses as $N\to\infty$};
\node[align=left, anchor=west] at (2.7,-3.08) {broad poles};
\node[anchor=north west, align=left] at (0.03,-3.7) {(b) Ergodic metal\\ Layer carries $\A_0/\pi$ per unit energy};
\end{scope}
\begin{scope}[xshift=12.0cm, yshift=-3.1cm]
\draw[->] (0,0) -- (4.3,0) node[below left]{$\Gamma$};
\draw[->] (0,0) -- (0,3.2);
\draw[thick, blue!70!black, -{Stealth[length=5pt]}] (0,0) -- (0,2.9);
\node[blue!70!black, anchor=west] at (0.1,2.85) {$\A_0\,\delta(\Gamma)$};
\draw[thick, blue!70!black, domain=0:4.1, samples=60] plot (\x,{1.5*\x*exp(-0.9*\x)});
\draw[thick, red!70!black, dashed, domain=0.06:4.1, samples=80] plot (\x,{0.55*\x^(-0.35)*exp(-0.55*\x)});
\node[blue!70!black, anchor=west] at (1.0,1.05) {metal, $\pi\Gamma\varrho_\infty$};
\node[red!70!black, anchor=west] at (1.0,1.75) {insulator, $\propto\Gamma^{-\beta_*}$};
\node[anchor=north west, align=left] at (-0.25,-0.60) {(c) Width-weighted density\\ in the limit $N\to\infty$};
\end{scope}
\end{tikzpicture}
\caption{Resonance condensation at a single contact (schematic).
The poles of the reflection amplitude lie at $E_j-\ii\Gamma_j/2$.
In (a) and (b) widths increase downwards.
(a) In the insulator the total width per unit energy below
a cutoff vanishes as the cutoff tends to zero.
(b) In the ergodic metal illustrated here the typical width
in the collapsing layer is of order the mean level spacing
$\Delta_N$. The layer retains a finite total width
$\A_0/\pi$ per unit energy as $N\to\infty$.
(c) The limiting measure $\lim_{N\to\infty}\pi\Gamma\varrho_N(\Gamma)$
has
a $\delta$-function at zero width in the metal (Eq.~\ref{eq:delta}).
In our Bethe-lattice calculation $\varrho_\infty(\Gamma)$
approaches a finite nonzero value as $\Gamma\to0$
(Fig.~\ref{fig:rrg}d). The factor $\Gamma$ therefore makes
the regular contribution vanish linearly. The dashed curve shows the
integrable singularity $\Gamma^{-\beta_*}$ of the insulating
tree (Eq.~\ref{eq:resloc}).}
\label{fig:concept}
\end{figure*}

Send a wave into a disordered sample through a single-channel lead and remove all
absorption. Every finite sample returns the incident flux in full, and so does an infinite
insulator, whereas an infinite metal lets part of the flux escape to infinity and never return.
Delocalization thus manifests itself as a spontaneous breakdown of scattering
unitarity~\cite{Fyodorov2003}. In the field theory of Anderson localization the symmetry broken in
the metallic phase is the noncompact hyperbolic symmetry of the nonlinear
$\sigma$-model~\cite{Wegner1979,Efetov1983,EversMirlin2008}. Its analysis on the Bethe
lattice~\cite{Efetov1985,Efetov1987,Zirnbauer1986,Zirnbauer1986b,Verbaarschot1988} led
Zirnbauer~\cite{Zirnbauer1986,Zirnbauer1986b} to identify the corresponding order-parameter
function, which was later shown to describe the joint distribution of the real and imaginary parts
of the local Green function~\cite{MirlinFyodorov1994}. In a single-channel scattering experiment the
two phases are told apart by the probability of no return~\cite{Fyodorov2003},
\begin{equation}
 \tau=1-|r|^2,\qquad
 r=\lim_{\epsilon\to0}\,\lim_{N\to\infty}r_N(E+\ii\epsilon),
 \label{eq:tau}
\end{equation}
where $r_N$ is the reflection amplitude of a sample of $N$ sites and $\epsilon$ a uniform absorption
inside it.  In this order of limits the probability of no return $\tau$
is simply the probability of escape to infinity. The order of limits is essential: reversing it restores unit reflection in either phase.
In the insulator $\tau\simeq2\epsilon\,t_{\rm W}\to0$, with $t_{\rm W}$ the Wigner time delay, and the breakdown is
only induced by the absorption (\textit{SI Appendix}, section~S2.1).

The poles of the reflection amplitude of a finite sample are
the resonances~\cite{DyatlovZworski2019,DaviesPushnitski2011}.
A pole at $E_j-\ii\Gamma_j/2$ describes a wave that decays at rate
$\Gamma_j$. What happens to these rates at the Anderson transition?

For chaotic cavities random-matrix theory and the associated zero-dimensional $\sigma$-model give exact width statistics
with and without time-reversal symmetry
~\cite{SokolovZelevinsky1989,HaakeEtAl1992,FyodorovSommers1996,FyodorovSommers1997,SommersFyodorovTitov1999,FyodorovKhoruzhenko1999,FyodorovOsman2022,KurilovOstrovsky2026}.
Numerical~\cite{KottosSmilansky2000,GluckKolovskyKorsch2002} and
experimental tests~\cite{KuhlHoehmannMainStoeckmann2008,ChenAnlageFyodorov2021}
include observations of resonance trapping~\cite{PerssonEtAl2000}.
In one dimension the density of narrow resonances follows a
$\Gamma^{-1}$ law~\cite{TitovFyodorov2000,KunzShapiro2008,Feinberg2009,Klopp2016,FyodorovMeibohm2026,Fyodorov2026refl,TerraneoGuarneri2000,OssipovKottosGeisel2000,HerreraGonzalezMendezBermudezIzrailev2019}.
At perfect coupling the broad tail is proportional to
$\Gamma^{-2}$~\cite{FyodorovMeibohm2026,Fyodorov2026refl}.
Diffusion can produce an intermediate $\Gamma^{-3/2}$
regime~\cite{BorgonoviGuarneriShepelyansky1991,BarraGaspard2001,GaspardSparenberg2022,SkipetrovVanTiggelen2006,FyodorovSkvortsovTikhonov2024}.
In three dimensions the distribution of rescaled widths was found
numerically to be scale invariant at the mobility edge~\cite{KottosWeiss2002,Kottos2005}.

Resonance poles approach the real axis on both sides of the
transition. Here we show that the distinction lies in the
\emph{sum of their widths per unit energy}.
Add up the widths of all resonances narrower than a cutoff
$\Gamma_c$, take the infinite-volume limit first and then let
$\Gamma_c\to0$. In an insulator this sum vanishes. In a metal it
stays finite, although each individual width tends to zero.
The width-weighted density thus develops a $\delta$-function at zero
width (Fig.~\ref{fig:concept}), reminiscent of Bose--Einstein
condensation. Its weight measures escape to infinity through
a logarithmic moment of the probability of no return in
Eq.~\eqref{eq:tau}. Equivalently, it counts the events of coherent
perfect absorption at vanishing loss, each weighted by the loss
that produces it.

This result follows from a sum rule independent of the microscopic
scattering mechanism. We test the prediction for the Anderson
model by comparing direct diagonalization on random regular
graphs (RRG) with population dynamics on the infinite Bethe lattice.

To follow the order parameter analytically through the transition,
we construct an exactly solvable scattering model with the same critical
structure as the tight-binding Bethe lattice. Its edges are disordered
wires and its vertices carry random unitary scattering matrices.
The Bethe lattice has long served as a model of Anderson
localization~\cite{ACT1973,MirlinFyodorov1991,MirlinFyodorov1994,MillerDerrida1994,MirlinFyodorov1997,MonthusGarel2009,BST2010,DeLucaAltshulerKravtsovScardicchio2014,AltshulerCuevasIoffeKravtsov2016,KravtsovAltshulerIoffe2018,TikhonovMirlin2016,SonnerTikhonovMirlin2017,TikhonovMirlin2021,RizzoTarzia2024,BandeiraVecchiarelliTarzia2026,ScardicchioVanoni2026,VanoniKLA2026,RizzoTarziaVecchiarelli2026,ArenzZirnbauer2026}.
Its possible relevance to localization in Fock space has renewed
interest in this geometry~\cite{AltshulerGefenKamenevLevitov1997,BaskoAleinerAltshuler2006,TikhonovMirlin2021,JobstWarzelAltlandPollmann2026}.
Studies of RRGs have characterized the correlation volume
$N_\xi$ in the metal~\cite{BST2010,TikhonovMirlinSkvortsov2016,TikhonovMirlin2019a,TikhonovMirlin2019,TikhonovMirlin2021,KhaymovichKravtsov2021,ColmenarezLuitzKhaymovichDeTomasi2022,HerreKarcherTikhonovMirlin2023}.

On the metric tree rare branches with appreciable escape dominate
the width condensate weight near the transition. We predict that this weight
vanishes as $N_\xi^{-1/2}$. We also express the weight in terms
of the order-parameter function of the supersymmetric $\sigma$-model
for systems with broken time-reversal symmetry in any dimension.
On the Bethe lattice this relation gives the same leading critical behavior.


\section*{Results}

\subsection*{Where the missing flux appears in the poles}
For a lossless sample unitarity pairs each pole $E_j-\frac\ii2\Gamma_j$ of the reflection amplitude
$r_N(E)$ with a zero at its mirror image $E_j+\frac\ii2\Gamma_j$. Integrating
$-\ln|r_N(E+\ii\epsilon)|$ over $E$ gives a contribution
$\pi\min(2\epsilon,\Gamma_j)$ from each pair (\matmethodsref{}).
The corresponding sum rule per unit energy is
\begin{equation}
 \A_N(\epsilon)\equiv-\big\langle\ln|r_N(E+\ii\epsilon)|\big\rangle
 =\pi\!\int_0^\infty\!\dd\Gamma\,\varrho_N(\Gamma)\min(2\epsilon,\Gamma),
 \label{eq:sumrule}
\end{equation}
where $\varrho_N$ counts poles per unit energy and unit width.
We average over an energy window and, for ensembles, over disorder.
The integrated identity is exact on the full real axis for a finite
Hamiltonian. Equation~\eqref{eq:sumrule} holds locally up to edge effects
of the energy window and becomes exact for statistically
stationary resonance spectra.

When the loss exceeds all widths the sum gives
$\pi\langle\Gamma\rangle/\Delta$, with $\Delta$ the mean level spacing.
At such strong loss the reflection amplitude is smoothed over many
resonances, and for a self-averaging amplitude one has
$\A_N=-\ln|\langle r\rangle|$. With $T=1-|\langle r\rangle|^2$ the
transmission coefficient of the contact, the combination of the two results yields
the Moldauer--Simonius relation
$\langle\Gamma\rangle/\Delta=-\ln(1-T)/(2\pi)$~\cite{Moldauer1967,Simonius1974,FyodorovSommers1997,KurilovOstrovsky2026}.

Equation~\eqref{eq:sumrule} holds for any absorption $\epsilon\ge0$.
Its slope, $\A_N'=2\pi\,\mathcal N_N(\Gamma>2\epsilon)$, where $\mathcal N_N$ is the number
of poles per unit energy, counts the poles broader than
$2\epsilon$~\cite{ChenAnlageFyodorov2021,ChenAnlageFyodorov2021b}, and its curvature,
$\A_N''=-4\pi\varrho_N(2\epsilon)$, gives their
density~\cite{FyodorovSkvortsovTikhonov2024,FyodorovMeibohm2026,KurilovOstrovsky2026,Fyodorov2026refl}.
For a related logarithmic-potential approach see
Ref.~\cite{GaspardSparenberg2022}.  Combining the
function with its slope isolates the narrow poles,
\begin{equation}
 \A_N(\epsilon)-\epsilon\A_N'(\epsilon)=\pi\!\int_0^{2\epsilon}\!\Gamma\,\varrho_N(\Gamma)\,\dd\Gamma ,
 \label{eq:narrow}
\end{equation}
and removes any smooth background linear in $\epsilon$, such as the absorption during free
propagation along the wires of the tree model below.

At fixed $N$ the right-hand side of Eq.~\eqref{eq:narrow} vanishes
as $\epsilon\to0$: unitarity is restored in a finite sample.
Consider instead taking $N\to\infty$ first.
At fixed absorption $\epsilon>0$ the thermodynamic limit
$\A(\epsilon)=\lim_{N\to\infty}\A_N(\epsilon)$
exists, is finite and strictly positive, and is
independent of the boundary conditions imposed
far from the contact
(\textit{SI Appendix}, sections~S2.3 and S3.1).

The function $\A(\epsilon)$ inherits from $\A_N(\epsilon)$
monotonicity and concavity, but its intercept $\A_0=\A(0^+)$
can be nonzero: resonances whose widths vanish in the
thermodynamic limit contribute their full width to
Eq.~\eqref{eq:sumrule} at \emph{every} positive absorption.
The limiting width-weighted density then takes the form
(\matmethodsref{})
\begin{equation}
 \begin{gathered}
 \pi\Gamma\,\varrho_N(\Gamma)\ \longrightarrow\
 \A_0\,\delta(\Gamma)+\pi\Gamma\,\varrho_\infty(\Gamma),\\
 \A_0=-\tfrac12\big\langle\ln(1-\tau)\big\rangle ,
 \end{gathered}
 \label{eq:delta}
\end{equation}
with $\int_0^\infty\delta(\Gamma)\,\dd\Gamma=1$ and
$\varrho_\infty(\Gamma)=\lim_{N\to\infty}\varrho_N(\Gamma)$
at fixed $\Gamma>0$, the density of the poles that retain
a finite width.
The weight $\A_0$ is a logarithmic moment of the order
parameter $\tau$, Eq.~\eqref{eq:tau}, and is nonzero precisely
when unitarity is broken spontaneously. The zero-absorption
limit of the logarithmic average is discussed in
\textit{SI Appendix}, section~S2.3.
This $\delta$-function represents a condensate of resonance
width, analogous to the singular contribution to the momentum
distribution in Bose--Einstein condensation. A measurement of $\A''$ at positive absorption resolves
$\varrho_\infty(2\epsilon)$ but misses $\A_0$: the weight of the width
condensate is the constant of integration.

The two orders of limits thus probe different physical
properties. Taking $\epsilon\to0$ first preserves information
about the finite-size structure of individual eigenstates
and is the order employed in
Refs.~\cite{AltshulerIoffeKravtsov2016,KravtsovAltshulerIoffe2018}
to distinguish ergodic from nonergodic extended states on
the Bethe lattice. Taking $N\to\infty$ first, as in
Eq.~\eqref{eq:tau}, isolates the probability of escape to infinity.

The slope $\A'(0^+)$ of the thermodynamic-limit function $\A(\epsilon)$
at zero absorption counts the poles that retain a finite width.
Away from zeros of $r$ the Cauchy--Riemann
relations give $\partial_\epsilon\ln|r|=-\partial_E\arg r$.
The mean Wigner delay therefore gives the same count
(\textit{SI Appendix}, section~S2.3),
\begin{equation}
 \int_0^\infty\varrho_\infty(\Gamma)\,\dd\Gamma=\frac{\A'(0^+)}{2\pi}=\frac{\langle t_{\rm W}\rangle}{2\pi} .
 \label{eq:broad}
\end{equation}
This mean delay is finite in the metallic regime studied below.
It diverges in the insulator owing to the accumulation of narrow
resonances (\textit{SI Appendix}, sections~S7.1--S7.3).

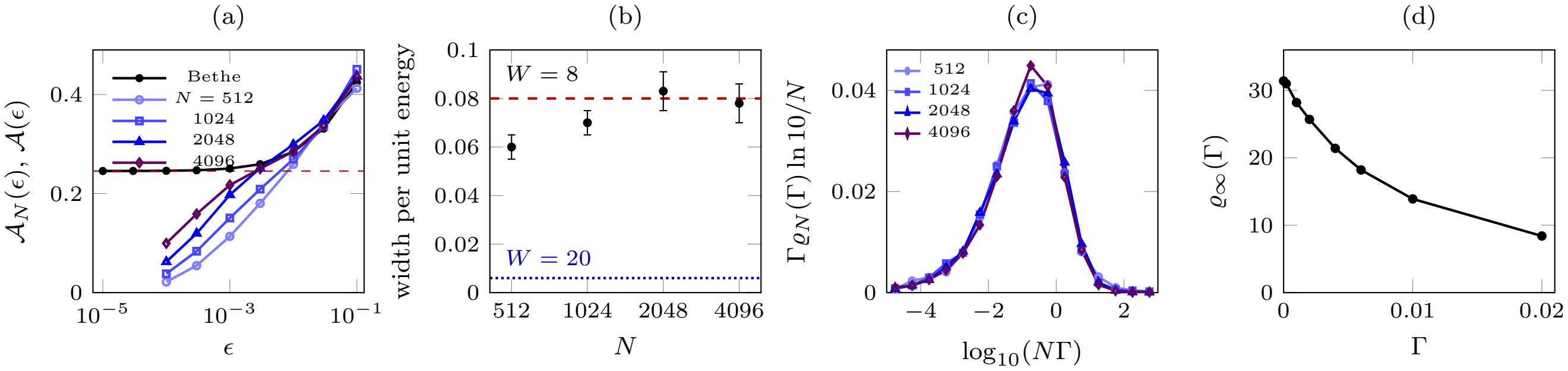
\begin{figure*}[t]
\centering
\begin{tikzpicture}
\begin{groupplot}[group style={group size=4 by 1,horizontal sep=1.40cm},
  scale only axis, width=3.02cm, height=2.7cm,
  tick label style={font=\scriptsize}, label style={font=\footnotesize},
  title style={font=\footnotesize, yshift=-3pt},
  legend style={font=\tiny, draw=none, fill=none, row sep=-2pt}]
\nextgroupplot[xmode=log, xlabel={$\epsilon$}, ylabel={$\A_N(\epsilon),\,\A(\epsilon)$},
  xmin=0.000007, xmax=0.13, ymin=0, ymax=0.49, legend pos=north west, title={(a)},
  xtick={1e-5,1e-3,1e-1}]
\addplot[black,thick,mark=*,mark size=0.9pt] coordinates {(0.00001,0.2456)(0.00003,0.2457)(0.0001,0.2460)(0.0003,0.2470)(0.001,0.2505)(0.003,0.2593)(0.01,0.2844)(0.03,0.3311)(0.1,0.4241)};
\addlegendentry{Bethe}
\addplot[blue!50,thick,mark=o,mark size=1.1pt] coordinates {(0.0001,0.0217)(0.0003,0.0546)(0.001,0.1136)(0.003,0.1803)(0.01,0.2590)(0.03,0.3445)(0.1,0.4125)};
\addlegendentry{$N=512$}
\addplot[blue!72,thick,mark=square,mark size=1.0pt] coordinates {(0.0001,0.0381)(0.0003,0.0837)(0.001,0.1507)(0.003,0.2089)(0.01,0.2695)(0.03,0.3363)(0.1,0.4509)};
\addlegendentry{$1024$}
\addplot[blue!90!black,thick,mark=triangle,mark size=1.3pt] coordinates {(0.0001,0.0623)(0.0003,0.1196)(0.001,0.1975)(0.003,0.2514)(0.01,0.2991)(0.03,0.3477)(0.1,0.4368)};
\addlegendentry{$2048$}
\addplot[violet!75!black,thick,mark=diamond,mark size=1.3pt] coordinates {(0.0001,0.0996)(0.0003,0.1588)(0.001,0.2172)(0.003,0.2502)(0.01,0.2852)(0.03,0.3363)(0.1,0.4356)};
\addlegendentry{$4096$}
\addplot[red!70!black, dashed, domain=0.000007:0.13, samples=2, forget plot] {0.2455};
\nextgroupplot[xlabel={$N$}, xmode=log, log basis x=2, xmin=420, xmax=5000,
  xtick={512,1024,2048,4096}, xticklabels={512,1024,2048,4096},
  ylabel={width per unit energy}, ymin=0, ymax=0.10, title={(b)},
  yticklabel style={/pgf/number format/fixed, /pgf/number format/precision=2}]
\addplot[red!70!black, thick, dashed] coordinates {(420,0.080)(5000,0.080)};
\addplot[black, only marks, mark=*, mark size=1.2pt, error bars/.cd, y dir=both, y explicit]
  coordinates {(512,0.060)+-(0,0.005) (1024,0.070)+-(0,0.005) (2048,0.083)+-(0,0.008) (4096,0.078)+-(0,0.008)};
\addplot[blue!60!black, densely dotted, thick] coordinates {(420,0.006)(5000,0.006)};
\node[font=\scriptsize, blue!60!black, anchor=south west] at (axis cs:440,0.007) {$W=20$};
\node[font=\scriptsize, black, anchor=south west] at (axis cs:440,0.083) {$W=8$};
\nextgroupplot[xmin=-5, xmax=3, ymin=0, ymax=0.048,
  xlabel={$\log_{10}(N\Gamma)$}, ylabel={$\Gamma\varrho_N(\Gamma)\ln10/N$},
  title={(c)}, legend pos=north west, scaled y ticks=false,
  legend style={at={(0.01,0.985)},anchor=north west,inner sep=1pt},
  legend image post style={xscale=0.48},
  ytick={0,0.02,0.04},
  yticklabel style={/pgf/number format/fixed, /pgf/number format/precision=2}]
\addplot[blue!50, thick, mark=o, mark size=1.0pt] coordinates {(-4.75,0.00071) (-4.25,0.00234) (-3.75,0.00305) (-3.25,0.00407) (-2.75,0.00793) (-2.25,0.01495) (-1.75,0.02523) (-1.25,0.03571) (-0.75,0.04069) (-0.25,0.04120) (0.25,0.02370) (0.75,0.00804) (1.25,0.00315) (1.75,0.00102) (2.25,0.00041)};
\addlegendentry{$512$}
\addplot[blue!72, thick, mark=square, mark size=0.9pt] coordinates {(-4.75,0.00086) (-4.25,0.00140) (-3.75,0.00298) (-3.25,0.00580) (-2.75,0.00788) (-2.25,0.01546) (-1.75,0.02495) (-1.25,0.03359) (-0.75,0.04143) (-0.25,0.03789) (0.25,0.02355) (0.75,0.00842) (1.25,0.00198) (1.75,0.00058) (2.25,0.00041) (2.75,0.00023)};
\addlegendentry{$1024$}
\addplot[blue!90!black, thick, mark=triangle, mark size=1.2pt] coordinates {(-4.75,0.00076) (-4.25,0.00148) (-3.75,0.00252) (-3.25,0.00506) (-2.75,0.00816) (-2.25,0.01582) (-1.75,0.02342) (-1.25,0.03387) (-0.75,0.04033) (-0.25,0.03942) (0.25,0.02574) (0.75,0.00964) (1.25,0.00203) (1.75,0.00041) (2.25,0.00010) (2.75,0.00008)};
\addlegendentry{$2048$}
\addplot[violet!75!black, thick, mark=diamond, mark size=1.2pt] coordinates {(-4.75,0.00104) (-4.25,0.00139) (-3.75,0.00256) (-3.25,0.00446) (-2.75,0.00779) (-2.25,0.01339) (-1.75,0.02296) (-1.25,0.03597) (-0.75,0.04490) (-0.25,0.04082) (0.25,0.02282) (0.75,0.00844) (1.25,0.00155) (1.75,0.00037) (2.25,0.00009) (2.75,0.00009)};
\addlegendentry{$4096$}
\nextgroupplot[xmin=0, xmax=0.021, ymin=0, ymax=36,
  xlabel={$\Gamma$}, ylabel={$\varrho_\infty(\Gamma)$},
  title={(d)}, scaled x ticks=false, xtick={0,0.01,0.02},
  xticklabel style={/pgf/number format/fixed}]
\addplot[black, thick, mark=*, mark size=1.1pt] coordinates {(0,31.4) (2e-4,31.0) (1e-3,28.2) (2e-3,25.7) (4e-3,21.4) (6e-3,18.2) (1e-2,13.9) (2e-2,8.4)};
\end{groupplot}
\end{tikzpicture}
\caption{Resonance condensation in the Anderson model on random regular
graphs of $N$ sites and on the infinite Bethe lattice.
We use $K=2$, box disorder of width $W$, coupling $g=1$ at
one site and $|E|<0.4$.
(a) At $W=8$ the finite-graph curves $\A_N(\epsilon)$ fall to zero as
$\epsilon\to0$ and approach the infinite-lattice curve as $N$ grows.
On the infinite lattice $\A(\epsilon)$ tends
to $\A_0=0.2455$ (dashed line).
(b) Total width per unit energy below $\Gamma_c=0.02$.
The dots give the sums over individual poles at $W=8$. The dashed line
includes both the condensate and the finite-width contribution
below the same cutoff. The dotted line marks the largest such sum found at $W=20$ for any $N$.
Since the sum also includes poles of finite width below the cutoff,
it bounds any condensate from above.
(c) Pole density at $W=8$ per unit energy and unit
$\log_{10}(N\Gamma)$, divided by $N$. The approximate collapse
for $512\le N\le4096$ is consistent with the ergodic scaling
$\Gamma\sim1/N$ on these graphs.
(d) Density of poles of finite width at $W=8$ from the
Kac--Rice formula (Eq.~\ref{eq:KR}) on the infinite Bethe lattice.}
\label{fig:rrg}
\end{figure*} 

The probability of no return is directly linked to the spectral type of the underlying
Hamiltonian $H$ of the closed medium, as seen from the contact. Write the local Green function at the contact, in units of
its clean value, as $\mathcal K=u-\ii v$, so that $v$ is the local density of states~\cite{FyodorovSavin2004}.
Then $r=(1-\ii\mathcal K)/(1+\ii\mathcal K)$ (\matmethodsref{}), and
\begin{equation}
 \tau=\frac{4v}{(1+v)^2+u^2} .
 \label{eq:LDOS}
\end{equation}
For almost every energy $E$ the condition $\tau>0$ is equivalent
to $v$ having a finite nonzero limit as the absorption is removed,
i.e.\ to absolutely continuous spectrum of $H$ (extended states) at
$E$~\cite{AizenmanWarzel2011}. The discrete pole representation is then no longer appropriate for the infinite system. Its reflection amplitude $r(E+\ii\epsilon)$
nevertheless remains analytic in the upper half-plane $\epsilon>0$. Resonances that retain a finite
width in the thermodynamic limit can therefore still be identified
through the zeros of $r$ in the upper half-plane, the limits of the mirror images of the poles. 
Converting the density of zeros at height $\Gamma/2$ to a
density per unit width gives the Kac--Rice formula
(\matmethodsref{}),
\begin{equation}
 \varrho_\infty(\Gamma)=\tfrac12\Big\langle|\partial_Er|^2\,\delta^2(r)\Big\rangle_{E+\ii\Gamma/2},
 \label{eq:KR}
\end{equation}
with $\delta^2$ the $\delta$-function in the plane of $r$.

In the ergodic metal of Fig.~\ref{fig:concept}b an extended
state has a typical intensity of order $1/N$ at the contact.
At fixed coupling its width is typically of order the mean
level spacing $\Delta_N$. More generally, in the metal only a finite number of poles per
unit energy keep a finite width (Eq.~\eqref{eq:broad}), so almost
all of the $1/\Delta_N$ poles per unit energy belong to the
collapsing layer. Since this layer carries the total width
$\A_0/\pi$ per unit energy, its mean width obeys the
Moldauer--Simonius form
$\langle\Gamma\rangle_{\rm layer}/\Delta_N\simeq\A_0/\pi$
(\textit{SI Appendix}, section~S2.4).
The value of the mean, however, leaves open how the resonances
of the collapsing layer share the total width among themselves.

The segregation of resonance widths invites comparison with
resonance trapping~\cite{SokolovZelevinsky1989,FyodorovSommers1997,PerssonEtAl2000}.
There, as the coupling to an open channel increases, a few broad
resonances acquire most of the total width at the expense
of the remaining narrow ones. In contrast, in resonance width condensation it is the narrow
resonances themselves that carry the effect. As the system grows at fixed
coupling to the contact, their individual widths vanish
yet their sum per unit energy remains finite in the metal. 
It is this sum that vanishes, with a critical behavior of its own, at the Anderson transition.

A different analogy is offered by Smilansky's irreversible
quantum graph~\cite{Smilansky2004,Solomyak2004}.
There an oscillator attached to a vertex opens an internal
continuum once its coupling exceeds a critical value.
In our case the continuum supporting irreversible decay emerges
at the Anderson transition, through delocalization of
the medium itself. The condensate weight $\A_0$ is thus
an order parameter of a disorder-driven phase transition.

\subsection*{A test with a single open channel}
For the Anderson model on RRG the poles are the eigenvalues of the effective non-Hermitian
Hamiltonian $H-\ii g|0\rangle\langle0|$~\cite{FyodorovSommers1997,SokolovZelevinsky1989}, and
the logarithmic reflection loss can be evaluated exactly from them using Eq.~\eqref{eq:jensen}, or through the width sums in Eq.~\eqref{eq:sumrule}. We take degree three ($K=2$), unit hopping,
box disorder of width $W$, coupling $g=1$ at one site and energies $|E|<0.4$
(\matmethodsref{}). In the metallic phase at
$W=8$, population dynamics on the infinite Bethe lattice gives
$\A_0=0.2455$. The finite-graph curves for $\A_N(\epsilon)$
follow the infinite-lattice curve above a few level spacings
and fall to zero as $\epsilon$ decreases further
(Fig.~\ref{fig:rrg}a). As $N$ grows they approach the
infinite-lattice curve at ever smaller $\epsilon$.

Figure~\ref{fig:rrg}b tests the width sum in Eq.~\eqref{eq:bound}
(\textit{SI Appendix}, section~S8.1).
For $\Gamma_c=0.02$ we expect a total width of $0.080$
per unit energy below the cutoff. The condensate contributes
$\A_0/\pi\simeq0.0781$ and poles of finite width contribute
about $0.002$. Direct summation on graphs of $512$, $1024$, $2048$
and $4096$ sites gives $0.060(5)$, $0.070(5)$, $0.083(8)$ and
$0.078(8)$, respectively. The two largest graphs agree with the
prediction within the quoted uncertainty.

Figure~\ref{fig:rrg}c counts poles irrespective of their widths.
The histograms of $N\Gamma$ nearly coincide for
$512\le N\le4096$, consistent with typical widths of order
$1/N$ on these graphs. There are about $0.106N$ poles
per unit energy. By Eq.~\eqref{eq:broad} the infinite-lattice mean delay predicts
$\langle t_{\rm W}\rangle/2\pi=0.81$ poles of finite width
per unit energy. Their density from Eq.~\eqref{eq:KR} reaches
its maximum $\varrho_\infty(0^+)\simeq31$ at zero width
(Fig.~\ref{fig:rrg}d). The collapsing layer, with widths of order $1/N$,
and the poles of finite width therefore overlap in width at finite $N$.

At $W=20$, on the localized side of $W_c\simeq18.17$~\cite{TikhonovMirlin2021}, the widths spread over ten
decades, but the poles below the same cutoff carry at most $0.006$ per unit energy, 
consistent with the absence of a width condensate in the localized phase.


\begin{figure*}[t]
\centering
\begin{tikzpicture}[
  wire/.style={line width=0.5pt, black!70,
    decorate, decoration={random steps, segment length=1.3pt, amplitude=0.6pt}},
  hiwire/.style={line width=0.9pt, red!75!black,
    decorate, decoration={random steps, segment length=1.3pt, amplitude=0.8pt}},
  vtx/.style={circle, draw=black, fill=gray!25, inner sep=0pt, minimum size=5.5pt},
  hivtx/.style={circle, draw=red!75!black, fill=red!15, inner sep=0pt, minimum size=6.5pt},
  lab/.style={font=\footnotesize}]
\pgfmathsetseed{7}
\begin{scope}[scale=0.56]
\fill[red!6] (0,0) -- (-3.5,-1.65) -- (-6.15,-5.4) -- (-0.25,-5.4) -- (-1.35,-3.0) -- (-2.92,-1.65) -- cycle;
\coordinate (O) at (0,0);
\foreach \i/\x in {1/-3.2,2/3.2} \coordinate (a\i) at (\x,-1.7);
\foreach \i/\x in {1/-4.8,2/-1.6,3/1.6,4/4.8} \coordinate (b\i) at (\x,-3.2);
\foreach \i/\x in {1/-5.6,2/-4.0,3/-2.4,4/-0.8,5/0.8,6/2.4,7/4.0,8/5.6}
  \coordinate (c\i) at (\x,-4.6);
\draw[hiwire] (O) -- (a1);
\draw[wire] (O) -- (a2);
\foreach \p/\q in {a1/b1,a1/b2,a2/b3,a2/b4,b1/c1,b1/c2,b2/c3,b2/c4,b3/c5,b3/c6,b4/c7,b4/c8}
  \draw[wire] (\p) -- (\q);
\foreach \j in {1,...,8}{
  \draw[black!45, densely dashed] (c\j) -- ++(-0.35,-0.7);
  \draw[black!45, densely dashed] (c\j) -- ++(0.35,-0.7);}
\node[lab, black!60] at (0,-5.75) {$\cdots$ infinite tree $\cdots$};
\foreach \p in {O,a2,b1,b2,b3,b4,c1,c2,c3,c4,c5,c6,c7,c8} \node[vtx] at (\p) {};
\node[hivtx] at (a1) {};
\draw[line width=1.5pt, blue!70!black] (O) -- (0,1.7);
\draw[-{Stealth[length=4pt]}, blue!70!black] (-0.4,1.6) -- node[left,lab]{$e^{-\ii kx}$} (-0.4,0.5);
\draw[-{Stealth[length=4pt]}, blue!70!black] (0.4,0.5) -- node[right,lab]{$r\,e^{\ii kx}$} (0.4,1.6);
\node[lab, blue!70!black] at (0,2.05) {lead};
\node[lab, red!75!black, anchor=south east] at (-0.45,-0.15) {$r_e$};
\node[lab, red!75!black, anchor=east] at ($(a1)+(-0.25,0.1)$) {$\rho_v$};
\node[lab] at ($(a1)+(-1.13,-0.38)$) {$r_1$};
\node[lab] at ($(a1)+(1.12,-0.38)$) {$r_2$};
\draw[black!60] (1.75,-0.92) -- (2.6,-0.25) node[right, lab, black, align=left]{wire $L$, $\gamma$};
\draw[black!60] ($(b4)+(0.15,0.12)$) -- (5.3,-2.3) node[above, lab, black]{CUE/COE};
\node[font=\small\bfseries] at (-6.0,1.9) {(a)};
\end{scope}
\begin{scope}[shift={(6.0,-1.55)}, scale=1.45]
\fill[gray!6] (0,0) circle (1);
\draw[line width=1.0pt] (0,0) circle (1);
\draw[black!60] (0.62,0.79) -- (0.70,1.08) node[above, lab, black]{$|r|=1$};
\fill (0,0) circle (0.6pt);
\coordinate (rho) at (0.340,0.247);
\draw[blue!70!black, dashed] (0.25053,0.18201) circle (0.47842);
\draw[-{Stealth[length=3pt]}, blue!70!black] plot[smooth] coordinates {(0.34000,0.24700) (0.39486,0.25329) (0.44691,0.26073) (0.49631,0.26913) (0.54320,0.27832) (0.58772,0.28816) (0.63003,0.29853) (0.67024,0.30934) (0.70848,0.32047)};
\draw[-{Stealth[length=3pt]}, blue!70!black] plot[smooth] coordinates {(0.34000,0.24700) (0.37516,0.28938) (0.40901,0.32905) (0.44161,0.36624) (0.47299,0.40116) (0.50322,0.43400) (0.53235,0.46493) (0.56042,0.49410) (0.58748,0.52165)};
\draw[-{Stealth[length=3pt]}, blue!70!black] plot[smooth] coordinates {(0.34000,0.24700) (0.33580,0.30262) (0.33434,0.35674) (0.33539,0.40923) (0.33873,0.46002) (0.34413,0.50903) (0.35139,0.55623) (0.36031,0.60158) (0.37069,0.64510)};
\draw[-{Stealth[length=3pt]}, blue!70!black] plot[smooth] coordinates {(0.34000,0.24700) (0.29690,0.28431) (0.25544,0.32453) (0.21590,0.36756) (0.17854,0.41326) (0.14363,0.46147) (0.11141,0.51200) (0.08209,0.56460) (0.05587,0.61904)};
\draw[-{Stealth[length=3pt]}, blue!70!black] plot[smooth] coordinates {(0.34000,0.24700) (0.28216,0.24207) (0.22118,0.23875) (0.15689,0.23732) (0.08914,0.23812) (0.01777,0.24152) (-0.05736,0.24795) (-0.13638,0.25791) (-0.21936,0.27193)};
\draw[-{Stealth[length=3pt]}, blue!70!black] plot[smooth] coordinates {(0.34000,0.24700) (0.30348,0.20164) (0.26556,0.15300) (0.22619,0.10076) (0.18534,0.04453) (0.14298,-0.01612) (0.09911,-0.08167) (0.05374,-0.15266) (0.00691,-0.22974)};
\draw[-{Stealth[length=3pt]}, blue!70!black] plot[smooth] coordinates {(0.34000,0.24700) (0.34718,0.19002) (0.35756,0.13187) (0.37137,0.07276) (0.38881,0.01294) (0.41008,-0.04731) (0.43534,-0.10767) (0.46472,-0.16777) (0.49833,-0.22725)};
\draw[-{Stealth[length=3pt]}, blue!70!black] plot[smooth] coordinates {(0.34000,0.24700) (0.38446,0.21266) (0.43000,0.18133) (0.47635,0.15301) (0.52325,0.12766) (0.57046,0.10525) (0.61775,0.08569) (0.66490,0.06889) (0.71172,0.05474)};
\fill[red!75!black] (rho) circle (0.9pt);
\draw[red!75!black, thin] (rho) -- (-0.33,0.50) node[left,lab,inner sep=1pt] {$\rho_v$};
\node[lab, blue!70!black, anchor=north, align=center] at (0,-1.05)
  {$\cosh d_{\rm w}=2/T_{\rm w}-1$};
\node[font=\small\bfseries] at (-1.1,1.25) {(b)};
\end{scope}
\begin{scope}[shift={(8.9,-4.0)}]
\begin{axis}[scale only axis, width=4.9cm, height=3.5cm, xmin=0, xmax=1.2, ymin=0, ymax=0.4, clip=false,
  xlabel={$\gamma L$}, ylabel={$|\beta-\tfrac12|$},
  tick label style={font=\scriptsize}, label style={font=\footnotesize}, ylabel style={yshift=-3pt}]
\addplot[blue!80!black, thick] coordinates {(0.0200,0.3788) (0.0300,0.3722) (0.0400,0.3655) (0.0500,0.3590) (0.0600,0.3525) (0.0700,0.3461) (0.0800,0.3397) (0.0900,0.3334) (0.1000,0.3271) (0.1100,0.3208) (0.1200,0.3146) (0.1300,0.3084) (0.1400,0.3022) (0.1500,0.2961) (0.1600,0.2900) (0.1700,0.2838) (0.1800,0.2777) (0.1900,0.2716) (0.2000,0.2655) (0.2100,0.2594) (0.2200,0.2532) (0.2300,0.2471) (0.2400,0.2409) (0.2500,0.2347) (0.2600,0.2285) (0.2700,0.2222) (0.2800,0.2158) (0.2900,0.2094) (0.3000,0.2029) (0.3100,0.1964) (0.3200,0.1897) (0.3300,0.1830) (0.3400,0.1761) (0.3500,0.1690) (0.3600,0.1618) (0.3700,0.1544) (0.3800,0.1468) (0.3900,0.1389) (0.4000,0.1306) (0.4100,0.1220) (0.4200,0.1129) (0.4300,0.1031) (0.4400,0.0925) (0.4500,0.0807) (0.4600,0.0672) (0.4700,0.0504) (0.4800,0.0245) (0.4831,0.0000)};
\addplot[red!80!black, thick] coordinates {(0.4831,0.0000) (0.4900,0.0362) (0.5000,0.0565) (0.5100,0.0710) (0.5200,0.0828) (0.5300,0.0930) (0.5400,0.1020) (0.5500,0.1102) (0.5600,0.1177) (0.5700,0.1247) (0.5800,0.1312) (0.5900,0.1373) (0.6000,0.1430) (0.6100,0.1485) (0.6200,0.1537) (0.6300,0.1586) (0.6400,0.1633) (0.6500,0.1679) (0.6600,0.1722) (0.6700,0.1764) (0.6800,0.1805) (0.6900,0.1843) (0.7000,0.1881) (0.7100,0.1917) (0.7200,0.1953) (0.7300,0.1987) (0.7400,0.2020) (0.7500,0.2052) (0.7600,0.2083) (0.7700,0.2114) (0.7800,0.2144) (0.7900,0.2172) (0.8000,0.2201) (0.8100,0.2228) (0.8200,0.2255) (0.8300,0.2281) (0.8400,0.2306) (0.8500,0.2331) (0.8600,0.2356) (0.8700,0.2379) (0.8800,0.2403) (0.8900,0.2425) (0.9000,0.2448) (0.9100,0.2470) (0.9200,0.2491) (0.9300,0.2512) (0.9400,0.2533) (0.9500,0.2553) (0.9600,0.2573) (0.9700,0.2592) (0.9800,0.2611) (0.9900,0.2630) (1.0000,0.2648) (1.0100,0.2666) (1.0200,0.2684) (1.0300,0.2702) (1.0400,0.2719) (1.0500,0.2736) (1.0600,0.2752) (1.0700,0.2768) (1.0800,0.2785) (1.0900,0.2800) (1.1000,0.2816) (1.1100,0.2831) (1.1200,0.2846) (1.1300,0.2861) (1.1400,0.2875) (1.1500,0.2890) (1.1600,0.2904) (1.1700,0.2918) (1.1800,0.2932) (1.1900,0.2945) (1.2000,0.2959)};
\addplot[blue!80!black, dashed, domain=0.02:0.4831, samples=100] {sqrt(0.19148*(0.4831-x))};
\addplot[red!80!black, dashed, domain=0.4831:1.2, samples=100] {sqrt(0.19148*(x-0.4831))};
\draw[black!50, densely dotted] (axis cs:0.4831,0) -- (axis cs:0.4831,0.4);
\node[font=\scriptsize, anchor=west] at (axis cs:0.4831,0.37) {$\gamma L_c$};
\node[font=\scriptsize, blue!80!black, align=center] at (axis cs:0.2,0.06) {delocalized\\ $\beta=\frac12\pm\ii\sigma$};
\node[font=\scriptsize, red!80!black, align=center] at (axis cs:0.95,0.06) {localized\\ $\beta_*,\ 1-\beta_*$};
\node[font=\small\bfseries] at (axis cs:-0.25,0.43) {(c)};
\end{axis}
\end{scope}
\end{tikzpicture}
\caption{Scattering on a regular tree of disordered wires.
(a) A single lead probes the root ($K=2$). The child amplitudes
$r_1,r_2$ determine the load $\rho_v$ at the vertex.
Propagation through the highlighted wire gives $r_e$.
(b) A lossless wire preserves hyperbolic distances
(Eq.~\ref{eq:hyp}). For the radial distribution the angular
average is equivalent to a step of length $d_{\rm w}$ in a
uniformly distributed direction from $\rho_v$. The dashed
circle shows the possible endpoints.
(c) For COE vertices and $K=2$ the two real roots
$\beta_*,1-\beta_*$ of $m(\beta)=1$ (red) merge at
$\gamma L_c=2\ln(4/\pi)$ and continue as
$\tfrac12\pm\ii\sigma$ (blue). Solid curves give the distance
of either root from $\tfrac12$ using Eq.~\ref{eq:m}.
Dashed curves give the square-root approximation
of Eq.~\ref{eq:sigma}.}
\label{fig:model}
\end{figure*}
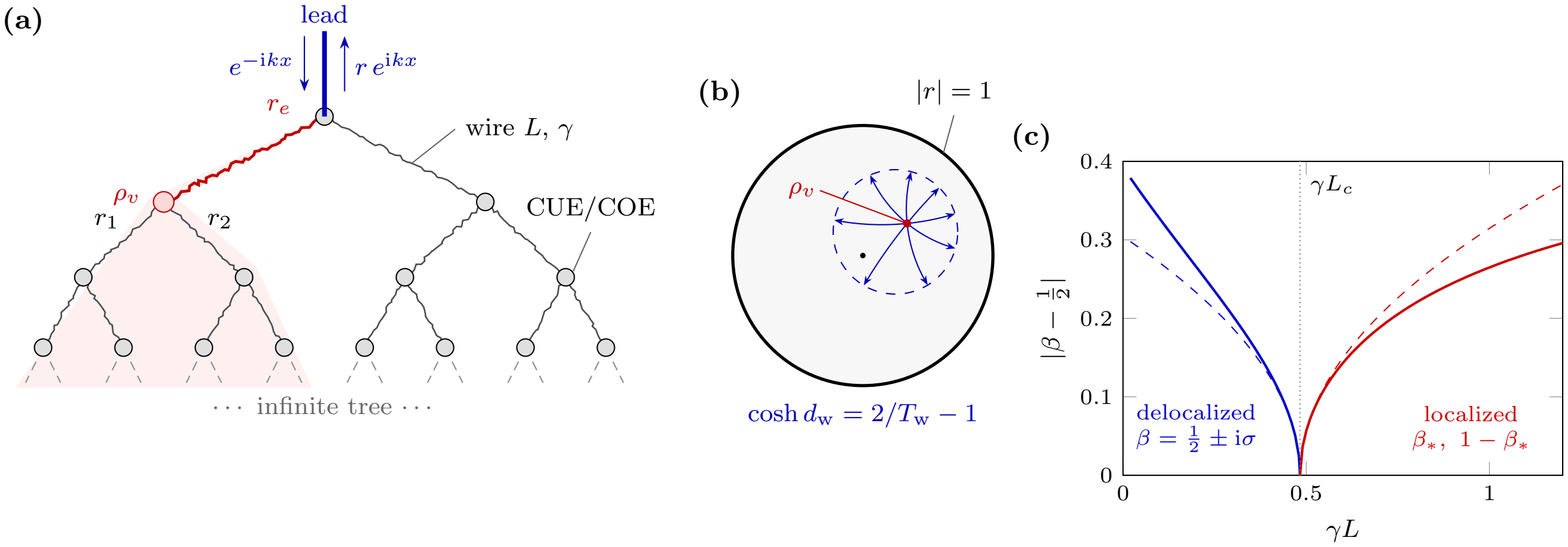

\subsection*{Zeros: perfect absorption and reflectionless coupling}
Each pole has a mirror zero at $E_j+\ii\Gamma_j/2$.
A uniform loss $\epsilon=\Gamma_j/2$ therefore makes the sample
perfectly absorbing at the real energy $E_j$. This is the time
reverse of lasing at threshold~\cite{ChongEtAl2010,WanEtAl2011}.
Coherent perfect absorption has been studied statistically in
chaotic cavities~\cite{LiEtAl2017,FyodorovSuwunnaratKottos2017,FyodorovOsman2022}
and realized in a disordered medium~\cite{PichlerEtAl2019}.
The density of these events in the $(E,\epsilon)$ plane is
$2\varrho_N(2\epsilon)$. Equation~\eqref{eq:narrow} counts events
below the loss cutoff with weight $2\pi$ times the loss at each event.
In the metal this weighted count per unit energy tends to $\A_0$
when the infinite-volume limit comes first. In the insulator
even a tiny loss can critically couple a distant localized state,
yet the weighted count vanishes (\textit{SI Appendix}, section~S2.5).

For $\Gamma_j\ll\epsilon$ each zero lowers $|r|$ by an amount
of order $\Gamma_j/\epsilon$ over an energy interval of order $\epsilon$.
The overlapping dips yield $0<|r|<1$ at generic energies in the
infinite metal as absorption is removed (\matmethodsref{}).
In a finite sample perfect absorption ($r=0$) requires tuning
of both the incident energy and the absorption
strength~\cite{SweeneyHsuStone2020}.
Let $p(0)$ be the probability density of $r$ at the centre of
the unit disc. Two identities relate reflection statistics to
the widths (\matmethodsref{}),
\begin{equation}
 \begin{gathered}
 \A_0=\int_0^1\frac{\dd\rho}{\rho}\,{\rm Prob}(|r|<\rho),\\
 \varrho_\infty(0^+)=\tfrac12\,p(0)\,\big\langle|\partial_Er|^2\big\rangle_{r=0},
 \end{gathered}
 \label{eq:dual}
\end{equation}
where the second follows from Eq.~\eqref{eq:KR} for a regular
joint distribution at $r=0$. A positive $p(0)$ implies $\A_0>0$.
A clean medium with a mismatched contact illustrates why the
converse fails. Its fixed reflection amplitude $0<|r_0|<1$
gives $\A_0=-\ln|r_0|$ even though $p(0)=0$.

On the tight-binding Bethe lattice at $W=8$ we find
$p(0)=0.097$ and $\langle|\partial_E r|^2\rangle_{r=0}\simeq630$,
consistent with Fig.~\ref{fig:rrg}d. Near the transition the
same rare configurations dominate both $p(0)$ and $\A_0$
(\textit{SI Appendix}, section~S8.2).

\subsection*{An exactly solvable metric Bethe lattice}
The natural geometry of one-channel reflection is hyperbolic. Inserting a lossless scatterer into the
lead in front of a load turns the reflection amplitude of the load into that of the combined system
by a fractional-linear map of the unit disc $|r|\le1$ onto itself. As Gertsenshtein and Vasil'ev observed for
waveguides with random inhomogeneities~\cite{GertsenshteinVasilev1959}, such maps preserve the
distances of the Lobachevsky (hyperbolic) plane, here in the form of the Poincar\'e disc $|r|\le1$, or
equivalently of the Poincar\'e half-plane $v>0$ of the local Green function $\mathcal K=u-\ii v$.
The hyperbolic distance $d$ of $r$ from the centre $r=0$ of the disc is the
logarithm of the standing-wave ratio, $e^d=(1+|r|)/(1-|r|)$. It is related to the
probability of no return $\tau=1-|r|^2$ and to the local Green function by
\begin{equation}
 \tau=\frac1{\cosh^2(d/2)},\quad
 \cosh d=\frac{1+|r|^2}{1-|r|^2}=\frac{u^2+v^2+1}{2v} .
 \label{eq:hyp}
\end{equation}
Unitarity is restored when $r$ runs off to the unit circle, infinitely far away, and broken when $r$
stays at a finite distance. The variable $\cosh d$ is the variable of the $\sigma$-model order-parameter
function~\cite{MirlinFyodorov1994}, read in the disc of reflection amplitudes.

Consider an infinite regular metric tree, in which every vertex has $K+1$ neighbours (branching number
$K\ge2$), with a single-channel lead attached to the root
(Fig.~\ref{fig:model}a). Each edge is a single-channel wire of length $L$ with an independent
white-noise potential, $\langle V(x)V(x')\rangle=D\,\delta(x-x')$. We work in the high-energy regime $k\gg\gamma$,
where $\gamma=D/(8k^2)$ is the Lyapunov exponent
of a single disordered wire. 
For a wire of arbitrary length $L$ the transmission obeys
$\langle\ln T_{\rm w}\rangle=-2\gamma L$
\cite{Abrikosov1981,Melnikov1980}. At each vertex the
$K+1$ waves scatter through an independent $(K+1)\times(K+1)$ matrix from the circular unitary (CUE) or
orthogonal (COE) ensemble, the scattering matrix of a small chaotic dot with ideal contacts. Absorption is introduced along the wires by replacing
$E=k^2$ with $E+\ii\epsilon$. To leading order in $\epsilon$
this amounts to $k\to k+\ii\epsilon/2k$. The vertices remain lossless.
 In the high-energy limit the right- and left-moving envelopes of the wave on a wire obey a one-dimensional Dirac
equation with complex white-noise backscattering (\textit{SI Appendix}, section~S3.0).  We take this limiting scattering problem as the definition of the exactly 
solvable model. The unitary vertex conditions make the operator on
the tree self-adjoint, in the orthogonal (COE) or unitary (CUE) class, and its mean density of
states is that of a free wire at any disorder (\textit{SI Appendix}, sections~S3.0 and S3.7). The model is thus a quantum graph~\cite{KottosSmilansky2000}
akin to the scattering networks of Shapiro~\cite{Shapiro1983}.
It shares the branching geometry of the directed network of Chalker and Siak~\cite{ChalkerSiak1990}.
In their model flux propagates along unidirectional links
carrying random phases. All nodes have the same scattering strength and time-reversal symmetry is broken.
In our model the links are disordered wires which support
backscattering and localization. The vertex scattering matrices
are random and can either preserve or break time-reversal symmetry.

Longer wires suppress transmission while branching multiplies
the paths of escape. The dimensionless wire length $\gamma L$
is thus the control parameter of the localization transition in our model.
It plays the role of the disorder strength $W$ in the
tight-binding model.

The reflection amplitude $r_e$ of a branch is related to those
of its $K$ children $r_c$ through the composition of a vertex
and a wire transformation (Fig.~\ref{fig:model}a).
Both transformations are fractional-linear in each individual
reflection amplitude. In the absence of absorption the wire
transformation is a hyperbolic isometry. The same holds for
the vertex transformation acting on one child amplitude
when all other children reflect unitarily
(Fig.~\ref{fig:model}b and \matmethodsref{}).
Along a lossless white-noise wire the radial dynamics
of the reflection amplitude $r$ is that of hyperbolic
Brownian motion~\cite{GertsenshteinVasilev1959}.
Phase invariance of the circular ensembles ensures that the
distribution of $r_e$ is isotropic in the complex plane for
any disorder strength and absorption
(\textit{SI Appendix}, section~S3.2).
For the tight-binding Anderson model this isotropy emerges
only in the $\sigma$-model
limit~\cite{MirlinFyodorov1994,FyodorovSavin2004}.
Applied generation by generation, the composition of vertex and
wire maps defines a recursion for the distribution of reflection
amplitudes on the infinite tree. Its physical stationary solution
at zero absorption is selected as in Eq.~\eqref{eq:tau}, by taking the
infinite-tree limit at fixed $\epsilon>0$ first.

Near the unit circle the lossless recursion reduces to
$\tau_e=W_{\rm w}\sum_c W_c\tau_c$
(Eq.~\eqref{eq:linearrec} in \matmethodsref{}).
Here $W_c$ and $W_{\rm w}$ are the local stretching factors
of the vertex transformation acting on child $c$ and of
the wire transformation respectively.
Phase invariance ensures statistical independence of
$W_{\rm w}$ and each $W_c$
(\textit{SI Appendix}, section~S4.1).

 Closing all but two legs of a vertex with
unitary reflectors produces an effective two-channel
scattering matrix distributed according to CUE$(2)$ or
COE$(2)$ independently of $K$ (\matmethodsref{}).
Its transmission statistics determine the moments
$J(\beta)=\langle W_c^\beta\rangle$.
For the white-noise wire the corresponding moments are
$\Phi(\beta)=\langle W_{\rm w}^\beta\rangle
=e^{-2\gamma L\beta(1-\beta)}$.
The factor $\beta(1-\beta)$ is the eigenvalue of the
negative hyperbolic Laplacian $-\Delta_h$ (defined below) on the
Legendre function $P_{\beta-1}$.
We thus obtain the exact branching moment
(\matmethodsref{})
\begin{equation}
 \begin{gathered}
 m(\beta)=\Big\langle\sum_c(W_{\rm w}W_c)^\beta\Big\rangle
 =K\,J(\beta)\,\Phi(\beta),\\
 J_{\rm CUE}(\beta)=\Gamma(1{+}\beta)\Gamma(2{-}\beta),\quad
 J_{\rm COE}(\beta)=\frac{1-2\beta}{\cos\pi\beta}.
 \end{gathered}
 \label{eq:m}
\end{equation}

\begin{figure*}[t]
\centering
\begin{tikzpicture}
\begin{groupplot}[group style={group size=2 by 1,horizontal sep=1.8cm},
  scale only axis, width=5.6cm, height=3.6cm,
  tick label style={font=\scriptsize}, label style={font=\footnotesize},
  title style={font=\footnotesize, yshift=-3pt}]
\nextgroupplot[xmin=0, xmax=294, xtick={0,100,200}, ymin=-89, ymax=0, ytick={-80,-60,-40,-20,0}, xlabel={generation $n$},
  ylabel={median of $\ln\tau$}, title={(a)}]
\addplot[blue!80!black, thick] coordinates {(1,-1.83) (6,-5.65) (11,-7.62) (16,-8.95) (21,-9.80) (26,-10.57) (31,-11.27) (36,-11.50) (41,-11.70) (46,-11.86) (51,-12.13) (56,-12.42) (61,-12.74) (66,-13.07) (71,-13.22) (76,-13.34) (81,-13.34) (86,-13.43) (91,-13.52) (96,-13.43) (101,-13.40) (106,-13.64) (111,-14.00) (116,-14.18) (121,-14.27) (126,-14.12) (131,-14.06) (136,-14.06) (141,-14.23) (146,-14.34) (151,-14.31) (156,-14.36) (161,-14.19) (166,-14.19) (171,-14.13) (176,-14.46) (181,-14.61) (186,-14.42) (191,-14.50) (196,-14.62) (201,-14.52) (206,-14.18) (211,-14.12) (216,-14.17) (221,-14.18) (226,-14.37) (231,-14.10) (236,-14.33) (241,-14.32) (246,-14.34)};
\addplot[blue!60, thick] coordinates {(1,-2.04) (6,-6.53) (11,-8.97) (16,-10.58) (21,-11.89) (26,-12.94) (31,-13.82) (36,-14.52) (41,-15.26) (46,-15.82) (51,-16.36) (56,-16.94) (61,-17.39) (66,-17.86) (71,-18.33) (76,-18.61) (81,-18.99) (86,-19.06) (91,-19.28) (96,-19.66) (101,-20.11) (106,-20.41) (111,-20.70) (116,-20.83) (121,-20.72) (126,-20.59) (131,-20.45) (136,-20.46) (141,-20.55) (146,-20.90) (151,-21.43) (156,-21.60) (161,-21.61) (166,-21.68) (171,-22.13) (176,-22.60) (181,-22.73) (186,-22.85) (191,-23.16) (196,-23.30) (201,-23.50) (206,-23.44) (211,-23.51) (216,-23.62) (221,-23.80) (226,-23.85) (231,-23.85) (236,-23.31) (241,-23.09) (246,-23.56)};
\addplot[black, thick] coordinates {(1,-2.20) (6,-7.25) (11,-10.14) (16,-12.13) (21,-13.75) (26,-14.99) (31,-16.28) (36,-17.20) (41,-18.24) (46,-19.02) (51,-19.64) (56,-20.44) (61,-21.27) (66,-21.74) (71,-22.00) (76,-22.30) (81,-22.63) (86,-22.90) (91,-23.35) (96,-23.92) (101,-24.70) (106,-25.53) (111,-25.98) (116,-26.22) (121,-26.68) (126,-27.21) (131,-28.04) (136,-28.78) (141,-29.64) (146,-30.43) (151,-31.05) (156,-31.41) (161,-31.68) (166,-31.90) (171,-32.18) (176,-32.40) (181,-33.12) (186,-33.82) (191,-34.37) (196,-35.05) (201,-35.80) (206,-36.79) (211,-37.53) (216,-38.08) (221,-38.80) (226,-39.58) (231,-40.19) (236,-40.44) (241,-41.11) (246,-41.59)};
\addplot[red!65, thick] coordinates {(1,-2.36) (6,-7.98) (11,-11.20) (16,-13.71) (21,-15.67) (26,-17.18) (31,-18.72) (36,-19.97) (41,-21.10) (46,-22.46) (51,-23.69) (56,-24.92) (61,-25.94) (66,-27.23) (71,-28.54) (76,-29.55) (81,-30.49) (86,-31.65) (91,-32.22) (96,-32.49) (101,-33.01) (106,-33.65) (111,-34.59) (116,-35.98) (121,-37.19) (126,-38.04) (131,-38.80) (136,-39.30) (141,-40.19) (146,-41.09) (151,-41.71) (156,-42.10) (161,-42.78) (166,-43.33) (171,-44.10) (176,-44.86) (181,-45.23) (186,-46.10) (191,-47.25) (196,-48.40) (201,-49.16) (206,-49.89) (211,-50.66) (216,-51.65) (221,-52.50) (226,-53.14) (231,-54.01) (236,-55.05) (241,-55.76) (246,-56.64)};
\addplot[red!80!black, thick] coordinates {(1,-2.57) (6,-8.81) (11,-12.55) (16,-15.54) (21,-17.99) (26,-20.08) (31,-22.14) (36,-23.61) (41,-24.37) (46,-25.84) (51,-27.34) (56,-28.98) (61,-30.81) (66,-32.74) (71,-34.62) (76,-36.32) (81,-37.80) (86,-39.58) (91,-40.85) (96,-41.92) (101,-42.66) (106,-43.61) (111,-44.58) (116,-45.58) (121,-46.55) (126,-47.21) (131,-48.29) (136,-49.43) (141,-50.44) (146,-51.74) (151,-53.31) (156,-54.92) (161,-56.45) (166,-57.84) (171,-59.11) (176,-60.39) (181,-61.77) (186,-63.31) (191,-64.86) (196,-66.41) (201,-67.91) (206,-69.17) (211,-70.52) (216,-72.05) (221,-73.44) (226,-74.90) (231,-76.09) (236,-77.58) (241,-79.38) (246,-81.02)};
\addplot[blue!80!black, dashed, domain=0:250, forget plot] {-15.48};
\addplot[blue!60, dashed, domain=0:250, forget plot] {-24.1};
\node[font=\scriptsize,inner sep=1pt,anchor=west,blue!80!black] at (axis cs:251,-11) {$0.30$};
\node[font=\scriptsize,inner sep=1pt,anchor=west,blue!65!black] at (axis cs:251,-24) {$0.40$};
\node[font=\scriptsize,inner sep=1pt,anchor=west,black] at (axis cs:251,-41) {$0.483$};
\node[font=\scriptsize,inner sep=1pt,anchor=west,red!70!black] at (axis cs:251,-57) {$0.56$};
\node[font=\scriptsize,inner sep=1pt,anchor=west,red!80!black] at (axis cs:251,-81) {$0.66$};
\node[font=\scriptsize,anchor=south west] at (axis cs:4,-88) {$\gamma L_c\simeq0.483$};
\nextgroupplot[xmin=0,xmax=20,ymin=0,ymax=2.05,xtick={0,5,10,15,20},
  xlabel={$\ln(1/x)$},ylabel={$\sqrt{x}\,\mathrm{Prob}(\tau>x)/\A_0$},title={(b)}]
\addplot[black,only marks,mark=*,mark size=0.68pt] coordinates {(0.25,0.1404447) (0.5,0.2733295) (0.75,0.3982015) (1,0.5125975) (1.25,0.6204556) (1.5,0.7217804) (1.75,0.8179508) (2,0.9105747) (2.25,0.9953912) (2.5,1.0770593) (2.75,1.1542434) (3,1.2263078) (3.25,1.2930947) (3.5,1.3567797) (3.75,1.4169562) (4,1.4711011) (4.25,1.5220363) (4.5,1.5683445) (4.75,1.6103990) (5,1.6487920) (5.25,1.6815343) (5.5,1.7100230) (5.75,1.7348094) (6,1.7545582) (6.25,1.7692901) (6.5,1.7793889) (6.75,1.7852511) (7,1.7866537) (7.25,1.7838395) (7.5,1.7760088) (7.75,1.7642693) (8,1.7485242) (8.25,1.7283059) (8.5,1.7042713) (8.75,1.6767095) (9,1.6455203) (9.25,1.6109072) (9.5,1.5733057) (9.75,1.5331383) (10,1.4902744) (10.25,1.4448222) (10.5,1.3973959) (10.75,1.3481532) (11,1.2973220) (11.25,1.2452224) (11.5,1.1921947) (11.75,1.1385545) (12,1.0844128) (12.25,1.0302585) (12.5,0.9762525) (12.75,0.9225345) (13,0.8695647) (13.25,0.8175406) (13.5,0.7666095) (13.75,0.7169823) (14,0.6688427) (14.25,0.6222743) (14.5,0.5775310) (14.75,0.5346329) (15,0.4937208) (15.25,0.4548056) (15.5,0.4179171) (15.75,0.3831339) (16,0.3504246) (16.25,0.3197876) (16.5,0.2911870) (16.75,0.2645858) (17,0.2399152) (17.25,0.2171083) (17.5,0.1960982) (17.75,0.1767934) (18,0.1591071) (18.25,0.1429505) (18.5,0.1282326) (18.75,0.1148559) (19,0.1027309) (19.25,0.0917660) (19.5,0.0818699) (19.75,0.0729587) (20,0.0649487)};
\addplot[blue!80!black,dashed,thick] coordinates {(0,0) (0.25,0.1405076) (0.5,0.2716347) (0.75,0.3944282) (1,0.5097678) (1.25,0.6183852) (1.5,0.7208823) (1.75,0.8177474) (2,0.9093704) (2.25,0.9960562) (2.5,1.0780373) (2.75,1.1554846) (3,1.2285179) (3.25,1.2972146) (3.5,1.3616175) (3.75,1.4217421) (4,1.4775824) (4.25,1.5291167) (4.5,1.5763115) (4.75,1.6191261) (5,1.6575156) (5.25,1.6914340) (5.5,1.7208363) (5.75,1.7456808) (6,1.7659309) (6.25,1.7815561) (6.5,1.7925333) (6.75,1.7988480) (7,1.8004946) (7.25,1.7974776) (7.5,1.7898112) (7.75,1.7775205) (8,1.7606413) (8.25,1.7392202) (8.5,1.7133147) (8.75,1.6829935) (9,1.6483362) (9.25,1.6094331) (9.5,1.5663851) (9.75,1.5193038) (10,1.4683109) (10.25,1.4135379) (10.5,1.3551263) (10.75,1.2932264) (11,1.2279978) (11.25,1.1596085) (11.5,1.0882347) (11.75,1.0140600) (12,0.9372753) (12.25,0.8580785) (12.5,0.7766732) (12.75,0.6932691)};
\draw[black!55,densely dotted] (axis cs:12.79718,0) -- (axis cs:12.79718,2.05);
\node[font=\scriptsize,anchor=west] at (axis cs:13.1,1.87) {$\ln(1/\tau_*)$};
\draw[blue!80!black,dashed,thick] (axis cs:13.25,1.49)--(axis cs:14.85,1.49);
\node[font=\scriptsize,anchor=west,inner sep=1pt] at (axis cs:15,1.49) {theory};
\fill (axis cs:14.05,1.21) circle (0.8pt);
\node[font=\scriptsize,anchor=west,inner sep=1pt] at (axis cs:15,1.21) {simulation};
\end{groupplot}
\end{tikzpicture}
\caption{Evolution of the escape probability at zero absorption
(COE, $K=2$). (a) The median of $\ln\tau$ approaches a
stationary value in the metal (blue) and decreases linearly
with depth in the insulator (red). Labels give $\gamma L$. The dashed lines show the
leading scale $-\pi/\sigma$ with $\sigma$ obtained from
$m(\tfrac12+\ii\sigma)=1$. At criticality (black) the finite
population adds a drift to the logarithmic delay.
(b) Stationary tail at $\gamma L=0.30$ ($\sigma\simeq0.203$).
The dots show the tail probability divided by the condensate
weight measured in the same six populations. The dashed curve
is the prediction without fitted parameters
(\matmethodsref{}). For the six runs see \textit{SI Appendix}, section~S13.
The factor $\sqrt{x}$ removes the leading power law.
The dotted line marks the first zero of the predicted density
(Eq.~\eqref{eq:taustar}). The cumulative probability remains
positive there.}
\label{fig:fronts}
\end{figure*}
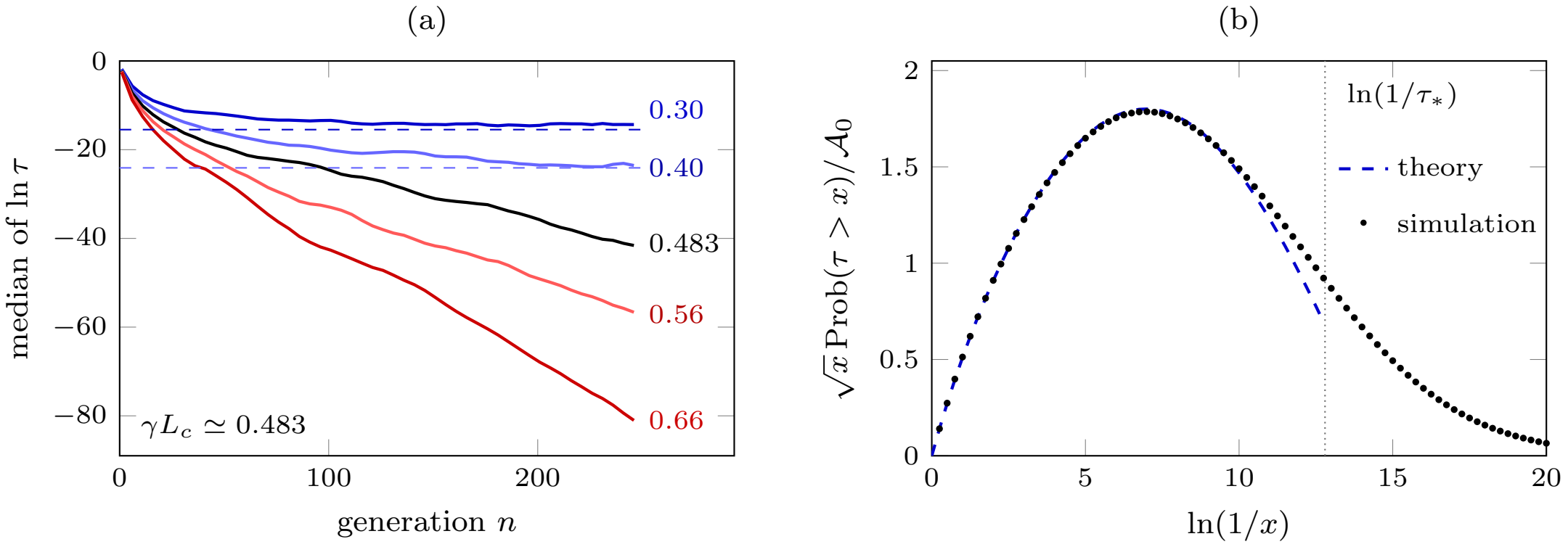

Iterating the linear recursion $\tau_e=W_{\rm w}\sum_cW_c\tau_c$
yields a sum over the $K^n$ paths reaching depth $n$.
This sum can be interpreted as the partition function of a
directed polymer on a tree~\cite{DerridaSpohn1988}
whose typical logarithmic growth rate per generation is
$\min_{0<\beta\le1}\beta^{-1}\ln m(\beta)$
\cite{DerridaSpohn1988,Biggins1977}.
In the linear regime this rate is the velocity with which the
distribution of $\ln\tau$, a travelling front, moves with depth
(Fig.~\ref{fig:fronts}a). The selection of this velocity is
discussed in \textit{SI Appendix}, sections~S4.2 and S4.3.
Since $\ln m$ is convex and symmetric about
$\beta=\frac12$, the solution $|r|=1$ is stable for $m(\frac12)<1$ and unstable for
$m(\frac12)>1$~\cite{ACT1973,ChalkerSiak1990}. 
Since $\Phi(\frac12)=e^{-\gamma L/2}$, the threshold
condition $m(\frac12)=1$ gives (\matmethodsref{})
\begin{equation}
 \gamma L_c=
 \begin{cases}
  2\ln(\pi K/4),&{\rm CUE},\\
  2\ln(2K/\pi),&{\rm COE}.
 \end{cases}
 \label{eq:Lc}
\end{equation}
Composing the vertex and wire maps along paths from
the root generates a branching random walk on the
hyperbolic plane. As in hyperbolic branching Brownian
motion~\cite{LalleySellke1997}, the threshold is reached
when the effective branching rate per generation
$\ln[KJ(\frac12)]$ balances the contribution of
hyperbolic diffusion $2\gamma L_c\times\frac14$.
Here $2\gamma$ is the diffusion constant and $\frac14$
is the bottom of the spectrum of the negative
hyperbolic Laplacian
$-\Delta_h=-\frac14(1-|r|^2)^2\nabla_r^2$
on the unit disc, where $\nabla_r^2$ is the ordinary
two-dimensional Laplacian.

In the localized phase the two solutions of $m(\beta)=1$
satisfy $\beta_*<\frac12<1-\beta_*$. At the transition they
merge, as on the tight-binding Bethe lattice~\cite{ACT1973,TikhonovMirlin2021,RizzoTarzia2024,BandeiraVecchiarelliTarzia2026,ScardicchioVanoni2026,RizzoTarziaVecchiarelli2026,ArenzZirnbauer2026}.
On the conducting side near threshold they form a complex pair
$\frac12\pm\ii\sigma$ with $\sigma^2\propto L_c-L$
(Fig.~\ref{fig:model}c and Eq.~\eqref{eq:sigma}).
This merger underlies both the essential singularity of the
correlation volume~\cite{MirlinFyodorov1991,TikhonovMirlinSkvortsov2016,TikhonovMirlin2021,ScardicchioVanoni2026,ArenzZirnbauer2026}
and the square-root approach to the jump in the inverse participation
ratio~\cite{MirlinFyodorov1991,RizzoTarzia2024,RizzoTarziaVecchiarelli2026}
(\textit{SI Appendix}, sections~S5.3 and S6.2).


\subsection*{Localized phase and critical point}
For $L>L_c$ the total-reflection solution $|r|=1$ is stable. The larger root $1-\beta_*$ of $m(\beta)=1$ sets the tail of the Wigner time delay of a branch,
$\mathrm{Prob}(t_{\rm W}>t)\propto t^{-(1-\beta_*)}$, so that $\langle t_{\rm W}\rangle=\infty$
(\textit{SI Appendix}, section~S6.1). Absorption cuts this tail off at
$t\sim1/\epsilon$, so that $\A(\epsilon)\propto\epsilon^{1-\beta_*}$ (cf.\
refs.~\cite{RizzoTarzia2024,BandeiraVecchiarelliTarzia2026,ScardicchioVanoni2026}) and Eq.~\eqref{eq:sumrule} gives
\begin{equation}
 \varrho_\infty(\Gamma)\propto\Gamma^{-1-\beta_*},\qquad
 \int_0^{2\epsilon}\Gamma\,\varrho_\infty\,\dd\Gamma\propto\epsilon^{1-\beta_*}\to0 .
 \label{eq:resloc}
\end{equation}
The narrower poles thus carry vanishing total width
(Fig.~\ref{fig:concept}a). The number of localized states grows exponentially
with distance from the root of the tree, while their
typical leakage to the contact decreases exponentially. This competition gives the counting exponent
$\beta_*$ (\textit{SI Appendix}, section~S7.1).
In the chain limit $K=1$ we have $\beta_*=0$ and
Eq.~\eqref{eq:resloc} becomes the $\Gamma^{-1}$ density of one-dimensional
localization~\cite{TitovFyodorov2000,TerraneoGuarneri2000,KunzShapiro2008,Feinberg2009,OssipovKottosGeisel2000,Klopp2016,FyodorovMeibohm2026,Fyodorov2026refl}.
Branching changes the exponent from $-1$ to $-1-\beta_*$.

On the branching tree the mean probability of no return
at weak absorption already reveals the approach to the
transition from the localized side.
It scales as $\langle 1-|r(E+\ii\epsilon)|^2\rangle
\propto\epsilon^{1-\beta_*}$ with the same exponent as
the total width in Eq.~\eqref{eq:resloc}.
As $L\to L_c$ the root $\beta_*$ approaches $\tfrac12$, with
$\tfrac12-\beta_*\propto(L-L_c)^{1/2}$ (Eq.~\eqref{eq:sigma}).
In contrast, the leading absorption exponents of the
moments of the local density of states $v$ in
Eq.~\eqref{eq:LDOS} remain unchanged throughout the
localized phase and at criticality.
For $0<q<1$ we find
$\langle v^q\rangle\propto\epsilon^{\min(q,1-q)}$,
up to logarithmic factors at $q=\tfrac12$
(\textit{SI Appendix}, section~S6.3).

At the threshold the two real solutions of
$m(\beta)=1$ merge at $\beta=\frac12$, giving $\A\propto\epsilon^{1/2}$ and $\varrho_\infty\propto\Gamma^{-3/2}$, still
with no condensed width (\textit{SI Appendix}, section~S7.2).
The conditions $m(1/2)=1$ and
$m'(1/2)=0$ imply that the travelling front associated
with the directed-polymer representation of the linear
recursion has zero asymptotic velocity.
For a branch of depth $n$ with absorbing leaves,
Bramson's logarithmic delay of the front then implies
that the typical probability of no return decays only
algebraically with depth, $\tau_{\rm typ}\propto n^{-3}\propto(\ln N)^{-3}$,
with $N$ the number of sites~\cite{Bramson1978,HuShi2009,Aidekon2013}. Typical Wigner time delays remain finite despite their divergent mean.
Accordingly, the second moment of the local Green function $G$ at a point
inside a wire grows as $\langle|G(E+\ii\epsilon)|^2\rangle\propto\epsilon^{-1}$
as $\epsilon\to0$ (\textit{SI Appendix}, sections~S6.3 and S11.2).
The critical point is thus of localized type, as found on
RRG~\cite{TikhonovMirlin2019a,TikhonovMirlin2021}. For a comparison with the singular-continuous scenario proposed
for the Wegner model~\cite{ArenzZirnbauer2026} and the role of
boundary conditions, see \textit{SI Appendix}, section~S11.

\subsection*{The conducting side near the threshold}
For $L<L_c$ the front of $\ln\tau$ approaches a stationary
position as the tree depth $n$ increases
(Fig.~\ref{fig:fronts}a).
Close to the threshold most branches have a small
escape probability of order $\tau_{\rm typ}\ll1$.
A branch with $\tau\gg\tau_{\rm typ}$ owes its escape to a
single exceptional child, while the remaining children reflect
almost unitarily and close the other legs of the vertex
(\matmethodsref{}). Along the exceptional path the reflection
amplitude then performs isotropic hyperbolic steps.
Crucially, we retain the full nonlinear dependence on the
reflection amplitude of the exceptional child. The resulting
equation for the probability density of $r$ is linear and can
be solved exactly.
In the radial coordinate $z=\cosh d=2/\tau-1$ the
density per unit hyperbolic area is proportional to
the conical function $P_{-\frac12+\ii\sigma}(z)$
(\matmethodsref{}, Eq.~\eqref{eq:conical}).
Regularity at the matched point $r=0$ fixes the
phase of its large-$z$ oscillations. Similarly to near-critical branching random walks with an absorbing
wall~\cite{DerridaSimon2007,BBS2011}, the solution oscillates, but here no wall is needed. The first zero $z_0$ of the conical function marks the limit
of validity of the rare-branch solution.
Beyond this point the conical function becomes negative
and the bulk of the distribution takes over.
For the resulting scale $\tau_*=2/(1+z_0)$ we find
$\ln(1/\tau_*)=\pi/\sigma-4\ln2+O(\sigma^2)$
(Eq.~\eqref{eq:taustar} in \matmethodsref{}).
We identify $N_\xi\equiv1/\tau_*$ with the counterpart of the
correlation volume in the tight-binding model for which
$\ln N_\xi\simeq\pi/\sigma$~\cite{TikhonovMirlin2021}.
Normalizing the tail probability by $\A_0$ eliminates the
unknown amplitude (\matmethodsref{}). With no fitted parameters
the prediction agrees with the pooled simulation data to within
$2\%$ over three decades in probability (Fig.~\ref{fig:fronts}b).

Matching the rare-branch tail to the typical branches fixes the
condensate weight. A one-parameter scaling form of $\A(\epsilon)$
then yields the metallic resonance density
\begin{equation}
 \A_0\sim e^{-\pi/2\sigma}\sim N_\xi^{-1/2},\qquad
 \varrho_\infty(\Gamma)\simeq N_\xi^{3/2}f(N_\xi\Gamma),
 \label{eq:scaling}
\end{equation}
with $f(y)\propto y^{-3/2}$ at $y\gg1$ (\matmethodsref{}).
Typical branches have $\tau\sim N_\xi^{-1}$. A fraction of order
$N_\xi^{-1/2}$ of all branches have $\tau$ of order unity, and these
rare branches dominate $\langle-\ln|r|\rangle$.
The threshold, the two roots and the conical-function tail are exact,
and the exponent $1/2$ in Eq.~\eqref{eq:scaling} follows from matching
the rare-branch solution to the nonlinear front.
Our population dynamics gives $\A_0\propto\tau_{\rm med}^{0.45}$
in terms of the median escape probability and
$\A_0\propto\tau_*^{0.56}$ in terms of $\tau_*$,
bracketing this prediction
(\textit{SI Appendix}, sections~S7.4 and S14).

The scaling form predicts that the critical $\Gamma^{-3/2}$
law crosses over to a finite density at $\Gamma\lesssim N_\xi^{-1}$,
with widths measured in units of the inverse delay of one wire.
The broad poles belong to states concentrated within a
correlation volume around the contact. The collapsing poles
reflect escape into the extended bulk beyond it
(\textit{SI Appendix}, section~S7.4).

The conical function also determines the ratio of $\A_0$ to the
density $p(0)$ of reflectionless coupling. It is an eigenfunction
of the hyperbolic Laplacian $\Delta_h$, and $-\ln|r|/(2\pi)$ is the
Green function of $-\Delta_h$ with its source at the matched point $r=0$.
Green's identity gives
$\A_0\simeq2\pi p(0)/(1+4\sigma^2)$ independently of the
normalization (\matmethodsref{}). Thus $p(0)\sim N_\xi^{-1/2}$.
Combined with the scaling form of the resonance density,
Eq.~\eqref{eq:dual} suggests
$\langle|\partial_Er|^2\rangle_{r=0}\sim N_\xi^2$.
Reflectionless configurations thus become increasingly rare
but increasingly sensitive to energy variations near the transition.

\subsection*{Field-theory form of the condensate and wide contacts}
The sum rule connects two descriptions of delocalization.
In a scattering experiment the resonance width condensate
measures the escape of flux to infinity. In the supersymmetric $\sigma$-model its
weight can be read directly from Zirnbauer's order-parameter
function $\mathcal F$ at the contact~\cite{Zirnbauer1986,MirlinFyodorov1994}.
Consider one channel of transparency $T$ with broken time-reversal
symmetry. The contact fixes the noncompact variable at
$\lambda_1=g_T=2/T-1$. In any dimension we obtain
(\textit{SI Appendix}, section~S9.1)
\begin{equation}
 \begin{gathered}
 \A(\epsilon)=\frac12\int_{-1}^{1}\dd\lambda\,
 \frac{1-\mathcal F(\lambda,g_T;\epsilon)}{g_T-\lambda},\\
 \A_0=\frac12\int_{-1}^{1}\dd\lambda\,
 \frac{1-\mathcal F_\infty(\lambda,g_T)}{g_T-\lambda},
 \end{gathered}
 \label{eq:sigmaOPF}
\end{equation}
where $\mathcal F_\infty=\lim_{\epsilon\to0^+}\lim_{V\to\infty}
\mathcal F$ for sample volume $V$.
The curvature $\A''=-4\pi\varrho_\infty(2\epsilon)$ gives the
density at positive widths~\cite{FyodorovSkvortsovTikhonov2024,KurilovOstrovsky2026}.
Differentiation removes the constant $\A_0$.
The second integral recovers it. In the insulator
$\mathcal F_\infty=1$ and the integral vanishes.
In the metal the departure of $\mathcal F_\infty$ from unity
measures the breaking of noncompact symmetry.

The critical behaviour of the condensate weight
can also be derived independently within the granular
$\sigma$-model on the Bethe lattice.
At perfect coupling $g_T=1$. Near the transition the leading
mode of the linearized equation gives
$1-\mathcal F_\infty(\lambda,1)\simeq \tilde C(1-\lambda)$.
The factor $1-\lambda$ cancels the denominator in
Eq.~\eqref{eq:sigmaOPF}, leaving $\A_0\simeq \tilde C$.
Matching the conical function of the noncompact variable
to the nonlinear front gives $\tilde C\sim\Omega^{-1/2}$ to leading
exponential accuracy, where $\Omega$ is the correlation volume
(\textit{SI Appendix}, section~S9.2).
Thus the field theory recovers the inverse-square-root law
of the metric tree, Eq.~\eqref{eq:scaling}. This uses two
assumptions on the link operator, stated in \textit{SI Appendix},
section~S9.2. In both calculations
rare events with escape of order unity dominate the condensate.
Typical events contribute only $O(\Omega^{-1})$ in the field theory.

The same framework covers a contact with many channels, for which
the sum rule involves $\ln|\det S|$. Let $T_j$ denote the eigenvalues
of $I-S^\dagger S$ and $g=\langle\sum_jT_j\rangle$ the dimensionless
conductance to infinity. For a good diffusive conductor with negligible
interface resistance the Dorokhov distribution of the $T_j$~\cite{Nazarov1994}
gives $\A_0=-\langle\ln|\det S|\rangle\simeq\pi^2g/8$
(\textit{SI Appendix}, section~S10.2). The $\sigma$-model gives the same
result. The condensate weight equals half the free-energy cost of a
boundary twist through $\pi$ and thus probes the stiffness of the metal
(\textit{SI Appendix}, section~S9.3).

\section*{Discussion}
We expect condensation also at Anderson transitions in finite
dimensions. The sum rule fixes the limiting weight, while the
way it builds up can depend on geometry. Even a finite tree
and an RRG can have very different eigenfunction statistics~\cite{TikhonovMirlin2016,SonnerTikhonovMirlin2017}.
In a $d$-dimensional insulator a state at distance $R$ has
$\Gamma\sim\Gamma_0 e^{-2R/\xi}$ for microscopic width $\Gamma_0$.
Counting localization centres within that radius gives
$\varrho_\infty\propto\Gamma^{-1}[\ln(\Gamma_0/\Gamma)]^{d-1}$
up to subleading corrections~\cite{TerraneoGuarneri2000,KottosWeiss2002,WeissMendezBermudezKottos2006,Kottos2005}.
This accumulation carries no condensed width
(\textit{SI Appendix}, section~S7.1).

Earlier work related inverse moments of the Wigner delay to
eigenfunction multifractality~\cite{MendezBermudezKottos2005,OssipovFyodorov2005,MFME2006}.
We extend this link to the width condensate on the metallic side.
For a single channel coupled to a bulk site we conjecture
$\A_0\propto\xi^{-\Delta_{1/2}}$, with the same power for $p(0)$.
 Here $\xi$ is the correlation length and
$\Delta_q$ are the anomalous dimensions of the local density of
states~\cite{EversMirlin2008}. The symmetry
$\Delta_q=\Delta_{1-q}$~\cite{MFME2006} selects $q=1/2$.
The fluctuations dominating this moment have $v$ of order one
and permit efficient escape if the real part $u$ remains
noncritical (\matmethodsref{}).
A similar saturation at $q=1/2$ occurs for point-contact
conductance at the quantum Hall transition~\cite{JanssenMetzlerZirnbauer1999}.

In the three-dimensional orthogonal class,
$\nu\simeq1.57$~\cite{SlevinOhtsuki2014} and the singularity
spectrum peaks at $\alpha_0\simeq4.05$~\cite{RodriguezVasquezSlevinRomer2011}.
The parabolic estimate $\Delta_{1/2}\simeq(\alpha_0-d)/4$ gives
$\A_0\propto(W_c-W)^{\nu\Delta_{1/2}}$ with exponent about $0.4$.
Typical escape scales as $\tau_{\rm typ}\propto\xi^{-(\alpha_0-d)}$.
Its exponent $\nu(\alpha_0-d)\simeq1.65$ is close to the
conductivity exponent $s=\nu(d-2)$.
The much smaller exponent of $\A_0$ thus distinguishes escape
controlled by multifractality at the contact from escape
controlled by the bulk conductivity.

For a wide contact of linear size $a\gg\xi$ the multichannel result
$\A_0\simeq\pi^2g/8$ applies. In $d>2$ the spreading conductance scales as
$g\propto\sigma_{\mathrm{dc}}a^{d-2}$. In this regime $\A_0$
therefore vanishes with the same exponent $s$ as the bulk
conductivity $\sigma_{\mathrm{dc}}\propto(W_c-W)^s$.
For fixed $a$ we expect the point-contact law to take over
as $\xi$ exceeds $a$ (\textit{SI Appendix}, section~S10.2).

A single antenna suffices to measure the condensed width.
For a sample larger than the absorption length, multiplying
the measured impulse response by $e^{-\delta\epsilon\, t}$ adds a
known loss $\delta\epsilon$ to the intrinsic absorption. At total loss $\epsilon$
the combination $(\A-\epsilon\A')/\pi$ bounds the condensed
width per unit energy from above and approaches it as the loss
decreases (Eq.~\eqref{eq:bound}). Intrinsic loss and returns from
the boundary limit the accessible range
(\textit{SI Appendix}, section~S10.3).

The same spectra reveal perfect absorption~\cite{PichlerEtAl2019}
and allow pole extraction by harmonic
inversion~\cite{KuhlHoehmannMainStoeckmann2008} or modal
decomposition~\cite{WangGenack2011,DavyGenack2018}.
The antenna impedance~\cite{HemmadyEtAl2005,FyodorovSavin2004}
also gives $v$. Its moments probe multifractality, complementing
delay statistics~\cite{OssipovFyodorov2005} and spatial
maps~\cite{FaezEtAl2009,RichardellaEtAl2010}.
Possible settings include elastic networks~\cite{HuEtAl2008,FaezEtAl2009}
and networks of microwave cables~\cite{HulEtAl2004}.

Resonance width condensation thus makes the spontaneous
breakdown of scattering unitarity in an infinite metal
accessible to measurements on finite samples.


\section*{Materials and Methods}
\subsection*{Sum rule and the $\delta$-function}
Consider a sample with a Hermitian Hamiltonian $H$ on $N$ sites, attached at one site $|0\rangle$ to a
lead with an energy-independent coupling $g$. Eliminating the lead gives the effective
non-Hermitian Hamiltonian of the open sample,
$H_{\rm eff}=H-\ii g|0\rangle\langle0|$~\cite{SokolovZelevinsky1989,FyodorovSommers1997,FyodorovSavin2011}.
The reflection amplitude has the form used in Eq.~\eqref{eq:LDOS}, $r_N=(1-\ii\mathcal K)/(1+\ii\mathcal K)$, with
$\mathcal K=g\langle0|(E-H)^{-1}|0\rangle$, and the identity $\det(E-H\pm\ii g|0\rangle\langle0|)=\det(E-H)(1\pm\ii\mathcal K)$ turns it into
a ratio of polynomials,
\begin{equation*}
 r_N(E)=\frac{\det(E-H_{\rm eff}^\dagger)}{\det(E-H_{\rm eff})}
 =\prod_j\frac{E-E_j-\frac\ii2\Gamma_j}{E-E_j+\frac\ii2\Gamma_j} .
\end{equation*}
Its resonance poles $E_j-\frac{\ii}{2}\Gamma_j$
with $\Gamma_j>0$ are the eigenvalues of $H_{\rm eff}$.
The zeros of $r_N$ are their complex conjugates,
so that $|r_N|=1$ on the real axis. At $E+\ii\epsilon$, therefore,
\begin{equation}
 \ln|r_N(E+\ii\epsilon)|=\frac12\sum_j\ln\frac{(E-E_j)^2+(\epsilon-\frac12\Gamma_j)^2}{(E-E_j)^2+(\epsilon+\frac12\Gamma_j)^2}
 \label{eq:jensen}
\end{equation}
holds exactly.

 Upon integrating Eq.~\eqref{eq:jensen} over $E$ each pole
contributes
$\pi(|\epsilon-\frac12\Gamma_j|-\epsilon-\frac12\Gamma_j)
=-\pi\min(2\epsilon,\Gamma_j)$
by virtue of the identity
$\int_{-\infty}^{\infty}\dd x\,\ln[(x^2+a^2)/(x^2+b^2)]
=2\pi(|a|-|b|)$.
Dividing by the width of the energy window gives the
sample-wise version of Eq.~\eqref{eq:sumrule} up to edge effects. In a wire free propagation adds a background linear in
$\epsilon$ in the Dirac model (\textit{SI Appendix}, sections~S2.2 and S3.0).
For a Schr\"odinger wire this holds to leading order in $\epsilon$.
The linear term cancels from Eq.~\eqref{eq:narrow}.

The functions $\A_N$ converge to $\A$ at every $\epsilon>0$ (\textit{SI Appendix}, section~S2.3). Concavity
ensures convergence of the slopes wherever $\A$ is differentiable.
Taking the infinite-volume limit in Eq.~\eqref{eq:narrow}
gives
\begin{equation}
 \A(\epsilon)-\epsilon\A'(\epsilon)
 =\A_0+\pi\!\int_0^{2\epsilon}\!\Gamma
 \varrho_\infty(\Gamma)\,\dd\Gamma
 \ \ge\ \A_0 .
 \label{eq:bound}
\end{equation}
The left-hand side measures $\pi$ times the total width
per unit energy carried by resonances narrower than
$2\epsilon$. The integral vanishes as $\epsilon\to0$,
being bounded by $\A(\epsilon)-\A_0$.
In the metal a finite total width $\A_0/\pi$ per unit
energy is therefore carried by infinitely many
resonances of vanishing individual widths.
This is precisely the width condensation described by
Eq.~\eqref{eq:delta}.
The sum rule determines the condensate weight
independently of how the individual resonance widths
scale with system size.
The zeros of the
infinite-volume $r$ in the upper half-plane are the limits of the mirror images of the poles. For an
analytic function the map $(E,y)\mapsto({\rm Re}\,r,{\rm Im}\,r)$ has the Jacobian $|\partial_Er|^2$, which gives
Eq.~\eqref{eq:KR} with $y=\Gamma/2$.

\subsection*{Linear recursion on the tree}

Consider a vertex with scattering matrix $S$ and
$K$ children attached (Fig.~\ref{fig:model}a).
Label the leg leading towards the root by $0$ and
the remaining legs by $c\in C=\{1,\ldots,K\}$.
For a unit wave incident from above let $\rho_v$
be the reflection amplitude and $a_c$ the amplitude
sent down leg $c$. The wave returning along that
leg has amplitude $r_ca_c$. Hence
\[
 \rho_v=S_{00}+\sum_{c=1}^K S_{0c}r_ca_c,
 \qquad
 a=(I-S_{CC}\mathcal D)^{-1}S_{C0},
\]
where $a=(a_1,\ldots,a_K)^{\rm T}$,
$\mathcal D=\mathrm{diag}(r_1,\ldots,r_K)$
and the subscripts of $S$ specify the corresponding
blocks.

For the wire above the vertex let $r_{\rm w}$ and
$t_{\rm w}$ denote the reflection and transmission
amplitudes for incidence from above, and
$r'_{\rm w}$ and $t'_{\rm w}$ those for incidence
from below. Summing multiple reflections between
the wire and the vertex gives the reflection
amplitude of the entire branch,
\[
 r_e=r_{\rm w}+
 \frac{t_{\rm w}t'_{\rm w}\rho_v}
 {1-r'_{\rm w}\rho_v}.
\]
The vertex map is fractional-linear in each $r_c$
separately, and the wire map is fractional-linear
in $\rho_v$. For a lossless wire the transmission
probability is $T_{\rm w}=|t_{\rm w}|^2=|t'_{\rm w}|^2$.
Flux conservation at the vertex and along the wire
gives the exact identities
\begin{equation}
 \begin{aligned}
 1-|\rho_v|^2&=\sum_c|a_c|^2(1-|r_c|^2),\\
 1-|r_e|^2&=\frac{T_{\rm w}(1-|\rho_v|^2)}
 {|1-r'_{\rm w}\rho_v|^2}.
 \end{aligned}
 \label{eq:flux}
\end{equation}
Total reflection, $|r|=1$ on every branch, is
always a solution. To first order in the escape
probabilities $\tau_c=1-|r_c|^2$ we obtain
\begin{equation}
 \begin{gathered}
 \tau_e=W_{\rm w}\sum_c W_c\tau_c,\\
 W_c=|a_c|^2,\qquad
 W_{\rm w}=\frac{T_{\rm w}}{|1-r'_{\rm w}\rho_v|^2},
 \end{gathered}
 \label{eq:linearrec}
\end{equation}
where the weights are evaluated with all children
reflecting unitarily.

The weights have a simple geometrical interpretation.
The hyperbolic distance $d_{12}$ between two points
$\rho_1$ and $\rho_2$ of the unit disc is given by
\[
 \sinh^2\frac{d_{12}}2=
 \frac{|\rho_1-\rho_2|^2}
 {(1-|\rho_1|^2)(1-|\rho_2|^2)}.
\]
For $\rho_2=0$ this reduces to Eq.~\eqref{eq:hyp}.
The lossless wire map preserves this distance.
So does the vertex map as a function of $r_c$
when all other children reflect unitarily.
Both maps are therefore hyperbolic isometries
(Fig.~\ref{fig:model}b).

On the unit circle each map $f$ acts by locally
stretching or compressing the reflection phase.
The corresponding weight in Eq.~\eqref{eq:linearrec}
is precisely the stretching factor $W=|f'|$.
For a map that moves the centre of the disc through
a hyperbolic distance $d$, this factor is the
Poisson kernel
\[
 W=\frac{1}{\cosh d+\sinh d\cos\varphi},
 \qquad \cosh d=\frac2T-1,
\]
where $\varphi$ is the reflection phase measured
from a suitable origin.
Here $T=T_{\rm w}$ for the wire and $T=T_c$ for
the vertex, with $T_c$ the transmission probability
between legs $0$ and $c$ when all other legs are
closed by perfect reflectors.

The phase $\varphi$ is uniform at fixed $T$
(\textit{SI Appendix}, sections~S3.2 and S3.3). Averaging over this phase by
Laplace's integral gives
\[
 \langle W^s\rangle_\varphi
 =P_{-s}(\cosh d)=P_{s-1}(\cosh d).
\]
Averaging over the transmission yields
\begin{equation}
 \langle W^s\rangle=
 \left\langle P_{s-1}(2/T-1)\right\rangle ,
 \label{eq:WLegendre}
\end{equation}
which makes the symmetry $s\leftrightarrow1-s$
explicit.

\subsection*{Vertex and wire factors}
Terminate legs $2,\dots,K$ of the vertex by perfect
reflectors with arbitrary reflection phases, leaving
legs $0$ and $1$ open. Denote the effective scattering
matrix by $s$. A rotation $\mathrm{diag}(w,I_{K-1})$
with $w\in U(2)$ acts only on the open legs.
For the CUE, $S\to\mathrm{diag}(w,I_{K-1})\,S$ induces $s\to ws$.
For the COE, $S\to\mathrm{diag}(w^{\rm T},I_{K-1})\,S\,\mathrm{diag}(w,I_{K-1})$
induces $s\to w^{\rm T}sw$.
In each case the distribution is invariant, so $s$ belongs
to CUE$(2)$ or COE$(2)$ respectively for any $K$.
The transmission probability $T_c$ between the two open legs
is uniform on $[0,1]$
for the CUE and has density $1/(2\sqrt T)$ for the
COE~\cite{Beenakker1997}.
Averaging Eq.~\eqref{eq:WLegendre} over $T_c$ gives the vertex
factors in Eq.~\eqref{eq:m} (\textit{SI Appendix}, section~S3.4).
On the line $\beta=\frac12+\ii q$ these reduce to
$J_{\rm CUE}=\pi(\frac14+q^2)/\cosh\pi q$ and
$J_{\rm COE}=2q/\sinh\pi q$.

For a white-noise wire the radial variable $z=2/T_{\rm w}-1$
has probability density $P(z,L)$ obeying
$\partial_LP=2\gamma\,\partial_z[(z^2-1)\partial_zP]$
in the high-energy limit~\cite{Abrikosov1981,Melnikov1980}
(\textit{SI Appendix}, sections~S3.1 and S3.5).
The Legendre function $P_{s-1}$ is an eigenfunction of the
diffusion operator with eigenvalue $-2\gamma s(1-s)$.
At $L=0$ we have $z=1$ and $P_{s-1}(1)=1$.
Equation~\eqref{eq:WLegendre} therefore gives
$\Phi(s)=e^{-2\gamma Ls(1-s)}$.
Equivalently, $\ln W_{\rm w}$ is Gaussian with mean
$-2\gamma L$ and variance $4\gamma L$.

\subsection*{Threshold and roots}

Imposing the same small escape probability
$\tau_{\rm leaf}$ at every leaf of a branch of depth
$n$ and iterating Eq.~\eqref{eq:linearrec} gives
\begin{equation}
 Z_n\equiv\frac{\tau_n^{\rm lin}}{\tau_{\rm leaf}}
 =\sum_{|p|=n}\prod_{i=1}^n W_i(p),
 \label{eq:polymer}
\end{equation}
where $W_i(p)=W_{{\rm w},i}W_{c,i}$ is the weight
encountered at the $i$th step along path $p$.
This sum is the partition function of a directed
polymer at unit temperature with energy
$-\ln W_i(p)$ per step~\cite{DerridaSpohn1988,Fyodorov2010}.

At inverse temperature $\beta$ the disorder-averaged
partition function is
\[
 \left\langle\sum_{|p|=n}
 \prod_{i=1}^n W_i(p)^\beta\right\rangle
 =m(\beta)^n,
\]
with $m(\beta)$ given by Eq.~\eqref{eq:m}.
In particular, $\langle Z_n\rangle=m(1)^n=K^n$
grows exponentially even in the localized phase.
Rare paths with exceptionally large weights dominate
this average. Stability is therefore determined by
the typical growth rate.

For $0<\beta\le1$ the inequality
$(\sum_p a_p)^\beta\le\sum_p a_p^\beta$
for nonnegative $a_p$ gives
$\langle Z_n^\beta\rangle\le m(\beta)^n$.
Jensen's inequality then yields
\[
 \frac1n\langle\ln Z_n\rangle
 \le\min_{0<\beta\le1}\frac{\ln m(\beta)}{\beta}.
\]
The directed-polymer solution shows that this bound
becomes exact as $n\to\infty$
~\cite{DerridaSpohn1988,Biggins1977}
(\textit{SI Appendix}, section~S4.2).

Since $\ln m(\beta)$ is convex and symmetric about
$\beta=\frac12$, the typical growth rate is negative
if and only if $m(\frac12)<1$.
The threshold condition $m(\frac12)=1$ therefore gives
$\ln[KJ(\frac12)]=\gamma L_c/2$.

To determine how the two solutions of $m(\beta)=1$
merge at the threshold, put $\beta=\frac12+\delta$.
Expanding Eq.~\eqref{eq:m} gives
\begin{equation}
 \begin{aligned}
 \ln m(\tfrac12+\delta)
 &=\tfrac12\gamma(L_c-L)\\
 &\quad+(2\gamma L+j_2)\delta^2+O(\delta^4),
 \end{aligned}
 \label{eq:curvature}
\end{equation}
where $j_2=\frac12(\ln J)''(\frac12)$ equals
$\pi^2/2-4$ for the CUE and $\pi^2/6$ for the COE.
The wire contribution is exactly quadratic in $\delta$.

The two solutions are real,
$\beta_*$ and $1-\beta_*$, for $L>L_c$
and form a complex conjugate pair,
$\frac12\pm\ii\sigma$, for $L<L_c$.
Close to the threshold we thus obtain
\begin{equation}
 \begin{gathered}
 \sigma^2\simeq
 \frac{\gamma(L_c-L)}{2(2\gamma L_c+j_2)},\\
 \frac12-\beta_*\simeq
 \left[\frac{\gamma(L-L_c)}
 {2(2\gamma L_c+j_2)}\right]^{1/2}.
 \end{gathered}
 \label{eq:sigma}
\end{equation}
On the conducting side the complex exponents produce
oscillations at the leading edge of the front.
The nonlinear recursion arrests the front at a
finite distance from the centre of the disc
(\textit{SI Appendix}, sections~S4.3--S4.6 and S5.3).

\subsection*{Rare branches and the conical function}
Near the threshold on the delocalized side $\tau$ is concentrated around $\tau_{\rm typ}\ll1$. We call a
branch rare if its probability of no return is much larger, $\tau\gg\tau_{\rm typ}$. By
Eq.~\eqref{eq:flux}, $1-|\rho_v|^2=\sum_c|a_c|^2\tau_c$ is a sum of $K$ positive terms, and a rare value of
$\tau$ can arise in three ways. One child may itself be rare, $\tau_c\gg\tau_{\rm typ}$. Since
${\rm Prob}(\tau>x)$ falls off only as $x^{-1/2}$ in the rare region (Eq.~\eqref{eq:conical}), this is the
dominant way. Two rare children cost a further factor $(\tau_{\rm typ}/\tau)^{1/2}$. Alternatively, all children may be typical but one
stretching factor may be anomalously large,
$W\sim\tau/\tau_{\rm typ}$.
The wire factor $W_{\rm w}$ is log-normal.
For the vertex factor $W_c$ the moments $J(s)$
in Eq.~\eqref{eq:m} first diverge at $s=2$ (CUE)
and $s=\frac32$ (COE). The corresponding tails are
\[
 {\rm Prob}(W_c>y)\propto
 \begin{cases}
 y^{-2},&{\rm CUE},\\
 y^{-3/2},&{\rm COE}.
 \end{cases}
\]
Compared with escape through a single rare child,
this mechanism is suppressed by a factor
$(\tau_{\rm typ}/\tau)^{3/2}$ for the CUE and
$\tau_{\rm typ}/\tau$ for the COE.

The dominance of a single rare child is therefore
self-consistent. The remaining children reflect
almost unitarily and effectively close the other
legs of the vertex. The resulting two-channel
scattering matrix is distributed according to
CUE$(2)$ or COE$(2)$, as shown above.

Let $\nu(z)$ be the probability density of $r$ per unit
hyperbolic area $\dd A=\dd z\,\dd\theta$, where
$z=\cosh d$ and $\theta=\arg r$.
Along the exceptional path each generation acts
as a random hyperbolic isometry obtained by composing
the vertex and wire transformations.
Let $d_{\rm s}$ be the distance through which this
isometry moves the centre of the disc.

Any of the $K$ children can be exceptional.
Averaging over the length and direction of the
hyperbolic step gives the stationary equation
for the density of rare branches
(\textit{SI Appendix}, section~S5.2)
\begin{equation}
 \begin{aligned}
 \nu(z)&=K\Big\langle\int_0^{2\pi}
 \frac{\dd\phi}{2\pi}\,\nu(z')\Big\rangle ,\\
 z'&=z\cosh d_{\rm s}
 -\sqrt{z^2-1}\,\sinh d_{\rm s}\cos\phi .
 \end{aligned}
 \label{eq:rare}
\end{equation}
The second relation is the hyperbolic law of
cosines. The angular brackets denote averaging
over $d_{\rm s}$.

The key to solving Eq.~\eqref{eq:rare} is the product
formula for Legendre functions,
\[
 \int_0^{2\pi}\frac{\dd\phi}{2\pi}\,P_{s-1}(z')
 =P_{s-1}(z)P_{s-1}(\cosh d_{\rm s}).
\]
Applying this formula successively to the independent
vertex and wire steps gives
\[
 \langle P_{s-1}(\cosh d_{\rm s})\rangle
 =J(s)\Phi(s),
\]
by Eq.~\eqref{eq:WLegendre}.
Thus $P_{s-1}(z)$ solves the stationary equation
precisely when $KJ(s)\Phi(s)=m(s)=1$.

Near the transition the dominant solutions of this
characteristic equation on the conducting side are
$s=\frac12\pm\ii\sigma$ (Eq.~\eqref{eq:sigma}).
Both give the same real conical function,
\[
 \nu(z)=C\,P_{-\frac12+\ii\sigma}(z),
\]
regular at the matched point $r=0$, or $z=1$.

Since $\tau=2/(1+z)$, the event $\tau>x$ corresponds
to the hyperbolic disc $1\le z<Z=2/x-1$.
Writing $P(z)=P_{-\frac12+\ii\sigma}(z)$, we integrate
the density $\nu(z)=C P(z)$ over this disc and use
the Legendre equation
\[
 \frac{\dd}{\dd z}\big[(1-z^2)P'(z)\big]
 =\big(\tfrac14+\sigma^2\big)P(z)
\]
to obtain
\begin{equation}
 \begin{aligned}
 \mathrm{Prob}(\tau>x)
 &=2\pi C\int_1^Z P(z)\,\dd z\\
 &=\frac{2\pi C}{\frac14+\sigma^2}
 (1-Z^2)P'(Z).
 \end{aligned}
 \label{eq:conical}
\end{equation}
The boundary term at $z=1$ vanishes by regularity.

At large $z$ the conical function oscillates,
\[
 P(z)\simeq
 \frac{2|\Gamma(\ii\sigma)|}
 {\sqrt{2\pi z}\,|\Gamma(\frac12+\ii\sigma)|}
 \cos\big[\sigma\ln(2z)+\varphi\big],
\]
with a phase fixed by regularity at the centre
of the disc
(\textit{SI Appendix}, section~S5.3),
\[
 \begin{aligned}
 \varphi&=\arg\Gamma(\ii\sigma)
 -\arg\Gamma(\tfrac12+\ii\sigma)\\
 &=-\frac\pi2+2\sigma\ln2
 -2\zeta(3)\sigma^3+O(\sigma^5).
 \end{aligned}
\]

The rare-branch solution ceases to be physical
beyond the first zero $z_0$ of the conical function,
where it would give a negative probability density.
Near this scale the nonlinear bulk of the
distribution takes over.
We therefore define $\tau_*=2/(1+z_0)$.
Since $z_0\gg1$, the first zero satisfies
$\sigma\ln(2z_0)+\varphi\simeq\pi/2$.
Using $2z_0\simeq4/\tau_*$ gives
\begin{equation}
 \ln\frac1{\tau_*}
 =\frac\pi\sigma-4\ln2
 +2\zeta(3)\sigma^2+O(\sigma^4).
 \label{eq:taustar}
\end{equation}

\subsection*{The condensate near the threshold}

The condensate weight can be expressed through the
cumulative distribution of the escape probability,
\begin{equation}
 \A_0=-\frac12\langle\ln(1-\tau)\rangle
 =\frac12\int_0^1
 \frac{\mathrm{Prob}(\tau>x)}{1-x}\,\dd x .
 \label{eq:A0tail}
\end{equation}
Typical branches have $\tau\sim\tau_*$ and therefore
contribute only $O(\tau_*)$ to $\A_0$.
To estimate the contribution of rare branches we
need the normalization of the conical-function
solution.

For $\tau_*\ll x\ll1$ the large-$z$ asymptotics
of Eq.~\eqref{eq:conical} gives
\begin{equation}
 \mathrm{Prob}(\tau>x)\simeq
 \frac{A}{\sqrt{x}}\,
 \sin\left[\sigma\left(\ln\frac1x+4\ln2-2\right)\right].
 \label{eq:tailshape}
\end{equation}
The amplitude $A$ is fixed in order of magnitude
by matching this tail to the bulk of the distribution,
where the cumulative probability is of order one.

To see how the matching works, put $x=b\tau_*$
with $b\gg1$ fixed as $\sigma\to0$.
By Eq.~\eqref{eq:taustar} the argument of the sine
becomes $\pi-\sigma(\ln b+2)+O(\sigma^3)$.
Hence
\[
 \mathrm{Prob}(\tau>b\tau_*)
 \simeq\frac{A\sigma}{\sqrt{\tau_*}}\,
 \frac{\ln b+2}{\sqrt b}.
\]
Matching to a limiting distribution of
$\tau/\tau_*$ therefore requires
$A\sim\sqrt{\tau_*}/\sigma$
(\textit{SI Appendix}, section~S5.3).

For fixed $x$ in the rare-event tail the sine
in Eq.~\eqref{eq:tailshape} is itself of order
$\sigma$, cancelling the factor $1/\sigma$
in $A$. The probability of an escape of order
unity thus scales as $\sqrt{\tau_*}$.
These rare events dominate Eq.~\eqref{eq:A0tail}
and give
\begin{equation}
 \A_0\sim\sqrt{\tau_*}
 \sim e^{-\pi/(2\sigma)}
 \sim N_\xi^{-1/2}\gg\tau_* .
 \label{eq:A0critical}
\end{equation}

At finite absorption two regimes compete.
For $\epsilon\ll\tau_*$ escape into the infinite
tree dominates and $\A(\epsilon)\simeq\A_0$.
For $\tau_*\ll\epsilon\ll1$ absorption dominates
and we recover the critical behaviour
$\A(\epsilon)\propto\epsilon^{1/2}$
(\textit{SI Appendix}, sections~S6.3 and S7.2).
These two limits suggest the scaling form
\begin{equation}
 \A(\epsilon)\simeq\sqrt{\tau_*}\,
 F(\epsilon/\tau_*),
 \label{eq:Ascaling}
\end{equation}
with $F(0)$ finite and nonzero and
$F(y)\propto\sqrt y$ for $y\gg1$.

Using $\A''(\epsilon)=-4\pi\varrho_\infty(2\epsilon)$
and $N_\xi=1/\tau_*$ we obtain
\[
 \varrho_\infty(\Gamma)\simeq
 N_\xi^{3/2}f(N_\xi\Gamma),\qquad
 f(y)=-\frac1{4\pi}F''(y/2),
\]
as stated in Eq.~\eqref{eq:scaling}.
Similarly, Eq.~\eqref{eq:broad} gives
$\langle t_{\rm W}\rangle\simeq F'(0)\sqrt{N_\xi}$.

\subsection*{Zeros and reflectionless coupling}
Each zero at height $\Gamma_j/2$ corresponds to a
perfect-absorption event of weight $\pi\Gamma_j$
in Eq.~\eqref{eq:narrow}.
For $\Gamma_j\ll\epsilon$ its contribution to
$\ln|r_N|$ is $-\pi\Gamma_j$ times a normalized
Lorentzian of half-width $\epsilon$
(Eq.~\eqref{eq:jensen}).
For bounded on-site disorder density, averaging over
the contact potential controls the logarithmic
singularity at $r=0$
(\textit{SI Appendix}, sections~S2.3 and S2.5).

The first identity in Eq.~\eqref{eq:dual} follows by averaging
$-\ln|r|=\int_{|r|}^1\dd\rho/\rho$.
The second follows from Eq.~\eqref{eq:KR} as $\Gamma\to0^+$.
For the metric tree $-\ln|r|$ is $2\pi$ times the Green function
of $-\Delta_h$ with source at the origin. Integrating against the
conical eigenfunction with eigenvalue $\frac14+\sigma^2$ gives
$\A_0\simeq2\pi C/(\frac14+\sigma^2)$, where $C$ denotes
the density per hyperbolic area at $r=0$
(\textit{SI Appendix}, section~S7.4).
Since $p(0)=4C$ the unknown normalization cancels in
$\A_0/p(0)$. Substitution into Eq.~\eqref{eq:conical} gives
\[
 \frac{\mathrm{Prob}(\tau>x)}{\A_0}
 \simeq (1-Z^2)P'_{-\frac12+\ii\sigma}(Z),
 \qquad Z=2/x-1 .
\]
We evaluate $\A_0$ directly from the simulated reflection
amplitudes (\textit{SI Appendix}, section~S13).

\subsection*{Point contact in finite dimension}
We assume critical scaling up to $\xi$ in the metal.
For $v\sim\xi^{d-\alpha}$ the moment $\langle v^q\rangle$
selects $\alpha_q=d+\dd\Delta_q/\dd q$.
The symmetry of $\Delta_q$ gives $\alpha_{1/2}=d$~\cite{MFME2006}.
By Eq.~\eqref{eq:LDOS}, $\tau\simeq4v/(1+u^2)$ for $v\ll1$
and $\tau\le4/v$ for $v\gg1$.
For $q>1/2$ the dominant contribution to $\langle\tau^q\rangle$
therefore stays at $v$ of order one. If $u$ of order one costs
no further power of $\xi$, we obtain
$\langle\tau^q\rangle\propto\xi^{-\Delta_{\min(q,1/2)}}$ for $q>0$.
The exponent at $q=1$ also applies to $\A_0$ provided the
logarithmic singularity at perfect matching introduces no
additional power (\textit{SI Appendix}, section~S10.2).
In the typical range
$\langle\ln\tau\rangle\simeq\langle\ln v\rangle
\simeq-(\alpha_0-d)\ln\xi$.

\subsection*{Numerical methods}
\textit{Random regular graphs.} Graphs with $K=2$ were generated with \texttt{networkx}, with box disorder and
the coupling $-\ii g$, $g=1$, at one site. All complex eigenvalues were found by direct diagonalization
for $N=512$, $1024$, $2048$, $4096$ ($48$, $96$, $48$, $48$ samples at $W=8$; $48$, $24$, $12$, $4$ at $W=20$),
keeping $|E|<0.4$. The trace rule $\sum_j\Gamma_j=2g$ holds to machine precision, and $\A_N(\epsilon)$ is the exact
product in Eq.~\eqref{eq:jensen}, averaged over $81$ energies. \textit{Bethe lattice.} The cavity Green function at
$E+\ii\epsilon$ was iterated by population dynamics ($2\times10^5$ members), with $r=(1-\ii gG_{00})/(1+\ii gG_{00})$ at the
root. Energy derivatives propagated along with $G$ give $\A'(\epsilon)$ and, counting members with $|r|<\rho$ at
$E+\ii\Gamma/2$, the Kac--Rice estimate of Eq.~\eqref{eq:KR}. \textit{Tree of wires.} Populations of $2\times10^4$ to
$4\times10^5$ branches, each stored as the phase of $r$ and $\ln\tau$, were updated exactly through the vertex map,
the wire map and Eq.~\eqref{eq:flux}, with COE or CUE vertices obtained from Haar matrices. A white-noise
wire was represented by $30$ isotropic hyperbolic steps calibrated so that $\Phi(\frac12)=e^{-\gamma L/2}$
exactly. For Fig.~\ref{fig:fronts}b we sampled the COE in its polar
representation. Details and checks are in \textit{SI Appendix},
sections~S8.1, S8.2 and S13.

\subsection*{Use of AI tools}
Claude Opus~5 (Anthropic) was used to assist with asymptotic
analysis, the design of the numerical experiments, and critical
reading of the manuscript. ChatGPT (OpenAI) was used to assist
with analytical checks and manuscript
revision. All derivations and numerical results were checked
by the author, who takes full responsibility for them.

\section*{Data availability}
Code for the population dynamics and for the diagonalization of random regular graphs
will be deposited in a public repository (Zenodo) upon publication. All other study data are
included in the article and/or \textit{SI Appendix}.

\begin{acknowledgments}
The author thanks Antonello Scardicchio for communications which stimulated this project.
The research reported in this paper was supported by UKRI grant UKRI1015, ``Non-Hermitian Random
Matrices: Theory and Applications.''
\end{acknowledgments}


\clearpage
\onecolumngrid
\setcounter{equation}{0}\setcounter{figure}{0}\setcounter{table}{0}
\renewcommand{\theequation}{S\arabic{equation}}
\renewcommand{\theHequation}{S\arabic{equation}}
\renewcommand{\thefigure}{S\arabic{figure}}
\renewcommand{\theHfigure}{S\arabic{figure}}
\renewcommand{\thetable}{S\arabic{table}}
\renewcommand{\theHtable}{S\arabic{table}}
\let\cite\sicite

\begin{center}
{\large\bfseries Supporting Information Appendix for\\[0.5ex]
``Anderson delocalization as resonance width condensation''}\\[1.5ex]
Yan V. Fyodorov\\[0.5ex]
{\small Department of Mathematics, King's College London, London WC2R 2LS, United Kingdom}
\end{center}

\section*{S1. Overview}

The main text makes one general statement and checks it
in two models. The spontaneous breakdown of $S$-matrix
unitarity, characterized by the probability of no return
$\tau=1-|r|^2$ with the absorption removed after the
infinite-volume limit~\cite{S:Fyodorov2003}, manifests
itself as a $\delta$-function at zero width in the
width-weighted density of resonances. This statement follows from an exact sum rule and
the existence of a boundary-independent
thermodynamic limit at finite absorption.
The derivation is presented in Sec.~S2, following
the definition of the order parameter.
The independence from boundary conditions for the
tree of wires is explained in Sec.~S3.1. Section~S2.5 reads the same statement through the zeros of the reflection amplitude,
i.e.\ through perfect absorption and reflectionless coupling. The first model is a regular tree of disordered wires with random unitary
vertices. Section~S3 develops its scattering recursion
and hyperbolic geometry, including the diffusion kernel
for an individual wire. Section~S4 establishes the
threshold. Sections~S5 and S6 treat the stationary
conducting phase, the localized phase and criticality,
while Sec.~S7 connects these results to resonance
statistics. The second model is the tight-binding
Anderson model on random regular graphs and on the
Bethe lattice. Section~S8 tests the condensation
numerically and establishes positivity of the
reflectionless density analytically at the band centre. Section~S9 expresses the condensate through the order-parameter function of the supersymmetric
$\sigma$-model. It derives the critical scaling on the Bethe lattice and relates
the condensate weight at a wide contact to the stiffness of a diffusive metal. Section~S10 develops
the conjecture for finite dimension and the experimental protocol. Section~S11 derives bounds on the critical return with uniform bulk absorption
and compares two ways of selecting the critical state. Section~S12 collects results at large branching number that are not used in the main text, Sec.~S13 the numerical protocols, and Sec.~S14 states what is derived exactly, what rests on numerics and what is conjectured.

\begin{table}[h]
\renewcommand{\arraystretch}{1.2}
\begin{tabular}{ll}
\hline\hline
Main text & SI Appendix\\
\hline
Order parameter, Eq.~1; hyperbolic geometry, Eq.~9 & S2.1, S3.1--S3.2\\
Missing flux in the poles, Eqs.~2--7, Fig.~1, \textit{Methods} & S2; S3.1 (boundary independence)\\
Test with a single open channel, Fig.~2 & S8.1, S13\\
Zeros and reflectionless coupling, Eq.~8, \textit{Methods} & S2.5, S3.2, S5.1, S7.4, S8.2\\
Metric Bethe lattice, Eqs.~10, 11, Fig.~3 & S3, S4, S5\\
Flux, linear recursion and moments, Eqs.~17--19 & S3.1--S3.5, S4.1\\
Threshold and roots, Eqs.~20--22 & S4.1--S4.2, S4.6\\
Rare branches and conical function, Eqs.~23--25 & S5.2--S5.3\\
Condensate near the threshold, Eqs.~26--29 & S5.3, S7.3--S7.4\\
Localized phase and critical point, Eq.~12 & S6, S7.1, S7.2, S11\\
Conducting side near the threshold, Eq.~13, Fig.~4, \textit{Methods} & S5, S7.3--S7.4\\
Field-theory form of the condensate, Eq.~14 & S9.1--S9.2\\
Wide contacts and diffusive transport & S9.3, S10.2\\
Discussion: finite dimension and measurement, \textit{Methods} & S10\\
\hline\hline
\end{tabular}
\caption{Correspondence between the main text and the SI Appendix.}
\end{table}

\section*{S2. Sum rule and the $\delta$-function at zero width}

\subsection*{S2.1. Spontaneous unitarity breaking and boundary transmission}

The starting point of the present work is the scattering
formulation of the Anderson transition proposed in
Ref.~\cite{S:Fyodorov2003}.
A single lead is attached to a disordered medium with no
other open channels. Uniform absorption $\epsilon$ is
introduced as a symmetry-breaking field and removed after
the infinite-volume limit. The resulting probability of
no return measures the intrinsic ability of the infinite
medium to carry flux away from the contact. We write
\begin{equation}
 \tau=1-|r(E+\ii\epsilon)|^2,
 \label{s:tau}
\end{equation}
with the zero-absorption value understood to be taken
after the infinite-volume limit. The typical value is defined by
\begin{equation}
 \ln\tau_{\rm typ}=\langle\ln\tau\rangle .
 \label{s:typ}
\end{equation}

A related but physically distinct construction was
introduced earlier by Miller and Derrida~\cite{S:MillerDerrida1994}.
They attach outgoing wires to the boundary sites of a
finite tree and study transmission from a lead at its root
as the depth of the tree increases.
In their geometry $1-|r|^2$ is the Landauer transmission
of the branch, whose multifractal statistics were
subsequently studied in Ref.~\cite{S:MonthusGarel2009}.
While both constructions probe delocalization through
the escape of flux, the former addresses spontaneous
breakdown of scattering unitarity without introducing
outgoing channels at the boundary.

The distinction is essential for the present work.
Uniform absorption probes the reflection amplitude at
complex energy $E+\ii\epsilon$ and thereby provides
direct access to the statistics of scattering resonances.
In the localized phase it also retains information on
the Wigner delay through $\tau\simeq2\epsilon\,t_{\rm W}$,
providing a route to eigenfunction statistics.
Our central result is that spontaneous unitarity
breaking manifests itself as a condensate of resonance
widths, whose weight is determined by a logarithmic
moment of the probability of no return.

The single-lead construction of Ref.~\cite{S:Fyodorov2003}
was later independently employed by Aizenman and
Warzel~\cite{S:AizenmanWarzel2011}, who related subunitary
reflection to the absolutely continuous component of
the local spectral measure. Their analysis did not,
however, address the condensation of resonance widths
identified in the present work.

\subsection*{S2.2. Finite samples}

 Consider a finite sample with a single-channel lead and no absorption, for
instance a tree of depth $n$ whose leaves reflect totally. Its reflection amplitude
$r_n(E)$ is unimodular at real energy $E=k^2$ and analytic in the upper half-plane. Its
poles are the resonances $E_j-\frac\ii2\Gamma_j$, and its zeros are their mirror images
$E_j+\frac\ii2\Gamma_j$, so that
\begin{equation}
 \ln|r_n(E+\ii\epsilon)|=\frac12\sum_j\ln\frac{(E-E_j)^2+(\epsilon-\frac12\Gamma_j)^2}{(E-E_j)^2+(\epsilon+\frac12\Gamma_j)^2} ,
 \label{s:jensen}
\end{equation}
up to a smooth factor without zeros or poles near the real axis, whose contribution
is linear in $\epsilon$ and can be counted among the resonances of very large width. We
average over an energy window that is wide compared with $\epsilon$ and with the widths, and
narrow on the scale on which the density of resonances changes. Since
$\int\dd x\,\ln[(x^2+a^2)/(x^2+b^2)]=2\pi(|a|-|b|)$, each resonance contributes
$-\pi\min(2\epsilon,\Gamma_j)$ per unit energy, and
\begin{equation}
 \A_n(\epsilon)\equiv-\big\langle\ln|r_n(E+\ii\epsilon)|\big\rangle
 =\pi\int_0^\infty\dd\Gamma\,\varrho_n(\Gamma)\,\min(2\epsilon,\Gamma) ,
 \label{s:sumrule}
\end{equation}
where $\varrho_n(\Gamma)$ is the mean number of resonances per unit energy and unit width.
On the upper half-plane $r_n(E)$ is a Blaschke product, one factor for each resonance, up to the
free-propagation factor counted among the broad resonances, and Eq.~\eqref{s:sumrule} is the
Poisson--Jensen formula averaged over energy: the integrated form of the
Poincar\'e--Lelong identity that underlies its second derivative. It holds for every
sample, up to edge effects of the window, and therefore also for the average. For a finite
window $I$ the exact prescription is to average Eq.~\eqref{s:jensen} itself over $E\in I$, with the
poles outside $I$ kept in the product. Counting only the widths of the poles with centers in
$I$ is a different estimator; the two agree when the density of poles is constant across the
window, up to edge terms of relative order of the widths divided by the length of $I$. A smooth
factor from free propagation along wires, for instance $r=-e^{2\ii kL}$ for a clean wire closed by
a mirror, adds to $\A_n$ the term $2L\,{\rm Im}\sqrt{E+\ii\epsilon}=\epsilon L/k+O(\epsilon^3)$, linear in $\epsilon$, which
cancels from the combination~\eqref{s:narrow} below.

Three consequences follow at once. The function $\A_n$ is increasing and concave. Its
slope counts the resonances broader than $2\epsilon$, and its
curvature gives their density:
\begin{equation}
 \A_n'(\epsilon)=2\pi\,\mathcal N_n(\Gamma>2\epsilon),
 \qquad \A_n''(\epsilon)=-4\pi\varrho_n(2\epsilon).
 \label{s:derivatives}
\end{equation}
Here $\mathcal N_n$ is the number of resonances per unit energy
with widths in the indicated range. For $\epsilon$ smaller than all
the widths, $\A_n\simeq2\pi\epsilon\,\mathcal N_n$ vanishes linearly: on a finite sample unitarity is
always restored at zero absorption. Combining the function with its slope,
\begin{equation}
 \A_n(\epsilon)-\epsilon\A_n'(\epsilon)=\pi\int_0^{2\epsilon}\dd\Gamma\,\Gamma\,\varrho_n(\Gamma) ,
 \label{s:narrow}
\end{equation}
the total width per unit energy carried by the resonances narrower than $2\epsilon$.

Resonances enter only through finite samples, where they need no further definition. For a
tight-binding sample $r_n$ is a ratio of polynomials (\textit{Materials and Methods} of the main text); a finite tree of
wires closed at its leaves is a compact quantum graph with one lead, whose resonances are the poles
of the meromorphic continuation of its resolvent and scattering
matrix~\cite{S:DyatlovZworski2019,S:DaviesPushnitski2011}. Every statement about the infinite system
below concerns either its reflection amplitude in the upper half-plane, where it is analytic, or
limits of densities of finite-sample resonances at a fixed positive width. A continuation of the
resolvent of the infinite system across the real axis is neither used nor assumed.

The derivative identities~\eqref{s:derivatives} are known. The slope is the mean real part of
the complex Wigner delay at $E+\ii\epsilon$, and the relation $\A_n'=2\pi\mathcal N_n(\Gamma>2\epsilon)$ is the
pole-counting property of that delay found in
Refs.~\cite{S:ChenAnlageFyodorov2021,S:ChenAnlageFyodorov2021b}. The curvature relation,
derived through the Poincar\'e--Lelong identity, is the starting point of the
calculations of the resonance density in the $\sigma$-model~\cite{S:FyodorovSkvortsovTikhonov2024}
and in one-dimensional wires~\cite{S:FyodorovMeibohm2026,S:Fyodorov2026refl}. The integrated
form~\eqref{s:sumrule} is stronger than the Moldauer--Simonius relation between the mean width of
the resonances in units of their spacing and the transmission coefficient of the
channel~\cite{S:Moldauer1967,S:Simonius1974,S:FyodorovSommers1997}, which follows from it when the
absorption exceeds all widths and the smoothed amplitude $r(E+\ii\epsilon)$ self-averages, so that
$-\langle\ln|r|\rangle=-\ln|\langle r\rangle|=-\frac12\ln(1-T)$ and $\langle\Gamma\rangle/\Delta=-\ln(1-T)/2\pi$; the sum rule holds sample by
sample, at every absorption, and needs neither step.
Its counterpart was derived recently within the zero-dimensional $\sigma$-model (metallic grains),
the same average serving there as the generating function of the distribution
of widths~\cite{S:KurilovOstrovsky2025}.
A Lorentzian energy average of the reflection amplitude is the amplitude at $E+\ii\epsilon$, by
analyticity; here the logarithm of its modulus is averaged, rather than the modulus of
its average, which vanishes when the reflection phase is uniformly distributed. What
the integrated form adds to its derivatives is the constant of integration, which is
the subject of the rest of this section.

\subsection*{S2.3. The infinite system}

At fixed $\epsilon>0$ the distribution of $r_n(E+\ii\epsilon)$ converges, as
$n\to\infty$, to a unique limit, whatever boundary condition is imposed at the leaves of the tree; for the tree this is shown
at the end of Sec.~S3.1. For a lattice Hamiltonian in any dimension the same holds for every boundary condition
that amounts to a modification of the Hamiltonian near the boundary, an absorbing boundary
included. For finite-range tight-binding Hamiltonians with uniformly
bounded hopping and coordination number, the Combes--Thomas
estimate~\cite{S:CombesThomas1973,S:Kirsch2008} ensures
exponential decay of the resolvent in operator norm
between spatially separated regions at fixed $\epsilon>0$.
Consequently, bounded modifications of the Hamiltonian
near a remote boundary affect local Green functions only
exponentially weakly. This argument applies to both
finite-dimensional lattices and trees of bounded
coordination number.
For the metric tree of disordered wires we establish
boundary independence separately in Sec.~S3.1. 
 Hence $\A_n(\epsilon)\to\A(\epsilon)$ at every fixed $\epsilon>0$. Concavity survives the limit,
so $\A(\epsilon)$ is increasing and concave and has a value $\A_0=\A(0^+)$. Its second derivative
defines the density of resonances of the infinite system at every $\Gamma>0$,
\begin{equation}
 \A(\epsilon)=\A_0+\pi\int_0^\infty\dd\Gamma\,\varrho_\infty(\Gamma)\,\min(2\epsilon,\Gamma),\qquad
 \varrho_\infty(\Gamma)=-\frac1{4\pi}\,\A''\big(\tfrac12\Gamma\big)\ge0 ,
 \label{s:decomp}
\end{equation}
and $\varrho_\infty$ is the limit of $\varrho_n$ at fixed $\Gamma>0$. It is also the density of the zeros of the
reflection amplitude of the infinite system in the upper half-plane, the limits of the mirror
images of the resonances of finite samples. By the Kac--Rice formula for the zeros of an analytic
function, with $\delta^2$ standing for the Dirac $\delta$-function in the plane of $r$,
\begin{equation}
 \varrho_\infty(\Gamma)=\tfrac12\Big\langle\big|\partial_Er\big|^2\,\delta^2(r)\Big\rangle_{E+\ii\Gamma/2} .
 \label{s:KR}
\end{equation}
The density at zero width is therefore finite whenever the joint distribution of $r$ and
$\partial_Er$ at real energy is regular at the center of the disc, $r=0$.

\paragraph{The zero-absorption limit of the logarithmic average.}
To identify $\A_0=\A(0^+)$ in Eq.~\eqref{s:decomp} with
$-\langle\ln|r(E+\ii0)|\rangle$ we need to interchange
the zero-absorption limit and the disorder average.
For the Anderson model this can be justified analytically
when the on-site potentials are independent and their
probability density satisfies $p_V(V)\le C_V<\infty$.

For a single-channel contact of coupling strength $g>0$
the reflection amplitude is
\begin{equation}
 r=\frac{a-\ii g}{a+\ii g},\qquad
 a=E+\ii\epsilon-V_0-\Sigma ,
 \label{s:contactGF}
\end{equation}
where $V_0$ is the on-site potential at the contact and
the self-energy $\Sigma$ depends only on the disorder
at the other sites.
The condition $|r|<s$ for $0<s<1$ confines $a$ to
a disc of radius $2gs/(1-s^2)$.
At fixed $\Sigma$ this restricts $V_0$ to an interval
whose length cannot exceed the diameter of the disc.
Averaging over the disorder therefore gives
\begin{equation}
 \mathrm{Prob}(|r|<s)
 \le\min\left(1,\frac{4C_Vgs}{1-s^2}\right).
 \label{s:logbound}
\end{equation}
The bound~\eqref{s:logbound} is uniform in the sample size, energy and
positive absorption. Setting $s=e^{-t}$ shows that
the probability of $-\ln|r|>t$ decreases at least
exponentially at large $t$.
The logarithm is thus uniformly integrable.
Since the bounded analytic reflection amplitude has
boundary values at almost every real energy, the
zero-absorption limit can be interchanged with the
disorder average, also when averaged over a finite
energy window.

The constant $\A_0$ has no counterpart on a finite sample, where
$\A_n(0)=0$. In the Anderson model the preceding estimate justifies the identification
of $\A_0$ with a moment of the order parameter. We use the same relation more generally
under the assumption of logarithmic regularity:
\begin{equation}
 \A_0=-\tfrac12\big\langle\ln(1-\tau)\big\rangle_{\epsilon=0^+} .
 \label{s:A0}
\end{equation}
It is nonzero exactly when unitarity is broken spontaneously. Taking $n\to\infty$ in
Eq.~\eqref{s:narrow}, $\pi$ times the total width per unit energy below $2\epsilon$ tends to
$\A(\epsilon)-\epsilon\A'(\epsilon)=\A_0+\pi\int_0^{2\epsilon}\Gamma\varrho_\infty\,\dd\Gamma$, and the last term vanishes as
$\epsilon\to0$, being bounded by $\A(\epsilon)-\A_0$. A finite width $\A_0/\pi$ per unit energy is thus
carried by resonances narrower than any fixed width: the width-weighted density
develops a $\delta$-function at zero width,
\begin{equation}
 \lim_{n\to\infty}\pi\Gamma\,\varrho_n(\Gamma)=\A_0\,\delta(\Gamma)+\pi\Gamma\,\varrho_\infty(\Gamma),\qquad
 \int_0^\infty\delta(\Gamma)\,\dd\Gamma=1 .
 \label{s:delta}
\end{equation}
The same argument applies to a single sample with only the energy average kept: the weight is
then a non-negative random variable, positive in the metal,
$-(2|I|)^{-1}\int_I\ln[1-\tau(E)]\,\dd E$ for a window $I$, provided no condensed width sits on a set
of energies of zero length, where it would be invisible to $\tau(E)$ at almost every energy.
For the disorder-and-energy averaged Anderson model, the uniform-integrability estimate above
justifies the exchange of limits and hence the identification~\eqref{s:A0}. The corresponding
numerical check on the tight-binding Bethe lattice, $\A(10^{-5})-\A_0<10^{-4}$ at $W=8$,
illustrates this convergence.

At fixed $\Gamma>0$ the pole density can have a limit
$\varrho_\infty(\Gamma)$. In the metal the unweighted count
in any interval containing zero width diverges with sample size.
Weighting each pole by its width gives the finite singular
contribution in Eq.~\eqref{s:delta}. This argument places no
restriction on how the individual widths scale with size.
The two orders of limits differ
precisely by the $\delta$-function. With $\epsilon\to0$ first, the resonances of the condensing
layer are broader than $2\epsilon$ and each contributes only $2\pi\epsilon$; with $n\to\infty$ first, they
are narrower than $2\epsilon$ and contribute their full width.

The slope at the origin also has a meaning. Away from the zeros of $r$, the Cauchy--Riemann relations give
$\partial_\epsilon\ln|r|=-\partial_E\arg r$, and
\begin{equation}
 \A'(0^+)=\big\langle\partial_E\arg r(E+\ii0)\big\rangle=\langle t\rangle ,\qquad
 \int_0^\infty\varrho_\infty(\Gamma)\,\dd\Gamma=\frac{\langle t\rangle}{2\pi} ,
 \label{s:broad}
\end{equation}
with $t$ the Wigner delay of the infinite system. The resonances of positive width are
counted by the mean delay, in the spirit of the Friedel sum rule.

\subsection*{S2.4. What condenses}

In an ergodic metal an extended state on $N$ sites has a typical
intensity of order $1/N$ at the contact. For a single channel
at fixed coupling this gives a width of order the mean level
spacing $\Delta_N$, as in a chaotic cavity~\cite{S:FyodorovSommers1997}.

More generally, suppose the full population of collapsing poles
has density asymptotic to $1/\Delta_N$ per unit energy.
Dividing its total width per unit energy $\A_0/\pi$
by this density gives
\begin{equation}
 \frac{\langle\Gamma\rangle_{\rm layer}}{\Delta_N}\simeq\frac{\A_0}{\pi}=-\frac1{2\pi}\big\langle\ln(1-\tau)\big\rangle ,
 \label{s:MS}
\end{equation}
the Moldauer--Simonius form with the probability of no return
in place of the channel transmission. This is an arithmetic
mean over the full population. It need not characterize the
poles that carry most of the weight. For example, a fraction
of the poles that decreases with size could still carry
a finite share of the total width.

In the infinite medium flux can escape through the continuum
of extended states. The medium thus acts as an additional
outgoing channel at infinity.
This is made explicit by the elementary identity
\begin{equation}
 1-|r|^2=\frac{4v}{(1+v)^2+u^2},\qquad r=\frac{1-\ii\mathcal K}{1+\ii\mathcal K},\quad\mathcal K=u-\ii v ,
 \label{s:LDOS}
\end{equation}
where $\mathcal K$ is the local Green function at the contact in units of its clean value
$-\ii$, so that $v$ is the local density of states in units of its clean
value~\cite{S:FyodorovSavin2004}. At almost every energy reflection is subunitary precisely
when $v(E+\ii0)$ is finite and positive. This signals an
absolutely continuous component of the local spectral
measure~\cite{S:AizenmanWarzel2011}. In the localized phase the local spectral measure is
pure point, so that $v(E+\ii0)=0$ at almost every
energy, implying unitary reflection.

The resonances that retain a finite width as $N\to\infty$
are associated with states concentrated near the contact.
Their number in an energy interval of unit length is
$\langle t\rangle/2\pi$ by Eq.~\eqref{s:broad}.
This number remains finite in the delocalized phase
on the Bethe lattice.
The poles of finite width have a limiting density
$\varrho_\infty(\Gamma)$, while the widths in the condensing
layer shrink with increasing $N$. The two populations can
overlap at any finite size. Section~S8.1 illustrates this overlap for random regular graphs.
In the time domain the nonlinear part of $\A(\epsilon)$
probes the delayed return of flux to the contact,
with the small-$\Gamma$ behaviour of
$\varrho_\infty(\Gamma)$ reflecting the long-time
dynamics of this return.

The segregation of widths recalls resonance trapping, or the superradiance transition, of
open systems described by the same effective Hamiltonian
$H-\ii gWW^\dagger$~\cite{S:KleinwachterRotter1985,S:SokolovZelevinsky1989,S:CelardoKaplan2009,S:CelardoEtAl2013}:
there too the trace rule $\sum_j\Gamma_j=2g$ fixes the total width, a few states take a large
share of it, and the others, nearly orthogonal to the channel, are left with widths of the
order of the level spacing. The mechanism of the separation, and the distribution of widths
across it, were analysed for any number of channels and any coupling in
Ref.~\cite{S:FyodorovSommers1997}, and resonance trapping was observed directly in an open
microwave cavity with a waveguide of variable width~\cite{S:PerssonEtAl2000}. The differences between resonance trapping and
resonance-width condensation at the Anderson
transition are instructive. There the segregation is driven by the strength of the
coupling, and beyond a critical value almost all the width goes to the few broad states.
Here the coupling is fixed and the segregation is driven by the volume. By
Eqs.~\eqref{s:delta} and \eqref{s:broad}, the broad
resonances form a family of finite density, $\langle t\rangle/2\pi$ per unit energy, of states living
near the contact, and the narrow ones keep a finite share of the width, $\A_0/\pi$ per unit
energy, set by the order parameter. In this reading the region within the correlation
volume of the contact acts as a doorway, and Eq.~\eqref{s:MS} is the Moldauer--Simonius
relation for the fine structure behind it, with the probability of no return as the
transmission of the doorway into the bulk.

\subsection*{S2.5. Zeros: perfect absorption and reflectionless coupling}

\textit{Zeros as perfect-absorption points.}---Uniform absorption is the shift $E\to E+\ii\epsilon$, so
for a finite sample
\begin{equation}
 r_N(E+\ii\epsilon)=\prod_j\frac{E-E_j+\ii(\epsilon-\frac12\Gamma_j)}{E-E_j+\ii(\epsilon+\frac12\Gamma_j)}
 \label{s:rprod}
\end{equation}
vanishes at the real energy $E_j$ when $\epsilon=\Gamma_j/2$. With weak uniform absorption the sample reflects
no flux at this point. This is single-channel coherent
perfect absorption (critical coupling), the time
reverse of lasing at threshold~\cite{S:ChongEtAl2010,S:WanEtAl2011}. For localized losses the zeros
are those of a sub-block of a larger unitary $S$-matrix in which each absorber is replaced by a
channel; their statistics in chaotic cavities were obtained in
Refs.~\cite{S:LiEtAl2017,S:FyodorovSuwunnaratKottos2017}, and the shape of the deepest reflection dips
for uniform losses in Ref.~\cite{S:FyodorovOsman2022}. In the infinite medium the role of the extra
channel is played by the medium itself, the lead ``at infinity'' of Sec.~S2.4.

As $\epsilon$ grows each zero is met once, so the number of perfect-absorption events per unit energy
with loss between $\epsilon$ and $\epsilon+\dd\epsilon$ is given by
Eq.~\eqref{s:derivatives}:
\begin{equation}
 n_N(\epsilon)=2\varrho_N(2\epsilon)=-\A_N''(\epsilon)/2\pi .
 \label{s:absrate}
\end{equation}
Then
\begin{equation}
 \A_N(\epsilon)-\epsilon\A_N'(\epsilon)=\int_0^\epsilon2\pi\epsilon'\,n_N(\epsilon')\,\dd\epsilon' ,
 \label{s:weighted}
\end{equation}
since both sides vanish at $\epsilon=0$ and have the derivative $-\epsilon\A_N''$: the combination~\eqref{s:narrow}
counts the perfect-absorption events met while the loss is raised to $\epsilon$, each weighted by $2\pi$
times the loss at which it occurs. By Eq.~\eqref{s:delta}, as $N\to\infty$,
$2\pi\epsilon\,n_N(\epsilon)\to\A_0\,\delta(\epsilon)+2\pi\epsilon\,n_\infty(\epsilon)$
with $n_\infty(\epsilon)=2\varrho_\infty(2\epsilon)$.
Thus the condensate appears as an accumulation of
perfect-absorption events at vanishing loss.
In the ergodic example of Sec.~S2.4 their characteristic
loss is of order $\Delta_N$.
The weight is essential. The unweighted rate can diverge
in the insulating phase because states localized far from
the contact can be critically coupled by a tiny loss.
It is the width-weighted count that distinguishes
the conducting phase from the insulating one through
its nonzero limiting value in the former and its
vanishing in the latter. Sections~S7.1 and S8.1
illustrate this distinction explicitly.

\textit{No exact perfect absorption at zero loss.}--- In the infinite system $r$ is analytic in the upper
half-plane with $|r|\le1$.
A zero at height $\Gamma_j/2\ll\epsilon$ contributes
to $\ln|r(E+\ii\epsilon)|$ an amount equal to
$-\pi\Gamma_j$ times a normalized Lorentzian of
width $\epsilon$ centred at $E_j$.
Collectively, the collapsing zeros generate the outer
factor of $r$, whose logarithmic modulus is the Poisson
integral of $\ln|r(E+\ii0)|$, with
$\langle\ln|r(E+\ii0)|\rangle=-\A_0$.
The zeros that retain a finite height above the real
axis form the Blaschke factor of $r$ and have density
$\varrho_\infty$. The
limit of the layer is partial reflection, $0<|r(E+\ii0)|<1$, at almost every energy. Moreover
$r(E+\ii0)=0$ imposes two real conditions on the single real parameter $E$, so exact reflectionless
excitation requires the tuning of one further parameter~\cite{S:SweeneyHsuStone2020}, as in the
random anti-laser, where frequency and absorber strength are adjusted~\cite{S:PichlerEtAl2019}. At
$\epsilon=0$ there is no absorber: $r=0$ at a real energy means that all of the incident flux escapes to
infinity, the contact being matched to the infinite medium. The accumulation of perfect-absorption points in finite samples
accounts for partial reflection in the limit. Exact matching
to the infinite medium is a further condition.

\textit{The density of reflectionless coupling.}--- Let $p(r)$ denote the probability density of the
reflection amplitude per unit Euclidean area of the
disc, obtained by taking $N\to\infty$ before
$\epsilon\to0$:
\begin{equation}
 p(w)=\big\langle\delta^{(2)}(w-r)\big\rangle .
 \label{s:pdensity}
\end{equation}
Of particular interest is the density $p(0)$ at the
centre of the disc, which characterizes reflectionless
coupling to the infinite medium.
In Eq.~\eqref{s:LDOS} this point corresponds to $\mathcal K=-\ii$,
i.e.\ $u=0$ and $v=1$.

For comparison, a uniform distribution over the
Euclidean disc gives $p(0)=1/\pi$. Three relations are useful. First, since
$-\ln|r|=\int_{|r|}^1\dd\rho/\rho$, taking the expectation gives
\begin{equation}
 \A_0=\int_0^1\frac{\dd\rho}\rho\,\mathrm{Prob}(|r|<\rho)
 =\frac12\int_0^1\frac{\dd x}{1-x}\,\mathrm{Prob}(\tau>x).
 \label{s:A0prob}
\end{equation}
Second, $\mathrm{Prob}(|r|<\rho)\simeq\pi\rho^2p(0)$ for small $\rho$, so $p(0)>0$ implies $\A_0>0$. The converse is
false: a clean lead attached to a clean medium of different impedance has a fixed $r=r_0$, with
$0<|r_0|<1$, so that $\A_0=-\ln|r_0|>0$ while $p(0)=0$. A nonzero $p(0)$ is therefore a sufficient criterion for
spontaneously broken unitarity.
It measures the density of configurations in which the
contact is perfectly matched to the infinite medium.
Whether $p(0)$ provides an alternative order parameter
throughout the conducting phase depends on the microscopic
model.
Unlike $\A_0$, $p(0)$ is also sensitive to the
microscopic fluctuations that bring $r$ to the centre
of the disc. This distinction is particularly important
far from the transition. Third, at $\Gamma\to0^+$ the Kac--Rice formula~\eqref{s:KR}
factorizes,
\begin{equation}
 \varrho_\infty(0^+)=\tfrac12\,p(0)\,\big\langle|\partial_Er|^2\big\rangle_{r=0},
 \label{s:KRsplit}
\end{equation}
with the mean conditioned on $r=0$, provided the joint distribution of $r$ and $\partial_Er$ is regular
there. In the insulator $p(0)=0$ at $\epsilon=0$.
At positive height $\Gamma/2$, however, the large
derivatives $|\partial_Er|$ of states localized far
from the contact can outweigh the small probability of
$r\simeq0$, giving rise to a divergent resonance density
as $\Gamma\to0$.

The hyperbolic representation of the reflectionless
density and of the logarithmic moment is developed
in Sec.~S3.2. We establish positivity of $p(0)$
for the conducting metric tree in Sec.~S5.1 and
for the conducting tight-binding Bethe lattice
at the band centre in Sec.~S8.2.
The relation between $p(0)$ and $\A_0$ close to the
transition of the metric tree is derived in Sec.~S7.4.

\section*{S3. The tree of disordered wires}

\subsection*{S3.0. The model as a self-adjoint operator}

Let $\mathbb T_K$ be the regular tree in which every vertex has $K+1$ neighbors, each edge $e$ a
segment $[0,L]$ with a coordinate $x_e$ oriented away from a reference vertex. The Hilbert space is
$\bigoplus_eL^2([0,L],\mathbb C^2)$, with $\Psi_e=(R_e,L_e)$ the amplitudes of the waves moving towards larger
and smaller $x_e$. On each edge the Hamiltonian is a one-dimensional
Dirac operator with complex white-noise backscattering,
\begin{equation}
 h_e=-\ii\sigma_z\partial_x+
 \xi_e(x)\,\sigma_++\bar\xi_e(x)\,\sigma_- ,
 \qquad
 \langle\xi_e(x)\bar\xi_{e'}(x')\rangle
 =2\gamma\,\delta_{ee'}\delta(x-x'),
 \quad
 \langle\xi_e(x)\xi_{e'}(x')\rangle=0 ,
 \label{s:dirac}
\end{equation}
where $\sigma_x,\sigma_y,\sigma_z$ are the Pauli matrices
and $\sigma_\pm=(\sigma_x\pm\ii\sigma_y)/2$.
The white-noise Hamiltonian is understood in terms
of its transfer matrices. At a vertex $v$ with upper edge $e_0$ and lower edges
$e_1,\dots,e_K$, the incoming amplitudes are $R_{e_0}(L)$ and $L_{e_c}(0)$ and the outgoing ones
$L_{e_0}(L)$ and $R_{e_c}(0)$, and the vertex condition is
\begin{equation}
 \big(L_{e_0}(L),R_{e_1}(0),\dots,R_{e_K}(0)\big)^{\rm T}=S_v\,\big(R_{e_0}(L),L_{e_1}(0),\dots,L_{e_K}(0)\big)^{\rm T},
 \label{s:vertexcond}
\end{equation}
with independent $S_v$ from the CUE, or from the COE when time-reversal symmetry is kept.
The Hamiltonian $H$ acts as $h_e$ on each edge,
with its domain specified by the vertex
conditions~\eqref{s:vertexcond}.
To see why these conditions ensure self-adjointness,
consider first a single edge. For a smooth regularization
of the white-noise potential, the Hermitian potential
term in Eq.~\eqref{s:dirac} cancels in the difference
\begin{align}
 \langle\Phi_e,h_e\Psi_e\rangle
 -\langle h_e\Phi_e,\Psi_e\rangle
 &=-\ii\int_0^L\dd x\,
 \left[
 \Phi_e^\dagger\sigma_z\partial_x\Psi_e
 +(\partial_x\Phi_e^\dagger)\sigma_z\Psi_e
 \right]\nonumber\\
 &=-\ii\int_0^L\dd x\,
 \partial_x(\Phi_e^\dagger\sigma_z\Psi_e)=-\ii
 \left[\Phi_e^\dagger\sigma_z\Psi_e\right]_0^L .
 \label{s:edgeboundary}
\end{align}
The same boundary form applies in the transfer-matrix
limit. For $\Phi_e=\Psi_e$ the expression
$\Psi_e^\dagger\sigma_z\Psi_e=|R_e|^2-|L_e|^2$
is the net flux in the direction of increasing $x$.

Summing Eq.~\eqref{s:edgeboundary} over the edges
and collecting the endpoint contributions at each
vertex gives
\begin{equation}
 \begin{split}
 \langle\Phi,H\Psi\rangle-\langle H\Phi,\Psi\rangle
 &=\ii\sum_v
 \left[
 \mathbf b_v(\Phi)^\dagger\mathbf b_v(\Psi)
 -\mathbf a_v(\Phi)^\dagger\mathbf a_v(\Psi)
 \right],
 \end{split}
 \label{s:boundaryform}
\end{equation}
where $\mathbf a_v$ and $\mathbf b_v$ are the vectors
of incoming and outgoing amplitudes at vertex $v$,
respectively, as in Eq.~\eqref{s:vertexcond}.
Substituting $\mathbf b_v=S_v\mathbf a_v$
makes this boundary form vanish precisely when
$S_v^\dagger S_v=1$.
Since the unitary relation fixes exactly half of the
boundary amplitudes at each vertex, it specifies
self-adjoint vertex conditions.
We denote the spectral parameter of $H$ by
$\delta k\in\mathbb R$.
Energy-independent unitary vertex matrices are admissible here, while for the
Laplacian with point vertex conditions only involutions, $S^2=1$, are independent of energy.

On each edge, $h_e$ is the high-energy limit of the Schr\"odinger operator
$-\partial_x^2+V_e(x)$ with a weak white-noise potential
\cite{S:AbrikosovRyzhkin1978,S:Kolokolov1993}; for a single segment this limit was
established rigorously by Dumaz and Labb\'e \cite{S:DumazLabbe2023}. On a wire
with $-\psi''+V\psi=k^2\psi$ we write $\psi=R\,e^{\ii k_0x}+L\,e^{-\ii k_0x}$ and fix the two envelopes by
requiring $\psi'=\ii k_0(R\,e^{\ii k_0x}-L\,e^{-\ii k_0x})$, i.e.\ $R'e^{\ii k_0x}+L'e^{-\ii k_0x}=0$; then $R$ and
$L$ are determined by $\psi$ and $\psi'$ at each point, are constant where $V=0$ and $k=k_0$, and carry
the flux $k_0(|R|^2-|L|^2)$ exactly. Inserting $\psi''=\ii k_0(R'e^{\ii k_0x}-L'e^{-\ii k_0x})-k_0^2\psi$ into the
wave equation gives, without approximation,
$\frac{k^2-k_0^2}{2k_0}\,(R+e^{-2\ii k_0x}L)=-\ii R'+uR+\xi L$ and
$\frac{k^2-k_0^2}{2k_0}\,(L+e^{2\ii k_0x}R)=\ii L'+uL+\bar\xi R$, with $u=V/2k_0$ and
$\xi=(V/2k_0)e^{-2\ii k_0x}$. For $\delta k=k-k_0\ll k_0$ one has $(k^2-k_0^2)/2k_0\simeq\delta k$ and
$E\simeq k_0^2+2k_0\,\delta k$, and the terms $\delta k\,e^{\mp2\ii k_0x}$ oscillate on the scale of the wavelength,
while the envelopes vary on the scale of the mean free path; dropping them,
$\delta k\,R=-\ii R'+uR+\xi L$ and $\delta k\,L=\ii L'+uL+\bar\xi R$. With
$\langle V(x)V(x')\rangle=D\,\delta(x-x')$ both $u$ and $\xi$ have strength $D/4k_0^2=2\gamma$, while $\langle\xi\xi\rangle$ and
$\langle u\xi\rangle$ carry the fast phases $e^{-4\ii k_0x}$ and $e^{-2\ii k_0x}$ and vanish in the limit
$k_0\to\infty$ at fixed $\gamma=D/8k_0^2$. The forward term is then removed by writing
$R=e^{-\ii\theta}\tilde R$, $L=e^{\ii\theta}\tilde L$ with $\theta'=u$, $\theta(0)=0$, which turns $\xi$ into $\xi e^{2\ii\theta}$,
a complex white noise with the same statistics, as in Eq.~\eqref{s:dirac}. The carrier phases
$e^{\pm\ii k_0L}$ and the gauge phases $e^{\mp\ii\theta_e(L)}$ at the upper end of each edge multiply $S_v$
on both sides by the same diagonal unitary matrix, a change under which both the CUE and the COE
are invariant. 

The vertices represent small chaotic scatterers of
linear size much smaller than the mean free path.
Their scattering matrices are modelled by the CUE
or COE and vary with energy on the scale set by
the inverse dwell time. In the limit of vanishing
dwell time the vertex matrices become
energy-independent. For $K=1$ the network is a single disordered line, and $h_e$ is the
right- and left-mover form of one-dimensional localization in a white-noise potential at high
energy~\cite{S:Berezinskii1973,S:Abrikosov1981,S:Melnikov1980}. On each edge $h_e$ commutes with
time reversal $\sigma_xK$, which COE vertices preserve (class AI) and CUE vertices break (class A).
The operator should not be confused with the Dirac operator with a random real mass, $\xi=\bar\xi$,
which anticommutes with $\sigma_y$: its spectrum is symmetric about $\delta k=0$, and the band centre
carries the Dyson singularity of the density of states and a delocalized
state~\cite{S:Dyson1953,S:TexierHagendorf2010}. Here the phase of $\xi$ is uniformly random, so that
$h_e$ contains $\sigma_x$ and $\sigma_y$ with independent random coefficients; no constant matrix
anticommutes with all its terms, there is no chiral symmetry, and no value of $\delta k$ is
distinguished. The model is the counterpart, with two-way disordered links on a regular tree, of
the directed network of Ref.~\cite{S:ChalkerSiak1990}, compared in Sec.~S4.6.

The gauge transformation $R\to e^{\ii\alpha}R$, $L\to e^{-\ii\alpha}L$ on a single edge leaves the
distribution of $\xi_e$ invariant and multiplies the reflection amplitude of any open piece of
the edge by a phase, which is therefore uniformly distributed.

\subsection*{S3.1. Scattering description and recursion}

We now formulate the model defined by
Eqs.~\eqref{s:dirac} and~\eqref{s:vertexcond}
in terms of scattering amplitudes.
The transmission probability $T_{\rm w}$ of an
individual wire obeys
\begin{equation}
 \langle\ln T_{\rm w}\rangle=-2\gamma L ,
 \label{s:wiregamma}
\end{equation}
where $\gamma$ is the Lyapunov exponent.
This relation holds exactly for the white-noise
Dirac model, as shown in Sec.~S3.5.
For its Schr\"odinger realization,
$\gamma\simeq D/(8k^2)$ in the high-energy regime
$k\gg\gamma$ discussed in Sec.~S3.0.

At fixed branching number $K$ and vertex ensemble,
the only dimensionless parameter of the model at
zero absorption is $\gamma L$.
It plays the role of the disorder strength $W$
in the tight-binding Anderson model, with longer
wires favouring localization (Sec.~S4). Each vertex
carries a unitary $(K+1)\times(K+1)$ matrix $S$, drawn independently from the circular unitary
ensemble (CUE), or from the circular orthogonal ensemble (COE) when time-reversal
symmetry is kept: the scattering matrix of a chaotic dot with ideal contacts, i.e.\ of
the zero-dimensional $\sigma$-model. In the language of the granular $\sigma$-model on the Bethe
lattice~\cite{S:Efetov1985,S:Efetov1987,S:Zirnbauer1986,S:Zirnbauer1986b,S:Verbaarschot1988} the vertices
play the role of the granules, but neighbouring granules are joined by disordered wires
instead of tunnel contacts. A deterministic alternative is the Kirchhoff vertex, with
scattering matrix
\begin{equation}
 S_{ij}=\frac{2}{K+1}-\delta_{ij},\qquad i,j=0,\ldots,K .
 \label{s:Kirchhoff}
\end{equation}
It describes a junction of identical wires with continuity of the wave function and
conservation of current at the vertex. The model is a
quantum graph~\cite{S:KottosSmilansky2000} in the family of scattering networks on a Cayley tree
introduced by Shapiro~\cite{S:Shapiro1983}; its closest relative, the directed network of Chalker
and Siak~\cite{S:ChalkerSiak1990}, is compared in Sec.~S4.6.

Orient every edge away from the root, as in Sec.~S3.0.
For an edge $e$ let $r_e$ be the reflection amplitude
of the branch below it, measured at its upper end:
$r_e=L_e(0)/R_e(0)$ in the Dirac notation of
Eq.~\eqref{s:dirac}.

Let the lower end of $e$ be the vertex $v$ with
scattering matrix $S$. Leg $0$ points upwards and
legs $c=1,\dots,K$ downwards to the child edges.
In terms of the Dirac components the incoming and
outgoing amplitudes at this vertex are
\begin{equation}
 \begin{aligned}
 b^{\rm in}_0&=R_e(L),&
 b^{\rm out}_0&=L_e(L),\\
 b^{\rm in}_c&=L_{e_c}(0),&
 b^{\rm out}_c&=R_{e_c}(0).
 \end{aligned}
 \label{s:scatteringamplitudes}
\end{equation}
The vertex condition~\eqref{s:vertexcond} is thus
$b^{\rm out}=S b^{\rm in}$.
For a unit wave incident from above,
$b^{\rm in}_0=1$, we denote the amplitude entering
child $c$ by $a_c=b^{\rm out}_c$.
The child branch returns the amplitude
$b^{\rm in}_c=r_ca_c$.
We collect the child legs in $C=\{1,\ldots,K\}$
and use the block notation
\begin{equation}
 D=\mathrm{diag}(r_1,\dots,r_K),\qquad
 S=\begin{pmatrix}S_{00}&S_{0C}\\S_{C0}&S_{CC}\end{pmatrix}.
 \label{s:vertexblocks}
\end{equation}
This gives $a_c=S_{c0}+\sum_{c'}S_{cc'}r_{c'}a_{c'}$, i.e.\ $a=S_{C0}+S_{CC}Da$, while the wave leaving through
leg $0$ is $\rho_v=b^{\rm out}_0$. Hence the reflection amplitude of the vertex terminated by its
children,
\begin{equation}
 \rho_v=S_{00}+\sum_{c=1}^KS_{0c}\,r_c\,a_c,\qquad
 a=(1-S_{CC}D)^{-1}S_{C0}.
 \label{s:vertex}
\end{equation}
Expanding $(1-S_{CC}D)^{-1}$ in powers of $S_{CC}D$
represents Eq.~\eqref{s:vertex} as a sum over all
multiple reflections between the vertex and its children.

The wire above the vertex is a two-port whose
scattering matrix relates the Dirac components at
its two ends according to
\begin{equation}
 \begin{pmatrix}L_e(0)\\R_e(L)\end{pmatrix}
 =
 \begin{pmatrix}
 r_{\rm w}&t'_{\rm w}\\
 t_{\rm w}&r'_{\rm w}
 \end{pmatrix}
 \begin{pmatrix}R_e(0)\\L_e(L)\end{pmatrix}.
 \label{s:wirescattering}
\end{equation}
Here $r_{\rm w}$ and $r'_{\rm w}$ are the reflection
amplitudes from above and below, and $t_{\rm w}$ and
$t'_{\rm w}$ are the transmission amplitudes downwards
and upwards, respectively.
For a unit incident wave, $R_e(0)=1$ and
$L_e(0)=r_e$ by definition.
The load imposes $L_e(L)=\rho_v R_e(L)$.
The second row of Eq.~\eqref{s:wirescattering}
then gives the amplitude arriving at the load,
$d\equiv R_e(L)=t_{\rm w}/(1-r'_{\rm w}\rho_v)$.
The denominator accounts for repeated reflections
between the wire and the load. Substituting into the first row of
Eq.~\eqref{s:wirescattering} yields
\begin{equation}
 r_e=r_{\rm w}
 +\frac{t_{\rm w}t'_{\rm w}\,\rho_v}
 {1-r'_{\rm w}\rho_v}.
 \label{s:wire}
\end{equation}
Both maps are fractional-linear maps of the unit disc: Eq.~\eqref{s:wire} as a function of $\rho_v$,
and Eq.~\eqref{s:vertex} as a function of each $r_c$ at fixed values of the others, since $r_c$
enters $D$ as a rank-one term and the inverse of a matrix changes under a rank-one
perturbation by a fractional-linear function of its strength. The same bookkeeping gives
the balance of fluxes. Unitarity of $S$ means that as much flux leaves the vertex as arrives,
$|\rho_v|^2+\sum_c|a_c|^2=1+\sum_c|r_c|^2|a_c|^2$, and for the wire $|r_e|^2+|d|^2=1+|\rho_v|^2|d|^2$ with
$|t_{\rm w}|^2=T_{\rm w}$. Hence the two exact flux identities
\begin{equation}
 1-|\rho_v|^2=\sum_{c=1}^K|a_c|^2\big(1-|r_c|^2\big),\qquad
 1-|r_e|^2=\frac{T_{\rm w}}{|1-r'_{\rm w}\rho_v|^2}\big(1-|\rho_v|^2\big) .
 \label{s:flux}
\end{equation}
They express that what does not come back up an edge has been absorbed by the
children. Without absorption, $|r_c|=1$ for all children implies $|r_e|=1$: the unitary solution
$\tau\equiv0$ (Eq.~\eqref{s:tau}), in which every reflection amplitude lies on the unit circle, is always a solution of
the recursion, and on a finite tree the only one. The
question is whether it is stable on the infinite tree.

\textit{Composition law and hyperbolic motion.}---The hyperbolic distance $d_{12}$
between two points of the disc is fixed by
\begin{equation}
 \sinh^2\frac{d_{12}}2=\frac{|\rho_1-\rho_2|^2}{(1-|\rho_1|^2)(1-|\rho_2|^2)} ,
 \label{s:dist}
\end{equation}
which for $\rho_2=0$ reduces to Eq.~9 of the main text.
With $d=d_h(0,r)$ and $z=\cosh d$, the hyperbolic
area element on the disc (curvature $-1$) is
\begin{equation}
 \dd A=\frac{4\,\dd^2r}{(1-|r|^2)^2}
       =\sinh d\,\dd d\,\dd\theta
       =\dd z\,\dd\theta.
 \label{s:geometry}
\end{equation}
The corresponding Laplacian is
\begin{equation}
 \Delta_h=\tfrac14(1-|r|^2)^2\nabla_r^2 .
 \label{s:hyperlap}
\end{equation}
On isotropic functions,
\begin{equation}
 \Delta_h=\partial_z(z^2-1)\partial_z .
 \label{s:radlap}
\end{equation}
The distance from the center,
$e^{d}=(1+|r|)/(1-|r|)$, is the standing-wave ratio of microwave engineering: the modulus of the
wave $e^{-\ii kx}+r\,e^{\ii kx}$ in the lead oscillates along it between $1+|r|$, where the incident and
reflected waves are in phase, and $1-|r|$, where they are opposite, and the ratio of the two,
measured with a probe moved along the lead, is $1$ for a matched load and infinite for total
reflection. On the impedance (Smith) chart the circles of constant standing-wave ratio are the
circles of constant hyperbolic distance from the center. For two loads $\rho_{1,2}$ of the same
lossless wire, Eq.~\eqref{s:wire} gives
$r_e(\rho_1)-r_e(\rho_2)=t_{\rm w}t'_{\rm w}(\rho_1-\rho_2)/[(1-r'_{\rm w}\rho_1)(1-r'_{\rm w}\rho_2)]$, with
$|t_{\rm w}t'_{\rm w}|=T_{\rm w}$, and the second flux identity~\eqref{s:flux} multiplies each factor
$1-|\rho_i|^2$ by $T_{\rm w}/|1-r'_{\rm w}\rho_i|^2$: the ratio~\eqref{s:dist} is unchanged. If all children but
$c$ are lossless, the vertex terminated by them is a lossless two-port between legs $0$
and $c$, $\rho_v$ has the same form as a function of $r_c$, and the same algebra applies.
With loss in the other children or in the wire the same identities show that distances
can only shrink, which is the contraction used at the end of the section.

Consider first a lossless wire, for which the
spectral parameter $\delta k$ is real.
The transfer equation associated with the
Dirac Hamiltonian~\eqref{s:dirac} is
\begin{equation}
 \partial_{x_e}
 \begin{pmatrix}R_e\\L_e\end{pmatrix}
 =
 \begin{pmatrix}
 \ii\delta k&-\ii\xi_e\\
 \ii\bar\xi_e&-\ii\delta k
 \end{pmatrix}
 \begin{pmatrix}R_e\\L_e\end{pmatrix}.
 \label{s:diractransfer}
\end{equation}
Let $x$ denote the length of the wire grown towards
the incident wave. Adding an infinitesimal segment
of length $\dd x$ at its upper end and applying
the inverse transfer matrix of that segment
gives the stochastic Riccati equation for the
reflection amplitude $r=L_e/R_e$:
\begin{equation}
 \dd r=2\ii\delta k\,r\,\dd x
 +\dd\mathcal W_x-r^2\circ\dd\overline{\mathcal W}_x ,
 \label{s:riccatistrat}
\end{equation}
written in the Stratonovich convention.
Here $\dd\mathcal W_x=-\ii\bar\xi_e\,\dd x$
is a complex Wiener increment satisfying
\[
 \langle\dd\mathcal W_x\rangle=0,\qquad
 \langle(\dd\mathcal W_x)^2\rangle=0,\qquad
 \langle|\dd\mathcal W_x|^2\rangle=2\gamma\,\dd x .
\]
In the It\^o convention the infinitesimal
recursion takes the form
\begin{equation}
 r(x+\dd x)-r(x)
 =(2\ii\delta k-2\gamma)r(x)\,\dd x
 +\dd\mathcal W_x-r(x)^2\dd\overline{\mathcal W}_x .
 \label{s:riccatiSDE}
\end{equation}
The additional drift term $-2\gamma r\,\dd x$
is the It\^o correction arising from the
multiplicative noise.

Applying It\^o's formula to $w=|r|^2$ gives
\begin{equation}
 \dd w=2\gamma(1-w)^2\,\dd x
 +(1-w)
 \left(\bar r\,\dd\mathcal W_x
 +r\,\dd\overline{\mathcal W}_x\right).
 \label{s:radialSDE}
\end{equation}
The noise term has variance
$4\gamma w(1-w)^2\,\dd x$.
Introducing the hyperbolic radial variable
$z=\cosh d=(1+w)/(1-w)$, we obtain
\begin{equation}
 \dd z=4\gamma z\,\dd x
 +2\sqrt{\gamma(z^2-1)}\,\dd B_x ,
 \label{s:zSDE}
\end{equation}
where $B_x$ is a standard real Brownian motion.
The probability density $P(z,L)$ after
propagation along a wire of length $L$
therefore obeys the Fokker--Planck
(forward Kolmogorov) equation
\begin{equation}
 \partial_L P
 =2\gamma\,\partial_z
 \left[(z^2-1)\partial_z P\right].
 \label{s:hypBM}
\end{equation}
The operator on the right is $2\gamma$ times
the radial hyperbolic Laplacian~\eqref{s:radlap}.
Equation~\eqref{s:hypBM} thus describes radial
Brownian motion on the hyperbolic plane with
diffusion constant $2\gamma$.
This connection was established in 1959 by
Gertsenshtein and Vasil'ev in their study of
classical wave propagation in random
media~\cite{S:GertsenshteinVasilev1959}.
In the variable $\lambda=(z-1)/2$ the same
equation was rediscovered some two decades
later in the theory of one-dimensional electron
localization~\cite{S:Melnikov1980,S:Abrikosov1981},
as noted by Beenakker~\cite{S:Beenakker1997}.

More generally, writing $r=|r|e^{\ii\theta}$,
the backward generator of the complex process
defined by Eq.~\eqref{s:riccatiSDE} is
\begin{equation}
 \mathcal L_r
 =2\gamma\Delta_h
 +2\gamma\partial_\theta^2
 +2\delta k\,\partial_\theta .
 \label{s:complexgenerator}
\end{equation}
The last two terms describe angular diffusion
and rotation. They do not affect isotropic
distributions, which arise in our model from
the phase invariance of the circular vertex
ensembles. The evolution of such distributions
is therefore governed by the hyperbolic heat
equation.

For a wire terminated by a matched load the
initial condition is $r=0$, or $z=1$.
At small $L$, Eq.~\eqref{s:riccatiSDE} gives
$\langle|r|^2\rangle\simeq2\gamma L$
and hence $\langle d^2\rangle\simeq8\gamma L$.
This agrees with Eq.~\eqref{s:wiregamma}, since
$-\ln T_{\rm w}=2\ln\cosh(d/2)\simeq d^2/4$.

\textit{Absorption.}---Uniform absorption
$E\to E+\ii\epsilon$ in the underlying
Schr\"odinger problem corresponds to the shift
$\delta k\to\delta k+\ii\epsilon/(2k_0)$
of the Dirac spectral parameter.
In Eq.~\eqref{s:riccatiSDE} this produces
an additional drift towards the centre
of the disc:
\begin{equation}
 \dd r=
 \left(2\ii\delta k-2\gamma-\frac{\epsilon}{k_0}\right)
 r\,\dd x
 +\dd\mathcal W_x-r^2\dd\overline{\mathcal W}_x .
 \label{s:riccatiabs}
\end{equation}
The radial evolution~\eqref{s:zSDE} becomes
\begin{equation}
 \dd z=
 \left[4\gamma z-\frac{\epsilon}{k_0}(z^2-1)\right]
 \dd x
 +2\sqrt{\gamma(z^2-1)}\,\dd B_x ,
 \label{s:zSDEabs}
\end{equation}
and the corresponding probability density satisfies
\begin{equation}
 \partial_L P
 =2\gamma\,\partial_z
 \left[(z^2-1)\partial_zP\right]
 +\frac{\epsilon}{k_0}\,
 \partial_z\left[(z^2-1)P\right].
 \label{s:hypBMabs}
\end{equation}
Absorption thus adds a deterministic inward drift
to the hyperbolic diffusion.

The dimensionless absorption per wire is
\begin{equation}
 \alpha=\frac{\epsilon L}{k_0},
 \label{s:absorption}
\end{equation}
which equals the absorption multiplied by
the round-trip time of a clean wire.
A clean wire terminated by a perfect reflector,
for example, has $|r|=e^{-\alpha}$ and
$\tau=1-e^{-2\alpha}\simeq2\alpha$ at small
absorption. Within the accuracy of the
high-energy approximation we can replace
$k_0$ by $k$ in Eq.~\eqref{s:absorption}.

With absorption the wire becomes a lossy
two-port, $|r_{\rm w}|^2+T_{\rm w}<1$.
The composition law~\eqref{s:wire} retains
its form, while the second flux
identity~\eqref{s:flux} acquires an additional
positive term accounting for the flux
absorbed inside the wire.
We measure absorption per wire, i.e.\ in units
in which $L/k=1$, so that $\alpha=\epsilon$
in the tables of Sec.~S6.3, in Sec.~S11.2
and in the protocols of Sec.~S13.

\textit{Uniqueness at finite absorption.}---
By Eq.~\eqref{s:riccatiabs}, propagation along an
absorbing wire combines lossless hyperbolic
isometries with radial contractions
$r\to e^{-\epsilon\dd x/k_0}r$.
From Eq.~\eqref{s:dist} a radial contraction
$r\to ar$ satisfies
\[
 \tanh\frac{d_h(ar,a\tilde r)}4
 \leq a\tanh\frac{d_h(r,\tilde r)}4 .
\]
The corresponding contraction factor for an entire
wire is therefore $e^{-\alpha}$. The vertex map~\eqref{s:vertex} is analytic in
the child reflection amplitudes and maps the
unit polydisc into the unit disc.
Such a map cannot amplify the largest change
in a child reflection amplitude when changes
are measured by hyperbolic distances
(the Schwarz--Pick lemma).
Consequently the influence of the boundary
decreases exponentially with the depth of the tree.
At fixed absorption the infinite-tree limit is
unique and independent of the termination of the
branches by mirrors, outgoing leads or absorbers.
The subsequent zero-absorption limit inherits
this independence.

\subsection*{S3.2. Isotropy and the hyperbolic variable}

For the vertex matrix $S$ of Eq.~\eqref{s:vertexblocks},
the CUE is invariant under $S\to D_1SD_2$ with $D_{1,2}$ diagonal unitary, and the
COE under $S\to DSD$. Random phases on the legs of a vertex
are thus a direct consequence of this invariance. They
make the phase of every $r_c$ uniformly distributed and independent of everything else
that enters the vertex, and the phase of $\rho_v$ in Eq.~\eqref{s:vertex} uniformly distributed and independent of
the moduli $|a_c|$. The motion of $r$ on the disc is isotropic at every step, whatever the
wire, and the distribution of $r_e$ depends on $|r_e|$ alone. For the tight-binding model this isotropy emerges
in the $\sigma$-model limit~\cite{S:MirlinFyodorov1994,S:FyodorovSavin2004}.
In our model it follows exactly from the phase
invariance of both the circular vertex ensembles
and the white-noise Dirac Hamiltonian~\eqref{s:dirac}.
The hyperbolic geometry encoded in the target
space of the $\sigma$-model is thus realized
directly in the space of reflection amplitudes. In the $\sigma$-model formulation the Anderson
transition is associated with spontaneous breaking
of a noncompact symmetry to a compact
subgroup~\cite{S:Zirnbauer1986,S:MirlinFyodorov1991}.
Its scattering manifestation is the survival of
a nontrivial distribution of reflection amplitudes
inside the unit disc when absorption is removed
after the infinite-volume limit.

The physical content of isotropy is best seen through the impedance of a branch,
Eq.~\eqref{s:LDOS}. The map from $r$ to $\mathcal K=u-\ii v$ sends the unit disc to the half-plane
and its center $r=0$ to the clean value $\mathcal K=-\ii$, and
\begin{equation}
 x\equiv\frac{u^2+v^2+1}{2v}=\frac{1+|r|^2}{1-|r|^2}=z=\cosh d=\frac2\tau-1 .
 \label{s:x}
\end{equation}
The variable $x$ of the $\sigma$-model~\cite{S:MirlinFyodorov1994,S:Fyodorov2003} is therefore the
hyperbolic radial coordinate of the reflection amplitude, read in
the half-plane of the local Green function. A shift of the reflection phase,
$r\to e^{\ii\alpha}r$, is a hyperbolic rotation of the half-plane about the clean value and
leaves $x$ unchanged. A distribution of $r$ that depends on $|r|$ alone is therefore the
same thing as a joint distribution of $u$ and $v$ that depends on $x$ alone,
\begin{equation}
 \mathcal P(u,v)=\frac1{2\pi v^2}\,\mathcal P_z(x) ,
 \label{s:Px}
\end{equation}
with $\mathcal P_z$ the distribution of $z$ and $\dd A=\dd u\,\dd v/v^2$ the hyperbolic area~\eqref{s:geometry}
in half-plane coordinates. This form follows not from a particular symmetry
class or the $\sigma$-model approximation but from
the invariance of the scattering-matrix distribution
under phase transformations at the
contact~\cite{S:FyodorovSavin2004}.
In our metric model it is exact for every branch
at any energy, disorder strength and positive
absorption. The underlying phase invariance
does not require a tree geometry and holds more
generally for quantum graphs built from the
same white-noise Dirac wires and circular
vertex ensembles.

Two consequences are used below. The rotation by $\pi$ about the clean value $\mathcal K=-\ii$, the image of
$r=0$, is the phase shift $r\to-r$, i.e.\ $\mathcal K\to-1/\mathcal K$. It maps $(0,v)$ to $(0,1/v)$ and preserves
$x$, which gives for the distribution of the local density of states~\cite{S:FyodorovSavin2004} 
\begin{equation}
 \mathcal P_v(v)=v^{-3}\,\mathcal P_v(1/v),\qquad\langle v^q\rangle=\langle v^{1-q}\rangle,\qquad\langle v\rangle=1 .
 \label{s:vsym}
\end{equation}
Writing $r=\tanh(d/2)e^{\ii\varphi}$ gives
$v=(\cosh d+\sinh d\cos\varphi)^{-1}$.
Averaging over the uniformly distributed phase $\varphi$
then yields a Legendre function with argument
$z=\cosh d=2/\tau-1$, through its Laplace integral
representation; see Eq.~\eqref{s:laplace}:
\begin{equation}
 \langle v^q\rangle=\big\langle P_{q-1}(z)\big\rangle ,
 \label{s:vLeg}
\end{equation}
where the outer average is over $z$.
The symmetry $q\to1-q$ of Eq.~\eqref{s:vsym} and the symmetry $\beta\to1-\beta$ of the generalized
Lyapunov exponent below are one and the same identity, $P_{s-1}=P_{-s}$.

\textit{Reflectionless coupling and the hyperbolic Green function.}---
The Euclidean density $p$ of Eq.~\eqref{s:pdensity} and the density
$\nu$ per unit hyperbolic area are related through the
area element~\eqref{s:geometry}:
\begin{equation}
 \nu(r)=\tfrac14(1-|r|^2)^2p(r),\qquad
 p(0)=4\nu(z=1)=\frac{2}{\pi}\mathcal P_z(1).
 \label{s:p0density}
\end{equation}
The last equality uses isotropy and $\mathcal P_z(z)=2\pi\nu(z)$
for the density of $z$.
Thus $p(0)$ is proportional to the value of the
order-parameter function at the origin of the
$\sigma$ model~\cite{S:MirlinFyodorov1994,S:Fyodorov2003}.

The Green function of $-\Delta_h$ (Eq.~\eqref{s:hyperlap}) with a source at
the centre of the disc and zero boundary value is
\begin{equation}
 G_h=-\frac{1}{2\pi}\ln|r|
    =-\frac{1}{2\pi}\ln\tanh(d/2),
 \qquad -\Delta_hG_h=\delta_h,
 \label{s:hyperGreen}
\end{equation}
where $\delta_h$ is the hyperbolic delta function
normalized by $\int\dd A\,\delta_h=1$.
By the definition~\eqref{s:A0} of $\A_0$, we have
\begin{equation}
 \A_0=2\pi\int\dd A\,\nu G_h
 =2\pi\big[(-\Delta_h)^{-1}\nu\big](0).
 \label{s:A0Green}
\end{equation}
The condensate is thus $2\pi$ times the hyperbolic
potential at the matched point created by the
distribution of $r$.
This identity does not require isotropy and applies
to the tight-binding model as well.
We use it in Sec.~S7.4 to determine the ratio
$\A_0/p(0)$ near the transition.

\subsection*{S3.3. Linearization and Legendre moments}

The flux identities~\eqref{s:flux} are exact. Near the unitary solution they become a linear
recursion, because their weights may be evaluated on that solution. Write
$r_c=\sqrt{1-\tau_c}\,e^{\ii\varphi_c}$, and let $a_c^0$ and $\rho_v^0$ be the values that Eq.~\eqref{s:vertex}
gives for the lossless loads $e^{\ii\varphi_c}$, so that $|\rho_v^0|=1$. A loss $\tau_c$ moves a load off the
circle by $\tau_c/2+O(\tau_c^2)$. The quantities $a_c$ and $\rho_v$ are rational functions of the $r_c$, regular
wherever $1-S_{CC}D$ can be inverted. On the circle $D$ is unitary and $S_{CC}$ is a block of the unitary matrix
$S$, so that for any vector $x$ of amplitudes on the child legs flux conservation gives
$\|S_{CC}Dx\|^2=\|x\|^2-\|S_{0C}Dx\|^2$. An eigenvalue $1$ of $S_{CC}D$ therefore requires $S_{0C}Dx=0$: a wave
trapped between the vertex and the mirrors of its children, which sends nothing into leg $0$, i.e.\ a bound state
of this closed cavity decoupled from the lead. This requires a fine tuning of the phases: 
at fixed $S$ it happens only on a set of zero measure in the space of
the phases $(\varphi_1,\dots,\varphi_K)$, i.e.\ with probability zero, since the phases are uniformly distributed
and independent of $S$ (Sec.~S3.2). Hence $a_c=a_c^0+O(\tau_{\max})$ and $\rho_v=\rho_v^0+O(\tau_{\max})$, with
$\tau_{\max}=\max_c\tau_c$. In the first identity each weight $|a_c|^2$ multiplies a $\tau_c$ that is
already small, so it may be replaced by $|a_c^0|^2$ at the cost of a relative error $O(\tau_{\max})$. The
resulting small loss $\tau_v=1-|\rho_v|^2$ enters the second identity, whose weight is likewise frozen
at $\rho_v=\rho_v^0$. Its denominator does not vanish, since $|r'_{\rm w}|^2=1-T_{\rm w}<1$. Hence
\begin{equation}
 \tau_e=W_{\rm w}\sum_{c=1}^KW_c\,\tau_c\,\big[1+O(\tau_{\max})\big],\qquad W_c=|a_c^0|^2,\qquad
 W_{\rm w}=\frac{T_{\rm w}}{|1-r'_{\rm w}\rho_v^0|^2} .
 \label{s:linear}
\end{equation}
The linear recursion is thus the exact balance of fluxes with the weights taken on the unitary
solution. The weights depend on the phases, the vertex and the wire, but not on the losses. The
relative error is of the order of the losses themselves, so the recursion governs the regime
$\tau_{\rm typ}\ll1$ (Eq.~\eqref{s:typ}): the stability of the unitary solution, the localized phase and the threshold.

Both weights are stretching factors of fractional-linear maps on the unit circle. With the other
children lossless, the vertex terminated by them is a lossless two-port between legs $0$ and $c$.
Its transmission amplitudes $t_{c0}$ and $t_{0c}$ have equal modulus, $|t_{c0}|^2=T_c$, and $\rho'_c$ is its
reflection amplitude seen from leg $c$. Summing the reflections between this two-port and the
load $r_c$, exactly as for the wire, gives $a_c=t_{c0}/(1-\rho'_cr_c)$ and
$\rho_v=\rho_v|_{r_c=0}+t_{0c}t_{c0}\,r_c/(1-\rho'_cr_c)$, which has the form of Eq.~\eqref{s:wire}. The quantity
\begin{equation}
 T_c=1-|\rho'_c|^2=1-|\rho_v(r_c=0)|^2
 \label{s:Tc}
\end{equation}
is the transmission from leg $0$ into leg $c$ when that leg is matched (i.e.\ terminated without reflection,
$r_c=0$, equivalently, attached to an ideal outgoing lead) and the other legs are closed by mirrors with their own
random phases; it does not depend
on $\varphi_c$. Since $|1-\bar\zeta r|=|r-\zeta|$ for $|r|=1$,
\begin{equation}
 W_c=\frac{1-|\zeta_c|^2}{|e^{\ii\varphi_c}-\zeta_c|^2},\quad \zeta_c=\bar\rho'_c,\qquad\quad
 W_{\rm w}=\frac{1-|\zeta_{\rm w}|^2}{|\rho_v^0-\zeta_{\rm w}|^2},\quad \zeta_{\rm w}=\bar r'_{\rm w} .
 \label{s:poisson}
\end{equation}
Each is the Poisson kernel of the disc with pole $\zeta$, taken on the circle. Equivalently, it is the
modulus of the derivative there of the fractional-linear map (of $r_c$ for the vertex, of $\rho_v$ for
the wire): the factor by which the map stretches the circle at that point. A pole at hyperbolic
distance $d$ from the center has $T=1-|\zeta|^2$ and $\cosh d=2/T-1$. The powers of the Poisson kernel,
averaged over a uniformly distributed point of the circle, are Legendre functions (Laplace
integral):
\begin{equation}
 \int_0^{2\pi}\frac{\dd\varphi}{2\pi}\,\bigg(\frac{1-|\zeta|^2}{|e^{\ii\varphi}-\zeta|^2}\bigg)^{s}=P_{s-1}\Big(\frac2T-1\Big) .
 \label{s:laplace}
\end{equation}
The phase of $r_c$ is uniform and independent of the vertex, and the phase of $\rho_v$ is uniform and
independent of the wire (Sec.~S3.2). Averaging first over these phases with Eq.~\eqref{s:laplace}, at
fixed $T_c$ or $T_{\rm w}$, and then over the transmissions,
\begin{equation}
 \langle W_c^s\rangle=J(s)\equiv\Big\langle P_{s-1}\Big(\frac2{T_c}-1\Big)\Big\rangle,\qquad
 \langle W_{\rm w}^s\rangle=\Phi(s)\equiv\Big\langle P_{s-1}\Big(\frac2{T_{\rm w}}-1\Big)\Big\rangle .
 \label{s:JPhi}
\end{equation}
Both are symmetric under $s\to1-s$ and equal one at $s=0$ and $s=1$, the latter being flux
conservation.

\subsection*{S3.4. The vertex factor}

 Close legs $2,\dots,K$ of the vertex matrix $S$ with arbitrary unimodular loads.
Use the block notation of Eq.~\eqref{s:vertexblocks}, with $o=\{0,1\}$ the open legs,
$c=\{2,\dots,K\}$ the closed ones and $D$ restricted to the closed legs.
The resulting $2\times2$ scattering matrix is
\begin{equation}
 s=S_{oo}+S_{oc}D(1-S_{cc}D)^{-1}S_{co}.
 \label{s:twoport}
\end{equation}
A rotation $\mathrm{diag}(w,\mathbf 1_{K-1})$, with $w\in U(2)$,
acting on the open legs leaves $S_{cc}$ and $D$ unchanged.
Consequently, $S\to\mathrm{diag}(w,\mathbf 1_{K-1})\,S$ induces $s\to ws$, while
$S\to\mathrm{diag}(w^{\rm T},\mathbf 1_{K-1})\,S\,\mathrm{diag}(w,\mathbf 1_{K-1})$ induces $s\to w^{\rm T}sw$. For the CUE, $S$ is invariant
under the first, so $s$ is a unitary matrix whose distribution is invariant under $s\to ws$:
it is CUE$(2)$, whatever $K$ and whatever the loads, which may be random if independent
of $S$. For the COE, $S$ is symmetric and its distribution is invariant
under the second rotation. Thus $s$ is symmetric and unitary,
and its distribution is invariant under $s\to w^{\rm T}sw$.
This action is transitive on the space of symmetric unitary
$2\times2$ matrices, whose unique invariant probability measure
is COE$(2)$. For one open channel on each side, the polar
decomposition of the circular ensembles gives the density of
$T_c$ in Eq.~\eqref{s:Tc} (Eq.~(2.9) of Ref.~\cite{S:Beenakker1997}),
\begin{equation}
 p_T(T)=\frac{\beta_{\rm D}}{2}T^{\beta_{\rm D}/2-1},
 \qquad 0<T<1 .
 \label{s:twoportT}
\end{equation}
The Dyson index $\beta_{\rm D}$ is $2$ for the CUE and $1$ for
the COE. The corresponding densities are $1$ and $1/(2\sqrt T)$.
With
$\int_1^\infty(1+z)^{-m}P_{-\frac12+\ii q}(z)\,\dd z=2^{1-m}|\Gamma(m-\frac12+\ii q)|^2/\Gamma(m)^2$,
the vertex factor of Eq.~\eqref{s:JPhi} becomes
\begin{equation}
 J_{\rm CUE}(s)=\Gamma(1+s)\,\Gamma(2-s),\qquad J_{\rm COE}(s)=\frac{1-2s}{\cos\pi s}
 \label{s:Jexact}
\end{equation}
for every $K$. On the line $s=\frac12+\ii q$, $J_{\rm CUE}=\pi(\frac14+q^2)/\cosh\pi q$ and
$J_{\rm COE}=2q/\sinh\pi q$; in particular $J_{\rm CUE}(\frac12)=\pi/4$ and $J_{\rm COE}(\frac12)=2/\pi$.

\subsection*{S3.5. Hyperbolic diffusion and the wire factor}

At high energy, $k/\gamma\gg1$ with $\gamma$ from Eq.~\eqref{s:wiregamma}, the hyperbolic
diffusion along a lossless wire, Eq.~\eqref{s:hypBM},
is described by the heat kernel of $\Delta_h$ (Eq.~\eqref{s:hyperlap}).
We write the diffusion time as $t=2\gamma L$.
The kernel solves
\begin{equation}
 \partial_t H_t(r,\rho)=\Delta_{h,r}H_t(r,\rho),
 \qquad H_0(r,\rho)=\delta_h(r,\rho),
 \label{s:heatPDE}
\end{equation}
where $\delta_h$ is normalized with respect to
the hyperbolic area element~\eqref{s:geometry}. By hyperbolic invariance,
$H_t(r,\rho)=H_t(d_h(r,\rho))$. Its spectral representation
in terms of conical functions and an equivalent integral
representation are~\cite{S:Chavel1984}
\begin{align}
 H_t(d)&=\frac{1}{2\pi}\int_0^\infty
 \dd q\,q\tanh(\pi q)\,
 e^{-t(\frac14+q^2)}P_{-\frac12+\ii q}(\cosh d),
 \label{s:heatkernel}\\
 &=\frac{\sqrt{2}\,e^{-t/4}}{(4\pi t)^{3/2}}
 \int_d^\infty
 \frac{s\,e^{-s^2/(4t)}}{\sqrt{\cosh s-\cosh d}}\,\dd s.
 \label{s:heatpositive}
\end{align}
The latter makes strict positivity for $t>0$ manifest.
The spectral representation displays the eigenvalues
$\frac14+q^2$ of $-\Delta_h$.

For a wire terminated by a matched load, the initial
point is $r=0$. With $z=2/T_{\rm w}-1=\cosh d$ its
probability density per unit $z$ is
$2\pi H_t(\operatorname{arcosh} z)$, as follows from
$\dd A=\dd z\,\dd\theta$ (Eq.~\eqref{s:geometry}).
For a general isotropic distribution $\mu_v$ of the
reflection amplitude $\rho_v$ of Eq.~\eqref{s:vertex}
immediately below the wire, the density per unit hyperbolic area at its
upper end is
\begin{equation}
 \nu_e(r)=\int_{\mathbb D}H_{2\gamma L}(r,\rho)
 \,\dd\mu_v(\rho).
 \label{s:heatprop}
\end{equation}
Here $\mathbb D$ denotes the open unit disc $|r|<1$.
A perfectly reflecting load, $|\rho_v|=1$, remains
perfectly reflecting after propagation through a
lossless wire, $|r_e|=1$, as follows from Eq.~\eqref{s:flux}.
We will use Eq.~\eqref{s:heatprop} for reflectionless coupling in
Sec.~S5.1 and for the rare-branch convolution in Sec.~S5.2.

The same radial heat kernel governs the probability of no return
through a perfectly coupled single-channel contact in the
quasi-one-dimensional $\sigma$-model
(Eqs.~(12) and (13) of Ref.~\cite{S:Fyodorov2003}).
Indeed, setting $k=2q$ in the integral for $I(t;x)$
in Eq.~(13) of that reference and comparing with
Eq.~\eqref{s:heatkernel} gives
\begin{equation}
 I(t;z)=8\pi H_t(\operatorname{arcosh} z).
 \label{s:heatkernelPNR}
\end{equation}
The dimensionless length $t=L/\xi$ in Ref.~\cite{S:Fyodorov2003}
corresponds to $t=2\gamma L$ here.
In both descriptions the evolution with length is governed by
the radial hyperbolic Laplacian. In our model this geometry
arises directly from the composition of scattering amplitudes
along the wire.

To compute averages we multiply the
Fokker--Planck equation~\eqref{s:hypBM} by a smooth function
$f(z)$ and integrate over $z$. Two integrations by parts give
\begin{equation}
 \partial_L\langle f(z)\rangle
 =2\gamma\int_1^\infty P(z,L)\,\Delta_h f(z)\,\dd z
 =2\gamma\langle\Delta_h f(z)\rangle ,
 \label{s:backward}
\end{equation}
where $\Delta_h$ is the radial hyperbolic Laplacian
of Eq.~\eqref{s:radlap}. For the observables below the boundary
terms vanish because $z^2-1$ vanishes at $z=1$ and the heat
kernel decays rapidly as $z\to\infty$.

The Legendre function $P_{s-1}(z)$ is an eigenfunction
of $\Delta_h$ with eigenvalue $-s(1-s)$.
Equation~\eqref{s:backward} therefore gives
\[
 \partial_L\langle P_{s-1}(z)\rangle
 =-2\gamma s(1-s)\langle P_{s-1}(z)\rangle .
\]
At $L=0$ we have $z=1$ and $P_{s-1}(1)=1$.
For the wire factor defined in Eq.~\eqref{s:JPhi} we thus obtain
\begin{equation}
 \Phi(s)=\langle P_{s-1}(z)\rangle
 =e^{-2\gamma L\,s(1-s)} .
 \label{s:Phi}
\end{equation}
On the line $s=\frac12+\ii q$ this gives
$\Phi(\frac12+\ii q)=e^{-2\gamma L(\frac14+q^2)}$.
Since $\Phi(s)=\langle W_{\rm w}^s\rangle$ for every complex $s$
by Eq.~\eqref{s:JPhi}, it follows that $W_{\rm w}$ is log-normal.
The Gaussian variable $\ln W_{\rm w}$ has mean $-2\gamma L$
and variance $4\gamma L$.

The familiar result for the mean logarithmic
transmission~\cite{S:Melnikov1980,S:Abrikosov1981}
follows equally simply. Since $\ln T_{\rm w}=\ln[2/(1+z)]$,
we have
\[
 \Delta_h\ln T_{\rm w}
 =\partial_z\left[(z^2-1)\partial_z
 \ln\frac{2}{1+z}\right]=-1.
\]
Equation~\eqref{s:backward} therefore gives
$\partial_L\langle\ln T_{\rm w}\rangle=-2\gamma$.
Using $T_{\rm w}=1$ at $L=0$, we obtain
$\langle\ln T_{\rm w}\rangle=-2\gamma L$
for arbitrary wire length $L$.

The appearance of the eigenvalue $s(1-s)$ of
$-\Delta_h$ in Eq.~\eqref{s:Phi} provides a microscopic
realization of the hyperbolic geometry underlying
the scalar-field description of the linearized
cavity problem~\cite{S:ScardicchioVanoni2026}.
In our model propagation along each wire gives
rise to hyperbolic diffusion, while scattering at
each branching point produces an additional random
displacement characterized by the vertex factor
$J(s)$ of Eq.~\eqref{s:Jexact}.
The resulting process is a branching random walk
on the hyperbolic plane.

Some features of the transition extend beyond the
white-noise Dirac model. Consider more generally
independent single-channel wires with arbitrary
transmission statistics and isotropic scattering.
The wire factor $\Phi(s)$ is still given by
Eq.~\eqref{s:JPhi}, although its explicit form
depends on the transmission distribution.
The identity $P_{s-1}=P_{-s}$ ensures the symmetry
$\Phi(s)=\Phi(1-s)$, while the moment representation
$\Phi(s)=\langle W_{\rm w}^s\rangle$ implies
log-convexity on the real axis wherever the moments
exist.
The vertex factor $J(s)$ has the same properties
and a strictly positive logarithmic curvature at
$s=\frac12$ (Eq.~\eqref{s:curvature}).
Consequently, the branching moment
$m(s)=KJ(s)\Phi(s)$ has a quadratic minimum at
$s=\frac12$.
Provided this minimum crosses unity with a nonzero
slope as $L$ varies, the two roots of $m(s)=1$
merge at the transition and become
$s=\frac12\pm\ii\sigma$ on the conducting side,
with $\sigma\propto(L_c-L)^{1/2}$ (Sec.~S4).
The critical wire length and the proportionality
coefficient depend on the microscopic model.

\subsection*{S3.6. Non-ideal contact}

Attach the tree to an external lead through a contact of transparency $T_a$, a
fixed fractional-linear map of displacement $d_a$, $\cosh d_a=2/T_a-1$
(cf.\ Eq.~\eqref{s:x}), followed by a random phase. By
isotropy the hyperbolic distances add with a uniformly distributed angle,
\begin{equation}
 z_{\rm tot}=\cosh d_a\,z+\sinh d_a\sqrt{z^2-1}\,\cos\theta,\qquad \tau_{\rm tot}=\frac2{1+z_{\rm tot}} ,
 \label{s:contact}
\end{equation}
so that the distribution of the probability of no return seen through the contact is
a single $\theta$-integral over the radial distribution of the tree. This is the structure
of Eq.~(5) of Ref.~\cite{S:Fyodorov2003} and the composition rule of Eq.~(15) of
Ref.~\cite{S:FyodorovSavin2004} for a non-ideally coupled antenna. The weight $\A_0$ of the
$\delta$-function depends on the contact, as the Moldauer--Simonius form~\eqref{s:MS} suggests;
its vanishing at the transition does not.

\subsection*{S3.7. The mean density of states}

The density of states of the tree follows from the mean local Green function. At a point $x$ of
a wire, with $r_a$ and $r_b$ the reflection amplitudes of the two parts of the tree seen from $x$,
the one-dimensional scattering representation of the Green function~\cite{S:SchomerusEtAl2002} gives
\begin{equation}
 G(x,x)=\frac{(1+r_a)(1+r_b)}{2\ii k\,(1-r_ar_b)} ,
 \label{s:Gx}
\end{equation}
in the normalization $G_{\rm free}=1/2\ii k$. The amplitude $r_b$ is the image of $\rho_v$, the
reflection amplitude of the vertex~\eqref{s:vertex} at the lower end of the wire, under the fractional-linear map~\eqref{s:wire}
of the piece of wire between $x$ and that vertex. Likewise $r_a$ is the image of the reflection
amplitude $\rho'$ of the vertex at the upper end, seen from the wire, under the map of the upper
piece. The phase of $\rho_v$ is uniformly distributed and independent of its modulus and of
everything above it (Sec.~S3.2), and the same holds for $\rho'$, since the circular ensembles are
invariant under a phase rotation of a single leg. As a function of $\rho_v$ and $\rho'$,
Eq.~\eqref{s:Gx} is analytic inside the unit disc, and the average of an analytic function over
a uniformly distributed phase is its value at the center. Hence, at every point $x\in(0,L)$,
\begin{equation}
 \langle G(x,x)\rangle=\langle G_{\rm open}(x,x)\rangle ,
 \label{s:Gopen}
\end{equation}
where $G_{\rm open}$ is the Green function of a single
disordered wire of length $L$ attached at both ends
to perfectly matched leads.
Averaging over the vertex phases thus removes the
effect of the rest of the tree on the mean local
Green function.

For the white-noise Dirac Hamiltonian~\eqref{s:dirac}
the two pieces of the open wire on either side of $x$
have independent reflection amplitudes with uniformly
distributed phases, irrespective of their lengths
$x$ and $L-x$.
Averaging Eq.~\eqref{s:Gx} over these phases
therefore gives the free Green function at every
point along the wire,
\begin{equation}
 \langle G(x,x;E+\ii\epsilon)\rangle=\frac{1}{2\ii k},
 \qquad
 \langle\rho(E)\rangle=\frac{1}{2\pi k}
 \quad\text{per unit length}.
 \label{s:Weyl}
\end{equation}
The energy-independent vertex matrices have vanishing
Wigner--Smith delay, $-\ii S^\dagger\partial_E S=0$,
and hence contribute no additional states by the
Friedel sum rule.
In a physical realization the small chaotic scatterers
representing the vertices would contribute their own
density of states through a finite dwell time,
neglected in our model.

The mean density of states thus retains its Weyl value
for arbitrary branching number $K$, disorder strength
$\gamma L$ and absorption in both symmetry classes.
There are no band edges or spectral tails.
Since the branching moment $m(\beta)$ of
Eq.~\eqref{s:m} is independent of energy,
there is also no mobility edge.
Throughout the energy range described by the model
all states are localized for $L>L_c$ and
delocalized for $L<L_c$.

The localization transition is therefore invisible
in the mean local density of states but manifests
itself in its fluctuations.
Indeed, $\langle v\rangle=1$ at every positive
absorption in both phases (Eq.~\eqref{s:vsym}).
By contrast, the fractional moments
$\langle v^q\rangle=\langle P_{q-1}(z)\rangle$
with $0<q<1$ (Eq.~\eqref{s:vLeg}) vanish in the
localized phase and remain strictly positive in
the delocalized phase as the absorption is removed.
\section*{S4. Stability of the unitary solution: the directed polymer and its front}

The main text states the localization criterion as $m(\frac12)<1$. This section explains why the
generalized Lyapunov exponent $m(\beta)$ decides the stability of the unitary solution $\tau\equiv0$, why its
value at $\beta=\frac12$ rather than at $\beta=1$ matters, and what happens on the other side of the
threshold. The argument is that of Derrida and Spohn for directed polymers on
trees~\cite{S:DerridaSpohn1988}, in the form of the lectures of Ref.~\cite{S:Fyodorov2010}, to which
we refer for details.

\subsection*{S4.1. The linear recursion as a directed polymer}

Iterate the linear recursion~\eqref{s:linear} from the leaves of a branch of depth $n$, where
the probabilities of no return are $\tau_{\rm leaf}$, up to its root. Each of the $K^n$ paths $p$
from the root to a leaf contributes the product of the weights it meets, one vertex and
one wire per generation (the weights of Eq.~\eqref{s:linear}),
\begin{equation}
 \tau_n=\sum_p\,\prod_{i=1}^nW_i(p)\,\tau_{\rm leaf}(p),\qquad W_i=W_{{\rm w},i}\,W_{c,i} .
 \label{s:polymer}
\end{equation}
This is the partition function of a directed polymer on the tree at unit temperature, with
the energy $-\ln W_i$ for its $i$-th step. Weights at different vertices and wires are
independent. The $K$ weights that leave one vertex are correlated through its matrix $S$ and
share the factor $W_{\rm w}$ of the wire above it, which does not matter below. By isotropy
$W_{\rm w}$ is independent of the $W_c$ (Sec.~S3.2), and the annealed partition function of one
generation at inverse temperature $\beta$ factorizes into the moments
$J$ and $\Phi$ of Eq.~\eqref{s:JPhi}:
\begin{equation}
 m(\beta)\equiv\Big\langle\sum_{c=1}^K(W_{\rm w}W_c)^\beta\Big\rangle=K\,J(\beta)\,\Phi(\beta) ,
 \label{s:m}
\end{equation}
so that the annealed partition function of the whole branch is
$\langle\sum_p\prod_iW_i^\beta\rangle=m(\beta)^n$. This gives the branching moment of Eq.~10 of the main text.

For a common perturbation $\tau_{\rm leaf}>0$ at all leaves,
Eq.~\eqref{s:polymer} gives $\langle\tau_n\rangle=K^n\tau_{\rm leaf}$
since flux conservation implies $m(1)=K$.
This mean grows exponentially even in the insulator.
Rare paths with exceptionally large weights dominate the average.
To test stability we therefore follow the typical response
$\tau_{\rm typ}=\exp\langle\ln\tau_n\rangle$
(Eq.~\eqref{s:typ}).

\subsection*{S4.2. Typical growth rate and the stability criterion}

For $0<\beta\le1$ we have $(\sum_p a_p)^\beta\le\sum_p a_p^\beta$
for nonnegative $a_p$. Applying this inequality to the path sum
in Eq.~\eqref{s:polymer} gives
$\langle\tau_n^\beta\rangle\le m(\beta)^n\tau_{\rm leaf}^\beta$.
By concavity of the logarithm,
$\langle\ln\tau_n\rangle\le\beta^{-1}\ln\langle\tau_n^\beta\rangle$.
Minimizing over $\beta$ gives an upper bound on the typical
logarithmic growth rate of the \emph{linearized} recursion,
\begin{equation}
 \lim_{n\to\infty}\frac{1}{n}\langle\ln\tau_n\rangle
 \le \omega\equiv\min_{0<\beta\le1}\frac{\ln m(\beta)}{\beta}.
 \label{s:rate}
\end{equation}
The directed-polymer solution shows that this bound is sharp.
For almost every realization, $n^{-1}\ln\tau_n$ tends to
$\omega$~\cite{S:DerridaSpohn1988,S:Biggins1977}.
The physical probability of no return cannot exceed unity.
The linear response can grow exponentially, however, since
it describes the amplification of an infinitesimal perturbation
about the unitary solution.

Let $\beta_v$ denote the minimizer in Eq.~\eqref{s:rate}.
When $\beta_v<1$, it is the inverse temperature at which
the polymer freezes~\cite{S:DerridaSpohn1988,S:Fyodorov2010}.
The path sum~\eqref{s:polymer} is evaluated at inverse
temperature $\beta=1$ and is then dominated by a few paths
of lowest energy.

The sign of $\omega$ determines the stability of unitary reflection.
Since $\ln m(\beta)$ is convex and symmetric about $\beta=\frac12$,
its minimum is at $\frac12$. Thus the sign of $\omega$ is the
sign of $\ln m(\frac12)$.

\textit{Localized phase.}---For $m(\frac12)<1$ we have $\omega<0$.
The two roots of $m(\beta)=1$ are $\beta_*<\frac12$ and $1-\beta_*$.
The minimum in Eq.~\eqref{s:rate} lies at
$\beta_*<\beta_v<\frac12$, since the derivative of
$\beta^{-1}\ln m(\beta)$ at $\frac12$ is $-4\ln m(\frac12)>0$.
The typical response at the root decays exponentially with depth
at rate $|\omega|$. Unitary reflection is stable.

\textit{Delocalized phase.}---For $m(\frac12)>1$ we have $\omega>0$.
An arbitrarily small deviation from unitary reflection grows
until the nonlinear terms in Eqs.~\eqref{s:vertex} and~\eqref{s:wire}
limit its growth. The unitary solution is unstable and unitarity
is broken spontaneously.

\textit{Anderson transition.}---At $m(\frac12)=1$ the minimum
in Eq.~\eqref{s:rate} occurs at $\beta_v=\frac12$ and $\omega=0$.
The polymer is already frozen at the physical inverse temperature
$\beta=1$. What vanishes at the Anderson transition is the
exponential growth rate of the response. The typical response
still decays with depth, now as $n^{-3}$ (Secs.~S4.3 and S6.3).

\subsection*{S4.3. Generating function and travelling front}

To obtain the power-law correction to the exponential growth
or decay, we use the generating function of
Ref.~\cite{S:DerridaSpohn1988}, following Sec.~2 of
Ref.~\cite{S:Fyodorov2010},
\begin{equation}
 \mathcal G_n(x)=\big\langle\exp\big(-e^{x}\tau_n\big)\big\rangle ,
 \label{s:G}
\end{equation}
the Laplace transform of the distribution of $\tau_n$ at $p=e^x$. It falls from $\mathcal G=1$ at $x\to-\infty$
to $\mathcal G=0$ at $x\to+\infty$, and the drop, a front, sits at $x\simeq X_n\equiv-\ln\tau_{\rm typ}$ (Eq.~\eqref{s:typ}). 
Here $\tau_n$ is generated by the linear recursion~\eqref{s:linear}, and $\mathcal G_n$ is its exact
generating function. The exact nonlinear recursion, which keeps $\tau\le1$, enters only in
Sec.~S4.5. The $K$ children enter $\tau_e$ through a sum.
Taking the Laplace transform turns this sum into
a product and gives
\begin{equation}
 \mathcal G_{n+1}(x)=
 \Big\langle\prod_{c=1}^K
 \mathcal G_n\big(x+\ln(W_{\rm w}W_c)\big)
 \Big\rangle ,
 \label{s:Grec}
\end{equation}
where the average is over one vertex and the wire
above it. All correlations between the stretching
factors at the same vertex are retained.
This recursion is the counterpart of Eq.~(25)
of Ref.~\cite{S:Fyodorov2010}.

Ahead of the front the deviation
$h_n(x)=1-\mathcal G_n(x)$ is small.
Expanding the product in Eq.~\eqref{s:Grec}
to first order in $h_n$ gives
\begin{equation}
 h_{n+1}(x)\simeq
 \Big\langle\sum_{c=1}^K
 h_n\big(x+\ln(W_{\rm w}W_c)\big)
 \Big\rangle .
 \label{s:Greclinear}
\end{equation}
An exponential leading edge
$h_n(x)\propto e^{\beta(x-X_n)}$
is therefore reproduced provided
\begin{equation}
 X_{n+1}-X_n=-\frac{\ln m(\beta)}\beta .
 \label{s:velocity}
\end{equation}
Every decay rate $\beta$ of the leading edge thus comes with its own velocity. As for the KPP
equation~\cite{S:Bramson1978} and for the polymer~\cite{S:DerridaSpohn1988,S:Fyodorov2010}, a
steep initial condition, here $\mathcal G_0=\exp(-e^x\tau_{\rm leaf})$, which decays with $\beta=1$, selects the
extremal velocity: at $\beta_v$ if $\beta_v<1$, and at $\beta=1$ otherwise. This is Eq.~\eqref{s:rate}, read
as $\ln\tau_{\rm typ}=-X_n$. In the localized phase $X_n$ grows at the rate $-\omega>0$, so that the
distribution of $\ln\tau$ travels to $-\infty$ with a fixed shape, Fig.~\ref{fig:sfronts}(a), and
unitarity is restored. For $\beta_v<1$ the front position also carries
Bramson's logarithmic delay~\cite{S:Bramson1978,S:HuShi2009,S:Aidekon2013},
\begin{equation}
 X_n=-\omega n+\frac{3}{2\beta_v}\ln n+O(1).
 \label{s:Bramson}
\end{equation}
Thus, in the localized phase ($\omega<0$),
\begin{equation}
 \tau_{\rm typ}\propto
 e^{-|\omega|n}\,n^{-3/(2\beta_v)} .
 \label{s:tautyp}
\end{equation}
At the Anderson transition $\omega=0$ and $\beta_v=\frac12$,
so the logarithmic delay alone gives $\tau_{\rm typ}\propto n^{-3}$.
The finite-population shift of the velocity~\cite{S:BrunetDerrida1997}, which in our populations is
much larger than the Bramson delay, is used in Sec.~S13.

\subsection*{S4.4. A continuum version: the KPP equation}

\textit{Weak branching with scattering at every vertex.}---
Consider a random tree in which a fraction $p$ of the
vertices have two children and the remaining vertices
have only one. All vertices scatter according to the
corresponding circular ensemble.
Then $m(\beta)=(1+p)J(\beta)\Phi(\beta)$.
A conducting phase requires $(1+p)J(\frac12)>1$,
i.e.\ $p>4/\pi-1\simeq0.27$ (CUE) or
$p>\pi/2-1\simeq0.57$ (COE).
Below these branching thresholds the system remains
localized even for wires of zero length.
At fixed energy this limit describes a tree of
chaotic cavities connected directly by single-channel
point contacts, with disorder residing entirely in
the scattering matrices of the cavities.

\textit{Continuous branching along disordered wires.}---
A different and particularly transparent model emerges
if the non-branching vertices are perfectly transmitting.
Taking $L\to0$ and $p\to0$ with $p/L=\lambda$ fixed
gives a tree of disordered wires that split into two
at a rate $\lambda$ per unit length.
Each splitting is described by a random three-port
scattering matrix with stretching factors $W_1$ and
$W_2$ as in Eq.~\eqref{s:linear}, whose individual
moments are $J(\beta)$ (Eq.~\eqref{s:JPhi}).

Write $\mathcal G(y,x)$ for the continuum version
of the generating function~\eqref{s:G}, with $y$ the length of the branch.
Along a wire segment of length $\dd y$,
$\tau\to W_{\rm w}\tau$, where $\ln W_{\rm w}$ is
Gaussian with mean $-2\gamma\,\dd y$ and variance
$4\gamma\,\dd y$ by Eq.~\eqref{s:Phi}.
Propagation along the segment therefore gives,
to first order in $\dd y$,
\begin{equation}
 \big\langle\mathcal G(y,x+\ln W_{\rm w})\big\rangle
 =\mathcal G
 +2\gamma\,\dd y\,
 \big(\partial_x^2\mathcal G-\partial_x\mathcal G\big)
 +o(\dd y).
 \label{s:Gwirecont}
\end{equation}
A splitting occurs with probability
$\lambda\,\dd y$ and replaces $\mathcal G$ by
\[
 \big\langle
 \mathcal G(y,x+\ln W_1)\,
 \mathcal G(y,x+\ln W_2)
 \big\rangle .
\] Hence
\begin{equation}
 \partial_y \mathcal G=2\gamma\big(\partial_x^2-\partial_x\big)\mathcal G+\lambda\big[\langle \mathcal G(x+\ln W_1)\,\mathcal G(x+\ln W_2)\rangle-\mathcal G\big] .
 \label{s:KPP}
\end{equation}
In the formal limit of no stretching at the
branching vertices we have $W_1=W_2=1$ and
$J(\beta)=1$.
The evolution then reduces to the familiar
Fisher--Kolmogorov--Petrovsky--Piskunov (FKPP)
equation with drift,
\begin{equation}
 \partial_y\mathcal G
 =2\gamma(\partial_x^2-\partial_x)\mathcal G
 +\lambda(\mathcal G^2-\mathcal G).
 \label{s:FKPP}
\end{equation}
This is the counterpart of Eq.~(27) of
Ref.~\cite{S:Fyodorov2010}, with $g^2$ replaced
by $2\gamma$ and the nonlinearity
$\mathcal G\ln\mathcal G$ replaced by
$\mathcal G^2-\mathcal G$. In general a leading
edge $1-\mathcal G\propto e^{\beta(x-X)}$ moves at
\begin{equation}
 \frac{\dd X}{\dd y}=-\frac{g(\beta)}\beta,\qquad g(\beta)=-2\gamma\beta(1-\beta)+\lambda\big[2J(\beta)-1\big],
 \label{s:gKPP}
\end{equation}
with $g$ the logarithm of $m$ per unit length, and the unitary solution is stable for $g(\frac12)<0$,
i.e.\ for $\lambda<\lambda_c=\gamma/[2(2J(\frac12)-1)]$. At $J=1$ this is the Lalley--Sellke condition for hyperbolic
branching Brownian motion~\cite{S:LalleySellke1997}.

\subsection*{S4.5. Real and complex roots: travelling and stationary fronts}

A front at rest, $X_{n+1}=X_n$, needs by Eq.~\eqref{s:velocity} a leading edge whose decay rate
solves $m(\beta)=1$. In the localized phase the two real roots
$\beta_*$ and $1-\beta_*$ give monotone solutions
of the stationary leading-edge equation.
The dynamically selected front has the exponent
$\beta_v$ determined by the minimization in
Eq.~\eqref{s:rate}, with $\beta_*<\beta_v<\frac12$.
This front moves towards smaller $\tau$.
In the delocalized phase the direction of
propagation is reversed. The linear recursion
would let the front run off to $\tau\to\infty$. The exact nonlinear recursion~\eqref{s:vertex}--\eqref{s:wire}
keeps $\tau\le1$, so the front advances only until its leading edge reaches $x\simeq0$, i.e.\ values
of $\tau$ of order one, and there it stops. The linear recursion breaks down at $\tau\sim1$.
The stationary leading edge is then governed by
the rare-branch equation~\eqref{s:rare} derived
in Sec.~S5 below.
This equation retains the full nonlinear
scattering maps. Its isotropic eigenfunctions have the same eigenvalue $J(s)\Phi(s)$
(Sec.~S5.2), so a stationary edge still requires $m(\beta)=1$, whose roots $\frac12\pm\ii\sigma$ (Eq.~\eqref{s:sigma} below) are
complex: the edge, $1-\mathcal G\propto e^{x/2}\cos(\sigma x+\varphi)$, oscillates.

In the
continuum model at $J=1$ the edge $v=1-\mathcal G$ at rest solves $2\gamma(v''-v')+\lambda v=0$, with the
characteristic roots $\beta=\frac12\pm(\frac14-\lambda/2\gamma)^{1/2}$, real for $\lambda<\gamma/2=\lambda_c$ and complex
above. This is the alternative between over- and underdamped motion in the Newtonian
analogy of Ref.~\cite{S:Fyodorov2010}, Eqs.~(30)--(32): an underdamped edge would leave the
physical interval $0\le \mathcal G\le1$, and on an infinite line no such front exists. Here it exists
because the region it has to fill is finite. On one side it ends at $x\simeq0$, where $\tau$ reaches
one at the center of the disc, an ordinary point of the hyperbolic plane at which regularity
fixes the phase of the oscillation (Sec.~S5.2). On the other side it ends at the first zero of the
oscillation, where the nonlinear bulk takes over. The length of this region, $\pi/\sigma$ in the
variable $x\simeq\ln(1/\tau)$, is the scale~\eqref{s:taustar} of the broken phase at leading order,
and the oscillating edge is the conical-function distribution~\eqref{s:conical} of the rare
branches, Fig.~\ref{fig:sfronts}(b). In summary, when the two roots are real and distinct,
the front travels towards $\tau=0$ and unitarity
is restored.
When the roots are complex, the front comes
to rest at a finite distance from the centre
of the disc and unitarity is spontaneously broken.
The transition occurs when the two roots
merge at $\beta=\frac12$.

\subsection*{S4.6. The threshold and the two roots}

The threshold,
\begin{equation}
 K\,J(\tfrac12)\,\Phi(\tfrac12)=1 ,
 \label{s:criterion}
\end{equation}
is the Abou-Chacra--Thouless--Anderson criterion~\cite{S:ACT1973} in the present setting.
Both factors refer to the bottom of the spectrum of the hyperbolic Laplacian~\eqref{s:hyperlap},
$-\Delta_h\ge\frac14$, where its eigenfunction is the conical function $P_{-\frac12}$, i.e.\ $s=\frac12$ in the
notation of Sec.~S3.5. A single step of the reflection amplitude, at a vertex or along a wire,
is a convolution on the hyperbolic plane (Sec.~S5.2), with eigenvalues $J(\frac12+\ii q)$ and
$\Phi(\frac12+\ii q)$ on $P_{-\frac12+\ii q}$. Both are largest at $q=0$, so that $J(\frac12)$ and
$\Phi(\frac12)=e^{-\gamma L/2}$ are the largest growth factors of a step for distributions spread over
the plane, the counterparts of the spectral radius of a random walk. For a wire, $e^{-\gamma L/2}$ is
also the exponential factor of its mean transmission,
$\langle T_{\rm w}\rangle\propto(\gamma L)^{-3/2}e^{-\gamma L/2}$ at large $\gamma L$. On the real axis the same
point $\beta=\frac12$ is the minimum of $m(\beta)$, which decides the stability of the linear
recursion~\eqref{s:linear} (Sec.~S4.2). With the wire factor~\eqref{s:Phi} and the vertex
factor~\eqref{s:Jexact}, the transition occurs at the critical wire length
\begin{equation}
 \gamma L_c=2\ln(KJ(\tfrac12)).
 \label{s:Lc}
\end{equation}
For comparison the table also includes the deterministic Kirchhoff vertex~\eqref{s:Kirchhoff}
at $K=2$, for which $J(\frac12)$ is also obtained in closed form. Closing one child by a mirror
with the uniformly distributed phase $\varphi$, Eq.~\eqref{s:twoport} gives the transmission into the
other child,
\begin{equation}
 T_c=\frac{4(1+\cos\varphi)}{5+3\cos\varphi}=\frac{4}{4+\tan^2(\varphi/2)} .
 \label{s:TKirchhoff}
\end{equation}
With $P_{-\frac12}(2/T-1)=\frac2\pi\sqrt T\,\mathbf K(\sqrt{1-T})$, where
$\mathbf K(k)=\int_0^{\pi/2}\dd\theta\,(1-k^2\sin^2\theta)^{-1/2}$ is the complete elliptic integral,
the average over $\varphi$ in Eq.~\eqref{s:JPhi} reduces to
\begin{equation}
 J_{\rm Kir}(\tfrac12)=\frac8{\pi^2}\int_{\pi/3}^{\pi/2}\frac{\alpha\,\dd\alpha}{\sqrt{4\sin^2\alpha-3}}
 =\frac2\pi\,\mathbf K(\tfrac12)-\frac2{\pi^2}\,{}_3F_2\big(1,1,1;\tfrac32,\tfrac32;\tfrac14\big)
 =0.84359\ldots ,
 \label{s:JKirchhoff}
\end{equation}
the second form following from $\arccos x=\frac\pi2-\arcsin x$ and the power series of
$\arcsin x/\sqrt{1-x^2}$.
\begin{center}
\renewcommand{\arraystretch}{1.25}
\begin{tabular}{lcc}
\hline\hline
vertex & $J(\frac12)$ & $\gamma L_c$\\
\hline
CUE & $\pi/4$ & $2\ln(\pi K/4)$\\
COE & $2/\pi$ & $2\ln(2K/\pi)$\\
Kirchhoff, $K=2$ & $0.8436$ & $1.046$\\
\hline\hline
\end{tabular}
\end{center}
For $K=2$ the CUE value is $0.903$ and the COE value $0.483$. A
transition exists only if the clean tree is delocalized, $KJ(\frac12)>1$, which holds for all
$K\ge2$.  A direct simulation of the nonlinear
recursion~\eqref{s:vertex}--\eqref{s:wire} at zero absorption brackets the threshold in both
symmetry classes (Fig.~\ref{fig:sfronts}(c) and Sec.~S13).

\begin{figure}[t]
\centering
\begin{tikzpicture}
\begin{groupplot}[group style={group size=2 by 1, horizontal sep=1.9cm},
  width=0.475\textwidth, height=0.42\textwidth, tick label style={font=\footnotesize},
  label style={font=\small}, title style={font=\small}]
\nextgroupplot[xmin=0, xmax=1, ymin=0.7, ymax=2.1, xlabel={$\beta$}, ylabel={$m(\beta)=K J(\beta)\Phi(\beta)$},
  title={(a) COE vertices, $K=2$}]
\addplot[blue!80!black, thick, domain=0.001:0.999, samples=200] {2*(1-2*x)/cos(deg(pi*x))*exp(-2*0.3*x*(1-x))};
\addplot[black, thick, domain=0.001:0.999, samples=200] {2*(1-2*x)/cos(deg(pi*x))*exp(-2*0.4831*x*(1-x))};
\addplot[red!60, thick, domain=0.001:0.999, samples=200] {2*(1-2*x)/cos(deg(pi*x))*exp(-2*0.66*x*(1-x))};
\addplot[red!80!black, thick, domain=0.001:0.999, samples=200] {2*(1-2*x)/cos(deg(pi*x))*exp(-2*0.9*x*(1-x))};
\addplot[black!50, dashed, domain=0:1] {1};
\addplot[only marks, mark=*, mark size=1.6pt, red!80!black] coordinates {(0.2552,1) (0.7448,1)};
\addplot[only marks, mark=o, mark size=1.6pt, red!60] coordinates {(0.3278,1) (0.6722,1)};
\node[font=\scriptsize, blue!80!black] at (axis cs:0.5,1.15) {$0.30$};
\node[font=\scriptsize] at (axis cs:0.5,1.04) {$0.483$};
\node[font=\scriptsize, red!60] at (axis cs:0.5,0.95) {$0.66$};
\node[font=\scriptsize, red!80!black] at (axis cs:0.5,0.76) {$\gamma L=0.90$};
\node[font=\scriptsize, red!80!black, anchor=north east] at (axis cs:0.2552,0.99) {$\beta_*$};
\node[font=\scriptsize, red!80!black, anchor=north west] at (axis cs:0.7448,0.99) {$1-\beta_*$};
\nextgroupplot[xmin=0, xmax=1.2, ymin=0, ymax=0.4, xlabel={$\gamma L$},
  ylabel={$|\beta-\tfrac12|$}, title={(b) the roots $\frac12\pm\ii\sigma$ and $\beta_*$, $1-\beta_*$}]
\addplot[blue!80!black, thick] coordinates {(0.0200,0.3788) (0.0300,0.3722) (0.0400,0.3655) (0.0500,0.3590) (0.0600,0.3525) (0.0700,0.3461) (0.0800,0.3397) (0.0900,0.3334) (0.1000,0.3271) (0.1100,0.3208) (0.1200,0.3146) (0.1300,0.3084) (0.1400,0.3022) (0.1500,0.2961) (0.1600,0.2900) (0.1700,0.2838) (0.1800,0.2777) (0.1900,0.2716) (0.2000,0.2655) (0.2100,0.2594) (0.2200,0.2532) (0.2300,0.2471) (0.2400,0.2409) (0.2500,0.2347) (0.2600,0.2285) (0.2700,0.2222) (0.2800,0.2158) (0.2900,0.2094) (0.3000,0.2029) (0.3100,0.1964) (0.3200,0.1897) (0.3300,0.1830) (0.3400,0.1761) (0.3500,0.1690) (0.3600,0.1618) (0.3700,0.1544) (0.3800,0.1468) (0.3900,0.1389) (0.4000,0.1306) (0.4100,0.1220) (0.4200,0.1129) (0.4300,0.1031) (0.4400,0.0925) (0.4500,0.0807) (0.4600,0.0672) (0.4700,0.0504) (0.4800,0.0245) (0.4831,0.0000)};
\addplot[red!80!black, thick] coordinates {(0.4831,0.0000) (0.4900,0.0362) (0.5000,0.0565) (0.5100,0.0710) (0.5200,0.0828) (0.5300,0.0930) (0.5400,0.1020) (0.5500,0.1102) (0.5600,0.1177) (0.5700,0.1247) (0.5800,0.1312) (0.5900,0.1373) (0.6000,0.1430) (0.6100,0.1485) (0.6200,0.1537) (0.6300,0.1586) (0.6400,0.1633) (0.6500,0.1679) (0.6600,0.1722) (0.6700,0.1764) (0.6800,0.1805) (0.6900,0.1843) (0.7000,0.1881) (0.7100,0.1917) (0.7200,0.1953) (0.7300,0.1987) (0.7400,0.2020) (0.7500,0.2052) (0.7600,0.2083) (0.7700,0.2114) (0.7800,0.2144) (0.7900,0.2172) (0.8000,0.2201) (0.8100,0.2228) (0.8200,0.2255) (0.8300,0.2281) (0.8400,0.2306) (0.8500,0.2331) (0.8600,0.2356) (0.8700,0.2379) (0.8800,0.2403) (0.8900,0.2425) (0.9000,0.2448) (0.9100,0.2470) (0.9200,0.2491) (0.9300,0.2512) (0.9400,0.2533) (0.9500,0.2553) (0.9600,0.2573) (0.9700,0.2592) (0.9800,0.2611) (0.9900,0.2630) (1.0000,0.2648) (1.0100,0.2666) (1.0200,0.2684) (1.0300,0.2702) (1.0400,0.2719) (1.0500,0.2736) (1.0600,0.2752) (1.0700,0.2768) (1.0800,0.2785) (1.0900,0.2800) (1.1000,0.2816) (1.1100,0.2831) (1.1200,0.2846) (1.1300,0.2861) (1.1400,0.2875) (1.1500,0.2890) (1.1600,0.2904) (1.1700,0.2918) (1.1800,0.2932) (1.1900,0.2945) (1.2000,0.2959)};
\addplot[blue!80!black, dashed, domain=0.02:0.4831, samples=100] {sqrt(0.19148*(0.4831-x))};
\addplot[red!80!black, dashed, domain=0.4831:1.2, samples=100] {sqrt(0.19148*(x-0.4831))};
\draw[black!50, densely dotted] (axis cs:0.4831,0) -- (axis cs:0.4831,0.4);
\node[font=\scriptsize, anchor=west] at (axis cs:0.4831,0.37) {$\gamma L_c$};
\node[font=\scriptsize, blue!80!black, align=center] at (axis cs:0.2,0.06) {delocalized\\ $\beta=\frac12\pm\ii\sigma$};
\node[font=\scriptsize, red!80!black, align=center] at (axis cs:0.95,0.06) {localized\\ $\beta_*,\ 1-\beta_*$};
\end{groupplot}
\end{tikzpicture}
\caption{The generalized Lyapunov exponent of the tree, $m(\beta)=K\,J(\beta)\,\Phi(\beta)$, for COE vertices,
$K=2$ and high-energy white-noise wires, from the exact factors~\eqref{s:Jexact}
and~\eqref{s:Phi}; no simulation is involved. (a) $m(\beta)$ on the real axis for $\gamma L=0.30$,
$\gamma L_c=0.483$, $0.66$ and $0.90$. It is symmetric about $\beta=\frac12$ and equals $K$ at $\beta=0,1$. In the
localized phase it crosses $m=1$ at $\beta_*$ and $1-\beta_*$ (dots): the larger root is the tail exponent
of the Wigner delay, the smaller one sets the resonance density $\Gamma^{-1-\beta_*}$ and the anomalous
corrections. (b) The roots of $m(\beta)=1$ against $\gamma L$, the wire length in units of the localization length,
which drives the transition. On the localized side (red) the two real
roots approach $\frac12$ as $\gamma L$ decreases; they collide at $\gamma L_c$ and continue as the complex pair
$\frac12\pm\ii\sigma$ (blue), with $\ln(1/\tau_*)\simeq\pi/\sigma$. Dashed: the square-root forms~\eqref{s:sigma}
and~\eqref{s:betastar}, with $j_2=\pi^2/6$.}
\label{fig:sroots}
\end{figure}
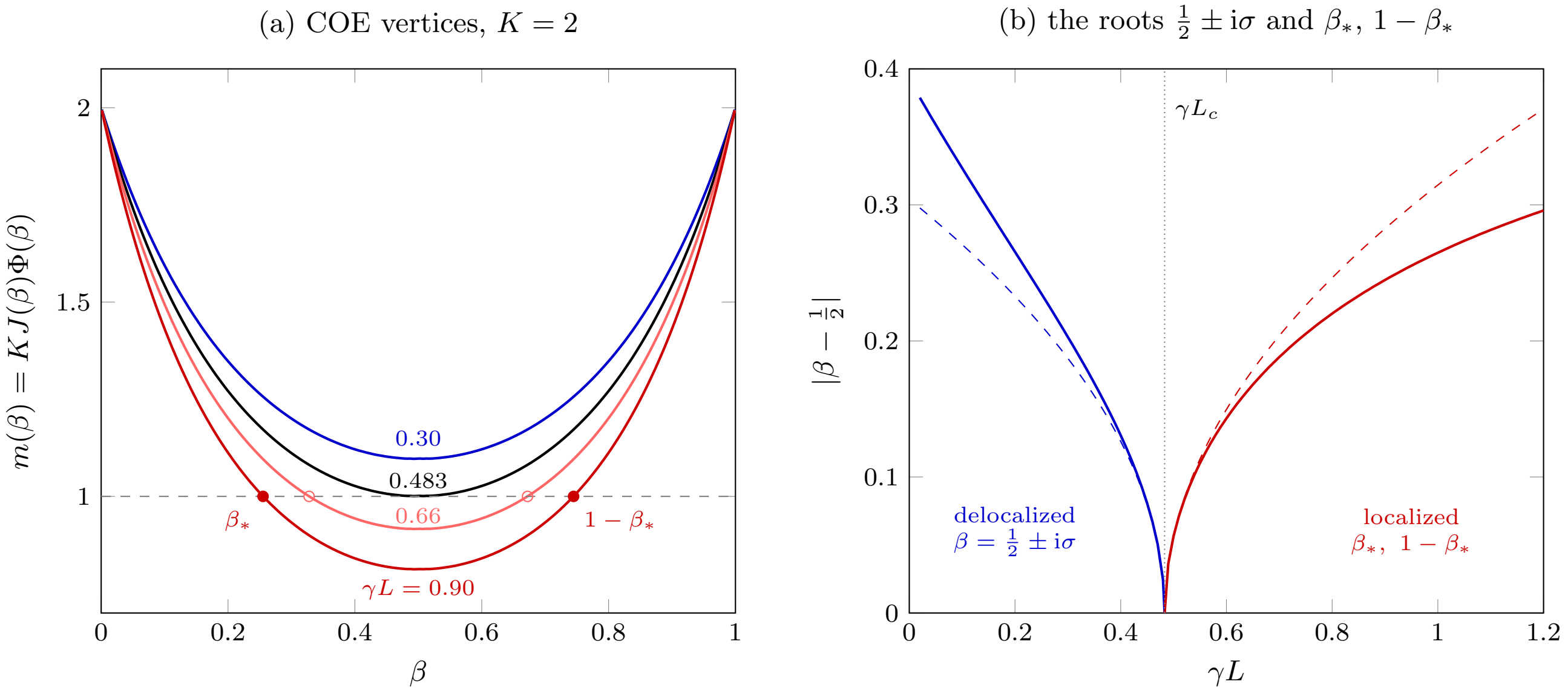

Put $\beta=\frac12+\ii q$ and let $j_2=\frac12(\ln J)''(\frac12)>0$ be the curvature of the vertex factor,
$\ln J(\frac12+\ii q)=\ln J(\frac12)-j_2q^2+O(q^4)$. With the wire factor~\eqref{s:Phi},
\begin{equation}
 \ln m(\tfrac12+\ii q)=\ln\big(KJ(\tfrac12)\big)-\frac{\gamma L}2-\big(2\gamma L+j_2\big)q^2+O(q^4),
 \qquad j_{2,{\rm CUE}}=\frac{\pi^2}2-4,\quad j_{2,{\rm COE}}=\frac{\pi^2}6 .
 \label{s:curvature}
\end{equation}
For $L<L_c$ the equation $m(\beta)=1$ has the complex roots $\beta=\frac12\pm\ii\sigma$, with
\begin{equation}
 \sigma^2\simeq\frac{\ln\big(KJ(\frac12)\big)-\gamma L/2}{2\gamma L+j_2}\simeq\frac{\gamma(L_c-L)}{2\,(2\gamma L_c+j_2)} .
 \label{s:sigma}
\end{equation}
For $L>L_c$ the roots are real,
$\beta_*<\frac12<1-\beta_*$, with
\begin{equation}
 \ln K+\ln J(\beta_*)=2\gamma L\,\beta_*(1-\beta_*),\qquad
 \beta_*\simeq\frac12-\Big[\frac{\gamma(L-L_c)}{2(2\gamma L_c+j_2)}\Big]^{1/2} .
 \label{s:betastar}
\end{equation}
The function $m(\beta)$ and the motion of its roots with $\gamma L$ are shown in
Fig.~\ref{fig:sroots}. Without the vertex factor, the equation for $\beta_*$ reduces to the
Lalley--Sellke formula for the Hausdorff dimension of the limit set of hyperbolic branching
Brownian motion, $\delta=(1-\sqrt{1-8\lambda})/2$ for fission rate
$\lambda\le\frac18$~\cite{S:LalleySellke1997}: the localized phase corresponds to their subcritical
regime and $\beta_*$ to $\delta$.

All recent treatments of the Bethe lattice are organized around the same function, the
generalized Lyapunov exponent of products of Green functions along paths, called
$\lambda_\beta$, $m(\beta)$ or $\Lambda(\mu)$ in the
literature~\cite{S:ACT1973,S:TikhonovMirlin2021,S:RizzoTarzia2024,S:ScardicchioVanoni2026}. It is
symmetric under $\beta\to1-\beta$, and the transition is the point where its minimum, at $\beta=\frac12$,
reaches the value set by the branching number. For the Anderson model it is the largest
eigenvalue of an integral operator built on the cavity distribution at real energy and is
known only numerically, e.g.\ $W_c=18.17\pm0.01$ for box disorder and $K=2$~\cite{S:TikhonovMirlin2021}.
The partner root $1-\beta_*$ is the exponent called $\beta$ in
Refs.~\cite{S:RizzoTarzia2024,S:RizzoTarziaVecchiarelli2026} and $\mu_+$ in
Ref.~\cite{S:ScardicchioVanoni2026}. The merging of the two roots is the ``conformality lost''
scenario of Ref.~\cite{S:ScardicchioVanoni2026}. In the tree of wires all these quantities are
explicit functions of the wire length in units of the localization length.

The same structure appears in the directed network of Chalker and Siak on a Cayley
tree~\cite{S:ChalkerSiak1990}, in which every link carries flux in one direction and only a
random phase, and every node has the same transfer matrix with entries $\cosh\theta$ and
$\sinh\theta$. Their stretching factor at a node is $\partial g/\partial\psi$ with
$g(\theta,\psi)=2\arctan(e^{-2\theta}\tan\frac\psi2)$, the Poisson kernel of a two-port of transmission
$T=1/\cosh^2\theta$, so that by Eq.~\eqref{s:laplace} their moment function is
$f(y)=P_{y-1}(\cosh2\theta)$, symmetric about $y=\frac12$ and convex, as they showed. Their condition for
the reflection coefficient of the tree to iterate to unity, $2f(\frac12)<1$, is
Eq.~\eqref{s:criterion} with $K=2$, the vertex factor of a fixed node and $\Phi=1$, and gives the
threshold in closed form, $2P_{-\frac12}(\cosh2\theta_1)=1$, i.e.\ $\theta_1=1.880$, their numerical value.
Their tail exponent of the phase gradient, fixed by $2f(\alpha-1)=1$, is the larger root,
$\alpha=2-\beta_*$, equal to $\frac32$ at the threshold. Their further distinctions on the conducting
side, at $\theta_2=\ln(1+\sqrt2)$ and $\theta_3=\frac12\ln2$, concern the scaling of eigenstate amplitudes
with the size of a finite tree, whose surface carries a finite fraction of the sites
(Sec.~S11.3). For the infinite tree with a bulk absorption $\theta_1$ is the only transition. Our metric tree of wires differs from their network in three respects. The backscattering sits in disordered two-way wires rather
than at the nodes, so that the control parameter is the length of a wire in units of its
localization length and the model is a self-adjoint operator in both time-reversal classes
(Sec.~S3.0). The vertices are random, which makes $J$ explicit. And the delocalized side, which
the linearization does not reach, is solved through the rare-branch equation (Sec.~S5).

\section*{S5. The delocalized phase: stationary distribution and rare branches}

\subsection*{S5.1. The order parameter and reflectionless coupling}

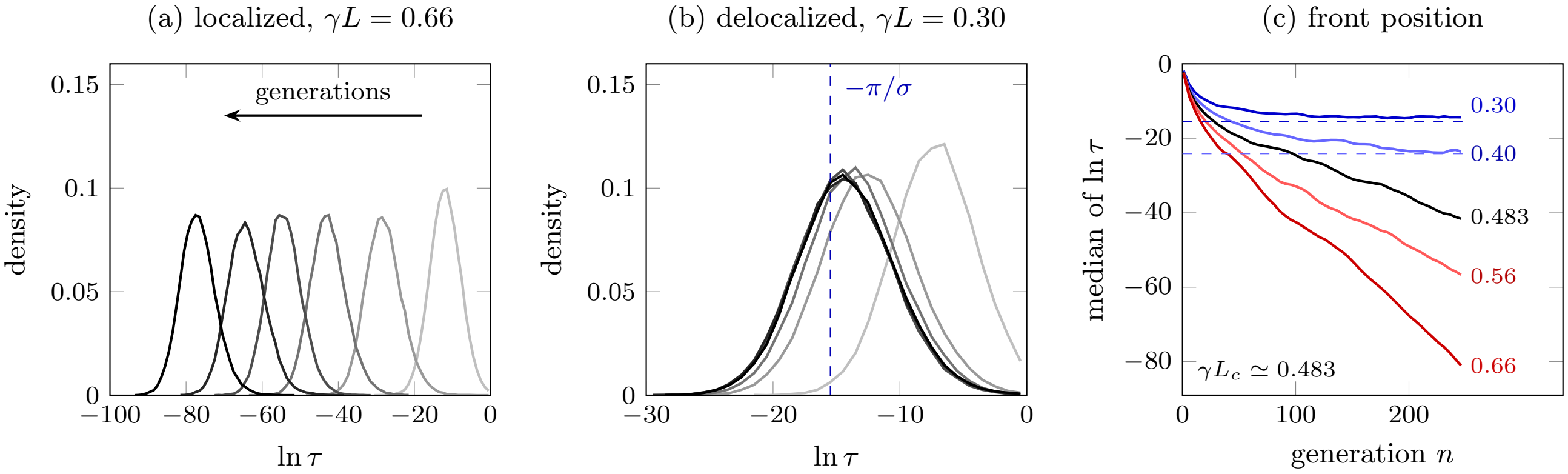
\begin{figure}[t]
\centering
\begin{tikzpicture}
\begin{groupplot}[group style={group size=3 by 1, horizontal sep=1.7cm},
  width=0.32\textwidth, height=0.29\textwidth, tick label style={font=\footnotesize},
  label style={font=\small}, title style={font=\small},
  yticklabel style={/pgf/number format/fixed}]
\nextgroupplot[xmin=-100, xmax=0, ymin=0, ymax=0.16, xlabel={$\ln\tau$}, ylabel={density},
  title={(a) localized, $\gamma L=0.66$}]
\addplot[black!25, thick] coordinates {(-30.5,0.0000) (-27.5,0.0001) (-26.5,0.0002) (-25.5,0.0003) (-24.5,0.0010) (-23.5,0.0015) (-22.5,0.0027) (-21.5,0.0055) (-20.5,0.0099) (-19.5,0.0163) (-18.5,0.0260) (-17.5,0.0378) (-16.5,0.0520) (-15.5,0.0679) (-14.5,0.0825) (-13.5,0.0931) (-12.5,0.0987) (-11.5,0.0995) (-10.5,0.0906) (-9.5,0.0809) (-8.5,0.0677) (-7.5,0.0554) (-6.5,0.0395) (-5.5,0.0279) (-4.5,0.0185) (-3.5,0.0117) (-2.5,0.0069) (-1.5,0.0040) (-0.5,0.0021)};
\addplot[black!40, thick] coordinates {(-48.5,0.0000) (-45.5,0.0000) (-44.5,0.0001) (-43.5,0.0003) (-42.5,0.0003) (-41.5,0.0010) (-40.5,0.0018) (-39.5,0.0032) (-38.5,0.0055) (-37.5,0.0092) (-36.5,0.0160) (-35.5,0.0233) (-34.5,0.0340) (-33.5,0.0474) (-32.5,0.0584) (-31.5,0.0693) (-30.5,0.0769) (-29.5,0.0848) (-28.5,0.0858) (-27.5,0.0826) (-26.5,0.0795) (-25.5,0.0689) (-24.5,0.0584) (-23.5,0.0472) (-22.5,0.0406) (-21.5,0.0295) (-20.5,0.0225) (-19.5,0.0162) (-18.5,0.0122) (-17.5,0.0085) (-16.5,0.0058) (-15.5,0.0040) (-14.5,0.0026) (-13.5,0.0015) (-12.5,0.0012) (-11.5,0.0005) (-10.5,0.0004) (-9.5,0.0003) (-8.5,0.0001) (-7.5,0.0001) (-6.5,0.0001) (-5.5,0.0001) (-3.5,0.0000) (-0.5,0.0000)};
\addplot[black!55, thick] coordinates {(-63.5,0.0000) (-59.5,0.0001) (-58.5,0.0001) (-57.5,0.0003) (-56.5,0.0007) (-55.5,0.0012) (-54.5,0.0028) (-53.5,0.0049) (-52.5,0.0078) (-51.5,0.0131) (-50.5,0.0205) (-49.5,0.0304) (-48.5,0.0404) (-47.5,0.0538) (-46.5,0.0632) (-45.5,0.0746) (-44.5,0.0834) (-43.5,0.0864) (-42.5,0.0869) (-41.5,0.0795) (-40.5,0.0738) (-39.5,0.0619) (-38.5,0.0519) (-37.5,0.0417) (-36.5,0.0338) (-35.5,0.0242) (-34.5,0.0190) (-33.5,0.0139) (-32.5,0.0098) (-31.5,0.0065) (-30.5,0.0048) (-29.5,0.0030) (-28.5,0.0022) (-27.5,0.0011) (-26.5,0.0009) (-25.5,0.0005) (-24.5,0.0003) (-23.5,0.0003) (-22.5,0.0001) (-21.5,0.0001)};
\addplot[black!70, thick] coordinates {(-72.5,0.0000) (-71.5,0.0001) (-70.5,0.0000) (-69.5,0.0003) (-68.5,0.0005) (-67.5,0.0007) (-66.5,0.0016) (-65.5,0.0032) (-64.5,0.0063) (-63.5,0.0096) (-62.5,0.0167) (-61.5,0.0251) (-60.5,0.0346) (-59.5,0.0472) (-58.5,0.0608) (-57.5,0.0718) (-56.5,0.0844) (-55.5,0.0869) (-54.5,0.0861) (-53.5,0.0851) (-52.5,0.0790) (-51.5,0.0702) (-50.5,0.0573) (-49.5,0.0455) (-48.5,0.0371) (-47.5,0.0285) (-46.5,0.0205) (-45.5,0.0138) (-44.5,0.0095) (-43.5,0.0065) (-42.5,0.0042) (-41.5,0.0029) (-40.5,0.0016) (-39.5,0.0009) (-38.5,0.0006) (-37.5,0.0005) (-36.5,0.0002) (-35.5,0.0002) (-34.5,0.0001) (-33.5,0.0001) (-32.5,0.0000) (-31.5,0.0000)};
\addplot[black!85, thick] coordinates {(-81.5,0.0001) (-80.5,0.0001) (-79.5,0.0003) (-78.5,0.0007) (-77.5,0.0015) (-76.5,0.0021) (-75.5,0.0038) (-74.5,0.0069) (-73.5,0.0115) (-72.5,0.0170) (-71.5,0.0262) (-70.5,0.0371) (-69.5,0.0480) (-68.5,0.0586) (-67.5,0.0705) (-66.5,0.0774) (-65.5,0.0801) (-64.5,0.0833) (-63.5,0.0797) (-62.5,0.0727) (-61.5,0.0647) (-60.5,0.0582) (-59.5,0.0474) (-58.5,0.0388) (-57.5,0.0312) (-56.5,0.0250) (-55.5,0.0172) (-54.5,0.0128) (-53.5,0.0082) (-52.5,0.0059) (-51.5,0.0039) (-50.5,0.0027) (-49.5,0.0020) (-48.5,0.0013) (-47.5,0.0011) (-46.5,0.0008) (-45.5,0.0004) (-44.5,0.0003) (-43.5,0.0002) (-42.5,0.0001) (-41.5,0.0001) (-40.5,0.0001) (-39.5,0.0000) (-38.5,0.0000)};
\addplot[black, thick] coordinates {(-93.5,0.0000) (-92.5,0.0001) (-91.5,0.0003) (-90.5,0.0008) (-89.5,0.0016) (-88.5,0.0024) (-87.5,0.0047) (-86.5,0.0087) (-85.5,0.0141) (-84.5,0.0212) (-83.5,0.0308) (-82.5,0.0431) (-81.5,0.0562) (-80.5,0.0697) (-79.5,0.0787) (-78.5,0.0842) (-77.5,0.0869) (-76.5,0.0861) (-75.5,0.0800) (-74.5,0.0724) (-73.5,0.0622) (-72.5,0.0494) (-71.5,0.0404) (-70.5,0.0297) (-69.5,0.0231) (-68.5,0.0168) (-67.5,0.0113) (-66.5,0.0084) (-65.5,0.0054) (-64.5,0.0041) (-63.5,0.0027) (-62.5,0.0018) (-61.5,0.0010) (-60.5,0.0006) (-59.5,0.0004) (-58.5,0.0003) (-57.5,0.0002) (-56.5,0.0001) (-55.5,0.0001) (-54.5,0.0000) (-53.5,0.0000) (-51.5,0.0000)};
\draw[-{Stealth[length=5pt]}, thick] (axis cs:-18,0.135) -- node[above, font=\footnotesize]{generations} (axis cs:-70,0.135);
\nextgroupplot[xmin=-30, xmax=0, ymin=0, ymax=0.16, xlabel={$\ln\tau$}, ylabel={density},
  title={(b) delocalized, $\gamma L=0.30$}]
\addplot[black!25, thick] coordinates {(-21.5,0.0001) (-20.5,0.0000) (-19.5,0.0002) (-18.5,0.0006) (-17.5,0.0011) (-16.5,0.0026) (-15.5,0.0062) (-14.5,0.0114) (-13.5,0.0203) (-12.5,0.0352) (-11.5,0.0546) (-10.5,0.0745) (-9.5,0.0968) (-8.5,0.1131) (-7.5,0.1192) (-6.5,0.1212) (-5.5,0.1041) (-4.5,0.0859) (-3.5,0.0631) (-2.5,0.0440) (-1.5,0.0292) (-0.5,0.0165)};
\addplot[black!40, thick] coordinates {(-28.5,0.0000) (-27.5,0.0001) (-26.5,0.0001) (-25.5,0.0001) (-24.5,0.0006) (-23.5,0.0009) (-22.5,0.0026) (-21.5,0.0050) (-20.5,0.0100) (-19.5,0.0172) (-18.5,0.0274) (-17.5,0.0433) (-16.5,0.0594) (-15.5,0.0787) (-14.5,0.0932) (-13.5,0.1051) (-12.5,0.1064) (-11.5,0.1034) (-10.5,0.0908) (-9.5,0.0766) (-8.5,0.0585) (-7.5,0.0423) (-6.5,0.0300) (-5.5,0.0204) (-4.5,0.0129) (-3.5,0.0074) (-2.5,0.0043) (-1.5,0.0021) (-0.5,0.0012)};
\addplot[black!55, thick] coordinates {(-29.5,0.0000) (-28.5,0.0000) (-27.5,0.0001) (-26.5,0.0002) (-25.5,0.0007) (-24.5,0.0013) (-23.5,0.0028) (-22.5,0.0058) (-21.5,0.0106) (-20.5,0.0186) (-19.5,0.0313) (-18.5,0.0445) (-17.5,0.0632) (-16.5,0.0800) (-15.5,0.0979) (-14.5,0.1044) (-13.5,0.1099) (-12.5,0.1018) (-11.5,0.0876) (-10.5,0.0712) (-9.5,0.0539) (-8.5,0.0413) (-7.5,0.0282) (-6.5,0.0194) (-5.5,0.0118) (-4.5,0.0068) (-3.5,0.0036) (-2.5,0.0017) (-1.5,0.0010) (-0.5,0.0005)};
\addplot[black!70, thick] coordinates {(-29.5,0.0001) (-28.5,0.0001) (-27.5,0.0002) (-26.5,0.0004) (-25.5,0.0013) (-24.5,0.0024) (-23.5,0.0047) (-22.5,0.0094) (-21.5,0.0152) (-20.5,0.0264) (-19.5,0.0426) (-18.5,0.0598) (-17.5,0.0761) (-16.5,0.0908) (-15.5,0.1036) (-14.5,0.1089) (-13.5,0.1021) (-12.5,0.0911) (-11.5,0.0764) (-10.5,0.0618) (-9.5,0.0437) (-8.5,0.0308) (-7.5,0.0214) (-6.5,0.0126) (-5.5,0.0084) (-4.5,0.0045) (-3.5,0.0026) (-2.5,0.0015) (-1.5,0.0007) (-0.5,0.0004)};
\addplot[black!85, thick] coordinates {(-29.5,0.0000) (-28.5,0.0001) (-27.5,0.0004) (-26.5,0.0005) (-25.5,0.0013) (-24.5,0.0025) (-23.5,0.0053) (-22.5,0.0098) (-21.5,0.0167) (-20.5,0.0280) (-19.5,0.0420) (-18.5,0.0574) (-17.5,0.0737) (-16.5,0.0923) (-15.5,0.1004) (-14.5,0.1044) (-13.5,0.1024) (-12.5,0.0888) (-11.5,0.0766) (-10.5,0.0616) (-9.5,0.0445) (-8.5,0.0335) (-7.5,0.0226) (-6.5,0.0142) (-5.5,0.0091) (-4.5,0.0056) (-3.5,0.0031) (-2.5,0.0019) (-1.5,0.0007) (-0.5,0.0005)};
\addplot[black, thick] coordinates {(-28.5,0.0001) (-27.5,0.0001) (-26.5,0.0004) (-25.5,0.0011) (-24.5,0.0025) (-23.5,0.0047) (-22.5,0.0086) (-21.5,0.0154) (-20.5,0.0245) (-19.5,0.0393) (-18.5,0.0580) (-17.5,0.0732) (-16.5,0.0890) (-15.5,0.1025) (-14.5,0.1064) (-13.5,0.1005) (-12.5,0.0929) (-11.5,0.0780) (-10.5,0.0625) (-9.5,0.0469) (-8.5,0.0339) (-7.5,0.0232) (-6.5,0.0146) (-5.5,0.0092) (-4.5,0.0055) (-3.5,0.0031) (-2.5,0.0019) (-1.5,0.0012) (-0.5,0.0007)};
\draw[dashed, blue!70!black] (axis cs:-15.48,0) -- (axis cs:-15.48,0.16);
\node[font=\footnotesize, blue!70!black, anchor=west] at (axis cs:-15.2,0.148) {$-\pi/\sigma$};
\nextgroupplot[xmin=0, xmax=336, xtick={0,100,200}, ymin=-89, ymax=0, ytick={-80,-60,-40,-20,0}, xlabel={generation $n$},
  ylabel={median of $\ln\tau$}, title={(c) front position}]
\addplot[blue!80!black, thick] coordinates {(1,-1.83) (6,-5.65) (11,-7.62) (16,-8.95) (21,-9.80) (26,-10.57) (31,-11.27) (36,-11.50) (41,-11.70) (46,-11.86) (51,-12.13) (56,-12.42) (61,-12.74) (66,-13.07) (71,-13.22) (76,-13.34) (81,-13.34) (86,-13.43) (91,-13.52) (96,-13.43) (101,-13.40) (106,-13.64) (111,-14.00) (116,-14.18) (121,-14.27) (126,-14.12) (131,-14.06) (136,-14.06) (141,-14.23) (146,-14.34) (151,-14.31) (156,-14.36) (161,-14.19) (166,-14.19) (171,-14.13) (176,-14.46) (181,-14.61) (186,-14.42) (191,-14.50) (196,-14.62) (201,-14.52) (206,-14.18) (211,-14.12) (216,-14.17) (221,-14.18) (226,-14.37) (231,-14.10) (236,-14.33) (241,-14.32) (246,-14.34)};
\addplot[blue!60, thick] coordinates {(1,-2.04) (6,-6.53) (11,-8.97) (16,-10.58) (21,-11.89) (26,-12.94) (31,-13.82) (36,-14.52) (41,-15.26) (46,-15.82) (51,-16.36) (56,-16.94) (61,-17.39) (66,-17.86) (71,-18.33) (76,-18.61) (81,-18.99) (86,-19.06) (91,-19.28) (96,-19.66) (101,-20.11) (106,-20.41) (111,-20.70) (116,-20.83) (121,-20.72) (126,-20.59) (131,-20.45) (136,-20.46) (141,-20.55) (146,-20.90) (151,-21.43) (156,-21.60) (161,-21.61) (166,-21.68) (171,-22.13) (176,-22.60) (181,-22.73) (186,-22.85) (191,-23.16) (196,-23.30) (201,-23.50) (206,-23.44) (211,-23.51) (216,-23.62) (221,-23.80) (226,-23.85) (231,-23.85) (236,-23.31) (241,-23.09) (246,-23.56)};
\addplot[black, thick] coordinates {(1,-2.20) (6,-7.25) (11,-10.14) (16,-12.13) (21,-13.75) (26,-14.99) (31,-16.28) (36,-17.20) (41,-18.24) (46,-19.02) (51,-19.64) (56,-20.44) (61,-21.27) (66,-21.74) (71,-22.00) (76,-22.30) (81,-22.63) (86,-22.90) (91,-23.35) (96,-23.92) (101,-24.70) (106,-25.53) (111,-25.98) (116,-26.22) (121,-26.68) (126,-27.21) (131,-28.04) (136,-28.78) (141,-29.64) (146,-30.43) (151,-31.05) (156,-31.41) (161,-31.68) (166,-31.90) (171,-32.18) (176,-32.40) (181,-33.12) (186,-33.82) (191,-34.37) (196,-35.05) (201,-35.80) (206,-36.79) (211,-37.53) (216,-38.08) (221,-38.80) (226,-39.58) (231,-40.19) (236,-40.44) (241,-41.11) (246,-41.59)};
\addplot[red!65, thick] coordinates {(1,-2.36) (6,-7.98) (11,-11.20) (16,-13.71) (21,-15.67) (26,-17.18) (31,-18.72) (36,-19.97) (41,-21.10) (46,-22.46) (51,-23.69) (56,-24.92) (61,-25.94) (66,-27.23) (71,-28.54) (76,-29.55) (81,-30.49) (86,-31.65) (91,-32.22) (96,-32.49) (101,-33.01) (106,-33.65) (111,-34.59) (116,-35.98) (121,-37.19) (126,-38.04) (131,-38.80) (136,-39.30) (141,-40.19) (146,-41.09) (151,-41.71) (156,-42.10) (161,-42.78) (166,-43.33) (171,-44.10) (176,-44.86) (181,-45.23) (186,-46.10) (191,-47.25) (196,-48.40) (201,-49.16) (206,-49.89) (211,-50.66) (216,-51.65) (221,-52.50) (226,-53.14) (231,-54.01) (236,-55.05) (241,-55.76) (246,-56.64)};
\addplot[red!80!black, thick] coordinates {(1,-2.57) (6,-8.81) (11,-12.55) (16,-15.54) (21,-17.99) (26,-20.08) (31,-22.14) (36,-23.61) (41,-24.37) (46,-25.84) (51,-27.34) (56,-28.98) (61,-30.81) (66,-32.74) (71,-34.62) (76,-36.32) (81,-37.80) (86,-39.58) (91,-40.85) (96,-41.92) (101,-42.66) (106,-43.61) (111,-44.58) (116,-45.58) (121,-46.55) (126,-47.21) (131,-48.29) (136,-49.43) (141,-50.44) (146,-51.74) (151,-53.31) (156,-54.92) (161,-56.45) (166,-57.84) (171,-59.11) (176,-60.39) (181,-61.77) (186,-63.31) (191,-64.86) (196,-66.41) (201,-67.91) (206,-69.17) (211,-70.52) (216,-72.05) (221,-73.44) (226,-74.90) (231,-76.09) (236,-77.58) (241,-79.38) (246,-81.02)};
\addplot[blue!80!black, dashed, domain=0:250, forget plot] {-15.48};
\addplot[blue!60, dashed, domain=0:250, forget plot] {-24.1};
\node[font=\scriptsize,inner sep=1pt,anchor=west,blue!80!black] at (axis cs:251,-11) {$0.30$};
\node[font=\scriptsize,inner sep=1pt,anchor=west,blue!65!black] at (axis cs:251,-24) {$0.40$};
\node[font=\scriptsize,inner sep=1pt,anchor=west,black] at (axis cs:251,-41) {$0.483$};
\node[font=\scriptsize,inner sep=1pt,anchor=west,red!70!black] at (axis cs:251,-57) {$0.56$};
\node[font=\scriptsize,inner sep=1pt,anchor=west,red!80!black] at (axis cs:251,-81) {$0.66$};
\node[font=\scriptsize,anchor=south west] at (axis cs:4,-88) {$\gamma L_c\simeq0.483$};
\end{groupplot}
\end{tikzpicture}
\caption{Travelling fronts of the order parameter: simulation of the nonlinear
recursion~\eqref{s:vertex}--\eqref{s:wire} at zero absorption, COE vertices, $K=2$, high-energy
white-noise wires, populations of $5\times10^4$ branches started from $\tau=\frac12$. (a) Localized side:
the distribution of $\ln\tau$ at generations $10,50,100,\dots,250$ (light to dark) travels to $-\infty$
with a fixed shape: unitarity is restored, $\tau\to0$, as the branch deepens. (b) Delocalized side:
the front stops; its stationary position, near $\ln\tau=-\pi/\sigma$, is the scale of the spontaneously
broken phase. (c) Median of $\ln\tau$ against generation for $\gamma L$ across the threshold
$\gamma L_c=2\ln(4/\pi)\simeq0.483$ for populations of $2\times10^4$ branches.
Labels give $\gamma L$. The dashed lines show $-\pi/\sigma$ with
$m(\tfrac12+\ii\sigma)=1$ (Eq.~\eqref{s:m}). At the threshold the
finite population adds a drift to the logarithmic
delay~\cite{S:BrunetDerrida1997}. The tail of the stationary
distribution against the exact conical-function solution is shown in Fig.~4b of the main text.}
\label{fig:sfronts}
\end{figure}

On the conducting side of the threshold~\eqref{s:criterion}, $L<L_c$,
the recursion~\eqref{s:vertex}--\eqref{s:wire} has, besides the unstable unitary
solution, a stationary solution with $\tau>0$ at zero absorption. Its distribution, radial by
isotropy, is the order parameter: the distribution of the probability of no return of
an infinite branch, which stays finite as $\epsilon\to0$ taken after the infinite-tree limit. The
branch acts as an absorbing termination, as in the problem of reflection from an
absorbing wire, but the absorption is generated self-consistently by the escape of the
flux into exponentially many paths. Figure~\ref{fig:sfronts} shows how this stationary
distribution forms, and how the front of $\ln\tau$ keeps travelling on the localized side.

\textit{Reflectionless coupling throughout the conducting phase.}---
We now show that the density $p(0)$ of the reflection amplitude at the center of the disc,
i.e.\ per unit Euclidean area at $r=0$, where the branch is perfectly matched to the lead
(Eqs.~\eqref{s:pdensity} and~\eqref{s:p0density}), provides an alternative order parameter for
this model. Equation~\eqref{s:heatprop} at the centre of the disc,
with $p(0)=4\nu_e(0)$, gives
\begin{equation}
 p(0)=4\int_{\mathbb D}H_{2\gamma L}(0,\rho)
 \,\dd\mu_v(\rho).
 \label{s:p0heat}
\end{equation}
The heat kernel~\eqref{s:heatpositive} is bounded and strictly positive for
$t>0$. Hence $0<p(0)<\infty$ for any $\gamma L>0$ in the conducting phase, where the distribution $\mu_v$ of
the reflection amplitude $\rho_v$ of the vertex below the wire, Eq.~\eqref{s:vertex}, has positive weight
inside the disc, i.e.\ the branch below the wire absorbs with nonzero probability.

The positivity does not rest on the diffusion along the wires: the random vertices alone can
match the contact in a single scattering event. The circular ensembles are uniform distributions,
on all unitary matrices for the CUE and on the symmetric unitary ones for the COE, so that their
probability density is nonzero near a vertex matrix that couples the incoming leg to a single
child, the other legs being decoupled, with the effective two-port
\begin{equation}
 s(b)=\begin{pmatrix}
 \bar b & \ii\sqrt{1-|b|^2}\\
 \ii\sqrt{1-|b|^2} & b
 \end{pmatrix},\qquad |b|<1,
 \label{s:matchport}
\end{equation}
which is unitary and symmetric and thus belongs to both ensembles. Closing the child leg by a
branch with reflection amplitude $r_c$, Eq.~\eqref{s:vertex} gives
\begin{equation}
 \rho_v=\frac{\bar b-r_c}{1-br_c} .
 \label{s:matchmap}
\end{equation}
For an absorbing child, $|r_c|<1$, this vanishes at $b=\bar r_c$, and more generally takes any
prescribed value inside the unit disc for exactly one $b$ with $|b|<1$. Since $\rho_v$ moves in every
direction as $b$ is varied around this value, the nonzero density of vertex matrices near
Eq.~\eqref{s:matchport} becomes a nonzero density of $\rho_v$ at any point of the disc, and, after a
lossless wire, whose map moves points of the disc without distorting it, a nonzero density of the
reflection amplitude at the center. The argument needs only that the child branch absorb, which
happens with nonzero probability in the conducting phase; it uses neither the white-noise form of
the wires nor the hyperbolic diffusion along them.

In fact, let $p_v$ denote the isotropic Euclidean
density of $\rho_v$. The lossless wire map~\eqref{s:wire} implements a
hyperbolic isometry whose inverse sends $r=0$ to a
point of modulus $\sqrt{1-T_{\rm w}}$.
The Euclidean area Jacobian of the inverse at the
centre is $T_{\rm w}^2$. Therefore
\begin{equation}
 p(0)=\big\langle T_{\rm w}^{\,2}
 p_v(\sqrt{1-T_{\rm w}})\big\rangle_{\rm w}.
 \label{s:p0wire}
\end{equation}
In the limit of transparent wires, $T_{\rm w}=1$,
the vertex density alone determines $p(0)$.
Unlike the clean limit of the tight-binding model, the
limit $\gamma L\to0$ retains strong randomness at the
vertices. Reflectionless coupling does not require a
collective rare fluctuation over many generations.
A regular nontrivial stationary distribution for
transparent wires has $p(0)>0$. We expect a finite
nonzero limit of $p(0)$ as $\gamma L\to0$; its value and
the convergence to it are not obtained by this argument.

\subsection*{S5.2. Exact solution for the rare branches}
 Near the threshold the distribution of $\tau$ is concentrated around
$\tau_{\rm typ}\ll1$ (Eq.~\eqref{s:typ}), and a branch with $\tau\gg\tau_{\rm typ}$ is rare. By the first flux
identity~\eqref{s:flux}, $1-|\rho_v|^2=\sum_c|a_c|^2\tau_c$ is a sum of $K$ positive contributions,
and a large value can arise in three ways. One child may itself be rare,
$\tau_c\gg\tau_{\rm typ}$; in the rare region $\mathrm{Prob}(\tau>x)$ falls off only as $x^{-1/2}$
(Sec.~S5.3), and this is the dominant way. Two or more children may be rare at once. For
a power-law tail this costs a further factor $(\tau_{\rm typ}/\tau)^{1/2}$, the familiar statement
that a large sum of a few independent variables with a power-law tail is made by its
largest term. Or all children may be typical while the vertex or the wire stretches
strongly, $W\sim\tau/\tau_{\rm typ}$. The tails of the weights follow from the first
singularities of their moments~\eqref{s:Jexact} and \eqref{s:Phi}: $J_{\rm CUE}(s)$ has its first pole at $s=2$ and
$J_{\rm COE}(s)$ at $s=\frac32$, so $\mathrm{Prob}(W_c>y)\propto y^{-2}$ and $y^{-3/2}$, while $\Phi(s)$ has no
singularities and $W_{\rm w}$ is log-normal (Sec.~S3.5). Relative to a rare child this route is
smaller by $(\tau_{\rm typ}/\tau)^{3/2}$ (CUE) or $\tau_{\rm typ}/\tau$ (COE). Finally, replacing the typical
children by exactly unitary loads changes $\tau_e$ by a relative amount of order $\tau_{\rm typ}/\tau$.
A branch in the rare region therefore owes its probability of no return to a single rare
child, the other $K-1$ children acting as unitary loads with uniformly distributed phases,
up to corrections of relative order $(\tau_{\rm typ}/\tau)^{1/2}$.
 The vertex closed by these loads is then a
fractional-linear map of the disc, the CUE$(2)$ or COE$(2)$ matrix~\eqref{s:twoport}, and the wire is
another one. In the rare region the reflection amplitude therefore performs exactly one
step of an isotropic random walk on the hyperbolic plane per generation: a
displacement $d$ with $\cosh d=2/T_c-1$ at the vertex, followed by one with
$\cosh d=2/T_{\rm w}-1$ along the wire, each in a uniformly distributed direction. Let $\nu(z)$
be the density of $r$ with respect to the hyperbolic area~\eqref{s:geometry}. Since
a step moves $r$ by a distance-preserving map of the disc, with displacement $d$ in a uniformly
distributed direction, independently of where $r$ is, it acts on $\nu$ as a convolution on the
hyperbolic plane. If $\mu(z)$, $z=\cosh d$, is the density of the displacement per unit
hyperbolic area, $\int\mu\,\dd A=1$, the density after the step is
\begin{equation}
 (\mu\star\nu)(x)=\int\dd A(y)\,\mu(\cosh d_{xy})\,\nu(y),\qquad
 \cosh d_{xy}=\cosh d_x\cosh d_y-\sinh d_x\sinh d_y\cos(\theta_x-\theta_y) ,
 \label{s:conv}
\end{equation}
where $d_{xy}$ is the hyperbolic distance between the points $x$ and $y$ of the disc, with polar
coordinates $(d_x,\theta_x)$ and $(d_y,\theta_y)$. Here $\mu$ is the kernel of one generation,
i.e.\ the convolution of the vertex kernel with the wire kernel. In the rare region the density
then obeys the linear equation
\begin{equation}
 \nu=K\,\mu\star\nu ,
 \label{s:rare}
\end{equation}
the factor $K$ counting the children. 

For the wire the kernel is the heat kernel $H_{2\gamma L}(d_{xy})$ of
Eqs.~\eqref{s:heatkernel}--\eqref{s:heatpositive} itself. The conical functions are the
eigenfunctions of this convolution: taking $\nu(y)=P_{-\frac12+\ii q}(\cosh d_y)$ in Eq.~\eqref{s:conv},
with $\mu(\cosh d_{xy})=H_{2\gamma L}(d_{xy})$, gives
\begin{equation}
 \int\dd A(y)\,H_{2\gamma L}(d_{xy})\,P_{-\frac12+\ii q}(\cosh d_y)
 =e^{-2\gamma L(\frac14+q^2)}\,P_{-\frac12+\ii q}(\cosh d_x)
 =\Phi(\tfrac12+\ii q)\,P_{-\frac12+\ii q}(\cosh d_x) .
 \label{s:heateigen}
\end{equation}
The eigenvalue is the weight with which $P_{-\frac12+\ii q}$ enters the spectral
representation~\eqref{s:heatkernel}, much as a convolution on a line multiplies a plane wave by
the Fourier transform of its kernel (see also Eq.~\eqref{s:product} below). Unlike the linearization~\eqref{s:linear}, Eq.~\eqref{s:rare} holds up to $\tau\sim1$: the maps are not
linearized, only the rare branches are taken to be isolated.

The isotropic eigenfunctions of such a convolution are the Legendre functions $P_{s-1}(z)$.
This is the product formula (the $m=0$ part of the addition theorem)
\begin{equation}
 \int_0^{2\pi}\frac{\dd\varphi}{2\pi}\,P_{s-1}(\cosh a\cosh b-\sinh a\sinh b\cos\varphi)
 =P_{s-1}(\cosh a)\,P_{s-1}(\cosh b),
 \label{s:product}
\end{equation}
valid for every complex $s$. Inserted in Eq.~\eqref{s:conv}, it gives
$\mu\star P_{s-1}=\langle P_{s-1}(z_{\rm step})\rangle\,P_{s-1}$, and for the composite step, with $z_{\rm step}=2/T-1$
at the vertex and along the wire, the eigenvalue is the product $J(s)\Phi(s)$ of the Legendre
averages~\eqref{s:JPhi}, in agreement with the Laplace integral~\eqref{s:laplace}.

A stationary solution of Eq.~\eqref{s:rare} therefore requires $m(s)=1$ (Eq.~\eqref{s:m}). On the
conducting side the two roots of this equation are complex, $s=\frac12\pm\ii\sigma$, with $\sigma$
determined by $m(\frac12+\ii\sigma)=1$. Close to the threshold, where the two roots merge at
$s=\frac12$, $\sigma$ is given by Eq.~\eqref{s:sigma}, and
\begin{equation}
 \nu(z)=C\,P_{-\frac12+\ii\sigma}(z),\qquad
 \mathrm{Prob}(\tau>x)=2\pi C\int_1^{Z}P_{-\frac12+\ii\sigma}(z)\,\dd z
 =\frac{2\pi C}{\frac14+\sigma^2}\,(1-Z^2)\,P'_{-\frac12+\ii\sigma}(Z),\qquad Z=\frac2x-1 ,
 \label{s:conical}
\end{equation}
where the Legendre equation $[(1-z^2)P']'=(\frac14+\sigma^2)P$ was used. The conical function is
real and regular at $z=1$: the center of the disc, $\tau=1$, is an ordinary point of the
hyperbolic plane, and no boundary condition has to be imposed there. This is what makes
the problem solvable. In the analogous problem of a near-critical branching random walk on a line with an
absorbing wall~\cite{S:DerridaSimon2007,S:GantertHuShi2011,S:BBS2011} the solution is a sine whose
phase is fixed by the condition that it vanish at the wall. Here there is no wall: the phase is
fixed instead by regularity at the center of the disc, an ordinary point of the hyperbolic
plane, where only one of the two solutions of the Legendre equation is finite.
The equation $m(s)=1$ also has infinitely many complex roots off the line $\mathrm{Re}\,s=\frac12$, at
distances of order one from it. A root with $\mathrm{Re}\,s=\frac12\pm x$ contributes a term of relative
size $\tau_*^{\,x}$ at $\tau\sim1$, i.e.\ corrections smaller by powers of $\tau_{\rm typ}$.

\subsection*{S5.3. Shape and scale}

At large distance from the center the conical function in Eq.~\eqref{s:conical} has the asymptotics
\begin{equation}
 P_{-\frac12+\ii\sigma}(z)\simeq2\,\mathrm{Re}\bigg[\frac{\Gamma(\ii\sigma)}{\sqrt\pi\,\Gamma(\frac12+\ii\sigma)}\,(2z)^{-\frac12+\ii\sigma}\bigg],
 \qquad
 \arg\Gamma(\ii\sigma)-\arg\Gamma(\tfrac12+\ii\sigma)=-\frac\pi2+2\sigma\ln2-2\zeta(3)\sigma^3+O(\sigma^5),
 \label{s:conicalasymp}
\end{equation}
and $2z\simeq4/\tau$ by Eq.~\eqref{s:x}. The density of $\ln(1/\tau)$ and the tail of the distribution in the range
$\tau_{\rm typ}\ll x\ll1$ are therefore
\begin{equation}
 \frac{\dd\,\mathrm{Prob}}{\dd\ln(1/\tau)}\propto\frac{\tau^{-1/2}}\sigma\,\sin\Big[\sigma\Big(\ln\frac1\tau+4\ln2\Big)\Big],\qquad
 \mathrm{Prob}(\tau>x)\simeq A\,x^{-1/2}\sin\Big[\sigma\Big(\ln\frac1x+4\ln2-2\Big)\Big],
 \label{s:shape}
\end{equation}
up to corrections $O(\sigma^3)$ in the phase: the oscillating power law of the linear
problem~\eqref{s:linear}, with its phase now fixed by the center of the disc.

The conical function changes sign at its first zero $z_0$, so the rare-branch
solution~\eqref{s:conical}, which must be a positive density, can hold only for $z<z_0$. Near $z_0$
the branches are no longer rare, the recursion becomes nonlinear, and the conical function
crosses over to the profile of the typical branches, which carry almost all of the
probability: the distribution of $\ln(1/\tau)$ is concentrated within a range of order one around
$\ln[(1+z_0)/2]$. We take this point as the definition of the scale of the spontaneously broken phase,
\begin{equation}
 \tau_*=\frac{2}{1+z_0},\qquad N_\xi\equiv1/\tau_* ,
 \label{s:correlation}
\end{equation}
the border between the rare branches, $\tau>\tau_*$, and the typical ones. It is not the position of
the maximum of the distribution, but any typical value, such as the median of $\ln(1/\tau)$, is
expected to differ from $\ln(1/\tau_*)$ by a constant of order one as $\sigma\to0$, which depends on
the nonlinear bulk (Sec.~S5.4). In the populations of Sec.~S7.4 this offset is still drifting. The
advantage of the definition~\eqref{s:correlation} is that $\tau_*$ depends on $\sigma$ alone:
\begin{equation}
 \ln\frac1{\tau_*}=\frac\pi\sigma-4\ln2+2\zeta(3)\,\sigma^2+O(\sigma^4),
 \label{s:taustar}
\end{equation}
up to corrections exponentially small in $1/\sigma$. This is the tree version of the
correlation volume of the tight-binding model, $\ln N_\xi\simeq\pi/\sigma$~\cite{S:TikhonovMirlin2021},
with $N_\xi$ defined by Eq.~\eqref{s:correlation}. The broken unitarity sets in with an essential
singularity, $\ln(1/\tau_*)\simeq\pi[2(2\gamma L_c+j_2)/\gamma(L_c-L)]^{1/2}$, with an explicit amplitude.
 Near $\tau_*$ the conical function vanishes linearly,
$\propto(u_*-u)\,e^{u/2}$ with $u=\ln(1/\tau)$, which is the form of the leading edge of the travelling
wave of the recursion at the threshold~\cite{S:DerridaSpohn1988,S:BrunetDerrida1997}, and that
constant is a property of the wave. Note that unlike the Brunet--Derrida cutoff~\cite{S:BrunetDerrida1997}, Eq.~\eqref{s:taustar} contains no
term in $\ln\sigma$, because the length $\pi/\sigma$ is measured from a fixed point, the center of
the disc. The same holds for branching Brownian motion killed at a wall~\cite{S:BBS2011}.

Matching to the front also fixes the amplitude in Eq.~\eqref{s:shape}, $A\propto\sigma^{-1}e^{-\pi/2\sigma}$.
At fixed $x$ the factor $\sigma^{-1}$ is cancelled by the small sine near the center, so that the
probability that a branch absorbs a finite fraction of the incoming flux is
\begin{equation}
 \mathrm{Prob}(\tau>x)\sim e^{-\pi/2\sigma}\sim\tau_*^{1/2}=N_\xi^{-1/2}\qquad(x\ \text{fixed},\ \sigma\to0),
 \label{s:rareprob}
\end{equation}
with no power of $\sigma$ in front, the counterpart of the $N_\xi^{-1/2}\rho^{-3/2}$ tail of the
local density of states in the tight-binding model~\cite{S:TikhonovMirlin2021} and the
analogue of the survival probability of near-critical branching Brownian motion,
$Q(x)\sim C\,L\,e^{-\mu(L-x)}\sin(\pi x/L)$~\cite{S:BBS2011,S:DerridaSimon2007}, with the hyperbolic distance
from the center in place of $x$ and the conical function in place of the sine. This is the
estimate that gives the weight of the $\delta$-function near the threshold (Sec.~S7.4).

The linear equation fixes the shape of the tail. Matching gives the
scale of $C$ but leaves its numerical prefactor undetermined.
We can eliminate $C$ by normalizing the tail by the condensate
weight $\A_0$. Section~S7.4 derives the prediction tested in
Fig.~4b of the main text.
The median of $\ln(1/\tau)$ lies within $1.4$ of $\ln(1/\tau_*)$ for $0.20<\sigma<0.33$, the
offset still varying with $\sigma$ (Sec.~S13). At fixed $x$ near one, $\mathrm{Prob}(\tau>x)\,e^{\pi/2\sigma}$ still
drifts by a factor of about $1.7$ over this range, the same pre-asymptotic drift.

\subsection*{S5.4. What the linear theory fixes}

The threshold~\eqref{s:criterion}, the roots $\beta_*$, $1-\beta_*$ and $\frac12\pm\ii\sigma$, the scale
$\tau_*$~\eqref{s:taustar} and the distribution~\eqref{s:conical} of the rare branches follow from linear
problems, and so do the tails of the delays and the exponents of the moments of $\tau$ at the
threshold (Sec.~S6). They depend on the vertices and wires only through $m(\beta)$ and, in the rare
region, through the distribution of a single step on the disc, and are obtained in closed form.
Constants that depend on the bulk of the distribution, where the $K$ children of a vertex are
combined and the recursion is nonlinear, are of a different kind: the offset between the median
of $\ln(1/\tau)$ and $\ln(1/\tau_*)$, and the jump $\langle P_2\rangle_c$ of the inverse participation ratio
and the amplitude $\kappa$ of its approach, Eq.~\eqref{s:iprapproach} (Sec.~S6.2). They are known only
numerically, like the position of the front of branching Brownian motion relative to its leading
edge~\cite{S:LalleySellke1987,S:BBS2011}, which is not known in closed form even in that simplest
case.

\section*{S6. The localized phase and the critical point}

\subsection*{S6.1. Delays of branches}

Add a small uniform absorption, $k^2\to k^2+\ii\epsilon$. Then $\tau_e\simeq2\epsilon\,t_e$, where $t_e$ is the Wigner
delay (Eq.~\eqref{s:broad}, for the branch below $e$), and the linear recursion~\eqref{s:linear} acquires a source,
\begin{equation}
 t_e=t_{{\rm w},e}+W_{\rm w}\sum_{c=1}^KW_c\,t_c ,
 \label{s:delay}
\end{equation}
with $t_{{\rm w},e}$ the delay accumulated inside the wire itself.
Iterating Eq.~\eqref{s:delay} expresses $t_e$ as a sum of wire delays.
Each delay is weighted by the product of the $W_i$ along the
path to that wire (Eq.~\eqref{s:polymer}).
For $0<\mu\le1$ we use $(\sum_i a_i)^\mu\le\sum_i a_i^\mu$
for nonnegative $a_i$.
Summing the averaged $\mu$th powers of the path weights
at depth $n$ gives $m(\mu)^n$ by Eq.~\eqref{s:m}.
Hence
\begin{equation}
 \langle t_e^\mu\rangle
 \le\langle t_{\rm w}^\mu\rangle
 \sum_{n\ge0}m(\mu)^n
 =\frac{\langle t_{\rm w}^\mu\rangle}{1-m(\mu)},
 \qquad m(\mu)<1 .
 \label{s:delaybound}
\end{equation}
This condition holds for $\beta_*<\mu<1-\beta_*$
by Eq.~\eqref{s:betastar}.
Lower positive moments are then finite as well.
The larger root sets the delay tail,
\begin{equation}
 \mathrm{Prob}(t_e>t)\simeq C\,t^{-(1-\beta_*)},\qquad \tfrac12<1-\beta_*<1 .
 \label{s:tail}
\end{equation}
This is the root at which $m$ is increasing.
To see why Eq.~\eqref{s:delay} selects this root, we proceed in three steps. First, a stationary distribution exists. In the localized phase
the linear part of Eq.~\eqref{s:delay}, $t\to W_{\rm w}\sum_cW_ct_c$, contracts typical delays, and
alone it would drive $\ln t$ to $-\infty$. The source term prevents this: no branch is faster than
its first wire, $t\ge t_{\rm w}$, so the distribution of $\ln t$ is held at the scale of a wire delay,
as by a wall. Second, at large $t$ the source is negligible, and the tail obeys the homogeneous
linear recursion. A power law $\mathrm{Prob}(t_e>t)\propto t^{-\mu}$ is reproduced by it only if $m(\mu)=1$, i.e.\ for
$\mu=\beta_*$ or $\mu=1-\beta_*$. Equivalently, the Laplace transform of the distribution of the
delay, $\psi(s)=\langle e^{-st}\rangle$, behaves at small $s$ as
$1-\psi(s)\simeq a\,s^{1-\beta_*}+b'\,s^{\beta_*}$. Third, Eq.~\eqref{s:delaybound}
implies that $\langle t^\mu\rangle$ is finite for all
$0<\mu<1-\beta_*$. This excludes the slower tail
$t^{-\beta_*}$ and gives $b'=0$.
Since $1-\beta_*<1$, the mean delay of an infinite branch is infinite throughout
the localized phase. This is as it must be: by the Friedel sum rule the mean delay counts the
states per unit energy, and an infinite branch has infinitely many. Negative moments of the delay, and hence of the probability of no return,
$\langle\tau^{-p}\rangle=(2\epsilon)^{-p}\langle t^{-p}\rangle$, are finite, in line with Sec.~3 of Ref.~\cite{S:Fyodorov2003}.

 For $K=1$ the tree is a chain of wires and scatterers, $m(\beta)=J(\beta)\Phi(\beta)$ equals one at $\beta=0$ and
$\beta=1$, and the larger root is $1$. The tail $\mathrm{Prob}(t_e>t)\propto t^{-1}$, i.e.\ a density of delays
falling off as $t^{-2}$, is the universal long-delay tail of one-dimensional disordered
systems~\cite{S:TexierComtet1999}. Equivalently, it is the $\tau^{-2}$ tail of the density of the
probability of no return in Eq.~(17) of Ref.~\cite{S:Fyodorov2003}.
Branching moves the tail exponent from $1$ to $1-\beta_*\in(\frac12,1)$.

\subsection*{S6.2. Eigenfunctions and the inverse participation ratio}

In this section the lead is removed and we consider the eigenfunctions of the closed system:
a finite tree of wires closed by mirrors at its leaves, or the infinite tree, whose spectrum is
pure point in the localized phase. Scattering quantities enter only as a tool. Cutting a wire
of the closed system at a point $x_0$ splits it into two branches, each of which reflects
totally, and their reflection phases and Wigner delays, measured at the cut, determine the
eigenenergies and the eigenfunction intensities at $x_0$.

\textit{The one-dimensional argument.}---Consider a finite disordered wire
closed at both ends and cut at an interior point $x_0$. The two pieces have unimodular
reflection amplitudes $r_L=e^{\ii\varphi_L}$ and $r_R=e^{\ii\varphi_R}$.
The eigenenergies $E_j$ of the reconnected wire satisfy
$\Theta(E_j)=2\pi m$, where $\Theta=\varphi_L+\varphi_R$.
With the Wigner delays $t_{L,R}=\partial_E\varphi_{L,R}$, the Jacobian of the
phase-matching condition is $t_L+t_R$.
The Kac--Rice identity is therefore
\begin{equation}
 \sum_j\delta(E-E_j)
 =|t_L+t_R|\,\delta_{2\pi}(\varphi_L+\varphi_R),
 \qquad \delta_{2\pi}(\theta)=\sum_{m\in\mathbb Z}\delta(\theta-2\pi m).
 \label{s:phasecount}
\end{equation}
This is the two-sided version of the phase-counting argument used for
boundary eigenfunctions in Refs.~\cite{S:GurevichShapiro2012,S:Fyodorov2026refl}.

The intensity of a normalized eigenfunction at the cut is the residue of
the local Green function~\eqref{s:Gx} at $E_j$.
At a matched phase $\varphi=\varphi_L=-\varphi_R$ modulo $2\pi$ the numerator
is $2(1+\cos\varphi)$, while
$1-r_Lr_R\simeq-\ii(t_L+t_R)(E-E_j)$.
Consequently,
\begin{equation}
 |\psi_j(x_0)|^2=\frac{c_\varphi}{t_L+t_R},
 \qquad c_\varphi=\frac{1+\cos\varphi}{k}.
 \label{s:intensitydelay}
\end{equation}
Here $t_L+t_R>0$ at the contributing eigenenergies, as also follows from the
positivity of the residue. The standing-wave factor $c_\varphi$ accounts for
the local oscillation of the wave amplitude. Equations~\eqref{s:phasecount}
and~\eqref{s:intensitydelay} give the local spectral moment for $q>0$:
\begin{equation}
 \left\langle\sum_j |\psi_j(x_0)|^{2q}\delta(E-E_j)\right\rangle
 =\left\langle
 \delta_{2\pi}(\varphi_L+\varphi_R)
 c_{\varphi_L}^{\,q}(t_L+t_R)^{1-q}
 \right\rangle .
 \label{s:IPRqdelay}
\end{equation}
One uses $c_{\varphi_L}$ on the right because the phase delta function enforces matching.
The Jacobian in Eq.~\eqref{s:phasecount} accounts for the exponent $1-q$,
rather than $-q$, of the total delay.

\textit{Extension to the metric tree.}---Cutting a wire of a closed finite tree
at $x_0$ gives two independent branches, with reflection amplitudes measured
at the cut. The same Green-function representation~\eqref{s:Gx} and
phase-matching condition apply, so Eqs.~\eqref{s:phasecount}--\eqref{s:IPRqdelay}
carry over without a change of form. The only difference is the statistics
of the delays, which now follow from the branching recursion~\eqref{s:delay}.
The segment from the cut to the first vertex is included in each delay.
At high energy the reflection phases are uniform and independent of
the delays, so that the angular average separates in Eq.~\eqref{s:IPRqdelay}.

For the generalized IPR $P_q=\int\dd x\,|\psi_j(x)|^{2q}$,
averaging Eq.~\eqref{s:IPRqdelay} over position gives
\begin{equation}
 \rho(E)\,\langle P_q\rangle
 =\frac1{2\pi}\langle c_\varphi^q\rangle_\varphi\,
 \overline{\big\langle(t_L+t_R)^{1-q}\big\rangle},
 \label{s:IPRmoments}
\end{equation}
where $\rho(E)$ is the mean density of states per unit
length, the phase average is uniform, and the overbar
denotes the position average along a representative wire.
For $q=2$ the phase average is
$\langle c_\varphi^2\rangle_\varphi=3/(2k^2)$ and
$\rho(E)=1/(2\pi k)$ by Eq.~\eqref{s:Weyl}.

\textit{An independent Green-function derivation
for $q=2$.}---Averaging the product of the local
Green functions~\eqref{s:Gx} over the two independent
uniform reflection phases gives
\begin{equation}
 \begin{split}
 K_\epsilon&\equiv
 \langle G(E+\ii\epsilon)G(E-\ii\epsilon)\rangle\\
 &=\frac1{4k^2}
 \left\langle
 \frac{(1+\rho_L^2)(1+\rho_R^2)+
 2\rho_L^2\rho_R^2}
 {1-\rho_L^2\rho_R^2}
 \right\rangle ,
 \end{split}
 \label{s:Keps}
\end{equation}
where $\rho_{L,R}=|r_{L,R}|$.
In the localized phase and at the threshold
the two reflection amplitudes approach the unit circle.
Using $\tau_{L,R}\simeq2\epsilon t_{L,R}$
(Eq.~\eqref{s:delay}) gives
\begin{equation}
 K_\epsilon\simeq\frac{3}{2k^2}
 \left\langle\frac1{\tau_L+\tau_R}\right\rangle
 \simeq\frac{3}{4k^2\epsilon}
 \left\langle\frac1{t_L+t_R}\right\rangle .
 \label{s:Kepsdelay}
\end{equation}
This expansion takes $\epsilon\to0$ at fixed depth. Section~S11.2
establishes the critical power of $\epsilon$ in the opposite
order without expanding the losses inside the average.
For a finite tree closed by mirrors the diagonal terms in the spectral
representation at a fixed cut $x_0$ give
\[
 \lim_{\epsilon\to0}\epsilon K_\epsilon
 =\pi\left\langle
 \sum_j|\psi_j(x_0)|^4\delta(E-E_j)
 \right\rangle .
\]
Averaging over position and dividing by
$\pi\rho(E)=1/(2k)$ yields
\begin{equation}
 \langle P_2\rangle
 =\frac3{2k}\,
 \overline{\left\langle\frac1{t_L+t_R}\right\rangle},
 \label{s:iprK}
\end{equation}
in agreement with Eq.~\eqref{s:IPRmoments}.

\textit{The stationary delay distribution and critical
behaviour of the IPR.}---Let $\psi(s)=\langle e^{-st}\rangle$ be the Laplace
transform of the delay distribution.
The independence of the two branches at a fixed cut
and the delay recursion~\eqref{s:delay} give
\begin{equation}
 \Big\langle\frac1{t_L+t_R}\Big\rangle
 =\int_0^\infty\psi_L(s)\,\psi_R(s)\,\dd s,\qquad
 \psi(s)=\E\Big[e^{-st_{\rm w}}\prod_{c=1}^K
 \psi\big(s\,W_{\rm w}W_c\big)\Big].
 \label{s:ipr}
\end{equation}
For $K=1$ the equation for $\psi$ is linear.
For a semi-infinite white-noise wire the delay has the inverse-gamma distribution
$t_0\,t^{-2}e^{-t_0/t}$~\cite{S:TexierComtet1999}, where $t_0=1/(2k\gamma)$ is the time a wave of
velocity $2k$ needs to travel one localization length $1/\gamma$. For two independent half-wires
this gives $\langle1/(t_L+t_R)\rangle=1/(3t_0)$.
For $K\ge2$ the equation becomes nonlinear.
Let $F_n(x)=\psi_n(e^x)$, where $\psi_n$ is the Laplace
transform of the delay distribution for a branch of
depth $n$. Equation~\eqref{s:ipr} then takes the form
\begin{equation}
 F_{n+1}(x)=\E\left[
 e^{-e^x t_{\rm w}}
 \prod_{c=1}^K F_n\big(x+\ln W_{\rm w}W_c\big)
 \right].
 \label{s:delayfront}
\end{equation}
This recursion differs from the travelling-front
recursion~\eqref{s:Grec} by the factor $e^{-e^x t_{\rm w}}$,
which breaks translation invariance in $x$ and fixes
the position of the stationary front in the localized phase.

At the threshold the delays remain finite (Sec.~S6.3),
so $\langle P_2\rangle_c>0$. On the conducting side
the delays diverge in the infinite-volume limit,
$\psi(s)=0$ for $s>0$, and the IPR vanishes.
The mean IPR therefore jumps at the transition,
as in Ref.~\cite{S:MirlinFyodorov1991}.

On approaching the threshold from the localized side,
consider the small-$s$ behaviour of
$h(x)=1-F(x)$ with $x=\ln s$.
Linearizing the stationary version of
Eq.~\eqref{s:delayfront} in $h$ and neglecting the
subleading source term of order $s$ gives
\begin{equation}
 h(x)=\E\left[\sum_{c=1}^K
 h\big(x+\ln W_{\rm w}W_c\big)\right].
 \label{s:delayfrontlinear}
\end{equation}
Substituting $h(x)\propto e^{\beta x}$ yields
the characteristic equation
\[
 \Big\langle\sum_{c=1}^K(W_{\rm w}W_c)^\beta
 \Big\rangle=m(\beta)=1.
\]
Its two real roots are $\beta_*$ and $1-\beta_*$,
as given by Eq.~\eqref{s:betastar}.
Writing $\Delta=\frac12-\beta_*$, the corresponding
linear combination of $s^{\beta_*}$ and
$s^{1-\beta_*}$ takes the form
\begin{equation}
 1-\psi(s)\simeq s^{1/2}\left[
 a\cosh(\Delta\ln s)
 +\frac{b}{\Delta}\sinh(\Delta\ln s)
 \right].
 \label{s:delaymodes}
\end{equation}
Both basis functions are analytic in $\Delta^2$.
As shown in Sec.~S6.1, the finiteness of the delay
moments $\langle t^\mu\rangle$ for
$\beta_*<\mu<1-\beta_*$ excludes the slower mode.
Eliminating the contribution $s^{1/2-\Delta}$
therefore requires $b=\Delta a$.

With this selection rule Eq.~\eqref{s:delaymodes}
reduces to
\[
 1-\psi_\Delta(s)\simeq a(\Delta)s^{1/2+\Delta}.
\]
Assuming that the amplitude has a regular expansion
$a(\Delta)=a_0+\Delta a_1+\cdots$ near the threshold,
we obtain in the matching region $s\ll1$ and
$|\Delta\ln s|\ll1$ (with $s$ in fixed units)
\[
 1-\psi_\Delta(s)\simeq
 s^{1/2}\left[a_0+\Delta(a_1+a_0\ln s)+\cdots\right].
\]
Thus the small-$s$ boundary condition changes
at first order in $\Delta$, although the parameters
of the nonlinear recursion change only at order
$\Delta^2$, since $L-L_c\propto\Delta^2$.

To see how this affects the IPR, write
\[
 \psi_\Delta(s)=\psi_{\rm crit}(s)
 +\Delta\,\chi(s)+O(\Delta^2),
\]
where $\psi_{\rm crit}$ is the stationary solution
at the threshold. Substituting this expansion into
Eq.~\eqref{s:ipr} gives, to first order in $\Delta$,
\begin{equation}
 \chi(s)=\E_{\rm crit}\left[
 e^{-st_{\rm w}}\sum_{c=1}^K
 \chi(sW_{\rm w}W_c)
 \prod_{c'\ne c}\psi_{\rm crit}(sW_{\rm w}W_{c'})
 \right],
 \label{s:delayresponse}
\end{equation}
where $\E_{\rm crit}$ denotes the disorder average at
$L=L_c$. Since $\chi=\partial_\Delta\psi_\Delta$ at $\Delta=0$, differentiating $1-\psi_\Delta(s)\simeq a(\Delta)\,s^{1/2+\Delta}$
with respect to $\Delta$ gives the small-$s$ boundary condition
\[
 \chi(s)\simeq-s^{1/2}\big(a_1+a_0\ln s\big).
\]
The logarithmic term in this boundary condition
generates a response of the stationary profile
even though the parameters of the recursion remain
unchanged to first order in $\Delta$.

Assuming that the response is regular also under
the Laplace integral~\eqref{s:ipr}, we obtain
\begin{equation}
 \langle P_2\rangle
 =\langle P_2\rangle_c
 \left[1+\kappa\Delta+O(\Delta^2)\right],
 \label{s:iprapproach}
\end{equation}
where the response coefficient is
\begin{equation}
 \kappa=
 2\frac{\displaystyle\int_0^\infty\dd s\,
 \overline{\chi_L(s)\psi_{R,{\rm crit}}(s)}}
 {\displaystyle\int_0^\infty\dd s\,
 \overline{\psi_{L,{\rm crit}}(s)
 \psi_{R,{\rm crit}}(s)}}.
 \label{s:kappaIPR}
\end{equation}
Here the overbar denotes the position average along
a representative wire, as in Eq.~\eqref{s:IPRmoments}.
The factor of two in Eq.~\eqref{s:kappaIPR}
follows because interchanging the two branches
leaves this average unchanged.
The functions $\chi_L$ and $\chi_R$ are the linear responses of the Laplace transforms of the
delays of the two branches seen from the cut. For a cut at distance $y$ above the lower vertex
of a wire, $\chi_L$ follows from Eq.~\eqref{s:delayresponse} with the wire of length $L$ replaced by
the segment of length $y$,
\[
 \chi_L(s)=\E_{\rm crit}\Big[e^{-st_{{\rm w},y}}\sum_{c=1}^K\chi(sW_{{\rm w},y}W_c)
 \prod_{c'\ne c}\psi_{\rm crit}(sW_{{\rm w},y}W_{c'})\Big],
\]
where $t_{{\rm w},y}$ and $W_{{\rm w},y}$ are the delay and the weight of the segment. On the regular tree
the vertex above the cut also leads to $K$ statistically equivalent branches, so that $\chi_R$ is
given by the same formula with $y$ replaced by $L-y$. Finally, Eq.~\eqref{s:betastar} gives
\[
 \Delta=\tfrac12-\beta_*
 \simeq
 \left[\frac{\gamma(L-L_c)}
 {2(2\gamma L_c+j_2)}\right]^{1/2},
\]
which gives the square-root singularity found in
Ref.~\cite{S:RizzoTarzia2024} for a nonzero $\kappa$.
The coefficient $\kappa$ can be calculated by solving
the critical stationary equation~\eqref{s:ipr} and
the linear response equation~\eqref{s:delayresponse}.

The same picture provides an interpretation of the
anomalous finite-absorption corrections found in
Ref.~\cite{S:RizzoTarziaVecchiarelli2026}.
At zero absorption the slower mode $s^{\beta_*}$
is absent. At fixed $L>L_c$, a finite absorption
cuts off the range of the delay approximation
$t\simeq\tau/(2\epsilon)$ at $t\sim1/\epsilon$
and modifies the small-$s$ boundary condition at
$s\sim\epsilon$.
Matching the two modes at this scale suggests that
the amplitude $B_\epsilon$ of the slower mode is
determined by
\[
 B_\epsilon\epsilon^{\beta_*}
 \sim a\,\epsilon^{1-\beta_*},
\]
giving
\begin{equation}
 B_\epsilon\propto\epsilon^{1-2\beta_*}.
 \label{s:anomalousIPR}
\end{equation}
A regular response of the stationary profile to this
mode then gives a correction to the IPR with the
same anomalous exponent.

\subsection*{S6.3. At the threshold}

At the Anderson transition the branching moment~\eqref{s:m}
satisfies $m(\frac12)=1$ and $m'(\frac12)=0$.
To see how these conditions determine the critical decay,
rescale the path energy of Sec.~S4.1 by the freezing inverse
temperature $\beta_v=\frac12$. For a path $p$ of length $n$ write
\begin{equation}
 V(p)=-\frac12\sum_{i=1}^n\ln W_i(p),\qquad
 Z_n=\sum_{|p|=n}e^{-2V(p)}
     =\frac{\tau_n}{\tau_{\rm leaf}} .
 \label{s:criticalpaths}
\end{equation}
Here $\tau_n$ is the linear response~\eqref{s:polymer} to a common
perturbation at the leaves. In these energy units the polymer
freezes at inverse temperature $1$, while $Z_n$ is evaluated at
inverse temperature $2$.

For a single step Eq.~\eqref{s:criticalpaths} gives
$W_1(p)^\beta=e^{-2\beta V(p)}$.
Evaluating the branching moment~\eqref{s:m} and its
derivative at $\beta=\frac12$ gives
\begin{equation}
 \Big\langle\sum_{|p|=1}e^{-V(p)}\Big\rangle
 =m(\tfrac12)=1,\qquad
 \Big\langle\sum_{|p|=1}V(p)e^{-V(p)}\Big\rangle
 =-\tfrac12 m'(\tfrac12)=0 .
 \label{s:criticalstep}
\end{equation}
Thus weighting the steps by $e^{-V}$ gives a normalized
distribution with zero drift. In this case the minimum of $V(p)$
at depth $n$ is typically $\frac32\ln n+O(1)$~\cite{S:Aidekon2013,S:HuShi2009}.
Since the polymer is frozen, the paths near this minimum dominate
$Z_n$. Their weights are of order $e^{-2(\frac32\ln n)}=n^{-3}$,
in agreement with Eq.~\eqref{s:Bramson}.
For a tree with outgoing wires at the leaves~\cite{S:MillerDerrida1994},
this gives the slow restoration of unitary reflection,
$\tau_{\rm typ}\propto n^{-3}\sim(\ln N)^{-3}$, where $N$ is
the number of sites~\cite{S:TikhonovMirlin2019a,S:ScardicchioVanoni2026}.

The delay~\eqref{s:delay} receives contributions from all depths.
The typical $n^{-3}$ law alone does not control the sum over
rare large contributions. Write $D_j$ for the contribution from
depth $j$. It is the sum in $Z_j$ with each weight multiplied
by the delay of the wire at the end of the path. Phase invariance
makes the conditional mean of each of these delays equal to
$\langle t_{\rm w}\rangle$ at fixed preceding weights (Sec.~S3.2).
Conditional averaging and concavity therefore give
\begin{equation}
 \langle D_j^q\rangle\le
 \langle t_{\rm w}\rangle^q\langle Z_j^q\rangle,\qquad
 \langle Z_j^q\rangle=j^{-3q+o(1)},\qquad
 \tfrac13<q<\tfrac12 .
 \label{s:depthmoment}
\end{equation}
The second relation follows from Theorem~1.6 of
Ref.~\cite{S:HuShi2009} at inverse temperature $2$.
The branching number is fixed and the step vectors at different
vertices are independent. Correlations between siblings are allowed.
The required exponential moments follow from the finiteness of
$m(s)$ in a neighbourhood of $[0,\tfrac12]$
(Eqs.~\eqref{s:m}, \eqref{s:Jexact} and \eqref{s:Phi}).
Equation~\eqref{s:criticalstep} supplies the two critical identities.

Since $3q>1$, subadditivity gives
$\langle t_e^q\rangle\le\sum_{j\ge0}\langle D_j^q\rangle<\infty$.
The delay series thus converges almost surely.
The estimate also holds for every truncation with
energy-independent lossless mirrors at the leaves.
For either piece of the cut wire the length $y$ satisfies
$0\le y\le L_c$. The mean delay accumulated in the piece
with a uniform reflecting phase is $2\pi\rho(E)y=y/k$
by Eq.~\eqref{s:Weyl}. The $q$th moment of its stretching
factor is $e^{-2\gamma yq(1-q)}\le1$ by Eq.~\eqref{s:Phi}.
The remaining vertex factors have finite $q$th moment
by Eq.~\eqref{s:Jexact}. Applying the recursion~\eqref{s:delay}
once more therefore gives a bound uniform in the cut position $x_0$,
\begin{equation}
 C_q\equiv\sup_{n,\,0<x_0<L_c}
 \Big\langle\big(t_L^{(n)}+t_R^{(n)}\big)^q\Big\rangle
 <\infty,\qquad \tfrac13<q<\tfrac12 ,
 \label{s:criticaldelaybound}
\end{equation}
where $n$ is the depth on either side of a bulk cut.
The same bound holds for the infinite delay series.
Applying Jensen's inequality to the convex function $u^{-1/q}$
in Eq.~\eqref{s:iprK} and then averaging over $x_0$ gives
\begin{equation}
 \langle P_2\rangle_c
 \geq\frac{3}{2k}\,C_q^{-1/q}>0 .
 \label{s:criticalIPRbound}
\end{equation}
Here the IPR is defined by the bulk average of Sec.~S6.2.
A uniform average over all wires of a finite Cayley tree
would give substantial weight to the boundary.
In Sec.~S11.2 we use Eq.~\eqref{s:criticaldelaybound}
to bound $K_\epsilon$ directly at a fixed cut.

The same properties fix the moments of the probability of no return at $L=L_c$ in both ways of
making the problem finite. With a weak absorption on the infinite tree, $\tau\simeq2\epsilon\,t$ as long as
$2\epsilon t\ll1$. The delay has the tail $C_c\,t^{-1/2}$ without a logarithm, the limit $\Delta\to0$ of the
selection rule $b=\Delta a$, and the absorption cuts this tail off at $t\sim1/\epsilon$, beyond which $\tau$ is
of order one. Hence
\begin{equation}
 \langle\tau^q\rangle\propto\epsilon^{\zeta(q)},
 \qquad
 \zeta(q)=
 \begin{cases}
  \min(q,1-\beta_*), & L>L_c,\\
  \min(q,\frac12), & L=L_c,\\
  0, & L<L_c .
 \end{cases}
 \label{s:delaymoments}
\end{equation}
with a factor $\ln(1/\epsilon)$ at $q=\frac12$. For $q<\frac12$ the moment is $(2\epsilon)^q\langle t^q\rangle$ and is set by
typical branches. For $q>\frac12$ it is set by the branches with $t\gtrsim1/\epsilon$, which absorb a finite
fraction of the flux and occur with probability $\sim\epsilon^{1/2}$. In the localized phase the same
argument gives $\zeta(q)=\min(q,1-\beta_*)$, and in the delocalized phase $\zeta(q)=0$. For a tree of depth $n$ with outgoing wires at the leaves,
the linear response~\eqref{s:criticalpaths} predicts a typical
probability of no return of order $n^{-3}$ at the root.
An exceptional path with $V(p)\lesssim0$ can produce a response
of order unity, where nonlinear saturation becomes important.
The probability of such a path is of order $n^{-3/2}$ up to a
logarithmic factor~\cite{S:HuShi2009,S:Aidekon2013}.
To leading power in $n$ we thus expect
\begin{equation}
 \langle\tau_n^q\rangle\propto n^{-3\zeta(q)}\sim(\ln N)^{-3\min(q,\frac12)} ,
 \label{s:delaymoments-n}
\end{equation}
and the two protocols match at $\epsilon\,n^3\sim1$. In both protocols the negative moments are
normal: they carry no exponent beyond that of the typical value. All the anomalous
behaviour sits at $q>\frac12$, and $\zeta(q)$ is piecewise linear with a single kink at the merged root,
the form that multifractal spectra take in the limit of strong multifractality, expected at a
critical point of localized type~\cite{S:EversMirlin2008}, with powers of the volume replaced
by powers of $\epsilon$ or of $\ln N$. The position of the kink is set by the geometry: the reflection amplitudes move in the
hyperbolic plane, whose curvature makes $\Phi(\beta)=e^{-2\gamma L\beta(1-\beta)}$ symmetric under $\beta\to1-\beta$, a symmetry shared by the unitary
vertices, so that the merged root sits at $\beta=\frac12$ in every model of the class. A piecewise-linear spectrum with a kink set by a
power-law tail also arises at the band centre of a Cayley tree with random hoppings only, where chiral symmetry makes the
cavity recursion positive. There the kink moves continuously with the distribution of weak links~\cite{S:VanoniKLA2026}, in line with
the non-universality of localization in wires with off-diagonal disorder~\cite{S:BMSA1998,S:BMF2000}. In a continuum limit of rare, weak branching the threshold becomes the confinement transition of a branching Brownian motion with drift~\cite{S:Monthus2026}, $f_c=2\sqrt{RD}$ for diffusion coefficient $D$, drift $f$ and branching rate $R$: the radial coordinate $d=\ln(4/\tau)$ has $f/D=1$ fixed by the curvature, so that the threshold is $R=D/4$ and the
marginal solutions are $e^{-d/2}$ and $d\,e^{-d/2}$, the square root and logarithm of Eq.~\eqref{s:delaymoments}.

The linear approximation $\tau\simeq2\epsilon t$ holds at fixed
depth as $\epsilon\to0$. Its accuracy need not be uniform in depth.
The bound~\eqref{s:passivitydelay} derived in Sec.~S11.2 avoids
this difficulty. It controls the probability of large values of
$\tau/\epsilon$ through Eq.~\eqref{s:criticaldelaybound}.
The following population data illustrate the critical scaling
for the COE tree with $K=2$ (Sec.~S13).
We use $\alpha=\epsilon L/k$ as in Eq.~\eqref{s:absorption}.
\begin{center}
\renewcommand{\arraystretch}{1.2}
\begin{tabular}{lcccc}
\hline\hline
$\alpha$ & $10^{-3}$ & $10^{-4}$ & $10^{-5}$ & $10^{-6}$\\
\hline
median of $\tau/2\alpha$ & $1.42$ & $1.49$ & $1.54$ & $1.57$\\
$2\alpha\langle\tau^{-1}\rangle$ & $1.045$ & $1.014$ & $0.996$ & $0.985$\\
$\sqrt{2\alpha}\langle\tau^{-1/2}\rangle$ & $0.889$ & $0.868$ & $0.855$ & $0.847$\\
$\langle\tau^{1/2}\rangle/\sqrt{2\alpha}$ & $1.94$ & $2.35$ & $2.79$ & $3.22$\\
$\alpha K_\epsilon$ & $0.166$ & $0.157$ & $0.152$ & $0.149$\\
\hline\hline
\end{tabular}
\end{center}
The median of $\tau/(2\alpha)$ and the scaled inverse moments
vary slowly, as does $\alpha K_\epsilon$. The growth of the
scaled half-moment is consistent with the logarithmic correction
in Eq.~\eqref{s:delaymoments}.
Combining Eqs.~\eqref{s:Kepsdelay} and~\eqref{s:iprK}
with $\alpha=\epsilon L/k$ (Eq.~\eqref{s:absorption})
gives the finite-absorption estimate of the critical
IPR as $3\alpha\,\overline{\langle1/(\tau_L+\tau_R)\rangle}/L_c$.
For the same COE tree with $K=2$, the numerical value
$\alpha\,\overline{\langle1/(\tau_L+\tau_R)\rangle}\simeq0.141$
at $\alpha=10^{-6}$ gives
$\langle P_2\rangle_c\approx0.42/L_c$,
with a slow residual drift as $\alpha$ decreases.

\textit{What the probability of no return reveals.}---
How much of the dependence on disorder survives in the
moments of the local density of states $v$?
The symmetry $\langle v^q\rangle=\langle v^{1-q}\rangle$
of Eq.~\eqref{s:vsym} holds in every phase.
It is the scattering counterpart of the symmetry discussed
in Ref.~\cite{S:MFME2006}.
For $0<q<1$ the phase average in Eq.~\eqref{s:vLeg}
selects the smaller of the two powers $q$ and $1-q$.
Indeed, as $\tau\to0$,
\begin{equation}
 P_{q-1}(2/\tau-1)\propto
 \begin{cases}
  \tau^{\min(q,1-q)}, & q\ne\tfrac12,\\
  \sqrt{\tau}\,\ln(1/\tau), & q=\tfrac12 .
 \end{cases}
 \label{s:LDOSphasepowers}
\end{equation}
Thus only moments of $\tau$ of order at most $\tfrac12$
enter the leading power. By Eq.~\eqref{s:delaymoments}
and its localized counterpart, the absorption-broadened
local density of states obeys
\begin{equation}
 \langle v^q\rangle\propto\epsilon^{\min(q,1-q)},
 \qquad 0<q<1 ,
 \label{s:LDOSmoments}
\end{equation}
throughout the localized phase and at the transition,
up to logarithmic factors at $q=\tfrac12$.

Even a single Lorentzian
$v\propto\epsilon/[(E-E_j)^2+\epsilon^2]$
gives the \emph{same} powers of $\epsilon$ as in
Eq.~\eqref{s:LDOSmoments} if the random level
$E_j$ has a smooth, nonzero probability density
at $E$.
Typical detunings give a contribution of order $\epsilon^q$.
A level within $\epsilon$ of $E$ occurs with probability
of order $\epsilon$ and contributes $v^q$ of order
$\epsilon^{-q}$. These two contributions exchange dominance
at $q=\tfrac12$. The resulting absorption exponents alone
do not imply spatial multifractality of the eigenfunctions.

The moments of the probability of no return $\tau$
in Eq.~\eqref{s:delaymoments} retain the information
lost in the phase average. In the localized phase the exponent
$\zeta(q)=\min(q,1-\beta_*)$ changes slope at $q=1-\beta_*$
(Eq.~\eqref{s:betastar}). As the transition is approached
from the localized side, this point moves down to $q=\tfrac12$.
The effect is already visible in the mean,
$\langle\tau\rangle\propto\epsilon^{1-\beta_*}$.
Thus on the tree the probability of no return is a more
sensitive probe of the approach to the localization transition
than the leading absorption exponents of the local density
of states.

The second relation of Ref.~\cite{S:MFME2006} connects
the Wigner delay in a single lead to the eigenfunction
intensity at the contact,
$\langle t^{-q}\rangle\propto\langle y^{1+q}\rangle$.
Its two-sided counterpart on the tree is the Kac--Rice
formula~\eqref{s:IPRmoments}.
Since $\langle t^\mu\rangle$ is finite for $\mu<1-\beta_*$
and diverges at $\mu=1-\beta_*$, the local eigenfunction
moments are finite for $q>\beta_*$ and diverge for
$q\le\beta_*$. The larger root $1-\beta_*$ therefore
determines the delay tail and the smaller root $\beta_*$
sets the threshold for convergence of the eigenfunction
moments. They meet at $\tfrac12$ at the transition.

\section*{S7. Resonances on the tree}

\subsection*{S7.1. The localized phase}

Here $\A_0=0$ (Eq.~\eqref{s:A0}) and $\langle t\rangle=\infty$ (Eq.~\eqref{s:tail}). Since $\A\simeq\frac12\langle\tau\rangle$ at small $\tau$ and, by
Eq.~\eqref{s:delaymoments} with $\zeta(1)=1-\beta_*$, $\langle\tau\rangle\propto\epsilon^{1-\beta_*}$, Eq.~\eqref{s:decomp} gives
\begin{equation}
 \A(\epsilon)\propto\epsilon^{1-\beta_*},\qquad \varrho_\infty(\Gamma)\propto\Gamma^{-1-\beta_*},\qquad \mathcal N(\Gamma'>\Gamma)\propto\Gamma^{-\beta_*} .
 \label{s:resloc}
\end{equation}
There are infinitely many narrow resonances per unit energy, which pile up towards the real axis,
but they carry no total width, since
$\int_0^{2\epsilon}\Gamma\varrho_\infty\,\dd\Gamma\propto\epsilon^{1-\beta_*}\to0$.
By Eqs.~\eqref{s:absrate} and~\eqref{s:weighted}, the unweighted
perfect-absorption rate $n_\infty(\epsilon)$ diverges as
$\epsilon^{-1-\beta_*}$, even though the weighted
count vanishes as $\epsilon^{1-\beta_*}$.

We can check the counting exponent in Eq.~\eqref{s:resloc}
by considering states localized at depth $n$.
We estimate their widths from the products of the weights
$W_i$ along the paths to the root (Eq.~\eqref{s:polymer}).
For a state of width $\Gamma'$ Markov's inequality gives
$\mathrm{Prob}(\Gamma'>\Gamma)
\le\Gamma^{-\mu}\langle(\Gamma')^\mu\rangle$.
Summing over depths and using the same estimate of the path
weights as in Eq.~\eqref{s:delaybound} gives the following
bound on the mean number of resonances broader than $\Gamma$
per unit energy,
\begin{equation}
 \mathcal N(\Gamma'>\Gamma)
 \lesssim\Gamma^{-\mu}\sum_{n\ge0}m(\mu)^n
 =\frac{\Gamma^{-\mu}}{1-m(\mu)},
 \qquad \beta_*<\mu<1-\beta_* .
 \label{s:rescountbound}
\end{equation}
Since $\mu$ can be taken arbitrarily close to $\beta_*$
from above, the growth exponent cannot exceed $\beta_*$.
Equation~\eqref{s:resloc} attains this upper bound.
The exponent reflects the competition between the exponential
growth in the number of states with depth and the exponential
decay of their leakage to the root.

There is an interesting parallel with chaotic scattering
on hyperbolic surfaces. The Hausdorff dimension $\delta$
of the limit set enters the upper bound on the number
of resonances~\cite{S:Zworski1999}.
This dimension is determined by the vanishing of
the topological pressure, $\mathcal P(\delta)=0$.
On our tree the exponent $\beta_*$ plays an analogous
role and satisfies $\ln m(\beta_*)=0$. The localization condition $m(\frac12)<1$, i.e.\ $\beta_*<\frac12$, has the form of
the pressure condition $\mathcal P(\frac12)<0$ under which the resonances of the trapped set keep a
finite distance from the real
axis~\cite{S:GaspardRice1989,S:NonnenmacherZworski2009}. The consequences are opposite: there
a thin trapped set makes the decay fast, while here the localized side accumulates resonances at
the real axis, Eq.~\eqref{s:resloc}, because the trapping is produced by disorder in an infinite
medium, and the counting runs over exponentially many localized states rather than over
periodic orbits.

The same counting in a $d$-dimensional insulator shows what the branching changes. Localization
centres fill the volume uniformly. A state centred at distance $R$ from a contact with few channels
has a width $\Gamma\sim e^{-2R/\xi}$, i.e.\ $R(\Gamma)\simeq\frac\xi2\ln\frac1\Gamma$, and the number of
states within this distance grows only as $R^d$. Hence
\begin{equation}
 \mathcal N(\Gamma'>\Gamma)\propto\Big[\xi\ln\frac1\Gamma\Big]^d,\qquad
 \varrho_\infty(\Gamma)\propto\frac1\Gamma\Big[\ln\frac1\Gamma\Big]^{d-1} ,
 \label{s:resloc-d}
\end{equation}
cut off in a finite sample at $\Gamma\sim e^{-2L/\xi}$. For $d=1$, which is also the tree with $K=1$ and
$\beta_*=0$, this is the $\Gamma^{-1}$ density of one-dimensional
localization~\cite{S:TitovFyodorov2000,S:TerraneoGuarneri2000,S:OssipovKottosGeisel2000,S:Klopp2016}.
It crosses over to the $\Gamma^{-2}$ density of broad resonances, which belong to states near the lead,
at a scale set by the localization
length~\cite{S:FyodorovSkvortsovTikhonov2024,S:FyodorovMeibohm2026,S:Fyodorov2026refl}. For $d\ge2$ the
logarithm makes the density look close to $\Gamma^{-1}$ over several decades, as found
numerically~\cite{S:KottosWeiss2002,S:WeissMendezBermudezKottos2006,S:Kottos2005}. On the tree the
volume within distance $R$ grows exponentially rather than as a power of $R$. The count then becomes the
power $\Gamma^{-\beta_*}$ instead of a power of $\ln(1/\Gamma)$, and branching changes the exponent of the
density from $-1$ to $-1-\beta_*$.

Fluctuations of the wave-function tails provide a
further distinction between finite dimensions and
the tree. In a strongly localized two-dimensional
system the amplitude at a distance $R$ from the
localization centre results from interference
between directed paths~\cite{S:MedinaKardarShapirWang1989}.
The fluctuations of $\ln|\psi|^2$ about its leading
behaviour $-2R/\xi$ grow as $(R/\xi)^{1/3}$,
as expected from Kardar--Parisi--Zhang
universality~\cite{S:SomozaOrtunoPrior2007,S:IzemEtAl2025}.
These sublinear fluctuations leave the leading
small-width asymptotics of Eq.~\eqref{s:resloc-d}
unchanged. They may, however, determine the shape
of the finite-size cutoff. For a point contact at
the centre of an isotropic disordered disc of
radius $L$ we expect the crossover near
$\ln(\Gamma_0/\Gamma)=2L/\xi$ to extend over an
interval of order $(L/\xi)^{1/3}$ in logarithmic
width and to reflect the underlying KPZ statistics.

On the tree the number of paths grows exponentially
with distance. Rare paths along which the wave
decays unusually slowly can therefore determine
the leading exponent itself. This explains why
$\beta_*$ is determined by the smaller solution
of $m(\mu)=1$ rather than by the typical decay rate.

The exponent has the same origin as in one dimension. There a state localized at a distance $x$
from the lead has a width $\Gamma\sim e^{-2x/\xi}$, and since the states are spread uniformly in $x$
the number broader than $\Gamma$ grows only as $\ln(1/\Gamma)$, which is the density $\Gamma^{-1}$. On the
tree the number of states within depth $n$ grows as $K^n$, and the same counting turns the
logarithm into a power: with a self-averaging leakage $e^{-2\gamma L}$ per generation it would give
$\Gamma^{-\ln K/2\gamma L}$, the entropy of branching per generation divided by the decay per
generation. The exact exponent solves $\ln K+\ln J(\beta_*)=2\gamma L\,\beta_*(1-\beta_*)$. It differs from the naive
ratio for two reasons. The vertex factor adds its own randomness. And the leakage fluctuates
from path to path, so that the counting is dominated by paths that decay more slowly than the
typical one. For long wires, $\gamma L\gg\ln K$, the root is small, and expanding to first order in
$\beta_*$ gives
\begin{equation*}
 \beta_*\simeq\frac{\ln K}{2\gamma L-J'(0)},\qquad J'_{\rm CUE}(0)=-1,\quad J'_{\rm COE}(0)=-2 .
\end{equation*}
 Since the width of a narrow
resonance is proportional to the intensity of its state at the contact, the same exponent
describes the eigenstates of the infinite tree: the number of states per unit energy whose
intensity at the contact exceeds $y$ grows as $y^{-\beta_*}$, and the local moments
$\langle\sum_j|\psi_j|^{2q}\delta(E-E_j)\rangle$ are finite exactly for $q>\beta_*$, in agreement with Sec.~S6.3.

The scaling $\A(\epsilon)\propto\epsilon^{1-\beta_*}$ has a counterpart for the tight-binding Bethe lattice.
There, in the localized phase, $\mathrm{Im}\,G(E+\ii\eta)=\eta\hat m$ with $\hat m$ finite as $\eta\to0$, and
the distribution of $\hat m$ has the tail $\hat m^{-(1+\beta)}$, with $\beta-\frac12\propto(W-W_c)^{1/2}$ near the
transition~\cite{S:RizzoTarzia2024}. This tail contributes to the distribution of the local
density of states a weight of order $\eta^\beta$ at values of order one, hidden in the marginal
distribution by the tail $y^{-3/2}$ of local resonances~\cite{S:BandeiraVecchiarelliTarzia2026}. On the
tree the delay plays the role of $\hat m$, $\tau\simeq2\epsilon t$, the exponent is $\beta=1-\beta_*$ (Sec.~S6.1)
with the same square-root approach, Eq.~\eqref{s:betastar}, and the weight of branches
that absorb a finite fraction of the flux is $\langle\tau\rangle\propto\epsilon^{1-\beta_*}$, which is $\A(\epsilon)$. Since $\tau$ is
bounded, local resonances cannot produce large values of it, and this weight is seen
directly.

\subsection*{S7.2. The threshold}

At $L=L_c$ (Eq.~\eqref{s:Lc}) the roots merge, $\A(\epsilon)\propto\epsilon^{1/2}$ by Eq.~\eqref{s:delaymoments}, and
$\varrho_\infty(\Gamma)\propto\Gamma^{-3/2}$ by Eq.~\eqref{s:decomp}. There is still no $\delta$-function, in agreement with the localized character of
the critical point (Secs.~S6.2 and S6.3).

\subsection*{S7.3. The delocalized phase}

In the conducting phase $\A_0>0$ by Eq.~\eqref{s:A0}.
Hence the collapsing poles carry a total width $\A_0/\pi$
per unit energy by Eq.~\eqref{s:delta}. On a finite tree
the mean in Eq.~\eqref{s:MS} refers to the full population
of collapsing poles. The sum rule alone does not determine
the distribution of their widths as the depth grows.
The distinction matters on a tree with reflecting leaves,
where the statistics of eigenfunction intensities at the root
can differ from those on random regular graphs~\cite{S:TikhonovMirlin2016,S:SonnerTikhonovMirlin2017}.
The broad resonances have limiting density $\varrho_\infty$.
Their number per unit energy is $\langle t\rangle/2\pi$
by Eq.~\eqref{s:broad} and remains finite in the delocalized phase.

\subsection*{S7.4. Near the threshold}

The weight of the $\delta$-function is carried by the rare branches of Eq.~\eqref{s:conical}. By Eq.~\eqref{s:A0prob},
the bulk at $\tau\sim\tau_*$ (the scale defined in Eq.~\eqref{s:correlation}) contributes only
$O(\tau_*)$, while the branches with $\tau$ of order one contribute their probability~\eqref{s:rareprob}.
Hence
\begin{equation}
 \A_0\sim e^{-\pi/2\sigma}\sim\tau_*^{1/2}=N_\xi^{-1/2} .
 \label{s:A0scaling}
\end{equation}
\textit{Relation between the condensate and the reflectionless density.}---
The rare-branch distribution of Eq.~\eqref{s:conical}
extends up to $\tau\sim1$, where the maximum escape
$r=0$ is attained. We can therefore determine the
ratio of $\A_0$ to $p(0)$ by applying the general
identity~\eqref{s:A0Green} to
$\nu=C\,P_{-\frac12+\ii\sigma}(z)$.
With the radial Laplacian~\eqref{s:radlap}, the Legendre equation gives
\begin{equation}
 -\Delta_h\nu=(\tfrac14+\sigma^2)\nu .
 \label{s:conicaleigen}
\end{equation}
Let $\mathcal D_0$ be the disc bounded by the first
zero $z_0=\cosh d_0$ of the conical function.
With the hyperbolic area element~\eqref{s:geometry},
Green's second identity takes the form
\begin{equation}
 \int_{\mathcal D_0}\dd A\,
 (G_h\Delta_h\nu-\nu\Delta_hG_h)
 =
 \oint_{\partial\mathcal D_0}
 (G_h\partial_n\nu-\nu\partial_nG_h)\,\dd s ,
 \label{s:greenboundary}
\end{equation}
where $\partial_n$ is the outward normal derivative
and $\dd s$ is the hyperbolic line element.
Substituting Eqs.~\eqref{s:hyperGreen} and~\eqref{s:conicaleigen} into
Eq.~\eqref{s:greenboundary}, and using
$\nu=0$ on $\partial\mathcal D_0$, we obtain
\[
 \int_{\mathcal D_0}\dd A\,\nu G_h
 =\frac{C+B}{\frac14+\sigma^2},
 \qquad
 B=-\oint_{\partial\mathcal D_0}
 G_h\partial_n\nu\,\dd s .
\]

On the boundary $G_h\simeq e^{-d_0}/\pi$ and the
circumference is $\simeq\pi e^{d_0}$.
Since $|\partial_d\nu|\sim C e^{-d_0/2}$, the boundary
term is of order $C\tau_*^{1/2}$.
The bulk of the distribution beyond $z_0$ contributes
$O(\tau_*)$ to $\A_0$.
Using $C\sim\tau_*^{1/2}$ from the matching argument in Sec.~S5.3 (Eq.~\eqref{s:rareprob}),
we find that both contributions are exponentially
small relative to the leading term.

Since $p(0)=4\nu(1)=4C$ by Eq.~\eqref{s:p0density}, to leading order in the
rare-branch approximation we obtain
\begin{equation}
 \A_0\simeq\frac{2\pi\,p(0)}{1+4\sigma^2}.
 \label{s:A0p0}
\end{equation}
Thus $p(0)\sim N_\xi^{-1/2}$.

\textit{A test without fitting the amplitude.}---The same cancellation
allows us to predict the entire rare-event tail relative to $\A_0$.
Equation~\eqref{s:A0p0} gives $\A_0\simeq 2\pi C/(\frac14+\sigma^2)$.
Dividing Eq.~\eqref{s:conical} by this expression yields
\begin{equation}
 \frac{\mathrm{Prob}(\tau>x)}{\A_0}
 \simeq \left(\tfrac14+\sigma^2\right)
 \int_1^Z P_{-\frac12+\ii\sigma}(z)\,\dd z
 =(1-Z^2)P'_{-\frac12+\ii\sigma}(Z),
 \qquad Z=\frac2x-1 .
 \label{s:normalizedtail}
\end{equation}
Here the prime denotes differentiation with respect to $Z$.
The prediction applies for $\tau_{\rm typ}\ll x<1$.
The conical function describes the rare branches, so we expect
deviations as $x$ approaches the bulk of the distribution.
Figure~4b of the main text tests Eq.~\eqref{s:normalizedtail}
with $\sigma$ fixed by $m(\tfrac12+\ii\sigma)=1$ and $\A_0$
measured directly from the population (Sec.~S13).

\textit{Scaling of the broad resonances.}---
For $\epsilon\gg\tau_*$ (Eq.~\eqref{s:correlation}) the absorption dominates the escape into the tree and the threshold behaviour
$\A\propto\epsilon^{1/2}$ holds. It saturates at $\A_0$ when $\epsilon^{1/2}\sim\tau_*^{1/2}$. This suggests the one-parameter form
\begin{equation}
 \A(\epsilon)\simeq\tau_*^{1/2}F(\epsilon/\tau_*),\qquad
 F(y)\propto y^{1/2}\quad (y\gg1),\quad F(0)\ \text{finite},
 \label{s:Ascaling}
\end{equation}
and by
Eq.~\eqref{s:decomp}
\begin{equation}
 \varrho_\infty(\Gamma)\simeq\tau_*^{-3/2}f\big(\Gamma/\tau_*\big),\qquad f(y)=-\frac{F''(y/2)}{4\pi}\propto y^{-3/2}\ \ (y\gg1),\qquad
 \langle t\rangle=F'(0)\,\tau_*^{-1/2} .
 \label{s:resscaling}
\end{equation}
The broad resonances follow the critical power law $\Gamma^{-3/2}$ down to a width $\Gamma_g\sim\tau_*$, below which
they level off. Since $\ln(1/\tau_*)\simeq\pi/\sigma\simeq\ln N_\xi$, the scale of depletion is the inverse of the
correlation volume, $\Gamma_g\sim1/N_\xi$ in units of the delay of one wire: a resonance remains broad
if its state lives inside the correlation volume around the root, and joins the condensing
layer otherwise. The scale $\Gamma_g$ vanishes at the threshold with the same essential singularity as the
inverse correlation volume, while the weight of the $\delta$-function vanishes as $N_\xi^{-1/2}$ and the number
of broad resonances grows as $N_\xi^{1/2}$.

The density at zero width follows from the Kac--Rice formula~\eqref{s:KR}, since a zero of $r$
lies at the center of the disc, $\tau=1$, inside the rare region. By Eq.~\eqref{s:KRsplit} it factorizes into
the density of $r$ at the center, $p(0)=4\nu(1)=4C$ (Eq.~\eqref{s:p0density}), and the mean square energy derivative of $r$ there,
and Eq.~\eqref{s:A0p0} fixes the first factor without any free amplitude:
\begin{equation}
 \varrho_\infty(0^+)=\tfrac12\,p(0)\,\big\langle|\partial_Er|^2\big\rangle_{r=0}
 \simeq\frac{\A_0\,(1+4\sigma^2)}{4\pi}\,\big\langle|\partial_Er|^2\big\rangle_{r=0} .
 \label{s:rho0}
\end{equation}
The second factor is set by the delays. Along a rare path each step is a distance-preserving
map $M_n$ of the disc: the wire map~\eqref{s:wire}, or the vertex closed by its lossless siblings
(Sec.~S3.1). Such a map preserves the hyperbolic length element $2|\dd w|/(1-|w|^2)$. Hence
$|M_n'(w)|=(1-|M_n(w)|^2)/(1-|w|^2)$, which is the lossless form of the flux identity~\eqref{s:flux}.
Since $1-|r|^2=\tau$, the product of these derivatives from depth $n$ up to the root telescopes to
$\tau_{\rm root}/\tau_n$.

Consider now a configuration with $r=0$ at the root, so that $\tau_{\rm root}=1$. A shift of energy
changes every step of the path. At depth $n$ it moves the reflection amplitude by a Euclidean
distance $\tau_nv_n$, where $v_n$ is the hyperbolic velocity of that step. Carried up to the root,
this displacement is multiplied by $1/\tau_n$, and the factors $\tau_n$ cancel. Thus
$\partial_Er\simeq\sum_nv_n\,e^{\ii\theta_n}$, a sum over generations with nearly independent phases. The
velocity of a step comes from the energy dependence of its map. It is set mainly by the Wigner
delays of the nearly unitary siblings that close the vertex, and to a smaller extent by the
delay of the wire.

Two factors therefore determine $\langle|\partial_Er|^2\rangle_{r=0}$. The first is the number of generations that a
rare path spends between the bulk and the center, of order $\pi/\sigma$. It is fixed by the
conical-function solution. The second is the mean square delay of a typical branch. It is a
property of the bulk of the distribution, where the recursion is nonlinear, and belongs with
the constants listed in Sec.~S5.4. Typical delays are $t\sim1/\tau_{\rm typ}\sim N_\xi$, so that
$\langle|\partial_Er|^2\rangle_{r=0}\sim N_\xi^2$. This holds up to factors of order one, and possibly up to a power of
$\ln N_\xi$ coming from the number of generations or from the tail of the delays. With
$p(0)\sim N_\xi^{-1/2}$ this gives $\varrho_\infty(0^+)\sim N_\xi^{3/2}$. The scaling function $f$ of Eq.~\eqref{s:resscaling}
is thus finite at zero. Below $\Gamma_g$ the broad resonances are depleted relative to the critical
power law, but no gap opens. Equivalently, at reflectionless configurations the inverse
root-mean-square slope of the reflection amplitude is of the order of the level spacing within
a correlation volume, up to the same possible logarithmic factors. 
On the tight-binding Bethe lattice the product
$\langle|\partial_Er|^2\rangle_{r=0}\A_0^4$ changes only from $2.3$ to $3.2$ between $W=8$ and $W=14$ (Sec.~S8.2), while
$\ln N_\xi\sim2\ln(1/\A_0)$ roughly quadruples, which argues against a full factor $\ln N_\xi$. The curvature
relation $\varrho_\infty(0^+)=-\A''(0^+)/4\pi$ offers no shortcut: by the Poincar\'e--Lelong identity the
curvature of $\A$ at zero absorption is itself the density of zeros on the real axis. The constant
$f(0)$ thus reduces exactly to $\A_0$ times the mean square energy derivative of $r$ at the center, and
the latter is known only through the delays of typical branches, not in closed form. In the stationary populations of Sec.~S13
(COE, $K=2$) we find
\begin{center}
\renewcommand{\arraystretch}{1.15}
\begin{tabular}{cccccc}
\hline\hline
$\gamma L$ & $\sigma$ & $\ln(1/\tau_*)$ & median of $\ln(1/\tau)$ & difference & $\A_0$\\
\hline
$0.10$ & $0.327$ & $7.04$ & $6.88$ & $\phantom{-}0.16$ & $1.79\times10^{-2}$\\
$0.20$ & $0.265$ & $9.21$ & $9.68$ & $-0.47$ & $5.03\times10^{-3}$\\
$0.30$ & $0.203$ & $12.80$ & $14.17$ & $-1.37$ & $6.68\times10^{-4}$\\
\hline\hline
\end{tabular}
\end{center}
The slope of $\ln\A_0$ against $1/\sigma$ is $-1.76$, against $-\pi/2=-1.57$, and $\A_0\propto\tau_{\rm med}^{0.45}$ in
terms of the median, against $\tau_*^{0.56}$ in terms of the exact scale: the predicted $\frac12$ lies
between the two, and the spread is the drifting offset between the median and $\tau_*$
(Sec.~S5.3). Settling it requires $\sigma<0.2$, populations much larger than $e^{\pi/2\sigma}$ so that the
rare region is populated, and of order $(\pi/\sigma)^2$ generations.

\section*{S8. The tight-binding model on random regular graphs and on the Bethe lattice}

\subsection*{S8.1. Condensation of widths and broad resonances}

The statements of Secs.~S2 and S7.3 use only the sum rule~\eqref{s:sumrule}, the uniqueness
of the regularized infinite system and the distribution of the probability of no return, so they
hold for the tight-binding Anderson model as well. There the resonances are the eigenvalues
of the effective non-Hermitian Hamiltonian $H-\ii g\,|0\rangle\langle0|$~\cite{S:FyodorovSommers1997}, and
Eq.~\eqref{s:sumrule} can be evaluated exactly from them. We take random regular graphs of $N$
sites with branching number $K=2$, box disorder of width $W$ ($W_c=18.17$~\cite{S:TikhonovMirlin2021}),
coupling $g=1$ at one site, and energies $|E|<0.4$. The corresponding infinite Bethe lattice is
solved by population dynamics. With $G_{00}$ the local Green function of the closed system,
the contact relation~\eqref{s:contactGF} reads
\begin{equation}
 r=\frac{1-\ii gG_{00}}{1+\ii gG_{00}} .
 \label{s:tbcontact}
\end{equation}
The protocols are given in Sec.~S13.

At $W=8$ the infinite Bethe lattice gives $\A_0=0.2455$
by Eq.~\eqref{s:A0}. The condensed width per unit energy is
therefore $\A_0/\pi\simeq0.0781$. For a finite cutoff $\Gamma_c$, Eqs.~\eqref{s:narrow}
and~\eqref{s:decomp} give the limiting total width per unit energy
\begin{equation}
 \frac{\A(\epsilon)-\epsilon\A'(\epsilon)}{\pi}
 =\frac{\A_0}{\pi}
 +\int_0^{\Gamma_c}\Gamma\,\varrho_\infty(\Gamma)\,\dd\Gamma ,
 \qquad \epsilon=\Gamma_c/2 .
 \label{s:rrgcut}
\end{equation}
At $\Gamma_c=0.02$ the integral adds about $0.002$,
raising the prediction to $0.080$. Direct summation gives
$0.060(5)$, $0.070(5)$, $0.083(8)$ and $0.078(8)$ for $N=512$, $1024$,
$2048$ and $4096$, respectively (Fig.~2b of the main text).
The results for $N=2048$ and $4096$ agree with the prediction within
the quoted uncertainty. On the same graphs $\A_N(\epsilon)$
follows the infinite-lattice curve above a few level spacings,
falls to zero as $\epsilon\to0$, and approaches the infinite-lattice
curve as $N$ grows (Fig.~2a of the main text).

\begin{figure}[t]
\centering
\begin{tikzpicture}
\begin{groupplot}[group style={group size=3 by 1, horizontal sep=1.6cm},
  scale only axis, width=3.95cm, height=3.6cm,
  tick label style={font=\scriptsize}, label style={font=\footnotesize},
  title style={font=\footnotesize, yshift=-4pt},
  legend style={font=\tiny, draw=none, fill=none, row sep=-2pt}]
\nextgroupplot[xmin=-5, xmax=3, ymin=0, ymax=0.048,
  xlabel={$\log_{10}(N\Gamma)$}, ylabel={$H_N(y)$},
  title={(a) $W=8$}, legend pos=north west, scaled y ticks=false,
  ytick={0,0.02,0.04},
  yticklabel style={/pgf/number format/fixed, /pgf/number format/precision=2}]
\addplot[blue!50, thick, mark=o, mark size=1.0pt] coordinates {(-4.75,0.00071) (-4.25,0.00234) (-3.75,0.00305) (-3.25,0.00407) (-2.75,0.00793) (-2.25,0.01495) (-1.75,0.02523) (-1.25,0.03571) (-0.75,0.04069) (-0.25,0.04120) (0.25,0.02370) (0.75,0.00804) (1.25,0.00315) (1.75,0.00102) (2.25,0.00041)};
\addlegendentry{$512$}
\addplot[blue!72, thick, mark=square, mark size=0.9pt] coordinates {(-4.75,0.00086) (-4.25,0.00140) (-3.75,0.00298) (-3.25,0.00580) (-2.75,0.00788) (-2.25,0.01546) (-1.75,0.02495) (-1.25,0.03359) (-0.75,0.04143) (-0.25,0.03789) (0.25,0.02355) (0.75,0.00842) (1.25,0.00198) (1.75,0.00058) (2.25,0.00041) (2.75,0.00023)};
\addlegendentry{$1024$}
\addplot[blue!90!black, thick, mark=triangle, mark size=1.2pt] coordinates {(-4.75,0.00076) (-4.25,0.00148) (-3.75,0.00252) (-3.25,0.00506) (-2.75,0.00816) (-2.25,0.01582) (-1.75,0.02342) (-1.25,0.03387) (-0.75,0.04033) (-0.25,0.03942) (0.25,0.02574) (0.75,0.00964) (1.25,0.00203) (1.75,0.00041) (2.25,0.00010) (2.75,0.00008)};
\addlegendentry{$2048$}
\addplot[black, thick, mark=diamond, mark size=1.2pt] coordinates {(-4.75,0.00104) (-4.25,0.00139) (-3.75,0.00256) (-3.25,0.00446) (-2.75,0.00779) (-2.25,0.01339) (-1.75,0.02296) (-1.25,0.03597) (-0.75,0.04490) (-0.25,0.04082) (0.25,0.02282) (0.75,0.00844) (1.25,0.00155) (1.75,0.00037) (2.25,0.00009) (2.75,0.00009)};
\addlegendentry{$4096$}
\nextgroupplot[xmin=-14, xmax=1, ymode=log, ymin=0.02, ymax=80,
  xlabel={$\log_{10}\Gamma$}, ylabel={density},
  title={(b) $W=20$}, legend pos=north west]
\addplot[blue!50, thick, mark=o, mark size=1.0pt] coordinates {(-13.5,0.052) (-12.5,0.208) (-11.5,0.573) (-10.5,1.406) (-9.5,2.760) (-8.5,4.375) (-7.5,5.885) (-6.5,4.870) (-5.5,3.073) (-4.5,1.615) (-3.5,0.729) (-2.5,0.339) (-1.5,0.104) (-0.5,0.052) (0.5,0.026)};
\addplot[blue!72, thick, mark=square, mark size=0.9pt] coordinates {(-13.5,0.208) (-12.5,0.781) (-11.5,2.031) (-10.5,4.531) (-9.5,7.240) (-8.5,8.646) (-7.5,9.167) (-6.5,7.708) (-5.5,3.437) (-4.5,2.292) (-3.5,1.198) (-2.5,0.573) (-1.5,0.469) (-0.5,0.104)};
\addplot[blue!90!black, thick, mark=triangle, mark size=1.2pt] coordinates {(-13.5,1.354) (-12.5,3.021) (-11.5,8.542) (-10.5,13.542) (-9.5,20.312) (-8.5,19.375) (-7.5,14.687) (-6.5,8.333) (-5.5,6.042) (-4.5,3.750) (-3.5,1.042) (-2.5,0.625) (-0.5,0.208)};
\addplot[black, thick, mark=diamond, mark size=1.2pt] coordinates {(-13.5,4.375) (-12.5,8.750) (-11.5,20.312) (-10.5,31.875) (-9.5,40.625) (-8.5,32.500) (-7.5,27.812) (-6.5,14.688) (-5.5,8.438) (-4.5,3.125) (-3.5,1.562) (-2.5,0.312) (-1.5,0.625)};
\nextgroupplot[xmin=0, xmax=0.021, ymin=0, ymax=36,
  xlabel={$\Gamma$}, ylabel={$\varrho_\infty(\Gamma)$},
  title={(c) $W=8$, Bethe}, scaled x ticks=false, xtick={0,0.01,0.02},
  xticklabel style={/pgf/number format/fixed}]
\addplot[black, thick, mark=*, mark size=1.1pt] coordinates {(0,31.4) (2e-4,31.0) (1e-3,28.2) (2e-3,25.7) (4e-3,21.4) (6e-3,18.2) (1e-2,13.9) (2e-2,8.4)};
\end{groupplot}
\end{tikzpicture}
\caption{Resonance widths in the Anderson model on random regular
graphs and on the infinite Bethe lattice. We use $K=2$,
$W_c\simeq18.17$, $g=1$ at one site and $|E|<0.4$.
(a) At $W=8$ the histograms $H_N(y)$ of pole counts per unit energy
and unit $y=\log_{10}(N\Gamma)$, divided by $N$, nearly coincide for
$512\le N\le4096$. This is consistent with typical widths
of order $1/N$ on these graphs.
(b) At $W=20$ the pole counts per unit energy and unit
$\log_{10}\Gamma$ span a broad range of widths. Symbols identify $N$ as in (a).
(c) At $W=8$ the density of poles of finite width on the
infinite Bethe lattice approaches a nonzero limit as
$\Gamma\to0$ (Eq.~\eqref{s:KR}).
Panels (a) and (c) correspond to Fig.~2c and d of the main
text. Figure~2b gives the direct sums of widths.}
\label{fig:sres}
\end{figure}
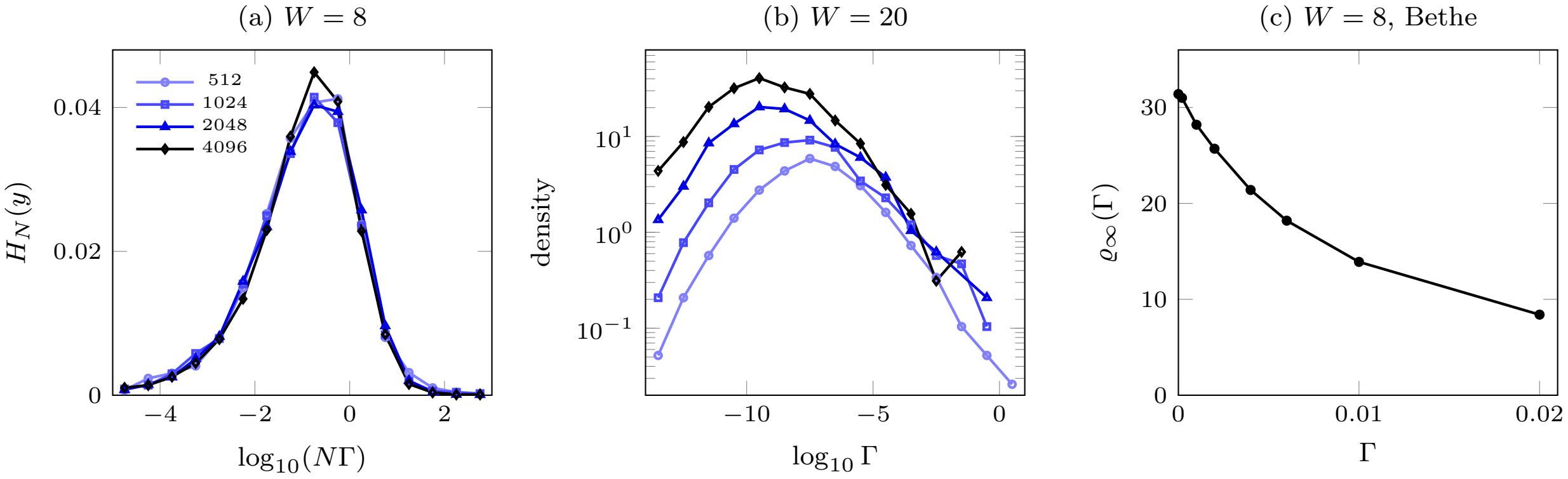

The graphs have about $0.106N$ resonances per unit energy,
consistent with the Bethe-lattice density of states of
$0.1045$ per site. Figure~\ref{fig:sres}(a) gives each pole
equal weight. The histograms of $N\Gamma$ nearly coincide
over the range $512\le N\le4096$. This is consistent with
typical widths of order $1/N$ on these graphs.
To see the distinction between counting poles and summing
their widths, let $y=\log_{10}(N\Gamma)$ and let $H_N(y)$
denote the plotted count per unit energy and unit $y$,
divided by $N$. The total width per unit energy in a bin
$\dd y$ is then $10^y H_N(y)\,\dd y$. A small fraction of
poles in the upper tail can thus carry appreciable weight.
Figure~2b of the main text tests Eq.~\eqref{s:rrgcut}
directly by summing the widths below the cutoff.

By Eq.~\eqref{s:broad}, the mean delay of the infinite lattice is
$\langle t\rangle=\A'(0^+)=5.11\pm0.02$, i.e.\ $0.81$ broad resonances per unit energy. Their density
follows directly from the Kac--Rice formula~\eqref{s:KR}, evaluated on the population with
$\partial_EG$ propagated along with $G$: $\varrho_\infty(\Gamma)=31.4$, $31.0$, $28.2$, $25.7$, $21.4$, $18.2$, $13.9$ and
$8.4$ at $\Gamma=0^+$, $2\times10^{-4}$, $10^{-3}$, $2\times10^{-3}$, $4\times10^{-3}$, $6\times10^{-3}$, $10^{-2}$ and $2\times10^{-2}$
(Fig.~\ref{fig:sres}(c)), the same within $3\%$ at $E=0$ and $E=0.3$ and for counting radii
$0.05\le\rho\le0.3$. The density is finite and largest at zero width. Thus there is
no gap separating the broad poles from the collapsing layer.
Integrating $\varrho_\infty$ reproduces the independently
calculated delay difference
$\A'(0^+)-\A'(\epsilon)=2\pi\mathcal N_\infty(\Gamma<2\epsilon)$
to within $2\%$ at $\epsilon=10^{-3}$ and $2\times10^{-3}$.
An earlier estimate from differences of mean delays suggested
a soft gap. It fell two to three standard deviations below
the direct Kac--Rice estimates at small absorption.
By Eq.~\eqref{s:absrate} the unweighted perfect-absorption
rate is $n_\infty(0^+)=2\varrho_\infty(0^+)\simeq63$ per unit
energy and unit loss for this example. In the insulating
phase of the metric tree this rate diverges (Sec.~S7.1).

At $W=20$ the widths on random regular graphs span ten
decades (Fig.~\ref{fig:sres}(b)). The poles below the same
cutoff $\Gamma_c=0.02$ carry at most $0.006$ in total width
per unit energy, consistent with the absence of a condensate.

\subsection*{S8.2. Reflectionless coupling on the Bethe lattice}

On the tight-binding Bethe lattice at the band centre the density $p(0)$ is also nonzero
throughout the conducting phase, for any box disorder $W>0$. The argument is local. At $E=0$ the
cavity Green functions obey
\begin{equation}
 G=\frac{1}{-V-\sum_{j=1}^K G_j} ,
 \label{s:tbcavity}
\end{equation}
and the contact gives $r=(B-\ii g)/(B+\ii g)$ with $B=1/G_{00}=-V_0-\sum_{j=1}^{K+1}G_j$, by
Eq.~\eqref{s:contactGF}. There are configurations of the neighbouring cavity Green functions, all
in the lower half-plane and occurring with nonzero probability, for which $B=\ii g$, i.e.\ $r=0$.
The on-site potentials at the contact and at one of its neighbours are independent and move $B$
in two independent directions. The probability density of $r$ is therefore nonzero at the center
of the disc,
\begin{equation}
 \liminf_{\rho\to0}\frac{\mathrm{Prob}(|r|<\rho)}{\pi\rho^2}>0 .
 \label{s:p0box}
\end{equation}

Being nonzero does not make $p(0)$ appreciable. At weak disorder the reflection amplitude stays
close to its clean value $r_0=0.36$. Bringing it to the center requires a coherent fluctuation
over a number of generations of order $1/W$, i.e.\ over exponentially many sites. This contrasts
with the tree of wires, where a single random vertex can match the contact (Sec.~S5.1).

Population dynamics (Sec.~S13) agrees with this picture. The density $p(0)$ is too small to be
resolved for $W\le1$. It peaks near $W\simeq4$, at about twice the uniform value $1/\pi$, and then
decreases together with $\A_0$ towards $W_c=18.17$. At $W=8$ the Kac--Rice
factorization~\eqref{s:KRsplit} reproduces the density $\varrho_\infty(0^+)=31.4$ of Sec.~S8.1 within the
statistical error. Between $W=8$ and $W=14$ the weight $\A_0$ drops by a factor of fifty, while
$\langle|\partial_Er|^2\rangle_{r=0}\,\A_0^4$ stays between $2.3$ and $3.2$, in line with
$\langle|\partial_Er|^2\rangle_{r=0}\propto N_\xi^2$ and $\A_0\propto N_\xi^{-1/2}$ (Sec.~S7.4). In the localized phase, $W=20$,
$p(0)$ vanishes as the absorption is removed.

\section*{S9. The condensate in the language of the $\sigma$-model}

\subsection*{S9.1. The order-parameter function and the condensate}

Consider a single channel and broken
time-reversal symmetry. Let $\mathcal F(\lambda,\lambda_1;\epsilon)$ be the order-parameter function of
Zirnbauer~\cite{S:Zirnbauer1986,S:MirlinFyodorov1991} at the contact site of the closed medium, with the
compact variable $\lambda\in[-1,1]$ and the non-compact variable $\lambda_1\ge1$. It obeys
\begin{equation}
 \mathcal F(1,1;\epsilon)=1,\qquad \mathcal F(\lambda,\lambda_1;\epsilon)\to0\quad(\lambda_1\to\infty,\ \epsilon>0) .
 \label{s:OPFnorm}
\end{equation}
It determines the joint distribution of the real and imaginary parts of the local Green function,
normalized as in Eq.~\eqref{s:LDOS}~\cite{S:MirlinFyodorov1994}. By isotropy, Eq.~\eqref{s:Px}, this
distribution depends on $x$ of Eq.~\eqref{s:x} alone, and the density of $z=x$ is
\begin{equation}
 \mathcal P_z(z)=\frac12\,\frac{\dd}{\dd z}\Big[(z^2-1)\frac{\dd\phi}{\dd z}\Big],\qquad
 \phi(z)=\int_{-1}^1\dd\lambda\,\frac{\mathcal F(\lambda,z;\epsilon)}{z-\lambda}
 \label{s:PzOPF}
\end{equation}
(Eq.~(4) of Ref.~\cite{S:Fyodorov2003} and Eqs.~(22), (23) of
Ref.~\cite{S:FyodorovSkvortsovTikhonov2024}). The operator on the right is the radial hyperbolic
Laplacian~\eqref{s:radlap}. Integrating once,
\begin{equation}
 \mathrm{Prob}(z>y)=-\tfrac12(y^2-1)\,\phi'(y),\qquad
 \lim_{y\to1}\mathrm{Prob}(z>y)=\mathcal F(1,1;\epsilon)=1,\qquad z=\frac2\tau-1 ,
 \label{s:Ptail}
\end{equation}
where the last relation holds for an ideal contact, $\tau$ being its probability of no return.

For a contact of transparency $T$, Eq.~\eqref{s:contact} gives the reflection amplitude through the
contact in terms of the ideal one, $r=\tanh(d/2)\,e^{\ii\theta}$ with $z=\cosh d$:
\begin{equation}
 |r_{\rm tot}|=\tanh\frac{d_{\rm tot}}2,\qquad
 \cosh d_{\rm tot}=g\,z+\sqrt{g^2-1}\,\sqrt{z^2-1}\,\cos\theta,\qquad g=\cosh d_a=\frac2T-1 .
 \label{s:rtot}
\end{equation}
As a function of $r$, $\ln|r_{\rm tot}|=-2\pi G_h(r,r_a)$ is the hyperbolic Green function~\eqref{s:hyperGreen}
with its source at the point $r_a$, $|r_a|=\tanh(d_a/2)$, that the contact maps to $r_{\rm tot}=0$. A Green
function is harmonic away from its source and symmetric in its two arguments. Its average over a
circle about the centre therefore equals its value at the centre when the circle does not enclose
the source, and its value on the circle when it does, as for the potential of a uniformly charged
ring in two dimensions. With $\theta$ uniformly distributed,
\begin{equation}
 \int_0^{2\pi}\frac{\dd\theta}{2\pi}\,\ln\tanh\frac{d_{\rm tot}}2=\ln\tanh\frac{\max(d,d_a)}2 .
 \label{s:Newton}
\end{equation}
Since $\tanh^2(d/2)=1-\tau$ and $\tanh^2(d_a/2)=1-T$,
\begin{equation}
 \A(\epsilon)=-\tfrac12\big\langle\ln\big[1-\min(\tau,T)\big]\big\rangle ,
 \label{s:capped}
\end{equation}
with $\tau$ the probability of no return through an ideal contact at the same absorption. When the
absorption exceeds all widths, $\tau\to1$ and Eq.~\eqref{s:capped} gives the Moldauer--Simonius value
$\A=-\frac12\ln(1-T)$ of Sec.~S2.2. Equation~\eqref{s:capped} uses isotropy alone. It holds on the tree as well
and gives the dependence of $\A_0$ on the contact noted in Sec.~S3.6.

To insert the $\sigma$-model distribution, define
\begin{equation}
 h(y)=\frac12\ln\frac{y+1}{y-1}=\frac12\int_{-1}^1\frac{\dd\lambda}{y-\lambda},\qquad
 h\Big(\frac2\tau-1\Big)=-\tfrac12\ln(1-\tau),\qquad h'(y)=-\frac1{y^2-1} .
 \label{s:hdef}
\end{equation}
Then Eq.~\eqref{s:capped} and Eq.~\eqref{s:Ptail}, with $\phi(\infty)=0$, give
\begin{equation}
 \A(\epsilon)=\big\langle h\big(\max(z,g)\big)\big\rangle
 =h(g)-\int_g^\infty\frac{\dd y}{y^2-1}\,\mathrm{Prob}(z>y)
 =h(g)+\frac12\int_g^\infty\dd y\,\phi'(y)=h(g)-\frac12\,\phi(g) ,
 \label{s:Asteps}
\end{equation}
that is,
\begin{equation}
 \A(\epsilon)=\frac12\int_{-1}^{1}\dd\lambda\,\frac{1-\mathcal F(\lambda,g;\epsilon)}{g-\lambda},\qquad
 \A_0=\frac12\int_{-1}^{1}\dd\lambda\,\frac{1-\mathcal F_\infty(\lambda,g)}{g-\lambda},\qquad
 \mathcal F_\infty=\lim_{\epsilon\to0}\lim_{V\to\infty}\mathcal F .
 \label{s:AOPF}
\end{equation}
This is Eq.~14 of the main text. For a metallic grain,
$\mathcal F=\exp[-(2\pi\epsilon/\Delta)(\lambda_1-\lambda)]$ (Eq.~(33) of Ref.~\cite{S:FyodorovSkvortsovTikhonov2024}), and at ideal
coupling Eq.~\eqref{s:AOPF} and Eq.~\eqref{s:derivatives} give
\begin{equation}
 \A(\epsilon)=\frac12\int_0^{4\pi\epsilon/\Delta}\frac{1-e^{-s}}{s}\,\dd s\simeq\frac{2\pi\epsilon}\Delta\ \ (\epsilon\ll\Delta),\qquad
 \varrho(\Gamma)=\frac{2\pi}{\Delta^2}\,\frac{1-(1+y)\,e^{-y}}{y^2},\quad y=\frac{2\pi\Gamma}\Delta .
 \label{s:grain}
\end{equation}
The density $\varrho$ is normalized to $1/\Delta$ and is Eq.~(34) of
Ref.~\cite{S:FyodorovSkvortsovTikhonov2024} for one channel, with $\Gamma$ defined as in Sec.~S2.2. For this grain
Eqs.~\eqref{s:capped} and~\eqref{s:AOPF} also agree with a direct average over the distribution of $\tau$ in
Eq.~(9) of Ref.~\cite{S:Fyodorov2003}, at $T=1$, $0.6$ and $0.2$.

Equation~\eqref{s:AOPF} holds in any dimension. Its curvature, $\A''=-4\pi\varrho(2\epsilon)$, is the
resonance density derived in Ref.~\cite{S:FyodorovSkvortsovTikhonov2024} for broken time-reversal symmetry at
the band centre, for any coupling of identical channels. The same $\sigma$-model representation was
obtained for all three symmetry classes and arbitrary coupling in Ref.~\cite{S:KurilovOstrovsky2025}, from the
generating function $\langle\ln\det[S^{-1}(E-\ii\epsilon)S(E+\ii\epsilon)]\rangle=-2\A(\epsilon)$, and evaluated there for metallic
grains. Like Eq.~\eqref{s:decomp}, the curvature cannot see the constant of integration, which the
order-parameter function supplies. In the insulator $\mathcal F_\infty=1$ and $\A_0=0$. In the metal $\mathcal F_\infty\neq1$,
and the weight of the $\delta$-function is the spontaneously broken symmetry of Ref.~\cite{S:Zirnbauer1986}
seen through the resonances.

\subsection*{S9.2. The $\sigma$-model on the Bethe lattice}

\textit{Self-consistency.}---Consider the granular unitary $\sigma$-model on a
Bethe lattice with branching number $K$~\cite{S:Efetov1985,S:Efetov1987,S:Zirnbauer1986,S:Zirnbauer1986b}.
For two points $Q,Q'$ of the manifold let $\lambda_1^{\rm rel},\lambda^{\rm rel}$ be the radial coordinates of $Q'$ measured
from $Q$, and
\begin{equation}
 d(Q,Q')=\lambda_1^{\rm rel}-\lambda^{\rm rel}\propto-\mathrm{Str}\,QQ',\qquad d(Q,Q)=0,\qquad d(\Lambda,Q)=\lambda_1-\lambda .
 \label{s:dQQ}
\end{equation}
Neighbouring granules are coupled with the weight $e^{-Jd(Q,Q')}$, with $J$ proportional to the conductance
between granules, and the absorption enters each granule as $e^{-\eta d(\Lambda,Q)}$ with $\eta=2\pi\epsilon/\Delta_{\rm g}$. A
single granule then has the order-parameter function of Eq.~\eqref{s:grain}. Integrating out a branch
with $Q$ held fixed at its root gives
\begin{equation}
 \Phi(Q)=\int\dd Q'\,e^{-Jd(Q,Q')}\,e^{-\eta d(\Lambda,Q')}\,\Phi(Q')^K,\qquad
 \mathcal F(Q)=e^{-\eta d(\Lambda,Q)}\,\Phi(Q)^{K+1} ,
 \label{s:sigmasc}
\end{equation}
the supermatrix form of Eq.~(15) of Ref.~\cite{S:MirlinFyodorov1991}. A function of $\lambda_1$ and $\lambda$ alone
integrates to its value at the origin,
\begin{equation}
 \int\dd Q\,f(\lambda_1,\lambda)=f(1,1)\quad\Longrightarrow\quad \Phi(\Lambda)=\mathcal F(\Lambda)=1\ \ \text{at every }\eta,\qquad
 \Phi\equiv1\ \ \text{solves Eq.~\eqref{s:sigmasc} at }\eta=0 .
 \label{s:susynorm}
\end{equation}
The solution $\Phi\equiv1$ is invariant under the whole non-compact group. It is the solution of the
insulator, where $\mathcal F_\infty=1$ and $\A_0=0$.

\textit{Linearization.}---Near the transition $1-\mathcal F_\infty$ is small at $\lambda_1$ of order one. Writing
$\Phi=1-\psi$ in Eq.~\eqref{s:sigmasc} at $\eta=0$ and using Eq.~\eqref{s:susynorm},
\begin{equation}
 \psi=K\,\mathcal T_J\psi+O(\psi^2),\qquad (\mathcal T_J f)(Q)=\int\dd Q'\,e^{-Jd(Q,Q')}f(Q'),\qquad
 \psi(\Lambda)=0,\qquad 1-\mathcal F_\infty=(K+1)\psi+O(\psi^2) .
 \label{s:sigmalinEq}
\end{equation}
Here $\mathcal T_J$ is the link operator, the convolution with the weight of one link. It commutes with the Laplacian, whose radial part for the unitary class,
\begin{equation}
 \Delta_{\rm rad}=(\lambda_1-\lambda)^2\Big[\partial_{\lambda_1}\frac{\lambda_1^2-1}{(\lambda_1-\lambda)^2}\partial_{\lambda_1}
 +\partial_\lambda\frac{1-\lambda^2}{(\lambda_1-\lambda)^2}\partial_\lambda\Big] ,
 \label{s:Deltarad}
\end{equation}
is the operator of the quasi-one-dimensional transfer-matrix equation. Conjugation by $\lambda_1-\lambda$
separates the variables exactly,
\begin{equation}
 \Delta_{\rm rad}\big[(\lambda_1-\lambda)\,g\big]=(\lambda_1-\lambda)(L_1+L_2)\,g,\qquad
 L_1=\partial_{\lambda_1}(\lambda_1^2-1)\partial_{\lambda_1},\quad L_2=\partial_\lambda(1-\lambda^2)\partial_\lambda ,
 \label{s:conj}
\end{equation}
with $L_1$ the radial Laplacian~\eqref{s:radlap} of the hyperbolic plane. The eigenfunctions are
\begin{equation}
 f_{s,n}=(\lambda_1-\lambda)\,P_{s-1}(\lambda_1)\,P_n(\lambda),\qquad
 \Delta_{\rm rad}f_{s,n}=-\big[s(1-s)+n(n+1)\big]f_{s,n},\qquad
 \mathcal T_Jf_{s,n}=\Upsilon_n(s)\,f_{s,n} ,
 \label{s:sigmaeigen}
\end{equation}
all vanishing at the origin, where the last relation, diagonal action of the invariant operator $\mathcal T_J$, is
assumed. Only $n=0$ enters $\A$, since Eq.~\eqref{s:AOPF} involves $1-\mathcal F$ only through its $\lambda$-integral
with the weight $(g-\lambda)^{-1}$, and
\begin{equation}
 \int_{-1}^1\dd\lambda\,\frac{f_{s,n}(z,\lambda)}{z-\lambda}=2\,\delta_{n0}\,P_{s-1}(z),\qquad
 \int_{-1}^1\dd\lambda\,\frac{(\Delta_{\rm rad}f)(z,\lambda)}{z-\lambda}=L_1\int_{-1}^1\dd\lambda\,\frac{f(z,\lambda)}{z-\lambda} .
 \label{s:projection}
\end{equation}
The second relation follows from Eq.~\eqref{s:conj} and $\int\dd\lambda\,L_2g=0$, and is the origin of $L_1$ in
Eq.~\eqref{s:PzOPF}. The eigenvalue of the link operator in the sector $n=0$, $\Upsilon(s)\equiv\Upsilon_0(s)$, has the properties
\begin{equation}
 \Upsilon(s)=\Upsilon(1-s),\qquad \Upsilon(0)=\Upsilon(1)=1,\qquad
 \Upsilon(\tfrac12+\ii q)=\Upsilon(\tfrac12)\big[1-c_Jq^2+O(q^4)\big],\quad c_J>0 .
 \label{s:muprops}
\end{equation}
The symmetry follows from $P_{s-1}=P_{-s}$. The value at $s=1$ holds because the mean Green function of a
granule takes its unperturbed value at any coupling, so that a link leaves the linear function
$f_{1,0}=\lambda_1-\lambda\propto\mathrm{Str}\,\Lambda Q$ unchanged. This is the counterpart of flux conservation, $m(1)=K$, on the
tree. The behaviour on the line $\mathrm{Re}\,s=\frac12$ is assumed, as for the corresponding eigenvalue of the tight-binding
problem (Sec.~4 of Ref.~\cite{S:MirlinFyodorov1991}, with $\beta=2s$). The function $K\Upsilon(s)$ plays the role of $m(s)$ of the tree:
\begin{equation}
 K\Upsilon_{J_c}(\tfrac12)=1,\qquad
 K\Upsilon_J(\tfrac12+\ii\bar\sigma)=1,\qquad
 \bar\sigma^2\simeq\frac{\ln[K\Upsilon_J(\frac12)]}{c_J}\propto J-J_c,\qquad
 \Upsilon(s)\simeq e^{-s(1-s)/2J}\ \ (J\gg1) ,
 \label{s:sigmathreshold}
\end{equation}
the last form, for strong coupling between granules, being the counterpart of the wire
factor~\eqref{s:Phi}.

\textit{Solution regular at the origin.}---The second Legendre function is logarithmically singular at
$\lambda_1=1$, so in the linear region
\begin{equation}
 1-\mathcal F_\infty(\lambda,\lambda_1)\simeq C\,(\lambda_1-\lambda)\,P_{-\frac12+\ii\bar\sigma}(\lambda_1),\qquad
 \mathcal P_z(z)=C\big(\tfrac14+\bar\sigma^2\big)P_{-\frac12+\ii\bar\sigma}(z),\qquad 1\le\lambda_1,z<z_0 ,
 \label{s:sigmalin}
\end{equation}
where the second form follows from Eqs.~\eqref{s:PzOPF} and~\eqref{s:projection} and is the conical-function
distribution~\eqref{s:conical} of the tree. Positivity of $\mathcal P_z$ ends the linear region before the first
zero $z_0$ of the conical function. At large $\lambda_1$, Eq.~\eqref{s:conicalasymp} gives
\begin{equation}
 1-\mathcal F_\infty\simeq C\,\frac{\sqrt2}{\pi\bar\sigma}\,\lambda_1^{1/2}\sin\big[\bar\sigma(\ln\lambda_1+3\ln2)\big],\qquad
 \ln z_0=\frac\pi{\bar\sigma}-3\ln2+O(\bar\sigma^2) ,
 \label{s:sigmaasym}
\end{equation}
which grows as in Eq.~(60) of Ref.~\cite{S:MirlinFyodorov1991}, and whose node reproduces
$\ln(1/\tau_*)=\ln[(1+z_0)/2]$ of Eq.~\eqref{s:taustar}.

\textit{Matching to the front.}---At large $\lambda_1$ Eq.~\eqref{s:sigmasc} depends on $\ln\lambda_1$ only through
differences, as Eq.~(58) of Ref.~\cite{S:MirlinFyodorov1991}. Its solution there is a front with a leading
edge built from the two linear modes,
\begin{equation}
 \mathcal F_\infty\simeq Y(t),\quad t=\ln\frac{\lambda_1}\Omega,\qquad
 1-Y(t)\simeq A_{\rm f}\,e^{t/2}\sin\big[\bar\sigma(b-t)\big]\quad(t\to-\infty),\qquad
 A_{\rm f}\simeq\frac a{\bar\sigma} ,
 \label{s:front}
\end{equation}
with $a$ and $b$ properties of the nonlinear profile, of order one. The form of $A_{\rm f}$ expresses that the
edge depends smoothly on $J$ and tends at the threshold to the critical edge $a\,e^{t/2}(b-t)$ of a double
root. Equating Eqs.~\eqref{s:sigmaasym} and~\eqref{s:front} in the overlap $1\ll\lambda_1\ll\Omega$, with the first node
selected by positivity,
\begin{equation}
 \bar\sigma\,(\ln\Omega+3\ln2)=\pi-\bar\sigma b,\qquad C\,\frac{\sqrt2}{\pi\bar\sigma}\,\Omega^{1/2}=A_{\rm f}
 \quad\Longrightarrow\quad
 \ln\Omega=\frac\pi{\bar\sigma}-b-3\ln2,\qquad C\simeq\frac{\pi a}{\sqrt2}\,\Omega^{-1/2} .
 \label{s:matching}
\end{equation}
The first relation is Eq.~(69) of Ref.~\cite{S:MirlinFyodorov1991} with $l=1$, as for the
$\sigma$-model~\cite{S:Zirnbauer1986}. In the second the factor $\bar\sigma^{-1}$ of the conical function cancels that of
$A_{\rm f}$.

\textit{The condensate.}---By Eqs.~\eqref{s:AOPF}, \eqref{s:projection} and~\eqref{s:sigmalin},
$\A_0=C\,P_{-\frac12+\ii\bar\sigma}(g)\,[1+O(\Omega^{-1/2})]$. At perfect coupling, $g=1$,
\begin{equation}
 1-\mathcal F_\infty(\lambda,1)=C\,(1-\lambda)\quad\Longrightarrow\quad
 \A_0=\frac12\int_{-1}^1\dd\lambda\,C=C\big[1+O(\Omega^{-1/2})\big] ,
 \label{s:A0sigma}
\end{equation}
the correction coming from the quadratic terms of Eq.~\eqref{s:sigmalinEq}. With Eq.~\eqref{s:matching},
\begin{equation}
 \A_0\simeq\frac{\pi a}{\sqrt2}\,\Omega^{-1/2}=\frac{\pi a}{\sqrt2}\exp\Big[-\frac\pi{2\bar\sigma}+\frac{b+3\ln2}2\Big]
 \sim\exp\big(-\tfrac12\,\mathrm{const}\,|J-J_c|^{-1/2}\big) ,
 \label{s:A0Bethe}
\end{equation}
with the same form when the energy is the control parameter~\cite{S:MirlinFyodorov1991,S:EversMirlin2008}.
In terms of escape, Eqs.~\eqref{s:capped} and~\eqref{s:sigmalin}, with $L_1h=0$ and $(z^2-1)h'=-1$ from
Eq.~\eqref{s:hdef}, give
\begin{equation}
 \A_0=\int_1^\infty\dd z\,\mathcal P_z\,h
 =C\int_1^{z_0}\dd z\,\big(-L_1P_{-\frac12+\ii\bar\sigma}\big)\,h+O(\Omega^{-1})
 =C\Big[1+\frac{\sqrt2}\pi\,z_0^{-1/2}\Big]+O(\Omega^{-1}),\qquad
 \A_0=\frac{2\pi\,p(0)}{1+4\bar\sigma^2} .
 \label{s:A0escape}
\end{equation}
In the first relation the term $C$ comes from escapes of order one, $z=O(1)$, and the typical
configurations, $z\sim\Omega$ or $\tau\sim1/\Omega$, contribute $O(\Omega^{-1})$. The second relation uses
$p(0)=(2/\pi)\mathcal P_z(1)=(2/\pi)C(\frac14+\bar\sigma^2)$ from Eq.~\eqref{s:p0density} and is the relation~\eqref{s:A0p0} of
the tree. Equation~\eqref{s:A0Bethe} is the counterpart of Eq.~\eqref{s:A0scaling}. The
identity~\eqref{s:conj} and the regular solution~\eqref{s:sigmalin} are exact. The diagonal
action~\eqref{s:sigmaeigen}, the behaviour~\eqref{s:muprops} of $\Upsilon$ on the line $\mathrm{Re}\,s=\frac12$ and the form of the
edge~\eqref{s:front} are the inputs. The result holds at leading exponential accuracy, and the absence of a
power of $\bar\sigma$ in front rests on the assumed form of $A_{\rm f}$.

\textit{Comparisons.}---The diffusion constant~\cite{S:MirlinFyodorov1991,S:EversMirlin2008}, the typical
escape and the moments of the local density of states~\cite{S:MirlinFyodorov1994,S:EversMirlin2008} obey
\begin{equation}
 D\propto\Omega^{-1}\ln^3\Omega,\qquad \tau_{\rm typ}\sim\Omega^{-1},\qquad
 \langle v^q\rangle\propto\Omega^{-\Delta_q},\quad \Delta_q=\tfrac12-\big|q-\tfrac12\big|=\min(q,1-q) .
 \label{s:Bethecomp}
\end{equation}
Hence $\A_0\sim D^{1/2}$ up to logarithmic factors, while $\tau_{\rm typ}$ vanishes like $D$. The form of $\Delta_q$ is the
extreme multifractal form assumed for the tree in Sec.~S10.2, and Eq.~\eqref{s:finited} with $\xi^d$ replaced by
$\Omega$ gives $\A_0\propto\Omega^{-\Delta_{1/2}}=\Omega^{-1/2}$, in agreement with Eq.~\eqref{s:A0Bethe}. At the transition itself the
absorption cuts off the linear region at $\lambda_1\sim\Delta_{\rm g}/\epsilon$, and the same matching gives $\A(\epsilon)\sim\epsilon^{1/2}$ up to
logarithmic factors, as on the tree (Sec.~S7.2).

\subsection*{S9.3. The diffusive limit and a wide contact}

A wide contact probes the stiffness of the metallic phase.
We first express the condensate weight as the response to a finite
rotation of the $\sigma$-model field. We then evaluate this response
in the diffusive regime.

For a contact with $M$ channels let $S$ denote the reflection matrix after taking the
infinite-volume limit and then removing absorption. The eigenvalues $T_j$ of
$I_M-S^\dagger S$ measure the fraction of incident flux escaping to infinity in the
corresponding incident eigenchannels. The multichannel condensate weight and the
mean dimensionless conductance $g$ obey
\begin{equation}
 \A_0=-\frac12\left\langle\sum_{j=1}^M\ln(1-T_j)\right\rangle,
 \qquad g=\left\langle\sum_{j=1}^M T_j\right\rangle.
 \label{s:multiA}
\end{equation}
Introduce the generating function of the transmission eigenvalues
\begin{equation}
 \mathcal W(\theta)=-\left\langle\sum_{j=1}^M
 \ln\!\left(1-T_j\sin^2\frac{\theta}{2}\right)\right\rangle,
 \qquad 0\le\theta<\pi .
 \label{s:twistgen}
\end{equation}
Expansion at small $\theta$ gives $\mathcal W(\theta)=g\theta^2/4+O(\theta^4)$.
At the opposite end of the interval the logarithm approaches $\ln(1-T_j)$.
Thus Eq.~\eqref{s:multiA} gives two exact identities,
\begin{equation}
 g=2\mathcal W''(0),\qquad
 \A_0=\tfrac12\mathcal W(\pi^-).
 \label{s:twistlimits}
\end{equation}
Conductance measures the curvature at zero twist. The condensate
weight measures half the free-energy cost of a twist through $\pi$.

In the diffusive $\sigma$-model the source $\theta$ rotates the field
at the contact relative to its value in a distant reservoir.
For the strip geometry this construction is given explicitly in
Eqs.~(48)--(52) of Ref.~\cite{S:Schuessler2010}.
For a spreading contact we take the outer reservoir to infinity in $d>2$.
We assume $1\ll g\ll M$ and negligible interface resistance.
At the saddle point the field follows the shortest compact rotation
between the two boundary values. In the retarded--advanced sector it has the form
\begin{equation}
 Q(\mathbf r)=
 \begin{pmatrix}
 \cos\vartheta(\mathbf r)&\sin\vartheta(\mathbf r)\\
 \sin\vartheta(\mathbf r)&-\cos\vartheta(\mathbf r)
 \end{pmatrix},
 \qquad
 \vartheta|_{\rm contact}=\theta,\qquad \vartheta|_{\infty}=0 .
 \label{s:twistQ}
\end{equation}
Since $\mathrm{tr}_{\rm RA}(\nabla Q)^2=2|\nabla\vartheta|^2$,
the gradient action reduces to
\begin{equation}
 \mathcal W(\theta)\simeq\frac14\int\dd^d r\,
 \sigma_{\rm dc}(\mathbf r)|\nabla\vartheta|^2,\qquad
 \nabla\cdot(\sigma_{\rm dc}\nabla\vartheta)=0 .
 \label{s:twistaction}
\end{equation}
Here $\sigma_{\rm dc}$ is expressed in conductance-quantum units.
The prefactor agrees with the small-angle normalization in
Eq.~\eqref{s:twistlimits}. Insulating surfaces carry no normal current.

The saddle-point equation is the classical conduction equation.
Write $\vartheta(\mathbf r)=\theta u(\mathbf r)$, where $u$ is the
electric potential for a unit voltage drop. Integration by parts gives
\begin{equation}
 \int\dd^d r\,\sigma_{\rm dc}|\nabla u|^2
 =\int_{\rm contact}\dd S\,\sigma_{\rm dc}\partial_n u
 =g_{\rm cl}.
 \label{s:twistcurrent}
\end{equation}
The normal points out of the metal. The surface integral is the current
entering the metal at unit voltage, equal to the classical conductance
$g_{\rm cl}\simeq g$. Thus the geometry enters only through $g$.
Taking $\theta\to\pi^-$ in the leading saddle-point result yields
\begin{equation}
 \mathcal W(\theta)\simeq\frac{g\theta^2}{4},\qquad
 \A_0\simeq\frac{\pi^2}{8}g .
 \label{s:twistresult}
\end{equation}
The essential step is that the quadratic dependence persists all the
way to $\pi$ at this order. The curvature at zero alone would not
determine $\A_0$. For the Dorokhov distribution of transmission eigenvalues,
$\rho_T(T)\simeq g/[2T\sqrt{1-T}]$, which holds to leading order for a good
diffusive conductor independently of its shape~\cite{S:Nazarov1994},
the quadratic form is in fact exact. Inserting $\rho_T$ into
Eq.~\eqref{s:twistgen} and using
\begin{equation}
 \int_0^1\frac{\dd T}{2T\sqrt{1-T}}\,\ln\!\big(1-T\sin^2\varphi\big)=-\varphi^2,
 \qquad 0\le\varphi\le\tfrac\pi2,
 \label{s:arcsinidentity}
\end{equation}
gives $\mathcal W(\theta)=g\theta^2/4$ for every $0\le\theta<\pi$, so that
the transmission eigenvalues and the saddle point give the same
condensate weight. Section~S10.2 discusses the crossover to a point contact.

\section*{S10. Finite dimension and experiment}

\subsection*{S10.1. The conjecture}

The construction rests on the sum rule~\eqref{s:sumrule}, which holds for any system
coupled to a lead with a finite number of channels (with $\ln|\det S|$ in place of $\ln|r|$), and on
the order of limits that defines the spontaneous breakdown of unitarity~\cite{S:Fyodorov2003}. It
does not rely on the tree. We therefore conjecture that the Anderson transition in finite dimension restructures the
resonances in the same way: the width-weighted density of resonances develops a $\delta$-function
at zero width in the metal, and its weight $\A_0$ vanishes at the transition.
In the metal the poles approaching the real axis carry a finite
total width $\A_0/\pi$ per unit energy. Here
$\A_0=-\langle\ln|\det S(E+\ii\epsilon)|\rangle$ in the limit
$\epsilon\to0$ taken after the infinite-volume limit.
In an ergodic sample we expect typical widths in the
collapsing layer to be of order the level spacing.
The broad resonances that remain are controlled by the return of the wave to the contact.
For a contact with one or a few channels they belong to states in its vicinity, with a
density falling off as $\Gamma^{-2}$. The diffusive tail $\Gamma^{-3/2}$ of quasi-one-dimensional samples
appears only for contacts with many
channels~\cite{S:FyodorovSkvortsovTikhonov2024}, cf.\ Refs.~\cite{S:BorgonoviGuarneriShepelyansky1991,S:KurilovOstrovsky2025}.
The law $\Gamma^{-3/2}$ of the tree at the threshold, Sec.~S7.2, shares the exponent but not the
physics: there the merged root $\frac12$ makes the hyperbolic distance of the reflection amplitude,
$d\simeq\ln(4/\tau)$ (Eq.~\eqref{s:x}), perform an unbiased random walk, since writing its density as $e^{-d/2}f(d)$ one
generation multiplies $e^{\ii qd}$ by $m(\frac12+\ii q)\simeq1-(2\gamma L_c+j_2)q^2$ by Eq.~\eqref{s:curvature}. The diffusing variable is
the logarithm of the escape amplitude of a single channel, not the position of the particle, and
off the threshold the walk acquires a drift that moves the exponent to $-1-\beta_*$.

In the insulator the narrow resonances pile up towards the real axis, with a density close to
the one-dimensional $\Gamma^{-1}$, as found
numerically~\cite{S:TerraneoGuarneri2000,S:KottosWeiss2002,S:WeissMendezBermudezKottos2006,S:Kottos2005},
but no width condenses at zero. At the transition the weight of the $\delta$-function vanishes: it is
an order parameter of the Anderson transition defined entirely in terms of resonances.

In the language of the supersymmetric $\sigma$-model the weight $\A_0$ is given by the order-parameter
function at the contact, Eq.~14 of the main text (Sec.~S9).
 Near the mobility edge of open three-dimensional samples the
distribution of decay rates has been studied by the self-consistent theory of
localization~\cite{S:SkipetrovVanTiggelen2006} and
numerically~\cite{S:KottosWeiss2002,S:WeissMendezBermudezKottos2006}.

\subsection*{S10.2. How the weight vanishes at a point contact}

For a contact with a single channel the bottleneck is the escape from the contact out
to the correlation length $\xi$. Beyond $\xi$ the medium is a metal, and the remaining resistance is
of the order of the inverse critical conductance. In the metal the normalized local density of states $v$
at the contact (Eq.~\eqref{s:LDOS}), at $\epsilon\to0$ after $V\to\infty$, is that of the critical system smoothed over the level
spacing of a correlation volume, $\epsilon_\xi\sim1/(\nu_0\xi^d)$ with $\nu_0$ the density of states per unit
volume, the counterpart of the scale $\Gamma_g\sim1/N_\xi$ of Eq.~\eqref{s:resscaling}. Its moments are multifractal:
\begin{equation}
 \langle v^q\rangle\propto\xi^{-\Delta_q},\qquad
 \Delta_q=\Delta_{1-q},
 \label{s:mf}
\end{equation}
with $\xi$ in units of the mean free path~\cite{S:MFME2006}. Assuming that $v$ takes the value $v\sim\xi^{d-\alpha}$ with probability $\xi^{f(\alpha)-d}$, the moment is dominated by the exponent $\alpha_q=d+\dd\Delta_q/\dd q$ at which $f'(\alpha_q)=q$. The symmetry gives
$\alpha_{1/2}=d$, i.e.\ $v\simeq1$, exactly at $q=\frac12$, and the probability of $v\simeq1$ scales as $\xi^{-\Delta_{1/2}}$. By
Eq.~\eqref{s:LDOS}, $\tau\simeq4v/(1+u^2)$ for $v\ll1$ and $\tau\le4/v$ for $v\gg1$: the probability of no return
is bounded, and it is of order one only where both $v$ and the reactive part $u$ are of order one.
We assume that, at $v\simeq1$, a value of $u$ of order one carries no further power of $\xi$, and that
the joint distribution of $u$ and $v$ develops no singular scale near the matched point
$(u,v)=(0,1)$, where $-\ln(1-\tau)\propto-\ln[u^2+(v-1)^2]$ is integrable. The same assumption at typical
small $v$ gives the typical value. Then $\A_0$ and $\frac12\langle\tau\rangle$ carry the same power of $\xi$, even if
not the same prefactor. Under the same regularity
assumption, $p(0)$ probes the matched point $(u,v)=(0,1)$
and is expected to have the same leading critical power
$\xi^{-\Delta_{1/2}}$. For $q<\frac12$ the moment $\langle\tau^q\rangle$ is set by typical small $v$, as
$\langle v^q\rangle$. For $q\ge\frac12$ the dominant exponent $\alpha_q<d$ would require $v>1$, where $\tau$ decreases again, and the
moment is pinned at $v\simeq1$. Hence, with the correlation length of the metal diverging at the transition as
$\xi\propto(W_c-W)^{-\nu}$,
\begin{equation}
 \langle\tau^q\rangle\propto\xi^{-\Delta_{\min(q,1/2)}},\qquad
 \A_0\propto(W_c-W)^{\nu\Delta_{1/2}},\qquad
 \tau_{\rm typ}\propto(W_c-W)^{\nu(\alpha_0-d)},
 \label{s:finited}
\end{equation}
with $\Delta_q$ the anomalous dimensions, $\alpha_0$ the position of the maximum of the singularity
spectrum and $\nu$ the correlation-length exponent. Here $\ln\tau_{\rm typ}\simeq\langle\ln v\rangle$ (Eq.~\eqref{s:typ}). On the tree, where the anomalous dimensions in units of
$\ln N_\xi$ take the extreme form $\Delta_q=\min(q,1-q)$, Eq.~\eqref{s:finited} reproduces
$\A_0\propto N_\xi^{-1/2}$, Eq.~\eqref{s:A0scaling}, and the threshold moments~\eqref{s:delaymoments}.

The weight of the $\delta$-function at a point contact is therefore not controlled by the conductivity exponent
$s=\nu(d-2)$, which describes a contact much wider than $\xi$. For a point contact a naive
estimate that adds the resistances of the scales between the contact and $\xi$ gives only a
logarithm of $\xi$. The power law is a consequence of the multifractality at the contact. The
same mechanism is known for the conductance $T$ between two interior point contacts at
distance $r$ at the quantum Hall transition: $\langle T^q\rangle\propto r^{-X(q)}$ with $X(q)=X_tq(1-q)$ for $q<\frac12$
and $X(q)=X_t/4$ for $q\ge\frac12$, the moments with $q\ge\frac12$ being controlled by the probability of
nearly perfect transmission because $T\le1$~\cite{S:JanssenMetzlerZirnbauer1999}. Our $\tau\le1$ plays
the role of $T$, and the parabolic form corresponds to $\Delta_q\simeq(\alpha_0-d)\,q(1-q)$ for each of the two
contacts. For the three-dimensional orthogonal class, $\nu\simeq1.57$~\cite{S:SlevinOhtsuki2014} and
$\alpha_0\simeq4.05$~\cite{S:RodriguezVasquezSlevinRomer2011} give $\nu(\alpha_0-d)\simeq1.65$, close to $s=\nu$ by the
accident $\alpha_0-d\simeq d-2$, while the parabolic estimate $\Delta_{1/2}\simeq(\alpha_0-d)/4$ gives
$\nu\Delta_{1/2}\simeq0.4$.

At the mobility edge itself, with $\epsilon$ in place of $\epsilon_\xi$, the same argument gives
$\A(\epsilon)\propto\epsilon^{\Delta_{1/2}/d}$ and $\tau_{\rm typ}\propto\epsilon^{(\alpha_0-d)/d}$, i.e.\ about $\epsilon^{0.09}$ and $\epsilon^{0.35}$ in three
dimensions. At a single-channel contact the mean and the typical probability of no return thus
vanish with different exponents, both at the transition and on approaching it from the metal,
which would not happen without multifractality. Since the typical exponent is close to $s$ in
three dimensions, it is the mean logarithmic reflection loss $\A_0$ that distinguishes
control by the multifractality of the contact from control by the conductivity.
\paragraph{Crossover to a wide contact.}
Section~S9.3 relates the condensate weight $\A_0$ to the conductance $g$
through a boundary twist. For a good diffusive conductor ($1\ll g\ll M$) with
negligible interface resistance, Eq.~\eqref{s:multiA} with the Dorokhov density
and Eq.~\eqref{s:arcsinidentity} at $\varphi=\pi/2$ give the same coefficient directly
from the transmission eigenvalues,
\begin{equation}
 \A_0\simeq-\frac{g}{4}\int_0^1\frac{\ln(1-T)}{T\sqrt{1-T}}\,\dd T
 =\frac{\pi^2}{8}g.
 \label{s:widecontact}
\end{equation}
The logarithmic singularity at $T=1$ is integrable with this density.
The relation is a diffusive prediction rather than an identity for an arbitrary contact.

For a contact of linear size $a\gg\xi$ feeding an infinite metal in Euclidean dimension
$d>2$, the current spreads through shells with area proportional to $R^{d-1}$.
The spreading resistance therefore scales as
\[
 \mathcal R_{\mathrm{spread}}\propto
 \frac{1}{\sigma_{\mathrm{dc}}}\int_a^\infty\frac{\dd R}{R^{d-1}}
 \propto(\sigma_{\mathrm{dc}}a^{d-2})^{-1}.
\]
Here $\sigma_{\mathrm{dc}}\propto(W_c-W)^s$ is the bulk conductivity.
Most of the resistance comes from distances of order $a$. When $a\gg\xi$ these
scales are already diffusive. Equation~\eqref{s:widecontact} and the spreading
resistance thus predict $\A_0\propto\sigma_{\mathrm{dc}}a^{d-2}$ in this regime.
When $a\ll\xi$ the contact instead probes critical fluctuations on the scales
between $a$ and $\xi$. For a fixed finite contact we expect the point-contact
exponent $\nu\Delta_{1/2}$ of Eq.~\eqref{s:finited} to take over as $W\to W_c$ (for the same local
critical geometry and subject to the regularity assumptions above). Varying the contact size should expose the crossover
at $\xi\sim a$. The broad-resonance density also changes with the contact from the
$\Gamma^{-2}$ tail for few perfectly transmitting channels to a diffusive
intermediate asymptotics for many channels (Sec.~S10.1).

The Bethe lattice has no direct analogue of the Euclidean spreading-resistance
law. As a reference case, $M$ independent contacts to disjoint scalar trees have
$\A_0^{(M)}=M\A_0^{(1)}$ exactly. The expected number of branches with escape
probability of order unity scales as $M N_\xi^{-1/2}$ near the threshold by Eq.~\eqref{s:rareprob}, so that
collective escape becomes common when $M$ exceeds $N_\xi^{1/2}$ to leading power.
This changes the fluctuations of the total loss but not its mean critical
exponent at fixed $M$. A more substantial test of collective transport would use
multichannel disordered wires and random unitary vertices with mode mixing.
The reflection matrix would then replace the scalar amplitude in the recursion.
Whether its escape eigenvalues approach the diffusive distribution in a suitable
large-channel limit is an open question.

\subsection*{S10.3. Tests}

The predictions can be tested numerically with effective non-Hermitian Hamiltonians
$H-\ii VV^\dagger$ of finite rank attached to Anderson samples of growing
size~\cite{S:FyodorovSommers1997,S:KottosWeiss2002,S:WeissMendezBermudezKottos2006}, by following the
total width of the narrow resonances in units of their spacing, the density of the broad ones,
and the probability of no return at decreasing $\epsilon$. A point-contact test at $L\gg\xi$ near $W_c$ is
costly, and it has not been done here.

In wave experiments absorption is never absent, but the order of limits of the spontaneous
breakdown is realized whenever the sample is larger than the absorption length, and further
absorption can be added exactly afterwards: multiplying the measured reflection signal in the
time domain by $e^{-\epsilon t}$ shifts it to the energy $E+\ii\epsilon$. A single antenna thus gives $\A(\epsilon)$ above the
intrinsic absorption and its slope $\A'(\epsilon)=\langle\partial_E\arg r(E+\ii\epsilon)\rangle$, the mean phase delay. By
Eq.~\eqref{s:narrow} their combination $[\A(\epsilon)-\epsilon\A'(\epsilon)]/\pi$
is the total width per unit energy below $2\epsilon$ in the thermodynamic
limit. It bounds $\A_0/\pi$ from above for every $\epsilon>0$. The poles
themselves can be extracted from the same reflection spectrum by harmonic
inversion~\cite{S:KuhlHoehmannMainStoeckmann2008}, and the reflection amplitude of a single antenna,
or its normalized impedance~\cite{S:HemmadyEtAl2005,S:FyodorovSavin2004}, gives the local density of
states $v$ of Eq.~\eqref{s:LDOS} directly. A non-ideal coupling of the antenna enters through the
composition rule~\eqref{s:contact}, and changes $\A_0$ but not its vanishing at the transition. In three-dimensional elastic networks Anderson
localization of ultrasound and the multifractality of the wave field near the mobility edge have
been observed~\cite{S:HuEtAl2008,S:FaezEtAl2009}, and the frequency tunes the system through the
transition. A point transducer used as source and receiver measures $r$.
Such a measurement gives multifractal exponents without spatial imaging. The moments of
the local density of states $v$, from the impedance, give $\Delta_q$. Those of the probability of
no return give $\Delta_{\min(q,1/2)}$, with $\A_0$ fixing $\Delta_{1/2}$ and $\tau_{\rm typ}$ fixing $\alpha_0-d$. At the
mobility edge the absorption takes the place of the correlation length,
$\A(\epsilon)\propto\epsilon^{\Delta_{1/2}/d}$. Varying the width of the contact could expose the crossover to the
conductivity exponent at $\xi\sim a$ (Sec.~S10.2). So far multifractality at the Anderson
transition has been seen mainly in spatial maps of the wave
intensity~\cite{S:FaezEtAl2009} and of the local density of
states~\cite{S:RichardellaEtAl2010}. 
Microwave networks of coaxial cables realize quantum
graphs~\cite{S:HulEtAl2004}. A tree of cables can reproduce
the branching geometry at finite depth. The exponential growth
in the number of wires and the intrinsic attenuation limit
the depths accessible to measurements of the return signal.
\section*{S11. Boundary conditions and the singular-continuous scenario}

\subsection*{S11.1. Two ways of selecting the critical state}

Arenz and Zirnbauer~\cite{S:ArenzZirnbauer2026} distinguish two orders of limits in their study of
the one-orbital Wegner model in high dimension, treated within the Abou-Chacra--Thouless--Anderson
(AAT) self-consistency (their Sec.~XII.B). The common observable is the second moment of the
local Green function, $K_\epsilon=\langle|G(E+\ii\epsilon)|^2\rangle$, which grows as $\epsilon^{-1}$ for a pure-point local spectrum.

In the first protocol a uniform bulk absorption $\epsilon$ is kept fixed while the volume goes to
infinity. The regulator then selects a single state, the centre of the orbit of the broken
symmetry, and at criticality $K_\epsilon$ is of order $\epsilon^{-1}$. This is the order of limits of the
spontaneous breakdown of unitarity used throughout this work, and Sec.~S11.2 derives the same
scaling independently for the metric tree.

In the second protocol a weakly absorbing boundary sets the weights of a family of critical
``extremal'' states, while $\epsilon$ only cuts off the noncompact fluctuations. The extremal states are
obtained from the metallic state by a boost whose rapidity diverges on approaching the transition,
and the boundary absorption $\gamma_{\rm b}$ (our notation, to avoid confusion with the Lyapunov
exponent $\gamma$ of the wires) tends to zero together with the boost, at a fixed product $\kappa$ (their
Eq.~(208)). The resulting mixture gives $K_\epsilon\sim\epsilon^{-1/2}$ for $\kappa\epsilon\ll w_T$, with $w_T$ the hopping
scale, and a $t^{-1/2}$ regime of the energy-projected return probability (their Eqs.~(214)
and~(219)). At fixed $\kappa$ the authors describe an irregular absolutely continuous regime. Their
singular-continuous interpretation concerns the subsequent limit $\kappa\to\infty$ after $\epsilon\to0$ (their
Sec.~XII.A), and reversing these limits leads back to the first protocol. The mixture is uniform
in angle, so an isotropic distribution of the reflection amplitude, as on our tree, does not by
itself distinguish the two prescriptions.

Near the transition the two descriptions agree. In both, the linearized instability sets in at
the bottom of the hyperbolic spectrum, and on the metallic side the oscillating profile of
Ref.~\cite{S:ArenzZirnbauer2026} has the same phase shift as the large-distance form of
Eq.~\eqref{s:shape}. At leading exponential accuracy:
\begin{center}
\renewcommand{\arraystretch}{1.25}
\begin{tabular}{ll}
\hline\hline
Ref.~\cite{S:ArenzZirnbauer2026} & this work\\
\hline
spectral parameter $\lambda$, critical point $\lambda=0$ & $\beta=\frac12+\ii q$, threshold $q=0$\\
$\lambda_*\propto(w_c-w)^{1/2}$ & $\sigma\propto(L_c-L)^{1/2}$, Eq.~\eqref{s:sigma}\\
$\Lambda\simeq\pi/|\lambda_*|$ & $\ln(1/\tau_*)\simeq\pi/\sigma$, Eq.~\eqref{s:taustar}\\
$C\sim e^{-\pi/(2|\lambda_*|)}$ & $\mathrm{Prob}(\tau>x)\sim e^{-\pi/(2\sigma)}$, Eq.~\eqref{s:rareprob}\\
\hline\hline
\end{tabular}
\end{center}
Two scales enter the last two rows. The amplitude $C$ of Ref.~\cite{S:ArenzZirnbauer2026}
corresponds on the tree to the probability of an escape of order one, which has the same leading
exponential dependence as the condensate weight $\A_0$ (Eq.~\eqref{s:A0scaling}). The typical
escape scale $\tau_*$ is parametrically smaller. Their correlation volume $C^{-1}$ (following their
Eq.~(183)) therefore corresponds to $N_\xi^{1/2}$ in our notation, with $N_\xi=1/\tau_*$
(Eq.~\eqref{s:taustar}). The coordinate that labels the extremal states is not a branch loss, and
identifying its distribution with a distribution of physical losses would require a separate
microscopic argument.

\subsection*{S11.2. Critical return with uniform bulk absorption}

Fix $L=L_c$ and observe the wave at a point $x_0$ inside a bulk wire. We first truncate the
branches on either side at depth $n$, close them by lossless mirrors, and denote the local second
moment of Eq.~\eqref{s:Keps} on this tree by $K_{\epsilon,n}$. The argument uses the zero-loss Wigner
delay to bound the loss at finite $\epsilon$, so that no expansion in the loss is needed inside the
average.

A passive branch cannot lose more than its delay allows. Its reflection amplitude is an analytic
map of the upper half-plane into the unit disc, unimodular on the real axis, and by the
Schwarz--Pick inequality such a map cannot increase hyperbolic distances. Comparing the amplitude
at $E+\ii\epsilon$ with its value at the real energy, where the loss vanishes and the phase advances at
the rate $t=\partial_E\arg r(E)$, gives
\begin{equation}
 \tau^{(n)}(E,\epsilon)=1-|r^{(n)}(E+\ii\epsilon)|^2\le2\epsilon\,t^{(n)}(E)
 \label{s:passivitydelay}
\end{equation}
at every depth and every $\epsilon$, not only to leading order in $\epsilon$.

The rest follows from typical branches. Put $U_n=(\tau_L^{(n)}+\tau_R^{(n)})/(2\epsilon)$. By
Eqs.~\eqref{s:passivitydelay} and~\eqref{s:criticaldelaybound}, the moments $\langle U_n^q\rangle$ are bounded
uniformly in depth for $\frac13<q<\frac12$. In Eq.~\eqref{s:Keps}, which holds at every depth by the
phase symmetries on the two sides of the cut (Sec.~S3.2), the numerator is at least one and the
denominator at most $\tau_L+\tau_R$. Jensen's inequality, $\langle U^{-1}\rangle\ge\langle U^q\rangle^{-1/q}$, then bounds $\epsilon K_{\epsilon,n}$
from below by a constant independent of $n$. At fixed $\epsilon$ the branch amplitudes converge as
$n\to\infty$ independently of the termination (Sec.~S3.1), and the bound on the positive moment carries
over to the infinite tree. A matching upper bound comes from the wire through the cut. One of its
two segments has length at least $L_c/2$, and the absorption along this segment alone, by
Eq.~\eqref{s:zSDEabs}, bounds the mean of $1/\tau$ for that side by a quantity of order $1/\epsilon$. Together,
\begin{equation}
 0<\liminf_{\epsilon\downarrow0}\epsilon K_\epsilon\le\limsup_{\epsilon\downarrow0}\epsilon K_\epsilon<\infty .
 \label{s:Kcriticalbound}
\end{equation}
The leading power at the critical point is thus $\epsilon^{-1}$, as in the first protocol of
Ref.~\cite{S:ArenzZirnbauer2026}, and $\epsilon^{-1/2}$ cannot be the leading law at $L_c$ in this order of
limits. The bounds do not fix the prefactor or exclude subleading terms, and they concern the
local return, not the whole spectral measure.

Why then can $\A(\epsilon)$ vary as $\sqrt\epsilon$ (Sec.~S7.2)? The mean logarithmic loss is dominated by
rare branches with an escape of order one. The return, in contrast, is enhanced when both branches
reflect almost perfectly, and the bound on $\langle U^q\rangle$ guarantees that such pairs occur with
nonvanishing probability. The two quantities are controlled by opposite ends of the distribution
of $\tau$.

Population data on the conducting side are consistent with this (COE, $K=2$, Sec.~S13). Along
paths with $L<L_c$ on which the absorption per wire is tied to the median escape at zero
absorption, $\alpha=u\,\tau_{\rm med}$, the combination $\epsilon\langle1/(\tau_L+\tau_R)\rangle$ hardly changes between
$\gamma L=0.20$ and $0.25$ at fixed $u=0.1$, $1$, $10$, whereas $\epsilon^{1/2}\langle1/(\tau_L+\tau_R)\rangle$ changes by a factor
of about three. This is a numerical observation away from the critical point.
Equation~\eqref{s:Kcriticalbound} applies at $L=L_c$ and asserts nothing uniform as $L$ approaches
$L_c$.

\subsection*{S11.3. When can the boundary matter?}

The order of limits of Sec.~S11.2 erases the boundary before the absorption is removed. At $L_c$
the mirror bound also holds if $\epsilon$ decreases with depth, however rapidly. The boundary can matter
only if the leaves allow escape while the bulk absorption vanishes. Then $|r^{(n)}(E)|$ can be
smaller than one at zero bulk loss, and the passivity bound~\eqref{s:passivitydelay} no longer
applies. At fixed positive bulk loss such leaves still give the same infinite tree.

A finite tree of depth $n$ has two scales: its level spacing, of order $K^{-n}$, and the inverse of
the time $nL/v_g$ that a signal needs to reach the leaves. Between them many levels are unresolved
while ballistic attenuation alone is weak. Disorder still suppresses the boundary response, which
at $L_c$ falls typically as $n^{-3}$ (Eq.~\eqref{s:Bramson}), and a finite fraction of the vertices of
a Cayley tree lie near its boundary~\cite{S:MillerDerrida1994,S:TikhonovMirlin2016,S:SonnerTikhonovMirlin2017}.
In finite-depth runs (Sec.~S13), $\alpha K_\epsilon$ on closed trees approaches a constant, and the
logarithmic slope of $K_\epsilon$ at $\alpha=10^{-4}$ is close to $-1$ for mirror leaves and between $-0.97$ and
$-0.96$ for absorbing ones. At fixed depth, escape through the leaves eventually cuts off the
growth of the return.

This window does not implement the second protocol of Ref.~\cite{S:ArenzZirnbauer2026}. There the
boundary controls a collective degree of freedom, under the condition $\epsilon V\ll\gamma_{\rm b}w_T$ for a
volume $V$ (their Sec.~XII.B), and the bulk cutoff and the preparation of the state have to be
varied separately. Whether suitably prepared terminations of the metric tree would generate their
mixture is not settled by the scalar leaf loads used here. For the Wegner model itself the local
Green functions along a path are correlated, while the independent steps used in
Eq.~\eqref{s:depthmoment} are specific to our circular vertices, so extending the bound of
Sec.~S11.2 would require separate control of the fractional moments.

Energy-projected returns need care as well. A window that shrinks with $\epsilon$ loses spectral weight,
which could be mistaken for a decay of the return. For a finite sample the Lorentzian-smoothed
return in a window splits exactly into the diagonal sum $\sum_j|\psi_j(x)|^4$ over the levels in the
window and the contribution of close pairs of levels, and both have to be followed with the same
normalization of the window.

The situation resembles the metastate of spin
glasses~\cite{S:AizenmanWehr1990,S:NewmanStein1996,S:Read2014}: an average over states selected by
different boundaries can retain information that is lost when a bulk field selects a single
state. For the metric tree, uniform bulk absorption selects a unique local response and gives the
bounds~\eqref{s:Kcriticalbound}. A square-root regime in a separately prepared boundary ensemble
remains possible, but it would concern a different limiting experiment.

\section*{S12. Large branching number}

These results are not used in the main text. At large $K$ the threshold moves to long wires,
$\gamma L_c=2\ln K+2\ln J(\frac12)$ for white noise (Eq.~\eqref{s:Lc}). For a high-energy white-noise wire $\ln W_{\rm w}$ is Gaussian with mean $-2\gamma L$ and variance
$4\gamma L$ (Eq.~\eqref{s:Phi}). At the threshold of a large-$K$ tree this variance, $8\ln K$, is much larger than the spread
of $\ln W_c$ at the vertex, and the linearized recursion is, to leading order, the directed polymer
on a tree with Gaussian disorder~\cite{S:DerridaSpohn1988}. The vertex adds the shift $\ln J(\frac12)$
and the curvature $j_2$ of Eq.~\eqref{s:curvature} at relative order $1/\ln K$. With $2\gamma L_c+j_2=4\ln K[1+O(1/\ln K)]$, Eqs.~\eqref{s:sigma},
\eqref{s:betastar} and~\eqref{s:taustar} give
\begin{equation}
 \sigma\simeq\Big[\frac{\gamma(L_c-L)}{8\ln K}\Big]^{1/2},\qquad
 \tfrac12-\beta_*\simeq\Big[\frac{\gamma(L-L_c)}{8\ln K}\Big]^{1/2},\qquad
 \ln\frac1{\tau_*}\simeq\pi\Big[\frac{8\ln K}{\gamma(L_c-L)}\Big]^{1/2}-4\ln2 .
 \label{s:largeK}
\end{equation}
At the threshold a wire is long compared with the localization length, its weight is
typically $W_{\rm w}\sim K^{-4}$, and the typical delay of a branch is that of its first wire. The
localized states at the threshold are then single-wire states, and the jump of the inverse
participation ratio tends to its one-dimensional value, $\langle P_2\rangle_c=\langle P_2\rangle_{\rm 1D}[1+O(1/\ln K)]$, with
$\kappa$ suppressed at least as $1/\ln K$. This is the counterpart of the tight-binding result that
at large connectivity the states at the threshold are localized essentially on a single
site~\cite{S:MirlinFyodorov1997,S:HerreKarcherTikhonovMirlin2023}. The correlation volume behaves
differently: in the tight-binding model $\ln N_\xi\simeq\pi(4/3)^{1/2}\ln m\,|\delta|^{-1/2}$, with $\delta$ the
relative distance to the threshold~\cite{S:MirlinFyodorov1997}, while here, with $\delta=(L_c-L)/L_c$,
$\ln(1/\tau_*)\simeq2\pi\,\delta^{-1/2}$ with no factor $\ln K$, because the same wire sets both the distance to the
threshold, $\ln m(\frac12)\simeq\delta\ln K$, and the curvature of $\ln m$ at $\beta=\frac12$.

\section*{S13. Numerical protocols}

\textit{Vertex factor.}---Haar matrices from the QR decomposition of complex Gaussian matrices
($4\times10^5$ samples). Closing legs $2,\dots,K$ with uniformly distributed phases
as in Eq.~\eqref{s:twoport}, and evaluating
$P_{s-1}(2/T_c-1)$ reproduces Eq.~\eqref{s:Jexact} at $s=\frac12$ and $0.3$ to four digits for $K=2,3,4$.

\textit{Wires.}---A high-energy white-noise wire is simulated as $30$ isotropic hyperbolic steps of
equal length, chosen so that $\Phi(\frac12)=e^{-\gamma L/2}$ exactly (Eq.~\eqref{s:Phi}). One generation of the recursion then
gives $m(\frac12)$ and $m(0.3)$ within $1\%$ of $KJ\Phi$.

\textit{Nonlinear recursion.}---Populations of $10^5$ branches (Fig.~\ref{fig:sfronts}: $5\times10^4$ and
$2\times10^4$), each stored as the phase of $r$ and $\ln(1-|r|^2)$, updated exactly through
Eqs.~\eqref{s:vertex}, \eqref{s:wire} and~\eqref{s:flux}, at zero absorption, $K=2$, $250$
generations. In the localized runs the drift of the median of $\ln\tau$ per generation, $-0.173$ and
$-0.268$ (COE, $\gamma L=0.56$, $0.66$) and $-0.165$ (CUE, $\gamma L=1.0$), compares with the Derrida--Spohn
rate $\min_\beta\beta^{-1}\ln m(\beta)$ (Eq.~\eqref{s:rate}), equal to $-0.078$, $-0.183$ and $-0.099$, shifted by the finite-population
correction $\pi^2\beta_vg''(\beta_v)/2\ln^2M\approx0.10$ of Ref.~\cite{S:BrunetDerrida1997} ($g=\ln m$, $M=10^5$):
$-0.178$, $-0.286$, $-0.204$. For the shape and position, separate runs with populations of
$4\times10^5$ branches, COE, $K=2$, $400$ generations, the last $50$ pooled; $\sigma$ computed for the
simulated wire differs from the root obtained with Eqs.~\eqref{s:m} and~\eqref{s:Phi} by less than $10^{-4}$. The ratio of the simulated
$\mathrm{Prob}(\tau>x)$ to Eq.~\eqref{s:conical}, with one fitted amplitude, is within about $3\%$ of unity for
$0.1\le\ln(1/x)\le6$, $7$ and $10$ at $\gamma L=0.10$, $0.20$ and $0.30$, respectively.

\textit{Normalized tail in Fig.~4b.}---For this comparison we ran six
independent populations of $4\times10^5$ branches at $\gamma L=0.30$
(COE, $K=2$). Starting from $\tau=1$, we iterated the recursion
for 400 generations and pooled the last 50 of each run.
We sampled the COE vertex in its polar representation and used
the 30 isotropic wire steps described above.
For each threshold $x$ we divided the fraction of branches with
$\tau>x$ by the mean of $-\frac12\ln(1-\tau)$ over the same samples.
The numerator and denominator are therefore correlated.
We used the continuum value $\sigma=0.202943$ in
Eq.~\eqref{s:normalizedtail}. The 30-step approximation gives
$\sigma=0.202903$.
The pooled estimate is $\A_0=6.60\times10^{-4}$ with a standard
error of $0.10\times10^{-4}$ estimated from the six runs.
On the grid $\ln(1/x)=j/4$ for $j=1,\ldots,40$, the empirical
tail probability increases from $1.05\times10^{-4}$ to $0.146$.
The maximum absolute relative deviation of the pooled ratio
from Eq.~\eqref{s:normalizedtail} is $1.50\%$ (rounded).
The corresponding maxima for the individual runs range from
$1.4\%$ to $3.4\%$. These comparisons concern the rare-event
region only. The plot extends to $\ln(1/x)=20$ to show the crossover
to the bulk.

\textit{Absorption and $K_\epsilon$.}---Populations of $5\times10^4$ branches, $250$--$300$ generations, with
absorption included in each of the $30$ wire steps as $w\to e^{-\alpha/30}w$,
with $\alpha$ from Eq.~\eqref{s:absorption}, so that a wire closed by a
perfect mirror has probability of no return $1-e^{-2\alpha}$. $\langle1/(\tau_L+\tau_R)\rangle$ is evaluated on pairs of
independent members of the stationary population. For the bulk crossover in Sec.~S11.2,
$\tau_{\rm med}$ is the median at $\alpha=0$ and
$\alpha=u\,\tau_{\rm med}$ is the absorption per wire.
This median differs from the geometric mean in Eq.~\eqref{s:typ}.

\textit{Absorption at $L_c$.}---An independent implementation with wires of $30$ weak scatterers (reflection amplitude complex Gaussian of variance $2\gamma L/30$, transmission
$\sqrt{1-|a|^2}\,e^{\ii\varphi}$ with a uniform random phase, the load multiplied by $e^{-\alpha/30}$ before each scatterer), COE vertices, $K=2$. The threshold of this discretization,
$\gamma L_c=0.466\pm0.003$, is the zero of $m(\frac12)-1$ computed on $2.4\times10^6$ loads uniform on the circle (the continuum value is $0.483$). Stationary runs: $10^5$ members, $300$ generations, converged
after about $20$. Finite trees: $n$ generations from the leaf condition (random phase, $\tau_{\rm leaf}=0,\frac12,1$), $4\times10^4$ members, $\alpha=10^{-1},\dots,10^{-4}$; closed trees
(mirror leaves) with $n=4,6,8$ and $\alpha$ down to $10^{-6}$.

\textit{Resonances.}---Random regular graphs with $K=2$ generated with \texttt{networkx}, box
disorder, the coupling $-\ii g$ with $g=1$ added at one site, and all complex eigenvalues found by
direct diagonalization: $N=512$, $1024$, $2048$, $4096$ with $48$, $96$, $48$, $48$ samples at $W=8$
and $48$, $24$, $12$, $4$ samples at $W=20$, keeping the resonances with $|E|<0.4$. The trace rule
$\sum_j\Gamma_j=2g$ holds to machine precision. The function $\A_N(\epsilon)$ is the exact product over
resonances of Eq.~\eqref{s:jensen}, averaged over $81$ energies in the window. On the infinite
lattice the cavity Green function at $E+\ii\epsilon$ is iterated by population dynamics
(the recursion~\eqref{s:tbcavity} with the energy term restored) ($2\times10^5$
members, $250$ iterations). The slope $\A'(\epsilon)$ (Eq.~\eqref{s:derivatives}) is obtained from the energy derivatives of the
cavity Green functions, propagated together with them. The same derivatives give the density
of broad resonances through Eq.~\eqref{s:KR}: at $z=E+\ii\Gamma/2$ the members with $|r|<\rho$ are
counted and $|\partial_Er|^2$ is summed over them, divided by $2\pi\rho^2$ per member; populations of
$2\times10^5$, $400$ iterations to equilibrate and $300$ to measure, at $E=0$ and $0.3$ ($0^+$ realized
as $10^{-8}$). The same runs reproduce $\A_0$ and $\langle t\rangle$ (Eqs.~\eqref{s:A0} and~\eqref{s:broad}).

\textit{Density of reflectionless coupling (Sec.~S8.2).}---Cavity population dynamics on the Bethe lattice
($K=2$, $g=1$, $E=0$, box disorder unless stated) with $M=4\times10^5$ members ($W\le6$ and $W=20$), $10^6$
($W=8$--$12$) and $2\times10^6$ ($W=14$), $200$--$400$ sweeps, $\epsilon=10^{-8}$--$10^{-9}$, and $8\times10^6$ to
$4\times10^7$ roots with $K+1=3$ neighbours drawn from the population; $p(0)$ of Eq.~\eqref{s:pdensity} from
$\mathrm{Prob}(|r|<\rho)/\pi\rho^2$ at $\rho=0.05$, $0.1$, $0.2$, $0.3$, stable to a few per cent except at $W=2$
(see Sec.~S8.2); the conditional mean of $|\partial_Er|^2$ over the same discs. Gaussian on-site disorder of
the same variance gives the same values at $W=1$, $2$, $4$ within the stated precision. Populations at
$W\ge16$ are not converged at $M=2\times10^6$ and are not used.

\section*{S14. Status of the results}

The energy-integrated sum rule~\eqref{s:sumrule} and its
consequences~\eqref{s:derivatives} and~\eqref{s:narrow}
hold with the energy averaging specified in Sec.~S2.2.
At fixed absorption the thermodynamic limit is independent
of the distant boundary by contraction on the tree (Sec.~S3.1)
and resolvent locality on a lattice (Sec.~S2.3).
The limiting width measure has the form~\eqref{s:delta}.
The identification of its singular weight in Eq.~\eqref{s:A0}
uses the logarithmic regularity discussed in Sec.~S2.3.
For the tree of wires, the factorization~\eqref{s:m}, the vertex and
wire factors~\eqref{s:Jexact} and~\eqref{s:Phi}, the threshold~\eqref{s:criterion}, the roots $\beta_*$ and $\frac12\pm\ii\sigma$
(Eqs.~\eqref{s:betastar} and~\eqref{s:sigma}) and the conical-function
solution of the rare-branch equation~\eqref{s:rare} are exact. The reduction to that equation
rests on the estimates of Sec.~S5.2, and the matching of its amplitude to the front, which
gives $\A_0\sim N_\xi^{-1/2}$ (Eq.~\eqref{s:A0scaling}), is a sketch supported by the populations of Sec.~S7.4, whose precision
does not yet separate the exponent $\frac12$ from its neighbours. The exponents of the delays and
of the resonance density in the localized phase and at the threshold follow from the
linear theory of Secs.~S4 and S6, with their prefactors left open. At $L=L_c$ the critical delay bound~\eqref{s:criticaldelaybound}
and passivity give a depth-independent lower bound on the local return
for mirror termination. Together with the radial wire estimate this
fixes the leading power of $K_\epsilon$ in the infinite metric tree
with uniform bulk absorption (Eq.~\eqref{s:Kcriticalbound}).
The boundary-selected limit discussed in Sec.~S11.3 lies outside
this conclusion. The tests of condensation on random regular graphs and
on the Bethe lattice (Sec.~S8.1) are numerical. The restructuring of
resonances in finite dimension and the point-contact exponents~\eqref{s:finited} are a conjecture,
resting on the scaling hypothesis for the multifractal local density of states and on the
assumption about its reactive part stated there.
The relation~\eqref{s:capped} is exact for any isotropic distribution of the reflection amplitude,
and Eq.~\eqref{s:AOPF} is exact given the $\sigma$-model representation~\eqref{s:PzOPF}. For the $\sigma$-model on the Bethe lattice the
separation of variables~\eqref{s:conj} and the regular solution~\eqref{s:sigmalin} of the linearized equation are
exact. The critical behaviour~\eqref{s:A0Bethe} also uses two assumptions stated in Sec.~S9.2, the diagonal
action of the link operator and the maximum of its eigenvalue at $s=\frac12$, and the matching to the nonlinear
front. It is a sketch at leading exponential accuracy.
The twist identities~\eqref{s:twistlimits} are exact.
Equation~\eqref{s:twistresult} gives the leading diffusive result for
a wide contact with negligible interface resistance.
The perfect-absorption interpretation of the sum rule and
Eqs.~\eqref{s:A0prob}, \eqref{s:KRsplit} (given regularity
at $r=0$) in Sec.~S2.5 are exact, as is the general
Green-function identity~\eqref{s:A0Green} of Sec.~S3.2.
The ratio~\eqref{s:A0p0} in Sec.~S7.4 follows to leading
order in the rare-branch approximation. The same holds for the
corresponding reduction~\eqref{s:rho0} of the density
of broad resonances at zero width to $\A_0$ times
$\langle|\partial_Er|^2\rangle_{r=0}$, whose estimate
through the delays of typical branches is a sketch.
The positivity of the local reflectionless density
is established analytically for the circular-vertex
metric tree (Sec.~S5.1) and for the conducting tight-binding
Bethe lattice at the band centre (Sec.~S8.2).
The relation~\eqref{s:p0wire} is exact for a regular
isotropic vertex density and a lossless wire.
The positivity statement~\eqref{s:p0box} does not
establish the weak-disorder asymptotics.
The estimated values of $p(0)$ for the tight-binding
model, including its non-monotonic dependence on
disorder, are numerical, and its scaling in finite
dimension is part of the conjecture of Sec.~S10.

\section*{References for the SI Appendix}
{\small
\begin{list}{[\arabic{sibibctr}]}{\usecounter{sibibctr}\setlength{\labelwidth}{2.2em}\setlength{\leftmargin}{2.8em}\setlength{\labelsep}{0.6em}\setlength{\itemsep}{0.2ex}}
\item\label{sibib:S:Fyodorov2003} Y.~V.~Fyodorov, Induced vs.\ spontaneous breakdown of
$S$-matrix unitarity: probability of no return in quantum chaotic and disordered
systems, JETP Lett.\ \textbf{78}, 250 (2003).

\item\label{sibib:S:MillerDerrida1994} J.~D.~Miller and B.~Derrida, Weak-disorder expansion
for the Anderson model on a tree, J.\ Stat.\ Phys.\ \textbf{75}, 357 (1994).

\item\label{sibib:S:MonthusGarel2009} C.~Monthus and T.~Garel, Anderson transition on the
Cayley tree as a traveling wave critical point for various probability
distributions, J.\ Phys.\ A: Math.\ Theor.\ \textbf{42}, 075002 (2009).

\item\label{sibib:S:AizenmanWarzel2011} M.~Aizenman and S.~Warzel, Absence of mobility edge for
the Anderson random potential on tree graphs at weak disorder, Europhys.\ Lett.\
\textbf{96}, 37004 (2011).

\item\label{sibib:S:DyatlovZworski2019} S.~Dyatlov and M.~Zworski, \emph{Mathematical Theory of Scattering
Resonances}, Graduate Studies in Mathematics Vol.~200 (American Mathematical Society,
Providence, 2019).

\item\label{sibib:S:DaviesPushnitski2011} E.~B.~Davies and A.~Pushnitski, Non-Weyl resonance asymptotics for
quantum graphs, Anal.\ PDE \textbf{4}, 729 (2011).

\item\label{sibib:S:ChenAnlageFyodorov2021} L.~Chen, S.~M.~Anlage, and Y.~V.~Fyodorov, Statistics
of complex Wigner time delays as a counter of $S$-matrix poles: theory and experiment,
Phys.\ Rev.\ Lett.\ \textbf{127}, 204101 (2021).

\item\label{sibib:S:ChenAnlageFyodorov2021b} L.~Chen, S.~M.~Anlage, and Y.~V.~Fyodorov,
Generalization of Wigner time delay to subunitary scattering systems, Phys.\ Rev.\ E
\textbf{103}, L050203 (2021).

\item\label{sibib:S:FyodorovSkvortsovTikhonov2024} Y.~V.~Fyodorov, M.~A.~Skvortsov, and
K.~S.~Tikhonov, Resonances in a single-lead reflection from a disordered medium:
$\sigma$-model approach, Ann.\ Phys.\ \textbf{460}, 169568 (2024).

\item\label{sibib:S:FyodorovMeibohm2026} Y.~V.~Fyodorov and J.~Meibohm, Density of reflection
resonances in one-dimensional disordered Schr\"odinger operators, New J.\ Phys.\
\textbf{28}, 034603 (2026).

\item\label{sibib:S:Fyodorov2026refl} Y.~V.~Fyodorov, Reflection resonances in the one-dimensional
Anderson localization: finite-length statistics, Wigner time delay, and boundary
eigenfunctions, arXiv:2608.15562.

\item\label{sibib:S:Moldauer1967} P.~A.~Moldauer, Unitary models of nuclear resonance reactions,
Phys.\ Rev.\ \textbf{157}, 907 (1967).

\item\label{sibib:S:Simonius1974} M.~Simonius, Unitarity and the energy averaged $S$-matrix,
Phys.\ Lett.\ B \textbf{52}, 279 (1974).

\item\label{sibib:S:FyodorovSommers1997} Y.~V.~Fyodorov and H.-J.~Sommers, Statistics of
resonance poles, phase shifts and time delays in quantum chaotic scattering: random
matrix approach for systems with broken time-reversal invariance, J.\ Math.\ Phys.\
\textbf{38}, 1918 (1997).

\item\label{sibib:S:KurilovOstrovsky2025} M.~S.~Kurilov and P.~M.~Ostrovsky, Density of scattering
resonances in a disordered system, SciPost Phys.\ \textbf{21}, 018 (2026) [arXiv:2512.18717].

\item\label{sibib:S:CombesThomas1973} J.~M.~Combes and L.~Thomas, Asymptotic behaviour of
eigenfunctions for multiparticle Schr\"odinger operators, Commun.\ Math.\ Phys.\
\textbf{34}, 251 (1973).

\item\label{sibib:S:Kirsch2008} W.~Kirsch, An invitation to random Schr\"odinger operators, in
\textit{Random Schr\"odinger Operators}, Panoramas et Synth\`eses \textbf{25}, 1 (Soci\'et\'e
Math\'ematique de France, Paris, 2008).

\item\label{sibib:S:FyodorovSavin2004} Y.~V.~Fyodorov and D.~V.~Savin, Statistics of impedance,
local density of states, and reflection in quantum chaotic systems with absorption,
JETP Lett.\ \textbf{80}, 725 (2004).

\item\label{sibib:S:KleinwachterRotter1985} P.~Kleinw\"achter and I.~Rotter, Phys.\ Rev.\ C
\textbf{32}, 1742 (1985).

\item\label{sibib:S:SokolovZelevinsky1989} V.~V.~Sokolov and V.~G.~Zelevinsky, Dynamics and
statistics of unstable quantum states, Nucl.\ Phys.\ A \textbf{504}, 562 (1989).

\item\label{sibib:S:CelardoKaplan2009} G.~L.~Celardo and L.~Kaplan, Superradiance transition in
one-dimensional nanostructures: an effective non-Hermitian Hamiltonian formalism, Phys.\
Rev.\ B \textbf{79}, 155108 (2009).

\item\label{sibib:S:CelardoEtAl2013} G.~L.~Celardo, A.~Biella, L.~Kaplan, and F.~Borgonovi,
Interplay of superradiance and disorder in the Anderson model, Fortschr.\ Phys.\
\textbf{61}, 250 (2013).

\item\label{sibib:S:PerssonEtAl2000} E.~Persson, I.~Rotter, H.-J.~St\"ockmann, and M.~Barth, Observation of
resonance trapping in an open microwave cavity, Phys.\ Rev.\ Lett.\ \textbf{85}, 2478 (2000).

\item\label{sibib:S:ChongEtAl2010} Y.~D.~Chong, L.~Ge, H.~Cao, and A.~D.~Stone, Coherent perfect
absorbers: time-reversed lasers, Phys.\ Rev.\ Lett.\ \textbf{105}, 053901 (2010).

\item\label{sibib:S:WanEtAl2011} W.~Wan, Y.~Chong, L.~Ge, H.~Noh, A.~D.~Stone, and H.~Cao,
Time-reversed lasing and interferometric control of absorption, Science \textbf{331}, 889 (2011).

\item\label{sibib:S:LiEtAl2017} H.~Li, S.~Suwunnarat, R.~Fleischmann, H.~Schanz, and T.~Kottos,
Random matrix theory approach to chaotic coherent perfect absorbers, Phys.\ Rev.\ Lett.\
\textbf{118}, 044101 (2017).

\item\label{sibib:S:FyodorovSuwunnaratKottos2017} Y.~V.~Fyodorov, S.~Suwunnarat, and T.~Kottos,
Distribution of zeros of the $S$-matrix of chaotic cavities with localized losses and coherent
perfect absorption: non-perturbative results, J.\ Phys.\ A: Math.\ Theor.\ \textbf{50}, 30LT01 (2017).

\item\label{sibib:S:FyodorovOsman2022} Y.~V.~Fyodorov and M.~Osman, Eigenfunction non-orthogonality
factors and the shape of CPA-like dips in a single-channel reflection from lossy chaotic cavities,
J.\ Phys.\ A: Math.\ Theor.\ \textbf{55}, 224013 (2022).

\item\label{sibib:S:SweeneyHsuStone2020} W.~R.~Sweeney, C.~W.~Hsu, and A.~D.~Stone, Theory of
reflectionless scattering modes, Phys.\ Rev.\ A \textbf{102}, 063511 (2020).

\item\label{sibib:S:PichlerEtAl2019} K.~Pichler, M.~K\"uhmayer, J.~B\"ohm, A.~Brandst\"otter,
P.~Ambichl, U.~Kuhl, and S.~Rotter, Random anti-lasing through coherent perfect absorption in a
disordered medium, Nature \textbf{567}, 351 (2019).

\item\label{sibib:S:AbrikosovRyzhkin1978}
A.~A.~Abrikosov and I.~A.~Ryzhkin, Conductivity of quasi-one-dimensional metal
systems, Adv. Phys. \textbf{27}, 147 (1978).

\item\label{sibib:S:Kolokolov1993}
I.~V.~Kolokolov, The method of functional integration for one-dimensional
localization, higher correlators, and the average current flowing in a mesoscopic
ring in an arbitrary magnetic field, Zh. Eksp. Teor. Fiz. \textbf{103}, 2196 (1993)
[JETP \textbf{76}, 1099 (1993)].

\item\label{sibib:S:DumazLabbe2023}
L.~Dumaz and C.~Labb\'e, The delocalized phase of the Anderson Hamiltonian in 1-D,
Ann. Probab. \textbf{51}, 805 (2023).

\item\label{sibib:S:Berezinskii1973} V.~L.~Berezinskii, Kinetics of a quantum particle in a
one-dimensional random potential, Zh.\ Eksp.\ Teor.\ Fiz.\ \textbf{65}, 1251 (1973)
[Sov.\ Phys.\ JETP \textbf{38}, 620 (1974)].

\item\label{sibib:S:Abrikosov1981} A.~A.~Abrikosov, The paradox with the static conductivity of a
one-dimensional metal, Solid State Commun.\ \textbf{37}, 997 (1981).

\item\label{sibib:S:Melnikov1980} V.~I.~Mel'nikov, Distribution of resistivity probabilities of a finite,
disordered system, Pis'ma Zh.\ Eksp.\ Teor.\ Fiz.\ \textbf{32}, 244 (1980) [JETP Lett.\
\textbf{32}, 225 (1980)].

\item\label{sibib:S:Dyson1953} F.~J.~Dyson, The dynamics of a disordered linear chain, Phys.\ Rev.\
\textbf{92}, 1331 (1953).

\item\label{sibib:S:TexierHagendorf2010} C.~Texier and C.~Hagendorf, Effect of boundaries on the
spectrum of a one-dimensional random mass Dirac Hamiltonian, J.\ Phys.\ A \textbf{43},
025002 (2010).

\item\label{sibib:S:ChalkerSiak1990} J.~T.~Chalker and S.~Siak, J.\ Phys.: Condens.\
Matter \textbf{2}, 2671 (1990).

\item\label{sibib:S:Efetov1985} K.~B.~Efetov, Anderson metal-insulator transition in a system of metal
granules: existence of a minimum metallic conductivity and a maximum dielectric
constant, Zh.\ Eksp.\ Teor.\ Fiz.\ \textbf{88}, 1032 (1985) [Sov.\ Phys.\ JETP \textbf{61},
606 (1985)].

\item\label{sibib:S:Efetov1987} K.~B.~Efetov, Anderson transition on a Bethe lattice (the
symplectic and orthogonal ensembles), Zh.\ Eksp.\ Teor.\ Fiz.\ \textbf{93}, 1125 (1987)
[Sov.\ Phys.\ JETP \textbf{66}, 634 (1987)].

\item\label{sibib:S:Zirnbauer1986} M.~R.~Zirnbauer, Localization transition on the Bethe lattice,
Phys.\ Rev.\ B \textbf{34}, 6394 (1986).

\item\label{sibib:S:Zirnbauer1986b} M.~R.~Zirnbauer, Nucl.\ Phys.\ B \textbf{265}, 375 (1986).

\item\label{sibib:S:Verbaarschot1988} J.~J.~M.~Verbaarschot, Graded symmetry and Anderson
localization on the Bethe lattice for time-reversal invariant systems, Nucl.\ Phys.\ B
\textbf{300}, 263 (1988).

\item\label{sibib:S:KottosSmilansky2000} T.~Kottos and U.~Smilansky, Chaotic scattering on graphs,
Phys.\ Rev.\ Lett.\ \textbf{85}, 968 (2000).

\item\label{sibib:S:Shapiro1983} B.~Shapiro, Quantum conduction on a Cayley tree, Phys.\ Rev.\
Lett.\ \textbf{50}, 747 (1983).

\item\label{sibib:S:GertsenshteinVasilev1959} M.~E.~Gertsenshtein and V.~B.~Vasil'ev, Waveguides with random inhomogeneities and
Brownian motion in the Lobachevsky plane, Teor.\ Veroyatn.\ Primen.\ \textbf{4}, 424 (1959)
[Theory Probab.\ Appl.\ \textbf{4}, 391 (1959)].

\item\label{sibib:S:Beenakker1997}
C.~W.~J. Beenakker,
Random-matrix theory of quantum transport,
Rev.\ Mod.\ Phys.\ \textbf{69}, 731--808 (1997).

\item\label{sibib:S:MirlinFyodorov1994} A.~D.~Mirlin and Y.~V.~Fyodorov, Distribution of local
densities of states, order parameter function, and critical behavior near the
Anderson transition, Phys.\ Rev.\ Lett.\ \textbf{72}, 526 (1994).

\item\label{sibib:S:MirlinFyodorov1991} A.~D.~Mirlin and Y.~V.~Fyodorov, Localization transition
in the Anderson model on the Bethe lattice: spontaneous symmetry breaking and
correlation functions, Nucl.\ Phys.\ B \textbf{366}, 507 (1991).

\item\label{sibib:S:Chavel1984} I.~Chavel, \textit{Eigenvalues in Riemannian Geometry}
(Academic Press, 1984), p.~246.

\item\label{sibib:S:ScardicchioVanoni2026} A.~Scardicchio and C.~Vanoni, Conformality
lost in Anderson localization in infinite dimensions, and regained in
finite dimensions: a phenomenological theory of the Anderson transition in
high dimensions, arXiv:2611.32725 (2026).

\item\label{sibib:S:SchomerusEtAl2002}
H.~Schomerus, M.~Titov, P.~W.~Brouwer, and C.~W.~J.~Beenakker,
Microscopic versus mesoscopic local density of states in one-dimensional
localization, Phys.\ Rev.\ B \textbf{65}, 121101(R) (2002).

\item\label{sibib:S:DerridaSpohn1988} B.~Derrida and H.~Spohn, Polymers on disordered trees, spin
glasses, and traveling waves, J.\ Stat.\ Phys.\ \textbf{51}, 817 (1988).

\item\label{sibib:S:Fyodorov2010} Y.~V.~Fyodorov, Multifractality and freezing phenomena in random energy landscapes:
an introduction, Physica A \textbf{389}, 4229 (2010).

\item\label{sibib:S:Biggins1977} J.~D.~Biggins, Chernoff's theorem in the branching random walk, J.\ Appl.\ Probab.\
\textbf{14}, 630 (1977).

\item\label{sibib:S:Bramson1978} M.~D.~Bramson, Maximal displacement of branching Brownian motion, Commun.\ Pure Appl.\
Math.\ \textbf{31}, 531 (1978).

\item\label{sibib:S:HuShi2009} Y.~Hu and Z.~Shi, Minimal position and critical martingale
convergence in branching random walks, and directed polymers on disordered trees, Ann.\
Probab.\ \textbf{37}, 742 (2009).

\item\label{sibib:S:Aidekon2013} E.~A\"id\'ekon, Convergence in law of the minimum of a branching
random walk, Ann.\ Probab.\ \textbf{41}, 1362 (2013).

\item\label{sibib:S:BrunetDerrida1997} E.~Brunet and B.~Derrida, Shift in the velocity of a
front due to a cutoff, Phys.\ Rev.\ E \textbf{56}, 2597 (1997).

\item\label{sibib:S:LalleySellke1997} S.~Lalley and T.~Sellke, Hyperbolic branching
Brownian motion, Probab.\ Theory Relat.\ Fields \textbf{108}, 171 (1997).

\item\label{sibib:S:ACT1973} R.~Abou-Chacra, D.~J.~Thouless, and P.~W.~Anderson, A selfconsistent
theory of localization, J.\ Phys.\ C \textbf{6}, 1734 (1973).

\item\label{sibib:S:TikhonovMirlin2021} K.~S.~Tikhonov and A.~D.~Mirlin, From Anderson
localization on random regular graphs to many-body localization, Ann.\ Phys.\
\textbf{435}, 168525 (2021).

\item\label{sibib:S:RizzoTarzia2024} T.~Rizzo and M.~Tarzia, Localized phase of the Anderson model on the Bethe lattice, Phys.\ Rev.\ B \textbf{110}, 184210 (2024).

\item\label{sibib:S:RizzoTarziaVecchiarelli2026} T.~Rizzo, M.~Tarzia and
A.~Vecchiarelli, Anomalous corrections to the inverse participation ratio
in the localized phase on the Bethe lattice: insights from a solvable
``toy'' non-linear $\sigma$-model, arXiv:2611.28709 (2026).

\item\label{sibib:S:DerridaSimon2007} B.~Derrida and D.~Simon, The survival probability of a
branching random walk in presence of an absorbing wall, Europhys.\ Lett.\ \textbf{78},
60006 (2007).

\item\label{sibib:S:GantertHuShi2011} N.~Gantert, Y.~Hu and Z.~Shi, Asymptotics for the
survival probability in a killed branching random walk, Ann.\ Inst.\ H.\
Poincar\'e Probab.\ Statist.\ \textbf{47}, 111 (2011).

\item\label{sibib:S:BBS2011} J.~Berestycki, N.~Berestycki, and J.~Schweinsberg, Survival of
near-critical branching Brownian motion, J.\ Stat.\ Phys.\ \textbf{143}, 833 (2011).

\item\label{sibib:S:LalleySellke1987} S.~P.~Lalley and T.~Sellke, A conditional limit theorem
for the frontier of a branching Brownian motion, Ann.\ Probab.\ \textbf{15}, 1052
(1987).

\item\label{sibib:S:TexierComtet1999} C.~Texier and A.~Comtet, Universality of the Wigner
time delay distribution for one-dimensional random potentials, Phys.\
Rev.\ Lett.\ \textbf{82}, 4220 (1999).

\item\label{sibib:S:GurevichShapiro2012}
E.~Gurevich and B.~Shapiro, Statistics of resonances in one-dimensional
disordered systems, Lith.\ J.\ Phys.\ \textbf{52}, 115--125 (2012).

\item\label{sibib:S:TikhonovMirlin2019a} K.~S.~Tikhonov and A.~D.~Mirlin, Statistics of
eigenstates near the localization transition on random regular graphs, Phys.\ Rev.\ B
\textbf{99}, 024202 (2019).

\item\label{sibib:S:EversMirlin2008} F.~Evers and A.~D.~Mirlin, Anderson transitions, Rev.\ Mod.\
Phys.\ \textbf{80}, 1355 (2008).

\item\label{sibib:S:VanoniKLA2026} C.~Vanoni, V.~E.~Kravtsov, A.~V.~Lunkin, and B.~L.~Altshuler,
Semi-fractality and localization on a chiral Cayley tree, arXiv:2607.18179 (2026).

\item\label{sibib:S:BMSA1998} P.~W.~Brouwer, C.~Mudry, B.~D.~Simons, and A.~Altland, Delocalization in coupled
one-dimensional chains, Phys.\ Rev.\ Lett.\ \textbf{81}, 862 (1998).

\item\label{sibib:S:BMF2000} P.~W.~Brouwer, C.~Mudry, and A.~Furusaki, Nonuniversality in quantum wires with
off-diagonal disorder: a geometric point of view, Nucl.\ Phys.\ B \textbf{565}, 653 (2000).

\item\label{sibib:S:Monthus2026} C.~Monthus, Statistical properties of valleys for diffusive potentials on random
continuous trees, with explicit results for the branching Brownian landscapes with or without drift,
arXiv:2612.10621 (2026).

\item\label{sibib:S:MFME2006} A.~D.~Mirlin, Y.~V.~Fyodorov, A.~Mildenberger, and F.~Evers, Exact
relations between multifractal exponents at the Anderson transition, Phys.\ Rev.\ Lett.\
\textbf{97}, 046803 (2006).

\item\label{sibib:S:Zworski1999} M.~Zworski, Dimension of the limit set and the density of resonances for
convex co-compact hyperbolic surfaces, Invent.\ Math.\ \textbf{136}, 353 (1999).

\item\label{sibib:S:GaspardRice1989} P.~Gaspard and S.~A.~Rice, Semiclassical quantization of the scattering
from a classically chaotic repellor, J.\ Chem.\ Phys.\ \textbf{90}, 2242 (1989).

\item\label{sibib:S:NonnenmacherZworski2009} S.~Nonnenmacher and M.~Zworski, Quantum decay rates in chaotic
scattering, Acta Math.\ \textbf{203}, 149 (2009).

\item\label{sibib:S:TitovFyodorov2000} M.~Titov and Y.~V.~Fyodorov, Time-delay correlations and
resonances in one-dimensional disordered systems, Phys.\ Rev.\ B \textbf{61}, R2444
(2000).

\item\label{sibib:S:TerraneoGuarneri2000} M.~Terraneo and I.~Guarneri, Distribution of resonance
widths in localized tight-binding models, Eur.\ Phys.\ J.\ B \textbf{18}, 303 (2000).

\item\label{sibib:S:OssipovKottosGeisel2000} A.~Ossipov, T.~Kottos, and T.~Geisel, Statistical
properties of phases and delay times of the one-dimensional Anderson model with one
open channel, Phys.\ Rev.\ B \textbf{61}, 11411 (2000).

\item\label{sibib:S:Klopp2016} F.~Klopp, Resonances for large one-dimensional ``ergodic'' systems,
Anal.\ PDE \textbf{9}, 259 (2016).

\item\label{sibib:S:KottosWeiss2002} T.~Kottos and M.~Weiss, Statistics of resonances and delay
times: a criterion for metal--insulator transitions, Phys.\ Rev.\ Lett.\ \textbf{89},
056401 (2002).

\item\label{sibib:S:WeissMendezBermudezKottos2006} M.~Weiss, J.~A.~M\'endez-Berm\'udez, and
T.~Kottos, Resonance width distribution for high-dimensional random media, Phys.\ Rev.\
B \textbf{73}, 045103 (2006).

\item\label{sibib:S:Kottos2005} T.~Kottos, Statistics of resonances and delay times in random
media: beyond random matrix theory, J.\ Phys.\ A \textbf{38}, 10761 (2005).

\item\label{sibib:S:MedinaKardarShapirWang1989} E.~Medina, M.~Kardar, Y.~Shapir, and X.~R.~Wang,
Interference of directed paths in disordered systems, Phys.\ Rev.\ Lett.\ \textbf{62},
941--944 (1989).

\item\label{sibib:S:SomozaOrtunoPrior2007} A.~M.~Somoza, M.~Ortu\~no, and J.~Prior, Universal
distribution functions in two-dimensional localized systems, Phys.\ Rev.\ Lett.\
\textbf{99}, 116602 (2007).

\item\label{sibib:S:IzemEtAl2025}
N.~Izem, B.~Georgeot, J.~Gong, G.~Lemari\'e, and S.~Mu,
Kardar--Parisi--Zhang and glassy properties in 2D Anderson
localization: eigenstates, Green functions and wave packets,
arXiv:2512.12085 (2025).

\item\label{sibib:S:BandeiraVecchiarelliTarzia2026} D.~Prado Bandeira, A.~Vecchiarelli, and
M.~Tarzia, Anderson localization on the Bethe lattice, arXiv:2606.24671 (2026).

\item\label{sibib:S:TikhonovMirlin2016} K.~S.~Tikhonov and A.~D.~Mirlin, Fractality of wave
functions on a Cayley tree: Difference between tree and locally tree-like graph
without boundary, Phys.\ Rev.\ B \textbf{94}, 184203 (2016).

\item\label{sibib:S:SonnerTikhonovMirlin2017} M.~Sonner, K.~S.~Tikhonov and A.~D.~Mirlin,
Multifractality of wave functions on a Cayley tree: From root to leaves, Phys.\
Rev.\ B \textbf{96}, 214204 (2017).

\item\label{sibib:S:Schuessler2010} A.~Schuessler, P.~M.~Ostrovsky, I.~V.~Gornyi, A.~D.~Mirlin,
Full counting statistics in disordered graphene at the Dirac point: From ballistics to diffusion,
Phys.\ Rev.\ B \textbf{82}, 085419 (2010).

\item\label{sibib:S:Nazarov1994} Yu.~V.~Nazarov, Limits of universality in disordered conductors,
Phys.\ Rev.\ Lett.\ \textbf{73}, 134 (1994).

\item\label{sibib:S:BorgonoviGuarneriShepelyansky1991} F.~Borgonovi, I.~Guarneri, and
D.~L.~Shepelyansky, Statistics of quantum lifetimes in a classically chaotic system,
Phys.\ Rev.\ A \textbf{43}, 4517 (1991).

\item\label{sibib:S:SkipetrovVanTiggelen2006} S.~E.~Skipetrov and B.~A.~van Tiggelen, Dynamics of
Anderson localization in open 3D media, Phys.\ Rev.\ Lett.\ \textbf{96}, 043902 (2006).

\item\label{sibib:S:JanssenMetzlerZirnbauer1999} M.~Janssen, M.~Metzler, and M.~R.~Zirnbauer,
Point-contact conductances at the quantum Hall transition, Phys.\ Rev.\ B \textbf{59},
15836 (1999).

\item\label{sibib:S:SlevinOhtsuki2014} K.~Slevin and T.~Ohtsuki, Critical exponent for the
Anderson transition in the three-dimensional orthogonal universality class, New J.\
Phys.\ \textbf{16}, 015012 (2014).

\item\label{sibib:S:RodriguezVasquezSlevinRomer2011} A.~Rodriguez, L.~J.~Vasquez, K.~Slevin, and
R.~A.~R\"omer, Multifractal finite-size scaling and universality at the Anderson
transition, Phys.\ Rev.\ B \textbf{84}, 134209 (2011).

\item\label{sibib:S:KuhlHoehmannMainStoeckmann2008} U.~Kuhl, R.~H\"ohmann, J.~Main, and
H.-J.~St\"ockmann, Resonance widths in open microwave cavities studied by harmonic
inversion, Phys.\ Rev.\ Lett.\ \textbf{100}, 254101 (2008).

\item\label{sibib:S:HemmadyEtAl2005} S.~Hemmady, X.~Zheng, E.~Ott, T.~M.~Antonsen, and
S.~M.~Anlage, Universal impedance fluctuations in wave chaotic systems, Phys.\ Rev.\
Lett.\ \textbf{94}, 014102 (2005).

\item\label{sibib:S:HuEtAl2008} H.~Hu, A.~Strybulevych, J.~H.~Page, S.~E.~Skipetrov, and
B.~A.~van Tiggelen, Localization of ultrasound in a three-dimensional elastic network,
Nat.\ Phys.\ \textbf{4}, 945 (2008).

\item\label{sibib:S:FaezEtAl2009} S.~Faez, A.~Strybulevych, J.~H.~Page, A.~Lagendijk, and
B.~A.~van Tiggelen, Observation of multifractality in Anderson localization of
ultrasound, Phys.\ Rev.\ Lett.\ \textbf{103}, 155703 (2009).

\item\label{sibib:S:RichardellaEtAl2010} A.~Richardella, P.~Roushan, S.~Mack, B.~Zhou, D.~A.~Huse,
D.~D.~Awschalom, and A.~Yazdani, Visualizing critical correlations near the
metal-insulator transition in Ga$_{1-x}$Mn$_x$As, Science \textbf{327}, 665 (2010).

\item\label{sibib:S:HulEtAl2004} O.~Hul, S.~Bauch, P.~Pako\'nski, N.~Savytskyy, K.~\.Zyczkowski,
and L.~Sirko, Experimental simulation of quantum graphs by microwave networks, Phys.\
Rev.\ E \textbf{69}, 056205 (2004).

\item\label{sibib:S:ArenzZirnbauer2026} J.~Arenz and M.~R.~Zirnbauer, Wegner model in high
dimension: singular continuous spectrum from U(1) symmetry breaking and AAT
self-consistency, arXiv:2611.24515v3.

\item\label{sibib:S:AizenmanWehr1990} M.~Aizenman and J.~Wehr, Rounding effects of quenched
randomness on first-order phase transitions, Commun.\ Math.\ Phys.\ \textbf{130},
489 (1990).

\item\label{sibib:S:NewmanStein1996} C.~M.~Newman and D.~L.~Stein, Spatial inhomogeneity and
thermodynamic chaos, Phys.\ Rev.\ Lett.\ \textbf{76}, 4821 (1996).

\item\label{sibib:S:Read2014} N.~Read, Short-range Ising spin glasses: the metastate
interpretation of replica symmetry breaking, Phys.\ Rev.\ E \textbf{90}, 032142
(2014).

\item\label{sibib:S:MirlinFyodorov1997} A.~D.~Mirlin and Y.~V.~Fyodorov, Localization and
fluctuations of local spectral density on treelike structures with large
connectivity: Application to the quasiparticle line shape in quantum dots,
Phys.\ Rev.\ B \textbf{56}, 13393 (1997).

\item\label{sibib:S:HerreKarcherTikhonovMirlin2023} J.-N.~Herre, J.~F.~Karcher, K.~S.~Tikhonov
and A.~D.~Mirlin, Ergodicity-to-localization transition on random regular graphs
with large connectivity and in many-body quantum dots, Phys.\ Rev.\ B \textbf{108},
014203 (2023).
\end{list}}


\begin{thebibliography}{113}

\bibitem{Fyodorov2003} Y.~V.~Fyodorov, Induced vs. spontaneous breakdown of {S}-matrix unitarity: probability of no return in quantum chaotic and disordered systems, JETP Lett. \textbf{78}, 250 (2003).

\bibitem{Wegner1979} F.~Wegner, The mobility edge problem: continuous symmetry and a conjecture, Z. Phys. B \textbf{35}, 207 (1979).

\bibitem{Efetov1983} K.~B.~Efetov, Supersymmetry and theory of disordered metals, Adv. Phys. \textbf{32}, 53 (1983).

\bibitem{EversMirlin2008} F.~Evers and A.~D.~Mirlin, {Anderson} transitions, Rev. Mod. Phys. \textbf{80}, 1355 (2008).

\bibitem{Efetov1985} K.~B.~Efetov, {Anderson} metal-insulator transition in a system of metal granules: existence of a minimum metallic conductivity and a maximum dielectric constant, Sov. Phys. JETP \textbf{61}, 606 (1985).

\bibitem{Efetov1987} K.~B.~Efetov, {Anderson} transition on a {B}ethe lattice (the symplectic and orthogonal ensembles), Sov. Phys. JETP \textbf{66}, 634 (1987).

\bibitem{Zirnbauer1986} M.~R.~Zirnbauer, Localization transition on the {B}ethe lattice, Phys. Rev. B \textbf{34}, 6394 (1986).

\bibitem{Zirnbauer1986b} M.~R.~Zirnbauer, {Anderson} localization and non-linear sigma model with graded symmetry, Nucl. Phys. B \textbf{265}, 375 (1986).

\bibitem{Verbaarschot1988} J.~J.~M.~Verbaarschot, Graded symmetry and {A}nderson localization on the {B}ethe lattice for time-reversal invariant systems, Nucl. Phys. B \textbf{300}, 263 (1988).

\bibitem{MirlinFyodorov1994} A.~D.~Mirlin and Y.~V.~Fyodorov, Distribution of local densities of states, order parameter function, and critical behavior near the {A}nderson transition, Phys. Rev. Lett. \textbf{72}, 526 (1994).

\bibitem{DyatlovZworski2019} S.~Dyatlov and M.~Zworski, \emph{Mathematical Theory of Scattering Resonances}, Graduate Studies in Mathematics, Vol.~200 (American Mathematical Society, Providence, 2019).

\bibitem{DaviesPushnitski2011} E.~B.~Davies and A.~Pushnitski, Non-{W}eyl resonance asymptotics for quantum graphs, Anal. PDE \textbf{4}, 729 (2011).

\bibitem{SokolovZelevinsky1989} V.~V.~Sokolov and V.~G.~Zelevinsky, Dynamics and statistics of unstable quantum states, Nucl. Phys. A \textbf{504}, 562 (1989).

\bibitem{HaakeEtAl1992} F.~Haake, F.~Izrailev, N.~Lehmann, D.~Saher, and H.-J.~Sommers, Statistics of complex levels of random matrices for decaying systems, Z. Phys. B \textbf{88}, 359 (1992).

\bibitem{FyodorovSommers1996} Y.~V.~Fyodorov and H.-J.~Sommers, Statistics of {S}-matrix poles in few-channel chaotic scattering: crossover from isolated to overlapping resonances, JETP Lett. \textbf{63}, 1026 (1996).

\bibitem{FyodorovSommers1997} Y.~V.~Fyodorov and H.-J.~Sommers, Statistics of resonance poles, phase shifts and time delays in quantum chaotic scattering: random matrix approach for systems with broken time-reversal invariance, J. Math. Phys. \textbf{38}, 1918 (1997).

\bibitem{SommersFyodorovTitov1999} H.-J.~Sommers, Y.~V.~Fyodorov, and M.~Titov, {S}-matrix poles for chaotic quantum systems as eigenvalues of complex symmetric random matrices: from isolated to overlapping resonances, J. Phys. A \textbf{32}, L77 (1999).

\bibitem{FyodorovKhoruzhenko1999} Y.~V.~Fyodorov and B.~A.~Khoruzhenko, Systematic analytical approach to correlation functions of resonances in quantum chaotic scattering, Phys. Rev. Lett. \textbf{83}, 65 (1999).

\bibitem{FyodorovOsman2022} Y.~V.~Fyodorov and M.~Osman, Eigenfunction non-orthogonality factors and the shape of {CPA}-like dips in a single-channel reflection from lossy chaotic cavities, J. Phys. A: Math. Theor. \textbf{55}, 224013 (2022).

\bibitem{KurilovOstrovsky2026} M.~S.~Kurilov and P.~M.~Ostrovsky, Density of scattering resonances in a disordered system, SciPost Phys. \textbf{21}, 018 (2026).

\bibitem{KottosSmilansky2000} T.~Kottos and U.~Smilansky, Chaotic scattering on graphs, Phys. Rev. Lett. \textbf{85}, 968 (2000).

\bibitem{GluckKolovskyKorsch2002} M.~Gl{\"u}ck, A.~R.~Kolovsky, and H.~J.~Korsch, {W}annier--{S}tark resonances in optical and semiconductor superlattices, Phys. Rep. \textbf{366}, 103 (2002).

\bibitem{KuhlHoehmannMainStoeckmann2008} U.~Kuhl, R.~H{\"o}hmann, J.~Main, and H.-J.~St{\"o}ckmann, Resonance widths in open microwave cavities studied by harmonic inversion, Phys. Rev. Lett. \textbf{100}, 254101 (2008).

\bibitem{ChenAnlageFyodorov2021} L.~Chen, S.~M.~Anlage, and Y.~V.~Fyodorov, Statistics of complex {W}igner time delays as a counter of {S}-matrix poles: theory and experiment, Phys. Rev. Lett. \textbf{127}, 204101 (2021).

\bibitem{PerssonEtAl2000} E.~Persson, I.~Rotter, H.-J.~St{\"o}ckmann, and M.~Barth, Observation of resonance trapping in an open microwave cavity, Phys. Rev. Lett. \textbf{85}, 2478 (2000).

\bibitem{TitovFyodorov2000} M.~Titov and Y.~V.~Fyodorov, Time-delay correlations and resonances in one-dimensional disordered systems, Phys. Rev. B \textbf{61}, R2444 (2000).

\bibitem{KunzShapiro2008} H.~Kunz and B.~Shapiro, Statistics of resonances in a semi-infinite disordered chain, Phys. Rev. B \textbf{77}, 054203 (2008).

\bibitem{Feinberg2009} J.~Feinberg, Statistics of resonances in one-dimensional continuous systems, Pramana \textbf{73}, 565 (2009).

\bibitem{Klopp2016} F.~Klopp, Resonances for large one-dimensional ``ergodic'' systems, Anal. PDE \textbf{9}, 259 (2016).

\bibitem{FyodorovMeibohm2026} Y.~V.~Fyodorov and J.~Meibohm, Density of reflection resonances in one-dimensional disordered {S}chr{\"o}dinger operators, New J. Phys. \textbf{28}, 034603 (2026).

\bibitem{Fyodorov2026refl} Y.~V.~Fyodorov, Reflection resonances in the one-dimensional {A}nderson localization: finite-length statistics, {W}igner time delay, and boundary eigenfunctions, arXiv:2608.15562 (2026).

\bibitem{TerraneoGuarneri2000} M.~Terraneo and I.~Guarneri, Distribution of resonance widths in localized tight-binding models, Eur. Phys. J. B \textbf{18}, 303 (2000).

\bibitem{OssipovKottosGeisel2000} A.~Ossipov, T.~Kottos, and T.~Geisel, Statistical properties of phases and delay times of the one-dimensional {A}nderson model with one open channel, Phys. Rev. B \textbf{61}, 11411 (2000).

\bibitem{HerreraGonzalezMendezBermudezIzrailev2019} I.~F.~Herrera-Gonz{\'a}lez, J.~A.~M{\'e}ndez-Berm{\'u}dez, and F.~M.~Izrailev, Complex energies of open one-dimensional disordered wires, {Physica E} \textbf{110}, 59 (2019).

\bibitem{BorgonoviGuarneriShepelyansky1991} F.~Borgonovi, I.~Guarneri, and D.~L.~Shepelyansky, Statistics of quantum lifetimes in a classically chaotic system, Phys. Rev. A \textbf{43}, 4517 (1991).

\bibitem{BarraGaspard2001} F.~Barra and P.~Gaspard, Transport and dynamics on open quantum graphs, Phys. Rev. E \textbf{65}, 016205 (2001).

\bibitem{GaspardSparenberg2022} D.~Gaspard and J.-M.~Sparenberg, Resonance distribution in the quantum random {L}orentz gas, Phys. Rev. A \textbf{105}, 042205 (2022).

\bibitem{SkipetrovVanTiggelen2006} S.~E.~Skipetrov and B.~A.~van Tiggelen, Dynamics of {A}nderson localization in open {3D} media, Phys. Rev. Lett. \textbf{96}, 043902 (2006).

\bibitem{FyodorovSkvortsovTikhonov2024} Y.~V.~Fyodorov, M.~A.~Skvortsov, and K.~S.~Tikhonov, Resonances in a single-lead reflection from a disordered medium: $\sigma$-model approach, Ann. Phys. \textbf{460}, 169568 (2024).

\bibitem{KottosWeiss2002} T.~Kottos and M.~Weiss, Statistics of resonances and delay times: a criterion for metal--insulator transitions, Phys. Rev. Lett. \textbf{89}, 056401 (2002).

\bibitem{Kottos2005} T.~Kottos, Statistics of resonances and delay times in random media: beyond random matrix theory, J. Phys. A \textbf{38}, 10761 (2005).

\bibitem{ACT1973} R.~Abou-Chacra, D.~J.~Thouless, and P.~W.~Anderson, A selfconsistent theory of localization, J. Phys. C \textbf{6}, 1734 (1973).

\bibitem{MirlinFyodorov1991} A.~D.~Mirlin and Y.~V.~Fyodorov, Localization transition in the {A}nderson model on the {B}ethe lattice: spontaneous symmetry breaking and correlation functions, Nucl. Phys. B \textbf{366}, 507 (1991).

\bibitem{MillerDerrida1994} J.~D.~Miller and B.~Derrida, Weak-disorder expansion for the {A}nderson model on a tree, J. Stat. Phys. \textbf{75}, 357 (1994).

\bibitem{MirlinFyodorov1997} A.~D.~Mirlin and Y.~V.~Fyodorov, Localization and fluctuations of local spectral density on treelike structures with large connectivity: application to the quasiparticle line shape in quantum dots, Phys. Rev. B \textbf{56}, 13393 (1997).

\bibitem{MonthusGarel2009} C.~Monthus and T.~Garel, {Anderson} transition on the {C}ayley tree as a traveling wave critical point for various probability distributions, J. Phys. A: Math. Theor. \textbf{42}, 075002 (2009).

\bibitem{BST2010} G.~Biroli, G.~Semerjian, and M.~Tarzia, {Anderson} model on {B}ethe lattices: density of states, localization properties and isolated eigenvalue, Prog. Theor. Phys. Suppl. \textbf{184}, 187 (2010).

\bibitem{DeLucaAltshulerKravtsovScardicchio2014} A.~De Luca, B.~L.~Altshuler, V.~E.~Kravtsov, and A.~Scardicchio, {Anderson} localization on the {B}ethe lattice: nonergodicity of extended states, Phys. Rev. Lett. \textbf{113}, 046806 (2014).

\bibitem{AltshulerCuevasIoffeKravtsov2016} B.~L.~Altshuler, E.~Cuevas, L.~B.~Ioffe, and V.~E.~Kravtsov, Nonergodic phases in strongly disordered random regular graphs, Phys. Rev. Lett. \textbf{117}, 156601 (2016).

\bibitem{KravtsovAltshulerIoffe2018} V.~E.~Kravtsov, B.~L.~Altshuler, and L.~B.~Ioffe, Non-ergodic delocalized phase in {A}nderson model on {B}ethe lattice and regular graph, Ann. Phys. \textbf{389}, 148 (2018).

\bibitem{TikhonovMirlin2016} K.~S.~Tikhonov and A.~D.~Mirlin, Fractality of wave functions on a {C}ayley tree: difference between tree and locally tree-like graph without boundary, Phys. Rev. B \textbf{94}, 184203 (2016).

\bibitem{SonnerTikhonovMirlin2017} M.~Sonner, K.~S.~Tikhonov, and A.~D.~Mirlin, Multifractality of wave functions on a {C}ayley tree: from root to leaves, Phys. Rev. B \textbf{96}, 214204 (2017).

\bibitem{TikhonovMirlin2021} K.~S.~Tikhonov and A.~D.~Mirlin, From {A}nderson localization on random regular graphs to many-body localization, Ann. Phys. \textbf{435}, 168525 (2021).

\bibitem{RizzoTarzia2024} T.~Rizzo and M.~Tarzia, Localized phase of the {A}nderson model on the {B}ethe lattice, Phys. Rev. B \textbf{110}, 184210 (2024).

\bibitem{BandeiraVecchiarelliTarzia2026} D.~Prado Bandeira, A.~Vecchiarelli, and M.~Tarzia, {Anderson} localization on the {B}ethe lattice, arXiv:2606.24671 (2026).

\bibitem{ScardicchioVanoni2026} A.~Scardicchio and C.~Vanoni, Conformality lost in {A}nderson localization in infinite dimensions, and regained in finite dimensions: a phenomenological theory of the {A}nderson transition in high dimensions, arXiv:2611.32725 (2026).

\bibitem{VanoniKLA2026} C.~Vanoni, V.~E.~Kravtsov, A.~V.~Lunkin, and B.~L.~Altshuler, Semi-fractality and localization on a chiral {C}ayley tree, arXiv:2607.18179 (2026).

\bibitem{RizzoTarziaVecchiarelli2026} T.~Rizzo, M.~Tarzia, and A.~Vecchiarelli, Anomalous corrections to the inverse participation ratio in the localized phase on the {B}ethe lattice: insights from a solvable ``toy'' non-linear $\sigma$-model, arXiv:2611.28709 (2026).

\bibitem{ArenzZirnbauer2026} J.~Arenz and M.~R.~Zirnbauer, {Wegner} model in high dimension: singular continuous spectrum from {U(1)} symmetry breaking and {AAT} self-consistency, arXiv:2611.24515 (2026).

\bibitem{AltshulerGefenKamenevLevitov1997} B.~L.~Altshuler, Y.~Gefen, A.~Kamenev, and L.~S.~Levitov, Quasiparticle lifetime in a finite system: a nonperturbative approach, Phys. Rev. Lett. \textbf{78}, 2803 (1997).

\bibitem{BaskoAleinerAltshuler2006} D.~M.~Basko, I.~L.~Aleiner, and B.~L.~Altshuler, Metal-insulator transition in a weakly interacting many-electron system with localized single-particle states, Ann. Phys. \textbf{321}, 1126 (2006).

\bibitem{JobstWarzelAltlandPollmann2026} B.~Jobst, S.~Warzel, A.~Altland, and F.~Pollmann, Localization transition in a spin chain with an exact {F}ock-space tree, arXiv:2611.21445 (2026).

\bibitem{TikhonovMirlinSkvortsov2016} K.~S.~Tikhonov, A.~D.~Mirlin, and M.~A.~Skvortsov, {Anderson} localization and ergodicity on random regular graphs, Phys. Rev. B \textbf{94}, 220203 (2016).

\bibitem{TikhonovMirlin2019a} K.~S.~Tikhonov and A.~D.~Mirlin, Statistics of eigenstates near the localization transition on random regular graphs, Phys. Rev. B \textbf{99}, 024202 (2019).

\bibitem{TikhonovMirlin2019} K.~S.~Tikhonov and A.~D.~Mirlin, Critical behavior at the localization transition on random regular graphs, Phys. Rev. B \textbf{99}, 214202 (2019).

\bibitem{KhaymovichKravtsov2021} I.~M.~Khaymovich and V.~E.~Kravtsov, Dynamical phases in a ``multifractal'' {R}osenzweig--{P}orter model, SciPost Phys. \textbf{11}, 045 (2021).

\bibitem{ColmenarezLuitzKhaymovichDeTomasi2022} L.~Colmenarez, D.~J.~Luitz, I.~M.~Khaymovich, and G.~De Tomasi, Sub-diffusive {T}houless time scaling in the {A}nderson model on random regular graphs, Phys. Rev. B \textbf{105}, 174207 (2022).

\bibitem{HerreKarcherTikhonovMirlin2023} J.-N.~Herre, J.~F.~Karcher, K.~S.~Tikhonov, and A.~D.~Mirlin, Ergodicity-to-localization transition on random regular graphs with large connectivity and in many-body quantum dots, Phys. Rev. B \textbf{108}, 014203 (2023).

\bibitem{Moldauer1967} P.~A.~Moldauer, Unitary models of nuclear resonance reactions, Phys. Rev. \textbf{157}, 907 (1967).

\bibitem{Simonius1974} M.~Simonius, Unitarity and the energy averaged {S}-matrix, Phys. Lett. B \textbf{52}, 279 (1974).

\bibitem{ChenAnlageFyodorov2021b} L.~Chen, S.~M.~Anlage, and Y.~V.~Fyodorov, Generalization of {W}igner time delay to subunitary scattering systems, Phys. Rev. E \textbf{103}, L050203 (2021).

\bibitem{AltshulerIoffeKravtsov2016} B.~L.~Altshuler, L.~B.~Ioffe, and V.~E.~Kravtsov, Multifractal states in self-consistent theory of localization: analytical solution, arXiv:1610.00758 (2016).

\bibitem{FyodorovSavin2004} Y.~V.~Fyodorov and D.~V.~Savin, Statistics of impedance, local density of states, and reflection in quantum chaotic systems with absorption, JETP Lett. \textbf{80}, 725 (2004).

\bibitem{AizenmanWarzel2011} M.~Aizenman and S.~Warzel, Absence of mobility edge for the {A}nderson random potential on tree graphs at weak disorder, {EPL} \textbf{96}, 37004 (2011).

\bibitem{Smilansky2004} U.~Smilansky, Irreversible quantum graphs, Waves Random Media \textbf{14}, 143 (2004).

\bibitem{Solomyak2004} M.~Solomyak, On a differential operator appearing in the theory of irreversible quantum graphs, Waves Random Media \textbf{14}, 173 (2004).

\bibitem{ChongEtAl2010} Y.~D.~Chong, L.~Ge, H.~Cao, and A.~D.~Stone, Coherent perfect absorbers: time-reversed lasers, Phys. Rev. Lett. \textbf{105}, 053901 (2010).

\bibitem{WanEtAl2011} W.~Wan, Y.~Chong, L.~Ge, H.~Noh, A.~D.~Stone, and H.~Cao, Time-reversed lasing and interferometric control of absorption, Science \textbf{331}, 889 (2011).

\bibitem{LiEtAl2017} H.~Li, S.~Suwunnarat, R.~Fleischmann, H.~Schanz, and T.~Kottos, Random matrix theory approach to chaotic coherent perfect absorbers, Phys. Rev. Lett. \textbf{118}, 044101 (2017).

\bibitem{FyodorovSuwunnaratKottos2017} Y.~V.~Fyodorov, S.~Suwunnarat, and T.~Kottos, Distribution of zeros of the {S}-matrix of chaotic cavities with localized losses and coherent perfect absorption: non-perturbative results, J. Phys. A: Math. Theor. \textbf{50}, 30LT01 (2017).

\bibitem{PichlerEtAl2019} K.~Pichler, M.~K{\"u}hmayer, J.~B{\"o}hm, A.~Brandst{\"o}tter, P.~Ambichl, U.~Kuhl, and S.~Rotter, Random anti-lasing through coherent perfect absorption in a disordered medium, Nature \textbf{567}, 351 (2019).

\bibitem{SweeneyHsuStone2020} W.~R.~Sweeney, C.~W.~Hsu, and A.~D.~Stone, Theory of reflectionless scattering modes, Phys. Rev. A \textbf{102}, 063511 (2020).

\bibitem{GertsenshteinVasilev1959} M.~E.~Gertsenshtein and V.~B.~Vasil'ev, Waveguides with random inhomogeneities and {B}rownian motion in the {L}obachevsky plane, Theory Probab. Appl. \textbf{4}, 391 (1959).

\bibitem{Abrikosov1981} A.~A.~Abrikosov, The paradox with the static conductivity of a one-dimensional metal, Solid State Commun. \textbf{37}, 997 (1981).

\bibitem{Melnikov1980} V.~I.~Mel'nikov, Distribution of resistivity probabilities of a finite, disordered system, JETP Lett. \textbf{32}, 225 (1980).

\bibitem{Shapiro1983} B.~Shapiro, Quantum conduction on a {C}ayley tree, Phys. Rev. Lett. \textbf{50}, 747 (1983).

\bibitem{ChalkerSiak1990} J.~T.~Chalker and S.~Siak, {Anderson} localisation on a {C}ayley tree: a new model with a simple solution, J. Phys.: Condens. Matter \textbf{2}, 2671 (1990).

\bibitem{DerridaSpohn1988} B.~Derrida and H.~Spohn, Polymers on disordered trees, spin glasses, and traveling waves, J. Stat. Phys. \textbf{51}, 817 (1988).

\bibitem{Biggins1977} J.~D.~Biggins, Chernoff's theorem in the branching random walk, J. Appl. Probab. \textbf{14}, 630 (1977).

\bibitem{LalleySellke1997} S.~Lalley and T.~Sellke, Hyperbolic branching {B}rownian motion, Probab. Theory Relat. Fields \textbf{108}, 171 (1997).

\bibitem{Bramson1978} M.~D.~Bramson, Maximal displacement of branching {B}rownian motion, Commun. Pure Appl. Math. \textbf{31}, 531 (1978).

\bibitem{HuShi2009} Y.~Hu and Z.~Shi, Minimal position and critical martingale convergence in branching random walks, and directed polymers on disordered trees, Ann. Probab. \textbf{37}, 742 (2009).

\bibitem{Aidekon2013} E.~A{\"i}d{\'e}kon, Convergence in law of the minimum of a branching random walk, Ann. Probab. \textbf{41}, 1362 (2013).

\bibitem{DerridaSimon2007} B.~Derrida and D.~Simon, The survival probability of a branching random walk in presence of an absorbing wall, {EPL} \textbf{78}, 60006 (2007).

\bibitem{BBS2011} J.~Berestycki, N.~Berestycki, and J.~Schweinsberg, Survival of near-critical branching {B}rownian motion, J. Stat. Phys. \textbf{143}, 833 (2011).

\bibitem{Nazarov1994} Yu.~V.~Nazarov, Limits of universality in disordered conductors, Phys. Rev. Lett. \textbf{73}, 134 (1994).

\bibitem{WeissMendezBermudezKottos2006} M.~Weiss, J.~A.~M{\'e}ndez-Berm{\'u}dez, and T.~Kottos, Resonance width distribution for high-dimensional random media, Phys. Rev. B \textbf{73}, 045103 (2006).

\bibitem{MendezBermudezKottos2005} J.~A.~M{\'e}ndez-Berm{\'u}dez and T.~Kottos, Probing the eigenfunction fractality using {Wigner} delay times, Phys. Rev. B \textbf{72}, 064108 (2005).

\bibitem{OssipovFyodorov2005} A.~Ossipov and Y.~V.~Fyodorov, Statistics of delay times in mesoscopic systems as a manifestation of eigenfunction fluctuations, Phys. Rev. B \textbf{71}, 125133 (2005).

\bibitem{MFME2006} A.~D.~Mirlin, Y.~V.~Fyodorov, A.~Mildenberger, and F.~Evers, Exact relations between multifractal exponents at the {A}nderson transition, Phys. Rev. Lett. \textbf{97}, 046803 (2006).

\bibitem{JanssenMetzlerZirnbauer1999} M.~Janssen, M.~Metzler, and M.~R.~Zirnbauer, Point-contact conductances at the quantum {H}all transition, Phys. Rev. B \textbf{59}, 15836 (1999).

\bibitem{SlevinOhtsuki2014} K.~Slevin and T.~Ohtsuki, Critical exponent for the {A}nderson transition in the three-dimensional orthogonal universality class, New J. Phys. \textbf{16}, 015012 (2014).

\bibitem{RodriguezVasquezSlevinRomer2011} A.~Rodriguez, L.~J.~Vasquez, K.~Slevin, and R.~A.~R{\"o}mer, Multifractal finite-size scaling and universality at the {A}nderson transition, Phys. Rev. B \textbf{84}, 134209 (2011).

\bibitem{WangGenack2011} J.~Wang and A.~Z.~Genack, Transport through modes in random media, Nature \textbf{471}, 345 (2011).

\bibitem{DavyGenack2018} M.~Davy and A.~Z.~Genack, Selectively exciting quasi-normal modes in open disordered systems, Nat. Commun. \textbf{9}, 4714 (2018).

\bibitem{HemmadyEtAl2005} S.~Hemmady, X.~Zheng, E.~Ott, T.~M.~Antonsen, and S.~M.~Anlage, Universal impedance fluctuations in wave chaotic systems, Phys. Rev. Lett. \textbf{94}, 014102 (2005).

\bibitem{FaezEtAl2009} S.~Faez, A.~Strybulevych, J.~H.~Page, A.~Lagendijk, and B.~A.~van Tiggelen, Observation of multifractality in {A}nderson localization of ultrasound, Phys. Rev. Lett. \textbf{103}, 155703 (2009).

\bibitem{RichardellaEtAl2010} A.~Richardella, P.~Roushan, S.~Mack, B.~Zhou, D.~A.~Huse, D.~D.~Awschalom, and A.~Yazdani, Visualizing critical correlations near the metal-insulator transition in {Ga$_{1-x}$Mn$_x$As}, Science \textbf{327}, 665 (2010).

\bibitem{HuEtAl2008} H.~Hu, A.~Strybulevych, J.~H.~Page, S.~E.~Skipetrov, and B.~A.~van Tiggelen, Localization of ultrasound in a three-dimensional elastic network, Nat. Phys. \textbf{4}, 945 (2008).

\bibitem{HulEtAl2004} O.~Hul, S.~Bauch, P.~Pako{\'n}ski, N.~Savytskyy, K.~{\.Z}yczkowski, and L.~Sirko, Experimental simulation of quantum graphs by microwave networks, Phys. Rev. E \textbf{69}, 056205 (2004).

\bibitem{FyodorovSavin2011} Y.~V.~Fyodorov and D.~V.~Savin, Resonance scattering of waves in chaotic systems, in \emph{The Oxford Handbook of Random Matrix Theory}, edited by G.~Akemann, J.~Baik, and P.~Di Francesco (Oxford University Press, Oxford, 2011) pp.~703--722.

\bibitem{Beenakker1997} C.~W.~J.~Beenakker, Random-matrix theory of quantum transport, Rev. Mod. Phys. \textbf{69}, 731 (1997).

\bibitem{Fyodorov2010} Y.~V.~Fyodorov, Multifractality and freezing phenomena in random energy landscapes: an introduction, Physica A \textbf{389}, 4229 (2010).

\end{thebibliography}
\end{document}